\documentclass[a4paper,nobind]{ociamthesis}

\correctionstrue

\usepackage[style=numeric, sorting=none, backend=biber, doi=true, isbn=false]{biblatex}
\newcommand*{\bibtitle}{References}

\usepackage{etoolbox}
\usepackage{changepage}

\usepackage[nomargin,inline,index,%
  status=draft 
]{fixme} 
\fxusetheme{colorsig}
\FXRegisterAuthor{fxAS}{anfxAS}{AS}
\FXRegisterAuthor{fxAB}{anfxAB}{AB}
\FXRegisterAuthor{fxNY}{anfxNY}{NY}
\FXRegisterAuthor{fxFZ}{anfxFZ}{FZ}
\FXRegisterAuthor{fxPH}{anfxPH}{PH}

\makeatletter
\DeclareFontFamily{OMX}{MnSymbolE}{}
\DeclareSymbolFont{MnLargeSymbols}{OMX}{MnSymbolE}{m}{n}
\SetSymbolFont{MnLargeSymbols}{bold}{OMX}{MnSymbolE}{b}{n}
\DeclareFontShape{OMX}{MnSymbolE}{m}{n}{
    <-6>  MnSymbolE5
   <6-7>  MnSymbolE6
   <7-8>  MnSymbolE7
   <8-9>  MnSymbolE8
   <9-10> MnSymbolE9
  <10-12> MnSymbolE10
  <12->   MnSymbolE12
}{}
\DeclareFontShape{OMX}{MnSymbolE}{b}{n}{
    <-6>  MnSymbolE-Bold5
   <6-7>  MnSymbolE-Bold6
   <7-8>  MnSymbolE-Bold7
   <8-9>  MnSymbolE-Bold8
   <9-10> MnSymbolE-Bold9
  <10-12> MnSymbolE-Bold10
  <12->   MnSymbolE-Bold12
}{}

\let\llangle\@undefined
\let\rrangle\@undefined
\DeclareMathDelimiter{\llangle}{\mathopen}%
                     {MnLargeSymbols}{'164}{MnLargeSymbols}{'164}
\DeclareMathDelimiter{\rrangle}{\mathclose}%
                     {MnLargeSymbols}{'171}{MnLargeSymbols}{'171}
\makeatother

\usepackage[inline]{enumitem}%

\usepackage{nicefrac}

\usepackage{proof}

\usepackage[most]{tcolorbox}
\newtcolorbox{myframe}[1][]{
  enhanced,
  arc=0pt,
  outer arc=0pt,
  colback=white,
  boxrule=0.5pt,
  boxsep=0mm,
  left=1mm,
  right=1mm,
  top=0.5mm,
  bottom=0.5mm,
  #1
}

\lstdefinelanguage{Scribble}{%
  basicstyle=\footnotesize\ttfamily,
  stringstyle=\color{Blue},
  showstringspaces=false,
  keywords={nested,new,calls,and,as,at,by,catches,choice,continue,do,from,global,import,instantiates,interruptible,local,module,or,par,protocol,rec,role,sig,throws,to,type,with,int,aux,reliable,crash},
  morestring=[b]",
  morestring=[b]',
  morecomment=[l][\color{greencomments}]{//},
}

\lstdefinelanguage{nuScr}{%
  basicstyle=\footnotesize\ttfamily,
  stringstyle=\color{Blue},
  showstringspaces=false,
  keywords={
    nested,new,calls,and,as,at,by,catches,choice,continue,do,from,global,import,instantiates,interruptible,local,module,or,par,protocol,rec,role,sig,throws,to,type,with,int,aux,
    safe
  },
  morestring=[b]",
  morestring=[b]',
  morecomment=[l][\color{greencomments}]{//},
  morecomment=[s][\color{magenta}]{(*}{*)},
}

\lstdefinelanguage{effpi}{
  keywords=[1]{
    case,class,sealed,abstract,object,extends,type,def,val,if,else,new,var,match
  },
  keywords=[2]{
    InChan,OutChan,RecVar,Rec,Out,In,InErr,Loop,
  },
  keywords=[3]{
    rec,send,receive,receiveErr,eval,par,Channel
  },
  keywordstyle=[1]{\color{blue}},
  keywordstyle=[2]{\color{ImperialIris}}, 
  keywordstyle=[3]{\color{OliveGreen}},
  otherkeywords={=>,.type,<:,>>:},
  morecomment=[l][\color{darkgray}]{//},
}

\usepackage{amsthm}
\usepackage{stmaryrd}
\usepackage{thmtools}
\usepackage{arydshln}

\usepackage{xifthen}
\usepackage{xspace}

\usepackage{mathtools}

\usepackage{balance}

\usepackage{hyperref}
\usepackage[capitalise]{cleveref}

\definecolor{ImperialBlue}{HTML}{003E74}
\definecolor{ImperialDarkGreen}{HTML}{02893B}
\definecolor{ImperialTangerine}{HTML}{EC7300}
\definecolor{ImperialIris}{HTML}{751E66}

\definecolor{RYB1}{RGB}{141, 211, 199}
\definecolor{RYB2}{RGB}{255, 255, 179}
\definecolor{RYB3}{RGB}{190, 186, 218}
\definecolor{RYB4}{RGB}{251, 128, 114}
\definecolor{RYB5}{RGB}{128, 177, 211}
\definecolor{RYB6}{RGB}{253, 180, 98}
\definecolor{RYB7}{RGB}{179, 222, 105}

\usetikzlibrary{automata, positioning, arrows, calc, fit}
\tikzset{
  >=stealth,
  node distance=2cm,
  every state/.style={thick, fill=gray!10},
  initial text=$ $,
}
\usepackage{pgfplots}
\pgfplotscreateplotcyclelist{stackexchange}{
  {RYB1!50!black,fill=RYB1},
  {RYB4!50!black,fill=RYB4},
  {RYB3!50!black,fill=RYB3},
  {RYB2!50!black,fill=RYB2},
  {RYB5!50!black,fill=RYB5},
  {RYB6!50!black,fill=RYB6},
  {RYB7!50!black,fill=RYB7},
}
\pgfplotscreateplotcyclelist{stackexchangePlusOne}{
  {RYB4!50!black,fill=RYB4},
  {RYB3!50!black,fill=RYB3},
  {RYB2!50!black,fill=RYB2},
  {RYB5!50!black,fill=RYB5},
  {RYB6!50!black,fill=RYB6},
  {RYB7!50!black,fill=RYB7},
}
\pgfplotsset{
  compat=1.8,
  /pgfplots/bar cycle list/.style={/pgfplots/cycle list={%
    {brown!60!black,fill=brown!30!white,mark=none},
    {red,fill=red!30!white,mark=none},
    {blue,fill=blue!30!white,mark=none},
    {black,fill=gray,mark=none},
    }
  },
}
\usepackage{tabularx}
\newcolumntype{L}{>{$}l<{$}}
\newcolumntype{C}{>{$}c<{$}}
\newcolumntype{P}[1]{>{\centering\arraybackslash$}p{#1}<{$}}
\usepackage{multirow}

\usepackage[export]{adjustbox}
\usepackage{ebproof}
\usepackage{exscale}

\Crefname{section}{\S\!}{\S\!}%
\Crefname{subsection}{\S\!}{\S\!}%
\Crefname{subsubsection}{\S\!}{\S\!}%
\Crefname{appendix}{Appendix \S\!}{Appendix \S\!}
\Crefname{definition}{Def.\@}{Defs.\@}%
\Crefname{figure}{Fig.\@}{Figs.\@}%
\Crefname{example}{Ex.\@}{Exs.\@}%
\Crefname{corollary}{Cor.\@}{Cors.\@}%
\Crefname{theorem}{Thm.\@}{Thms.\@}%
\Crefname{proposition}{Prop.\@}{Props.\@}%
\Crefname{lemma}{Lem.\@}{Lems.\@}
\Crefname{equation}{Eq.\@}{Eqs.\@}

\crefname{section}{\S\!}{\S\!}%
\crefname{subsection}{\S\!}{\S\!}%
\crefname{subsubsection}{\S\!}{\S\!}%
\crefname{appendix}{Appendix \S\!}{Appendix \S\!}
\crefname{definition}{Def.\@}{Defs.\@}%
\crefname{figure}{Fig.\@}{Figs.\@}%
\crefname{example}{Ex.\@}{Exs.\@}%
\crefname{corollary}{Cor.\@}{Cors.\@}%
\crefname{theorem}{Thm.\@}{Thms.\@}%
\crefname{proposition}{Prop.\@}{Props.\@}%
\crefname{lemma}{Lem.\@}{Lems.\@}
\crefname{equation}{Eq.\@}{Eqs.\@}

\usepackage{magicvariables}

\usepackage{verse}
\usepackage{epigraph} 
\usepackage{blindtext} 
\usepackage{expl3}
\usepackage{xparse}

\usepackage{tikz}
\usetikzlibrary{automata, positioning, arrows}

\usepackage{listings}
\usepackage{mathtools}

\newif\ifdraft%
  \draftfalse%
  \drafttrue%

\newcommand{\ifempty}[3]{%
  \ifthenelse{\isempty{#1}}{#2}{#3}%
}%

\newtoggle{techreport}%

\newtoggle{cruft}%
\newcommand{\dom}[1]{{\color{black}\operatorname{dom}\!\left({#1}\right)}}%
\newcommand{\fv}[1]{\operatorname{fv}\!\left({#1}\right)}
\newcommand{\fc}[1]{\operatorname{fc}\!\left({#1}\right)}
\newcommand{\dpv}[1]{\operatorname{dpv}\!\left({#1}\right)}
\newcommand{\fpv}[1]{\operatorname{fpv}\!\left({#1}\right)}
\newcommand{\unfold}[1]{%
  {\color{black}\operatorname{unf^{\ast}}\!\left({#1}\right)}}%
\newcommand{\unfoldOne}[1]{%
  {\color{black}\operatorname{unf}\!\left({#1}\right)}}%
\newcommand{\unfoldN}[2]{%
  {\color{black}\operatorname{unf^{#1}}\!\left({#2}\right)}}%
\newcommand{\notImpliedBy}{\mathrel{{\kern 1em}{\not{\kern -1em}\impliedby}}}%
\newcommand{\bnfsep}{\mathbin{\;\big|\;}}%

\def\eg{e.g.\@\xspace}%
\definecolor{ruleColor}{rgb}{0.1, 0.3, 0.1}
\newcommand{\inferrule}[1]{{\color{ruleColor}\textsc{\scriptsize [#1]}}}%
\newcommand{\inference}[3][]{\infer[\ifempty{#1}{}{\inferrule{#1}}]{#3}{#2}}%
\newcommand{\cinference}[3][]{\infer=[\ifempty{#1}{}{\inferrule{#1}}]{#3}{#2}}%
\newcommand{\predP}[1][]{\ifempty{#1}{\varphi}{\varphi_{#1}}}%
\newcommand{\predPApp}[2][]{\ifempty{#1}{\predP}{\predP[{#1}]}\!\left({#2}\right)}%

\newcommand{\bind}[2]{\nicefrac{#2}{#1}}%
\newcommand{\substenum}[1]{\mathord{\left\{{#1}\right\}}}%
\newcommand{\subst}[2]{\substenum{\bind{#1}{#2}}}%
\definecolor{hlColor}{rgb}{0.65, 1.0, 0.65}%

\newcommand{\lbbar}{\{\kern-0.2em|}
\newcommand{\rbbar}{|\kern-0.2em\}}

\newcommand{\hpFmt}[1]{{\color{black}{#1}}}%

\newcommand{\hpNil}{\hpFmt{\mathbf{end}}}%

\newcommand{\hpRes}[2]{\hpFmt{(\nu{#1}){#2}}}%
\newcommand{\piFmt}[1]{{\color{black}{#1}}}%
\newcommand{\piNil}{\piFmt{\mathbf{0}}}%
\definecolor{tyColorCustom}{rgb}{0.0, 0.0, 0.85}%
\newcommand{\tyCol}[1]{{\color{tyColorCustom}{#1}}}%
\newcommand{\tyFont}[1]{{#1}}%
\newcommand{\tyFmt}[1]{\tyCol{\tyFont{#1}}}%
\newcommand{\tyFontC}[1]{\operatorname{#1}}%
\newcommand{\tyFmtC}[1]{\tyCol{\tyFontC{#1}}}%

\newcommand{\stPJudge}[3]{%
  {#1} \mathrel{\tyCol{\vdash}} {#2} \mathrel{\triangleright} {#3}%
}%

\newcommand{\tyGround}[1][]{\tyFmt{\ifempty{#1}{B}{B_{#1}}}}%
\newcommand{\tyGroundi}[1][]{\tyFmt{\ifempty{#1}{B'}{B'_{#1}}}}%
\newcommand{\tyBool}{\tyFmtC{bool}}%
\newcommand{\tyUnit}{\tyFmtC{unit}}%
\newcommand{\tyInt}{\tyFmtC{int}}%
\newcommand{\tyReal}{\tyFmtC{real}}%
\newcommand{\tyS}[1][]{\tyCol{\ifempty{#1}{\tyFont{S}}{\tyFont{S}_{#1}}}}%
\newcommand{\tySi}[1][]{\tyCol{\ifempty{#1}{\tyFont{S}'}{\tyFont{S}'_{#1}}}}%
\newcommand{\tyT}[1][]{\tyCol{\ifempty{#1}{\tyFont{T}}{\tyFont{T}_{#1}}}}%
\newcommand{\tyTi}[1][]{\tyCol{\ifempty{#1}{\tyFont{T}'}{\tyFont{T}'_{#1}}}}%
\newcommand{\tyTii}[1][]{\tyCol{\ifempty{#1}{\tyFont{T}''}{\tyFont{T}''_{#1}}}}%
\newcommand{\muCol}[1]{{\color{red}#1}}%
\newcommand{\muWordEmpty}[1][]{\muCol{\epsilon}}%
{\centerline{\bf --- Begin Copied From Previous Paper ---} \hrule}%
{\hrule \centerline{\bf --- End Copied From Previous Paper ---}}%

{\centerline{\bf --- Begin Discussion\ifempty{#1}{}{: {#1}} ---}
  \hrule\vspace{1mm}}%
{\hrule\vspace{1mm}\centerline{\bf --- End Discussion ---}}%

\newtcolorbox{cross}{blank,breakable,parbox=false,
  overlay={\draw[red,line width=5pt] (interior.south west)--(interior.north east);
    \draw[red,line width=5pt] (interior.north west)--(interior.south east);}}

\definecolor{roleColor}{rgb}{0.5, 0.0, 0.0}
\newcommand{\roleCol}[1]{{\color{roleColor}#1}}%
\newcommand{\roleFmt}[1]{\ensuremath{{\boldsymbol{\roleCol{\mathtt{#1}}}}}\xspace}%

\newcommand{\roleP}[1][]{%
  \ifempty{#1}{{\color{roleColor}\roleFmt{p}}}{{\color{roleColor}\roleFmt{p}_{#1}}}%
}%
\newcommand{\rolePi}[1][]{%
  \ifempty{#1}{{\color{roleColor}\roleFmt{p}'}}{{\color{roleColor}\roleFmt{p}'_{#1}}}%
}%
\newcommand{\roleQ}[1][]{%
  \ifempty{#1}{{\color{roleColor}\roleFmt{q}}}{{\color{roleColor}\roleFmt{q}_{#1}}}%
}%
\newcommand{\roleR}[1][]{%
  \ifempty{#1}{{\color{roleColor}\roleFmt{r}}}{{\color{roleColor}\roleFmt{r}_{\!#1}}}%
}%
\newcommand{\roleRi}[1][]{%
  \ifempty{#1}{{\color{roleColor}\roleFmt{r}'}}{{\color{roleColor}\roleFmt{r}'_{\!#1}}}%
}%
\newcommand{\roleRii}[1][]{%
  \ifempty{#1}{{\color{roleColor}\roleFmt{r}''}}{{\color{roleColor}\roleFmt{r}''_{\!#1}}}%
}%

\newcommand{\roleC}[1][]{%
  \ifempty{#1}{{\color{roleColor}\roleFmt{c}}}{{\color{roleColor}\roleFmt{c}_{\!#1}}}%
}%

\newcommand{\roleS}[1][]{%
  \ifempty{#1}{{\color{roleColor}\roleFmt{s}}}{{\color{roleColor}\roleFmt{s}_{\!#1}}}%
}%
\definecolor{gtColor}{rgb}{0.43, 0.21, 0.1}
\newcommand{\gtFmt}[1]{\ensuremath{{\color{gtColor}#1}}\xspace}%
\newcommand{\gtMsgFmt}[1]{\gtFmt{\labFmt{#1}}}%
\newcommand{\gtLab}[1][]{%
  \ifempty{#1}{\gtMsgFmt{m}}{{\color{gtColor}\gtMsgFmt{m}_{#1}}}%
}%

\newcommand{\gtG}[1][]{\gtFmt{\ifempty{#1}{G}{G_{#1}}}}%

\newcommand{\gtSeq}{\mathbin{\gtFmt{.}}}%

\newcommand{\gtCommRaw}[3]{%
  \gtFmt{%
    {#1} {\to} {#2}{:}%
    \left\{%
      {#3}%
    \right\}%
  }%
}%
\newcommand{\gtComm}[6]{%
  \gtFmt{%
    \gtCommRaw{#1}{#2}{%
      \gtCommChoice{#4}{#5}{#6}%
    }_{#3}%
  }%
}%
\newcommand{\gtCommSingle}[5]{%
  \gtFmt{%
    {#1} {\to} {#2}{:}%
    \gtCommChoice{#3}{#4}{#5}%
  }%
}%
\newcommand{\gtCommChoice}[3]{%
  \gtFmt{%
    \gtMsgFmt{#1}\ifempty{#2}{}{({#2})}%
    \ifempty{#3}{}{\vphantom{x} \!\gtSeq\! {#3}}%
  }%
}%

\newcommand{\gtEnd}{\gtFmt{\mathbf{end}}}%

\newcommand{\gtRec}[2]{\gtFmt{\mu{#1}.{#2}}}%
\newcommand{\gtRecVarBase}{\gtFmt{\mathbf{t}}}%
\newcommand{\gtRecVar}[1][]{\gtFmt{\ifempty{#1}{\gtRecVarBase}{\gtRecVarBase_{#1}}}}%

\newcommand{\gtProj}[3][]{%
  {\color{stColor}\gtFmt{#2}\!\ifempty{#1}{\upharpoonright}{\upharpoonright_{#1}}\!\roleFmt{#3}}%
}%

\newcommand{\labFmt}[2][]{\ensuremath{\ifempty{#1}{\mathtt{#2}}{\mathtt{#2}\textsubscript{#1}}}\xspace}%

\definecolor{stColor}{rgb}{0, 0, 0.9}
\newcommand{\stFmt}[1]{\ensuremath{{\color{stColor}#1}}\xspace}%
\newcommand{\stFmtC}[1]{\stFmt{\operatorname{#1}}}

\newcommand{\stOut}[3]{\ifempty{#1}{}{\roleFmt{#1}}\stFmt{\oplus{#2}\ifempty{#3}{}{({#3})}}}%

\newcommand{\stChoice}[2]{\stLabFmt{#1}\ifempty{#2}{}{\stFmt{({#2})}}}%

\newcommand{\stSeq}{\mathbin{\!\stFmt{.}\!}}%
\newcommand{\stIntC}{\mathbin{\stFmt{\oplus}}}%
\newcommand{\stIntSum}[3]{\roleFmt{#1}\stFmt{\oplus\!\left\{#3\right\}_{#2}}}%
\newcommand{\stExtC}{\mathbin{\stFmt{\&}}}%
\newcommand{\stExtSum}[3]{\roleFmt{#1}\stFmt{\&\!\left\{#3\right\}_{#2}}}%
\newcommand{\stRec}[2]{\stFmt{\mu{#1}.{#2}}}%
\newcommand{\stEnd}{\stFmt{\mathbf{end}}}%

\newcommand{\stLabFmt}[1]{\stFmt{\labFmt{#1}}}%
\newcommand{\stLab}[1][]{%
  \ifempty{#1}{\stLabFmt{m}}{\stLabFmt{m}_{{\color{stColor}#1}}}
}%

\newcommand{\stS}[1][]{\stFmt{\ifempty{#1}{S}{S_{#1}}}}%
\newcommand{\stSi}[1][]{\stFmt{\ifempty{#1}{S'}{S'_{#1}}}}%

\newcommand{\stT}[1][]{\stFmt{\ifempty{#1}{T}{T_{#1}}}}%
\newcommand{\stTi}[1][]{\stFmt{\ifempty{#1}{T'}{T'_{#1}}}}%
\newcommand{\stRecVarBase}{\stFmt{\mathbf{t}}}%
\newcommand{\stRecVar}[1][]{\stFmt{\ifempty{#1}{\stRecVarBase}{\stRecVarBase_{#1}}}}%
\newcommand{\stRecVari}[1][]{\stFmt{\ifempty{#1}{\stRecVar'}{\stRecVar'_{#1}}}}%
\newcommand{\stProj}[2]{%
  {\color{stColor}\stFmt{#1} {\upharpoonright} \roleFmt{#2}}%
}%

\newcommand{\stSub}{\mathrel{\stFmt{\leqslant}}}%
\newcommand{\tyGroundSub}{\mathrel{\stFmt{{<}{:}}}}
\newcommand{\ltsSendRecv}[4]{\mpChanRole{#1}{#2}\mpFmt{[\roleFmt{#3}]}\labFmt{#4}}

\definecolor{mpColor}{rgb}{0, 0, 0}
\newcommand{\mpFmt}[1]{{\color{mpColor}#1}}%

\newcommand{\mpLab}[1][]{%
  \mpFmt{\ifempty{#1}{\labFmt{m}}{{\labFmt{m}}_{\mathnormal #1}}}%
}%
\newcommand{\mpLabCrash}[0]{\mpFmt{\labFmt{\mathbf{crash}}}}
\newcommand{\mpLabFmt}[1]{\mpFmt{\labFmt{#1}}}%

\newcommand{\mpChanRole}[2]{\mpFmt{{#1}[{#2}]}}%

\newcommand{\mpNil}{\mpFmt{\mathbf{0}}}%
\newcommand{\mpSeq}{\mathbin{\mpFmt{\!.\!}}}%
\newcommand{\mpIf}[3]{%
  \mpFmt{\mathbf{if}\,{#1}\,\mathbf{then}}\,{#2}\,\mathbf{else}\,{#3}%
}%
\newcommand{\mpChoice}[3]{%
  \mpFmt{%
    \mpLabFmt{#1}\ifempty{#2}{}{({#2})}\ifempty{#3}{}{\vphantom{x}\mpSeq {#3}}%
  }%
}%
\newcommand{\mpChoiceNoBind}[3]{%
  \mpFmt{%
    \mpLabFmt{#1}\ifempty{#2}{}{\langle{#2}\rangle}\ifempty{#3}{}{\vphantom{x}\mpSeq {#3}}%
  }%
}%
\newcommand{\mpBranchRaw}[3]{%
  \mpFmt{%
    {#1}[\roleFmt{#2}] \&%
      {#3}%
  }%
}%
\newcommand{\mpBranch}[7]{%
  \mpFmt{%
    {#1}[\roleFmt{#2}] \mathbin{\!\ifempty{\sum}{\sum}{\&}\!}%
    \ifempty{#3}{%
      \{\mpChoice{#4}{#5}{#6}\ifempty{#7}{}{,\;\mpChoice{\mpLabCrash}{}{#7}}\}_{#3}
    }{%
      \{\mpChoice{#4}{#5}{#6}\ifempty{#7}{}{,\;\mpChoice{\mpLabCrash}{}{#7}}\}_{#3}
    }%
  }%
}%
\newcommand{\mpBranchSingle}[5]{%
  \mpFmt{%
    {#1}[\roleFmt{#2}] \mathbin{\!\ifempty{\sum}{\sum}{\&}\!}%
    \mpChoice{#3}{#4}{#5}
  }%
}%
\newcommand{\mpSel}[5]{%
  \mpFmt{%
    {#1}[\roleFmt{#2}] \mathbin{\!\oplus\!}%
    \mpChoiceNoBind{#3}{#4}{#5}%
  }%
}%
\newcommand{\mpPar}{\mathbin{\mpFmt{\mid}}}%
\newcommand{\mpBigPar}[2]{\mathbin{\mpFmt{\big|_{#1}}{#2}}}%
\newcommand{\mpRes}[2]{\mpFmt{\left(\mathbf{\nu}{#1}\right){#2}}}%
\newcommand{\mpJustDef}[3]{%
  \mpFmt{{#1}(#2) = {#3}}%
}%
\newcommand{\mpDef}[4]{%
  \mpFmt{\mathbf{def}\;\mpJustDef{#1}{#2}{#3}\;\mathbf{in}\;{#4}}%
}%
\newcommand{\mpDefAbbrev}[2]{%
  \mpFmt{\mathbf{def}\;{#1}\;\mathbf{in}\;{#2}}%
}%
\newcommand{\mpCall}[2]{\mpFmt{{#1}\!\left\langle{#2}\right\rangle}}%
\newcommand{\mpCallSmall}[2]{\mpFmt{{#1}\langle{#2}\rangle}}
\newcommand{\mpErr}{\mpFmt{\boldsymbol{\mathtt{err}}}}%

\newcommand{\mpCtx}[1][]{\mpFmt{\ifempty{#1}{\mathbb{C}}{\mathbb{C}_{#1}}}}%
\newcommand{\mpCtxi}[1][]{\mpFmt{\ifempty{#1}{\mathbb{C}'}{\mathbb{C}'_{#1}}}}%
\newcommand{\mpCtxApp}[2]{{#1}\!\left[{#2}\right]}%

\newcommand{\mpV}[1][]{\mpFmt{\ifempty{#1}{v}{v_{#1}}}}

\newcommand{\mpE}[1][]{\mpFmt{\ifempty{#1}{e}{e_{#1}}}}%
\newcommand{\mpEi}[1][]{\mpFmt{\ifempty{#1}{e'}{e'_{#1}}}}%

\newcommand{\mpC}[1][]{\mpFmt{\ifempty{#1}{c}{c_{#1}}}}%
\newcommand{\mpCi}[1][]{\mpFmt{\ifempty{#1}{c'}{c'_{#1}}}}%
\newcommand{\mpD}[1][]{\mpFmt{\ifempty{#1}{d}{d_{#1}}}}%
\newcommand{\mpS}[1][]{\mpFmt{\ifempty{#1}{s}{s_{#1}}}}%
\newcommand{\mpSi}[1][]{\mpFmt{\ifempty{#1}{s'}{s'_{#1}}}}%
\newcommand{\mpSii}[1][]{\mpFmt{\ifempty{#1}{s''}{s''_{#1}}}}%
\newcommand{\mpX}[1][]{\mpFmt{\ifempty{#1}{X}{X_{#1}}}}%
\newcommand{\mpY}[1][]{\mpFmt{\ifempty{#1}{Y}{Y_{#1}}}}%
\newcommand{\mpP}[1][]{\mpFmt{\ifempty{#1}{P}{P_{#1}}}}%
\newcommand{\mpPi}[1][]{\mpFmt{\ifempty{#1}{P'}{P'_{#1}}}}%
\newcommand{\mpPii}[1][]{\mpFmt{\ifempty{#1}{P''}{P''_{#1}}}}%
\newcommand{\mpQ}[1][]{\mpFmt{\ifempty{#1}{Q}{Q_{#1}}}}%
\newcommand{\mpQi}[1][]{\mpFmt{\ifempty{#1}{Q'}{Q'_{#1}}}}%
\newcommand{\mpR}[1][]{\mpFmt{\ifempty{#1}{R}{R_{#1}}}}%
\newcommand{\mpRi}[1][]{\mpFmt{\ifempty{#1}{R'}{R'_{#1}}}}%
\newcommand{\mpDefD}[1][]{\mpFmt{\ifempty{#1}{D}{D_{#1}}}}%
\newcommand{\mpDefDi}[1][]{\mpFmt{\ifempty{#1}{D'}{D'_{#1}}}}%
\newcommand{\mpMove}{\to}%
\newcommand{\mpAnnot}[4]{{#1}{[#2]}{[#3]}{#4}}%
\newcommand{\mpMoveStar}{\mathrel{\mpMove{}^{\!\!\!*}}}%
\newcommand{\mpNotMoveP}[1]{\mpFmt{#1}\!\not{\!\!\!\mpMove}}%
\newcommand{\iruleMPRedCommExp}{R-$\oplus\&$-Exp}%
\newcommand{\iruleMPRedCommCh}{R-$\oplus\&$-Ch}%
\newcommand{\iruleMPRedCall}{R-$\mpX$}%
\newcommand{\iruleMPRedCongr}{R-$\equiv$}%
\newcommand{\iruleMPCtx}[1][]{R-Ctx\ifempty{#1}{}{#1}}
\newcommand{\iruleMPRedCtx}{\iruleMPCtx[]}%
\newcommand{\iruleMPErrLabel}{R-Err}%

\newcommand{\iruleMPIfTrue}{R-if-true}
\newcommand{\iruleMPIfFalse}{R-if-false}

\newcommand{\iruleSafeComm}{S-${\stIntC}{\stExtC}$}%
\newcommand{\iruleSafeRec}{S-$\stFmt{\mu}$}%
\newcommand{\iruleMove}{S-$\stEnvMove$}%
\newcommand{\iruleStSubEnd}{Sub-$\stEnd$}

\newcommand{\iruleStSubRecL}{Sub-$\stFmt{\mu}$L}
\newcommand{\iruleStSubRecR}{Sub-$\stFmt{\mu}$R}
\newcommand{\iruleStSubOut}{Sub-$\stFmt{\oplus}$}
\newcommand{\iruleStSubIn}{Sub-$\stFmt{\&}$}
\newcommand{\iruleStSubGround}{Sub-$\tyGround$}

\newcommand{\iruleMPEnd}{T-$\stEnvEndPred$}%
\newcommand{\iruleMPx}{T-$\mpFmt{x}$}%
\newcommand{\iruleMPSub}{T-Sub}%
\newcommand{\iruleMPNil}{T-$\mpNil$}%
\newcommand{\iruleMPDef}{T-$\mpFmt{\mathbf{def}}$}%
\newcommand{\iruleMPCond}{T-$\mpFmt{\mathbf{If}}$}%
\newcommand{\iruleMPCall}{T-Call}%
\newcommand{\iruleMPPar}{T-$\mpPar$}%
\newcommand{\iruleMPSafeRes}{T-$\mpFmt{\mathbf{\nu}}$}
\newcommand{\iruleMPBranch}{T-$\mpFmt{\&}$}%
\newcommand{\iruleMPSel}{T-$\mpFmt{\oplus}$}%

\newcommand{\iruleMPUnfL}{T-$\mpFmt{\mathbf{\mu}}$-L}
\newcommand{\iruleMPUnfR}{T-$\mpFmt{\mathbf{\mu}}$-R}

\newcommand{\iruleTCtxOut}{$\stEnv$-$\stFmt{\oplus}$}%
\newcommand{\iruleTCtxIn}{$\stEnv$-$\stFmt{\&}$}%
\newcommand{\iruleTCtxCom}{$\stEnv$-$\stFmt{\oplus\&}$}%
\newcommand{\iruleTCtxRec}{$\stEnv$-$\mu$}%
\newcommand{\iruleTCtxCong}{$\stEnv$-$\stEnvComp$}%
\newcommand{\stEnv}[1][]{\stFmt{\ifempty{#1}{\Delta}{\Delta_{#1}}}}%
\newcommand{\stEnvi}[1][]{\stFmt{\ifempty{#1}{\Delta'}{\Delta'_{#1}}}}%
\newcommand{\stEnvii}[1][]{\stFmt{\ifempty{#1}{\Delta''}{\Delta''_{#1}}}}%
\newcommand{\stEnviii}[1][]{\stFmt{\ifempty{#1}{\Delta'''}{\Delta'''_{#1}}}}%
\newcommand{\stEnvMap}[2]{\stFmt{\mpFmt{#1}\mathbin{\!:\!}{#2}}}%
\newcommand{\stEnvComp}{\mathpunct{\stFmt{,}}}%
\newcommand{\stEnvApp}[2]{\stFmt{#1\!\left(\mpFmt{#2}\right)}}%

\newcommand{\stEnvMove}{\mathrel{\stFmt{\to}}}%

\newcommand{\stEnvAnnotOutSym}{\stFmt{\oplus}}%
\newcommand{\stEnvAnnotInSym}{\stFmt{\&}}%
\newcommand{\stEnvAnnotGenericSym}[1][]{\stFmt{\ifempty{#1}{\alpha}{\alpha_{#1}}}}%
\newcommand{\stEnvMoveAnnot}[1]{\mathrel{\stFmt{\xrightarrow{#1}}}}
\newcommand{\stEnvMoveGenAnnot}{\stEnvMoveAnnot{\stEnvAnnotGenericSym}}%
\newcommand{\stEnvMoveInAnnot}[3]{%
  \stEnvMoveAnnot{\stEnvInAnnot{#1}{#2}{#3}}%
}%
\newcommand{\stEnvMoveOutAnnot}[3]{%
  \stEnvMoveAnnot{\stEnvOutAnnot{#1}{#2}{#3}}%
}%
\newcommand{\stEnvMoveCommAnnot}[4]{%
  \stEnvMoveAnnot{\ltsSendRecv{#1}{#2}{#3}{#4}}%
}%

\newcommand{\stEnvInAnnot}[3]{\mpChanRole{\mpS}{#1}:{#2}{\stEnvAnnotInSym}{#3}}%
\newcommand{\stEnvOutAnnot}[3]{\mpChanRole{\mpS}{#1}:{#2}{\stEnvAnnotOutSym}{#3}}%
\newcommand{\stEnvNotMoveP}[1]{{#1}\!\!\not\stEnvMove}%
\newcommand{\stEnvMoveStar}{\mathrel{\stFmt{\stEnvMove{}^{\!\!\!*}}}}%
\newcommand{\stEnvEndPred}{\operatorname{end}}%
\newcommand{\stEnvEndP}[1]{\stEnvEndPred(\stFmt{#1})}%

\newcommand{\stEnvSafePred}{\operatorname{safe}}%
\newcommand{\stEnvSafeP}[1]{\stEnvSafePred(\stFmt{#1})}%
\newcommand{\mpEnv}[1][]{\stFmt{\ifempty{#1}{\Gamma}{\Gamma_{#1}}}}%
\newcommand{\mpEnvi}[1][]{\stFmt{\ifempty{#1}{\Gamma'}{\Gamma'_{#1}}}}%
\newcommand{\mpEnvMap}[2]{\stFmt{\mpFmt{#1}{:}\stFmt{#2}}}%
\newcommand{\mpEnvComp}{\mathpunct{\stFmt{,}}}%
\newcommand{\stEnvEntails}[3]{%
  \stFmt{#1} \vdash \stFmt{\mpFmt{#2} \mathbin{\!:\!} {#3}}%
}%
\newcommand{\mpEnvEntails}[3]{%
  \stFmt{#1} \vdash \stFmt{\mpFmt{#2} \mathbin{\!:\!} \stFmt{#3}}%
}%

\newcommand{\probInterval}[1][]{\stFmt{\ifempty{#1}{\iota}{\iota_{#1}}}}%
\newcommand{\probIntervali}[1][]{\stFmt{\ifempty{#1}{\iota'}{\iota'_{#1}}}}%
\newcommand{\stPChoice}[3]{\stLabFmt{#1:#2}\ifempty{#3}{}{\stFmt{({#3})}}}%
\newcommand{\stIntPSum}[6]{\stIntSum{#1}{#2}{\stPChoice{#3}{#4}{#5} \stSeq #6}}
\newcommand{\mpPSel}[8]{%
  \mpFmt{%
    {#1}[\roleFmt{#2}] \mathbin{\!\ifempty{\sum}{\sum}{\oplus}\!}%
    \ifempty{#3}{%
      \{#8:\mpChoiceSend{#4}{#5}{#6}\ifempty{#7}{}{,\;\mpChoice{\mpLabCrash}{}{#7}}\}_{#3}
    }{%
      \{#8:\mpChoiceSend{#4}{#5}{#6}\ifempty{#7}{}{,\;\mpChoice{\mpLabCrash}{}{#7}}\}_{#3}
    }%
  }%
}%
\newcommand{\mpChoiceSend}[3]{%
  \mpFmt{%
    \mpLabFmt{#1}\ifempty{#2}{}{\langle{#2}\rangle}\ifempty{#3}{}{\vphantom{x}\mpSeq {#3}}%
  }%
}%

\newcommand{\defeq}{\vcentcolon=}
\newcommand{\mpMoveAnnotProb}[5]{\xrightarrow{\mpAnnot{#1}{#2}{#3}{#4}}_{#5}}%
\newcommand{\mpMoveLabelProb}[2]{\xrightarrow{#1}_{#2}}%

\newcommand{\mappings}[3]{\mpEnvMap{#1_1}{#2_1},\ldots,\mpEnvMap{#1_#3}{#2_#3}}
\newcommand{\procXargslist}{\tyGround[1], \ldots, \tyGround[n], \tyT[1], \ldots, \tyT[m]}

\newcommand{\stEnvMoveAnnotProb}[2]{\mathrel{\stFmt{\xrightarrow{#1}_{#2}}}}

\newcommand{\stEnvOutAnnotProb}[4]{\mpChanRole{\mpS}{#1}:{#2}{\stEnvAnnotOutSym}{\stChoice{#3}{#4}}}%

\newcommand{\stEnvMoveOutAnnotProb}[5]{%
  \stEnvMoveAnnotProb{\stEnvOutAnnotProb{#1}{#2}{#3}{#4}}{#5}}

\newcommand{\stEnvMoveCommAnnotProb}[5]{%
  \stEnvMoveAnnotProb{\ltsSendRecv{#1}{#2}{#3}{#4}}{#5}%
}%

\newcommand{\stEnvMoveGenAnnotProb}[1]{\stEnvMoveAnnotProb{\stEnvAnnotGenericSym}{#1}}

\newcommand{\stEnvMoveRolesProb}[3]{%
\stEnvMoveAnnotProb{\ltsSendRecv{}{#1}{#2}{}}{#3}%
}%

\newcommand{\listdef}{\widetilde{\mpDefD}}
\newcommand{\listdefArg}[1]{\widetilde{\mpDefD}_{#1}}
\newcommand{\listres}[2]{\hpFmt{(\nu \widetilde{#1})#2}}

\newcommand{\alphaeq}{=_\alpha}

\newcommand{\nodes}[1]{{\color{black}\operatorname{nodes}\!\left({#1}\right)}}%

\newcommand{\prismrole}[1]{{\fontfamily{qcr}\selectfont
#1
}}
\newcommand{\prismcommandgeneric}[5]{[#1]\,#2 \rightarrow \sum_{#3}#4: #5}
\newcommand{\prismcommand}[3]{[#1]\,#2 \rightarrow #3}
\newcommand{\prismmodule}[3]{\prismrole{#1}\!: \{#2\}_{#3}}
\newcommand{\prismmodulecomp}[3]{#1[#2]#3}
\newcommand{\prismbigcomp}[3]{[#1]_{#2}#3}

\newcommand{\irulePRISMsync}{M-sync}%
\newcommand{\irulePRISMnosync}{M-move}%
\newcommand{\irulePRISMstmove}{S-move}%

\newcounter{sarrow}
\newcommand\PRISMmove[2]{%
\stepcounter{sarrow}%
\mathrel{\begin{tikzpicture}[baseline= {( $ (current bounding box.south) + (0,-0.5ex) $ )}]
\node[inner sep=.5ex] (\thesarrow) {$\scriptstyle #1$};
\path[draw,<-,decorate,
  decoration={zigzag,amplitude=0.7pt,segment length=1.2mm,pre=lineto,pre length=4pt}] 
    (\thesarrow.south east) -- (\thesarrow.south west);
\node[inner sep=0pt, below right=-1pt of \thesarrow.south east] {$\scriptstyle #2$};
\end{tikzpicture}}%
}

\newcommand{\proj}[1]{\operatorname{proj}\!\left({#1}\right)}%
\newcommand{\messagelabels}[1]{\operatorname{labels}\!\left({#1}\right)}%
\newcommand{\labelsWithRole}[2]{\operatorname{labels_{#1}}\!\left({#2}\right)}%

\newcommand{\stEnvStar}{\mathrel{\stEnv{}^{\stFmt{*}}}}

\newcommand{\prismLabel}[3]{#1.#2.#3}

\newcommand{\projWithRole}[2]{\operatorname{proj_{#1}}\!\left(#2\right)}

\newcommand{\removeInterval}[2]{\texttt{remove}_{#2}\!\left(#1\right)}
\newcommand{\narrowInterval}[1]{\texttt{narrow}\!\left(#1\right)}
\newcommand{\narrowType}[1]{\texttt{n}\!\left(#1\right)}
\newcommand{\narrowTypeNoArgs}{\texttt{n}}
\newcommand{\removeIntervalNoArgs}{\texttt{remove}}
\newcommand{\narrowIntervalNoArgs}{\texttt{narrow}}
\newcommand{\dummy}[1]{\operatorname{dummy}\!\left(#1\right)}

\newcommand{\prismSafe}[1][]{%
  \Phi_{\text{safe}}%
  \ifx\\#1\\%
  \else%
    \left(#1\right)%
  \fi%
}

\newcommand{\prismDf}[1][]{%
  \Phi_{\text{df}}%
  \ifx\\#1\\%
  \else%
    \left(#1\right)%
  \fi%
}

\newcommand{\commands}[1]{\operatorname{commands}\!\left(#1\right)}

\newcommand{\rolesEnv}[1]{{\operatorname{roles}\left({#1}\right)}}%

\definecolor{PRISMcolor}{RGB}{83, 39, 40}
\newcommand{\prFmt}[1]{\ensuremath{{\color{PRISMcolor}\operatorname{#1}}}\xspace}%

\newcommand{\stSubP}{\stSub_{\text{p}}}
\newcommand{\stSubN}{\stSub_{\text{n}}}
\newcommand{\roleA}{\roleFmt{a}}

\definecolor{parColor}{RGB}{75, 40, 0}
\newcommand{\parFmt}[1]{\ensuremath{{\color{parColor}#1}}\xspace}%
\newcommand{\parIntSum}[2]{\parFmt{\oplus\!\left\{#1\right\}_{#2}}}%
\newcommand{\parLabFmt}[1]{\parFmt{\labFmt{#1}}}%
\newcommand{\parChoice}[2]{\parLabFmt{#1}\ifempty{#2}{}{\parFmt{({#2})}}}%
\newcommand{\parFmtC}[1]{\parFmt{\operatorname{#1}}}
\newcommand{\parSeq}{\mathbin{\!\parFmt{.}\!}}%
\newcommand{\parEnd}{\parFmt{\mathbf{end}}}%
\newcommand{\parExtSum}[2]{\parFmt{\&\!\left\{#1\right\}_{#2}}}%

\newcommand{\setOfIntervals}[1]{\left\{#1_{i}\right\}_{i \in I}}
\newcommand{\setOfIntervalsT}[2]{\left\{#1_{i}\right\}_{#2}}

\newcommand{\stPJudgeFmt}[3]{%
  \begin{array}{l}
  {#1} \mathrel{\tyCol{\vdash}} {#2} \\
  \phantom{{#1}\mathrel{\tyCol{\vdash}}} \mathrel{\triangleright} {#3}%
  \end{array}%
}%

\newcommand{\mdpSteps}{\texttt{steps}}
\newcommand{\mdpStepsArgs}[1]{\texttt{steps}\left(#1\right)}
\newcommand{\mdpAct}{\texttt{Act}}
\newcommand{\mdpDist}[1]{\operatorname{Dist}\left(#1\right)}

\newcommand{\prismSend}{\texttt{send}}
\newcommand{\prismPending}{\texttt{pending}}
\newcommand{\prismLab}[1]{\texttt{m}_{#1}}
\newcommand{\prismLabType}[1]{\texttt{mtype}_{#1}}

\newcommand{\pctlProb}[3]{\mathbf{P}_{#1 #2}[#3]}
\newcommand{\pctlNext}{\mathbf{X}}
\newcommand{\pctlGlobal}{\mathbf{G}}
\newcommand{\pctlFin}{\mathbf{F}}
\newcommand{\pctlUntil}[2]{#1 \mathbf{U} #2}
\newcommand{\pctlUntilBound}[3]{#1 \mathbf{U}^{\leq #2} #3}

\NewDocumentCommand{\stSelNew}{m o o o o o}{%
  \left(#1, \left\{%
    \IfValueT{#2}{%
      \begin{array}{l}
        #2
        \IfValueT{#3}{\\#3}%
        \IfValueT{#4}{\\#4}%
        \IfValueT{#5}{\\#5}%
        \IfValueT{#6}{\\#6}%
      \end{array}%
    }%
  \right\}\right)%
}

\newcommand{\mpXArgs}{\widetilde{x}: \widetilde{\tyGround}, \widetilde{y}: \widetilde{\tyT}}
\newcommand{\mpXArgsG}{\widetilde{x}: \widetilde{\tyGround}}
\newcommand{\mpXArgsT}{\widetilde{y}: \widetilde{\tyT}}

\newcommand{\df}[1]{\mathbf{df}\left(#1\right)}

\theoremstyle{definition}
\newtheorem{definition}{Definition}[chapter]
\newtheorem{theorem}[definition]{Theorem}
\newtheorem{lemma}[definition]{Lemma}
\newtheorem{example}[definition]{Example}
\newtheorem{corollary}[definition]{Corollary}

\theoremstyle{remark}
\newtheorem{remark}[definition]{Remark}

\title{A bottom-up approach to Probabilistic Multiparty Session Types}
\author{Word Count: 15,366}
\college{Kashish Raimalani}

\degree{MSc in Advanced Computer Science}
\degreedate{Trinity 2024}

\begin{document}

\setlength{\textbaselineskip}{22pt plus2pt}

\setlength{\frontmatterbaselineskip}{17pt plus1pt minus1pt}

\setlength{\baselineskip}{\textbaselineskip}


\setcounter{secnumdepth}{2}
\setcounter{tocdepth}{2}

\setlength{\parindent}{0pt}


\begin{romanpages}


\maketitle



\begin{abstract}
Distributed systems improve scalability by distributing tasks across multiple machines. However, ensuring their correctness is difficult. Bugs such as deadlocks are challenging to fix. Multiparty Session Types (MPSTs) provide a powerful formalism for specifying message-passing protocols. At the same time, probabilistic analysis has repeatedly proven invaluable in distributed systems, with Bitcoin's PoW protocol being a key example. It solves the trustless consensus problem by making the likelihood of a malicious actor controlling the network negligibly low. This thesis makes several contributions to developing a probabilistic variant of MPSTs (PMPSTs). We adapt the bottom-up approach to MPSTs to give a full characterization of PMPSTs, with new typing rules and a safety property. We prove the Subject Reduction Theorem and sketch a proof for Session Fidelity, a significant result that enables the verification of runtime properties during compilation. We encode PMPST typing contexts into PRISM modules using Markov Decision Processes, and properties such as deadlock-freedom and safety into Probabilistic Computational Tree Logic.  The encoding is implemented in PRISM, facilitating the efficient verification of deadlock-freedom. This work lays the foundation for a unified framework of Probabilistic Model Checking and type-checking for concurrent systems by combining the ease and efficiency of existing model checkers with the safety guarantees of session types.
\end{abstract}


\dominitoc 

\flushbottom

{
  \hypersetup{linkcolor=black}
  \tableofcontents
}




\end{romanpages}

\flushbottom





\chapter{\label{ch-intro}Introduction} 
In the realm of concurrent and distributed systems, ensuring correctness is a paramount yet complex task. Developing distributed systems is inherently challenging because of all the possible ways in which processes can interleave. This can lead to bugs such as deadlocks, where processes are unable to proceed because each of them is waiting for another to complete an action. Sometimes, bugs only arise in a particular order of interleavings, making debugging notoriously hard for developers.

Given the complexity of distributed systems, it is crucial to employ formal tools to analyze their behavior rigorously. These tools provide proofs that a process is free from certain errors and bugs. To this end, \textbf{session types} have emerged as a powerful formalism for specifying message-passing protocols, i.e., protocols in which processes communicate by sending and receiving messages rather than shared memory. Introduced by Honda et. al in \cite{introToBST, introToBST2, introToBST3}, session types are a type system for concurrent $\pi$-calculi that have now been incorporated into mainstream programming languages \cite{sessPL}. They were originally conceived for two-party communications, founded on the principle of \emph{duality} between the pair of interacting processes. This notion of duality was later extended to \emph{consistency} in Multiparty Session Types (MPSTs) \cite{introToMPST} and is referred to as the Top-down Approach. MPSTs abstract the structure of interactions between processes and guarantee that a well-typed process conforms to its specification. 

However, Scalas and Yoshida found this approach to be overly constraining \cite{lessIsMore}. Consistency is a syntactic notion that was unable to capture the inter-dependencies between different participants in a protocol. They introduced a more flexible, bottom-up approach to MPSTs, eschewing the restrictive consistency condition and introducing a more flexible \emph{safety} condition. This novel method integrated type-checking with model-checking. 

Concurrently, the field has seen advancements in incorporating probabilities into MPSTs \cite{prast, intervalsjour, inversoConcur2020}. This inclusion is motivated by the usefulness of probabilistic behaviors in distributed systems like \textbf{smart contracts} in Blockchain technology. Blockchain is a decentralised technology that implements a distributed ledger, recording and verifying transactions across a network of nodes without relying on a central authority. Instead, transactions are validated by the nodes themselves. This technology is most famously employed by the cryptocurrency Bitcoin.  While decentralisation is good for transparency, it also runs into a well-known issue. New transactions (also called \textbf{blocks}) are added to the ledger all the time. There may be broadcast delays, network issues, or malicious participants that cause different nodes to add different blocks to the ledger. The Bitcoin protocol has to decide which version of the ledger is the correct one. While this problem was demonstrated to be impossible in \cite{bitcoinImposs}, the protocol still guarantees that \emph{eventually}, all nodes will agree on the same ledger. They may disagree in the last `n' transactions, but after this point, the probability of disagreement is so small we may safely ignore it. This is just one example of how probabilistic behaviors can be useful in distributed systems.

Work has been done to analyse such protocols \cite{bitcoin} from a model-checking perspective. We approach this problem from a type-theoretic perspective by merging the bottom-up approach to MPSTs with probabilistic elements, thus laying the groundwork for a unified framework of Probabilistic Model Checking (PMC) and type-checking. This not only allows us to verify the correctness of the protocol but also \emph{statically} enforce desired runtime properties like deadlock-freedom and liveness.

In the field of PMC, the PRISM model-checker \cite{prismTool} stands out as a widely adopted tool. Its versatility ranges from security protocols \cite{prismsec} to biological systems \cite{prismbio}. We develop a tool that translates Probabilistic Multiparty Session Types (PMPSTs) into PRISM modules. This translation enables the verification of critical properties such as deadlock-freedom through model-checking.

\section{Contributions}

The main contributions of this work are as follows:

\begin{enumerate}[itemsep=-3pt,before=\vspace{-10pt}, after=\vspace{-5pt}]
    \item We adapt the definition of the aforementioned \emph{safety} property from \cite{lessIsMore} to a more conventional typing system while providing clarity on the conflicting definitions of subtyping in literature. 
    \item The bottom-up approach to MPSTs is adapted to Probabilistic Multiparty Session Types, providing syntax, semantics, and typing rules. The notion of safety is also adapted to this new setting. As compared to \cite{lessIsMore}, we use a more complex version of the $\pi$-calculus that can express conditional statements.
    \item We prove the Subject Reduction Theorem for PMPSTs, which ensures a well-typed process does not go wrong. 
    \item Session Fidelity, the converse of Subject Reduction, is the key result that allows us to prove dynamic properties of processes via types. All intermediate results are proved and a proof sketch of the main theorem is provided. The addition of conditionals makes this proof more challenging than previous works \cite{lessIsMore}.
    \item We encode typing contexts for PMPSTs into PRISM modules. Typing contexts are represented via Interval Markov Decision Processes, that can model both non-determinism and probability. This gives us an efficient way of verifying the aforementioned dynamic properties. 
    \item The properties we consider are deadlock-freedom and safety. They are encoded into Probabilistic Computational Tree Logic or PCTL, so they may be directly model-checked by PRISM.
    \item Finally, the ability to parse, translate, and model-check a typing context is added to PRISM. Examples are provided along with the code to demonstrate the utility of this tool.
\end{enumerate}

\section{Related Work}

\textbf{Probabilistic Session Types}. Bogdan and Ciobanu studied interval probabilities in session types \cite{intervalsjour} in 2022. Although they focus on a Top-down approach to MPSTs, they also prove properties about safety. \label{rel-work-bogdan} Our work mainly differs from theirs in terms of our operational semantics. They define the reductions to be fully probabilistic, while we define them to be non-deterministic in reductions and probabilistic in choice. We believe the former approach does not capture the essence of session types, and may even lead to errors when reasoning about liveness. More details in Chapter \ref{change:bogdan}.

Probabilistic Session Types were also studied in great detail by Das et. al \cite{prast}. They provide a multiverse semantics, incorporating both non-deterministic and probabilistic choice in the selection operator itself, while also taking into account the non-determinism in reductions. Their work focuses on automatic resource analysis via session types, while Inverso et. al \cite{inversoConcur2020} focus on a user-defined notion of successful termination. Both works are restricted to Binary Session Types, but we focus on Multiparty Session Types. 

\textbf{Probabilistic Model Checking}. Variants of the probabilistic $\pi$-calculus were studied in \cite{modelCheckProbPi, probPiSecurity}. This work demonstrates the usefulness of probabilistic $\pi$-calculus in security protocols. In our work, we aim to leverage the existing model-checking techniques to \emph{statically} enforce the properties explored in previous works. Lastly, \cite{chorPrism} introduced a probabilistic choreography language and its translation into PRISM. Their work also uses a Top-down approach, thus suffering from the same limitations described in \cite{lessIsMore}.

\section{Outline}

The rest of the thesis is structured as follows:

Chapter \ref{ch-prelim} provides the necessary background on Multiparty Session Types including syntax, semantics, typing rules, and subtyping. Chapter \ref{ch-safetyandcons} compares the Top-down and Bottom-up approaches to MPSTs, and adapts the notion of safety to our typing rules. Chapter \ref{ch-probpi} extends the $\pi$-calculus and MPSTs with probabilities. All relevant theory is derived, including syntax, semantics, typing rules. Subject Reduction and Session Fidelity are proved. Chapter \ref{ch-runtime} gives an overview of the PRISM model checker and the logic used by it, PCTL. We also define an operational semantics for PRISM IMDPs and an encoding of PMPSTs into PRISM modules with examples. Chapter \ref{ch-conc} concludes the thesis and provides directions for future work.

\chapter{\label{ch-prelim}Preliminaries}
We begin this chapter by presenting the syntax and semantics of the multiparty session $\pi$-calculus. Consider the following example about a small arithmetic service, adpated from \cite{gayAndHole}: A $\roleC$lient can select an addition service or a multiplication service. In either case, it sends two integers to the $\roleS$erver, and the $\roleS$erver returns their sum or product, as requested. In terms of the multiparty session $\pi$-calculus, the $\roleC$lient and $\roleS$erver processes are represented by the following, intuitive, syntax:

\smallskip
\centerline{\(
\label{eg-arith-service}
\begin{array}{c@{\vspace{0.5em}}}
    \mpP[\roleC] = 
        \mpSel{\mpChanRole{\mpS}{\roleC}}{\roleS}{add}{5}{\mpSel{
            \mpChanRole{\mpS}{\roleC}}{\roleS}{add}{10}{\mpBranchSingle{
                \mpChanRole{\mpS}{\roleC}}{\roleS}{sum}{y}{\mpNil}
            }}
    \\
    \mpP[\roleS] = \mpBranchRaw{\mpChanRole{\mpS}{\roleS}}{\roleC}{
        \left\{\!
        \begin{array}{l}
            \mpChoice{add}{x}{
                \mpBranchSingle{\mpChanRole{\mpS}{\roleS}}{\roleC}{add}{z}{\mpSel{\mpChanRole{\mpS}{\roleS}}{\roleC}{sum}{x+z}{
                    \mpNil
                }}
            } \\
            \mpChoice{mult}{x}{
                \mpBranchSingle{\mpChanRole{\mpS}{\roleS}}{\roleC}{mult}{z}{\mpSel{\mpChanRole{\mpS}{\roleS}}{\roleC}{product}{x*z}{
                    \mpNil
                }}
            }
        \end{array}
        \right\}
    }
\end{array}
\)}

Here we define a client that chooses to add 5 and 10, but this choice is arbitary. 

$\mpS$ is the \emph{session} on which the $\roleC$lient and $\roleS$erver communicate. $\mpChanRole{\mpS}{\roleS}$ and $\mpChanRole{\mpS}{\roleC}$ are the channel endpoints on session $\mpS$ used by the $\roleS$erver and $\roleC$lient respectively. $\mpFmt{\oplus}$ represents \emph{internal choice}, also known as \emph{selection}, and $\mpFmt{\&}$ represents \emph{external choice} or \emph{branching}.

We may want to extend this service such that the $\roleS$erver (resp. $\roleC$lient) can receive (resp. send) an indefinite amount of addition or muliplication requests. Recursion in $\pi$-calculus is represented with the help of the $\mathbf{def}$ operator:

\smallskip
\centerline{\(
\begin{array}{c@{\vspace{0.5em}}}
    \mpP[\roleFmt{rc}] = \mpDef{\mpX}{x}{
        \mpSel{x}{\roleS}{add}{5}{\mpSel{
            x}{\roleS}{add}{10}{\mpBranchSingle{
                x}{\roleS}{sum}{y}{\mpCall{\mpX}{x}}
            }}}{\mpCall{\mpX}{\mpChanRole{\mpS}{\roleC}}}
    \\
    \mpP[\roleFmt{rs}] = \mpDef{\mpY}{y}{\mpBranchRaw{y}{\roleC}{
        \left\{\!
        \begin{array}{l}
            \mpChoice{add}{x}{
                \mpBranchSingle{y}{\roleC}{add}{z}{\mpSel{y}{\roleC}{sum}{x+z}{
                    \mpCall{\mpY}{y}
                }}
            } \\
            \mpChoice{mult}{x}{
                \mpBranchSingle{y}{\roleC}{mult}{z}{\mpSel{y}{\roleC}{product}{x*z}{
                    \mpCall{\mpY}{y}
                }}
            }
        \end{array}
        \right\}
    }}{\mpCall{\mpY}{\mpChanRole{\mpS}{\roleS}}}
\end{array}
\)}

The full syntax of the multiparty session $\pi$-calculus is given by:

\begin{definition}[Syntax of the Multiparty Session $\pi$-Calculus]%
\label{def:syntax-mpst-intro}
\addtolength{\jot}{-10pt}
\begin{align*}
  \mpV  
  &\defeq
  \mpFmt{i} \bnfsep \mpFmt{r} \bnfsep \text{true} \bnfsep \text{false}
  & \mbox{\footnotesize(integers, reals and booleans)} \\
  \mpE,\mpEi
  &\defeq 
  \mpFmt{x} \bnfsep \mpV \bnfsep \neg~\mpE \bnfsep \mpE~+~\mpEi \bnfsep
  \\
  &\phantom{\defeq} \mpE < \mpEi \bnfsep \mpE \leq \mpEi
  & \mbox{\footnotesize(variables, basic values or expressions)}
  \\
  \mpC
  &\defeq
  \mpFmt{y} \bnfsep \mpChanRole{\mpS}{\roleP}%
  & \mbox{\footnotesize(variable or channel for session $\mpS$ with role $\roleP$)}
  \\
  \mpD
  &\defeq
  \mpFmt{x} \bnfsep \mpV \bnfsep \mpC
  & \mbox{\footnotesize(variable, value, or channel)}
  \\
  \mpP, \mpQ
  &\defeq
  \mpNil
    \bnfsep \mpRes{\mpS}{\mpP}%
  &
  \mbox{\footnotesize(nil, restriction)}
  \\
  &\phantom{\defeq}\!
  \bnfsep \mpSel{\mpC}{\roleQ}{\mpLab}{\mpD}{\mpP}{}{}
  &
  \mbox{\footnotesize(selection towards role $\roleQ$)}
  \\
  &\phantom{\defeq}\!
  \bnfsep \mpBranch{\mpC}{\roleQ}{i \in I}{\mpLab[i]}{x_i}{\mpP[i]}{}%
  &
  \mbox{\footnotesize(branching from role $\roleQ$ with an index set $I \neq \emptyset$)}
  \\
  &\phantom{\defeq}\!
  \bnfsep \mpDefAbbrev{\mpDefD}{\mpP}%
  \bnfsep%
 \mpCallSmall{\mpX}{\widetilde{\mpD}}
  &
  \mbox{\footnotesize(process definition, process call)} 
   \\
  &\phantom{\defeq}\!
  \bnfsep \mpP \mpPar \mpQ
  \bnfsep
   \mpErr
   &
   \mbox{\footnotesize(parallel composition, error)}
  \\
  \mpDefD
  &\defeq
  \mpJustDef{\mpX}{\widetilde{x}}{P}
  &
  \mbox{\footnotesize(declaration of process variable $\mpX$)}  
\end{align*}
\end{definition}

We use the shorthand $\listdef$ (resp. $\widetilde{\mpS}$) to denote nested definitions (resp. restricted sessions). For example, if $\widetilde{\mpDefD} = \mpDefD[1]$, $\mpDefD[2]$, $\ldots \mpDefD[n]$, then $\mpDefAbbrev{\listdef}{\mpP}$ = $\mpDefAbbrev{\mpDefD[1]}{\mpDefAbbrev{\mpDefD[2]}{\ldots \mpDefAbbrev{\mpDefD[n]}{\mpP}}}$. Similarly, if $\widetilde{\mpS}$ = $\mpS[1]$, $\mpS[2]$, $\ldots \mpS[n]$ then $\listres{\mpS}{\mpP} = \hpRes{\mpS[1]}{\hpRes{\mpS[2]}{\ldots \hpRes{\mpS[n]}\mpP}}$. 

A value $\mpV$ is an integer $i$, a real number $r$ or a boolean. $\mpFmt{x}$ is a variable representing a value, while the variable $\mpFmt{y}$ represents channels. A channel $\mpC$ can be a variable or a session with a role. $\mpNil$ is a process that has terminated. $\mpRes{\mpS}{\mpP}$ restricts a session $\mpS$ to the scope of $\mpP$. This construct is used when processes want to communicate over private channels. $\mpSel{\mpC}{\roleQ}{\mpLab}{\mpD}{\mpP}{}{}$ means an internal choice is made by channel $\mpC$, to send a label $\stLab$ and value $\mpD$ to role $\roleQ$. Then, we continue with process $\mpP$. On the other hand, in $\mpBranch{\mpC}{\roleQ}{i \in I}{\mpLab[i]}{x_i}{\mpP[i]}{}$, $\roleQ$ expects to receive one of $i$ label-value pairs and continue with $\mpP[i]$. 

A process can also end in error, represented by $\mpErr$. Finally, processes can be composed in parallel using $\mpPar$, such as $\mpP[\roleC] \mpPar \mpP[\roleS]$. Processes composed in parallel can communicate through shared sessions. For example, when the (non-recursive) $\roleC$lient and $\roleS$erver are composed in parallel, they can communicate through the shared session $\mpS$. $\mpP[\roleS]$ receives the integer 5 and binds it to the variable $x$: 

\smallskip
\centerline{\(
  \mpP[\roleC] \mpPar \mpP[\roleS] \;\;\mpMove\;\;
    \mpSel{\mpChanRole{\mpS}{\roleC}}{\roleS}{add}{10}{\mpBranchSingle{
        \mpChanRole{\mpS}{\roleC}}{\roleS}{sum}{y}{\mpNil}} \mpPar 
    \mpBranchSingle{\mpChanRole{\mpS}{\roleS}}{\roleC}{add}{z}{\mpSel{\mpChanRole{\mpS}{\roleS}}{\roleC}{sum}{5+z}{\mpNil}}
\)}

Before we can define these reductions formally, notice that there are some terms that are clearly equivalent to each other, but they may be syntactically different. For example, the term $\mpDef{\mpX}{x}{\mpSel{x}{\roleP}{\stLab[1]}{\mpD[1]}{\piNil}}{\mpCall{\mpX}{\mpChanRole{\mpS}{\roleQ}} \mpPar \mpR}$ is the same as the term $\mathbf{def}$ $\mpY(y)$ = $\mpSel{y}{\roleP}{\stLab[1]}{\mpD[1]}{\piNil}$ \textbf{in} $\mpCall{\mpY}{\mpChanRole{\mpS}{\roleQ}} \mpPar \mpR$, because the process variable $\mpX$ is defined identically to process variable $\mpY$.

\begin{definition}[$\alpha$-equivalence]
  We say $\mpP$ is alpha equivalent to $\mpQ$, or $\mpP \alphaeq \mpQ$, iff $\mpP$ and $\mpQ$ are identical up to renaming of bound variables, including process variables.
\end{definition}

However, alpha equivalence is not the only way in which 2 processes can be the same. For example, $\mpP \mpPar \mpQ$ is the same as $\mpQ \mpPar \mpP$. We define a structural congruence relation $\equiv$ to capture these equivalences between certain syntactic structures in \ref{def:mpst-pi-congruence}.

\begin{definition}[Structural congruence]
\label{def:mpst-pi-congruence}
Let $\fpv{\mpDefD}$ be the set of \emph{free process variables} in $\mpDefD$, and $\dpv{\mpDefD}$ be the set of \emph{declared process
variables} in $\mpDefD$. Structural congruence is defined by the following rules: \\

\smallskip
  \centerline{\(
    \begin{array}{@{\hskip 0mm}c@{\hskip 0mm}}
        \mpP \mpPar \mpQ
        \equiv
        \mpQ \mpPar \mpP
      \quad 
        \mpFmt{(\mpP \mpPar \mpQ) \mpPar \mpR}%
        \equiv%
        \mpP \mpPar \mpFmt{(\mpQ \mpPar \mpR)}%
      \quad
        \mpP \mpPar \mpNil%
        \equiv%
        \mpP%
 \quad
        \mpRes{\mpS}{\mpNil}%
        \equiv%
        \mpNil%
 \\[2mm]%
        \mpRes{\mpS}{%
          \mpRes{\mpSi}{%
            \mpP%
          }%
        }%
        \equiv%
        \mpRes{\mpSi}{%
          \mpRes{\mpS}{%
            \mpP%
          }%
        }%
    \qquad 
        \mpRes{\mpS}{(\mpP \mpPar \mpQ)}%
        \equiv%
        \mpP \mpPar \mpRes{\mpS}{\mpQ}%
        \;\;%
        \text{\footnotesize{}if\, $\mpS \!\not\in\! \fc{\mpP}$}%
      \\[2mm]
        \mpDefAbbrev{\mpDefD}{\mpNil}%
        \equiv%
        \mpNil%
      \qquad%
        \mpDefAbbrev{\mpDefD}{\mpRes{\mpS}{\mpP}}%
        \,\equiv\,%
        \mpRes{\mpS}{(
          \mpDefAbbrev{\mpDefD}{\mpP}%
          )}%
        \;\;%
        \text{\footnotesize{}if\, $\mpS \!\not\in\! \fc{\mpDefD}$}%
      \\[2mm]%
        \mpDefAbbrev{\mpDefD}{(\mpP \mpPar \mpQ)}%
        \,\equiv\,%
        \mpFmt{(\mpDefAbbrev{\mpDefD}{\mpP})} \mpPar \mpQ%
        \;\;
        \text{\footnotesize{}if\, $\dpv{\mpDefD} \cap \fpv{\mpQ} = \emptyset$}%
      \\[2mm]%
        \mpDefAbbrev{\mpDefD}{%
          (\mpDefAbbrev{\mpDefDi}{\mpP})%
        }%
        \;\equiv\;%
        \mpDefAbbrev{\mpDefDi}{%
          (\mpDefAbbrev{\mpDefD}{\mpP})%
        }%
      \\%
      \text{\footnotesize{}%
        if\, %
        \(%
        (\dpv{\mpDefD} \cup \fpv{\mpDefD}) \cap \dpv{\mpDefDi}%
        \,=\,%
        (\dpv{\mpDefDi} \cup \fpv{\mpDefDi}) \cap \dpv{\mpDefD}%
        \,=\,%
        \emptyset%
        \)%
      }%
      \\[2mm]
      \mpIf{\mpE}{\mpP}{\mpQ} \;\equiv\; \mpIf{\mpEi}{\mpPi}{\mpQi} 
      \;\; \text{\footnotesize if $\mpE \equiv \mpEi$, $\mpP \equiv \mpPi$ and $\mpQ \equiv \mpQi$}
      \\[2mm]
      \mpDefAbbrev{\mpDefD}{\mpP} \equiv \mpDefAbbrev{\mpDefD}{\mpQ} 
      \;\; \text{\footnotesize if $\mpP \equiv \mpQ$}
      \qquad
      \mpP \mpPar \mpQ \equiv \mpP \mpPar \mpR
      \;\; \text{\footnotesize if $\mpQ \equiv \mpR$}
      \qquad 
      \hpRes{\mpS}{\mpP} \equiv \hpRes{\mpS}{\mpQ} 
      \;\; \text{\footnotesize if $\mpP \equiv \mpQ$}
    \end{array}
    \)}%
\end{definition}

The operational semantics are then defined up-to this notion of congruence.

\begin{definition}[Reduction Context]
  \label{def:red-con}
  A reduction context is a process with a hole, defined as: \\
  $\mpCtx \coloneq \mpCtx \mpPar \mpP \bnfsep \mpRes{\mpS}{\mpCtx} \bnfsep \mpDefAbbrev{\mpD}{\mpCtx} \bnfsep [\;]$.
\end{definition}

The `hole' [\;] is a placeholder where a process may be substituted.

\begin{definition}[Semantics of Multiparty Session $\pi$-Calculus]%
  \label{def:sem-mpst}
   The reduction relation is inductively defined (up to structural congruence). A process $P$ is said to have an error iff $P = \mpCtxApp{\mpCtx}{\mpErr}$ for some $\mpCtx$.
\end{definition}

\addtolength{\jot}{-9pt}
\begin{align*}
    \label{def:mpst-sem-intro}
    \inferrule{\iruleMPRedCommExp} \ \  
    &\mpBranch{\mpChanRole{\mpS}{\roleP}}{\roleQ}{i \in I}{%
        \mpLab[i]}{x_i}{\mpP[i]}{}%
      \,\mpPar\,%
      \mpSel{\mpChanRole{\mpS}{\roleQ}}{\roleP}{%
      \mpLab[k]}{\mpE}{\mpQ} & \\[-0.5mm]
      &\qquad \qquad \mpMove \ \mpP[k]\subst{\mpFmt{x_k}}{\mpV}
      \,\mpPar\,%
      \mpQ%
      \;\;
      & \text{\footnotesize{}if\, $k \!\in\! I$ and $e \downarrow v$}%
      \\
      \inferrule{\iruleMPRedCommCh} \ \ 
      &\mpBranch{\mpChanRole{\mpS}{\roleP}}{\roleQ}{i \in I}{%
        \mpLab[i]}{x_i}{\mpP[i]}{}%
      \,\mpPar\,%
      \mpSel{\mpChanRole{\mpS}{\roleQ}}{\roleP}{%
      \mpLab[k]}{\mpChanRole{\mpS}{\roleR}}{\mpQ} & \\[-0.5mm]
      &\qquad \qquad \mpMove \ \mpP[k]\subst{\mpFmt{x_k}}{\mpChanRole{\mpS}{\roleR}}
      \,\mpPar\,%
      \mpQ%
      \;\;
      & \text{\footnotesize{}if\, $k \!\in\! I$}%
      \\
      \inferrule{\iruleMPErrLabel} \ \ 
      &\mpBranch{\mpChanRole{\mpS}{\roleP}}{\roleQ}{i \in I}{%
        \mpLab[i]}{x_i}{\mpP[i]}{}%
      \,\mpPar\,%
      \mpSel{\mpChanRole{\mpS}{\roleQ}}{\roleP}{%
      \mpLab[k]}{\mpD}{\mpQ} & \\[-0.5mm]
      &\qquad \qquad \mpMove \ \mpErr%
      & \text{\footnotesize{}if\, $k \!\not\in\! I$}%
      \\
      \inferrule{\iruleMPRedCall} \ \
      &\mpFmt{\mathbf{def}} \ \mpJustDef{\mpX}{x_1,\ldots,x_n,y_1,\ldots,y_m}{\mpP} & \\[-0.5mm]
      &\mathbf{in} \ \mpCallSmall{\mpX}{\mpV[1], \ldots,%
            \mpV[n],\mpChanRole{\mpS[1]}{\roleP[1]},\ldots,\mpChanRole{\mpS[m]}{\roleP[m]}}%
            \,\mpPar\,%
            \mpQ & \\[-0.5mm]
      &\qquad \qquad \mpMove \ \mpFmt{\mathbf{def}} \  \mpJustDef{\mpX}{x_1,\ldots,x_n,y_1,\ldots,y_m}{\mpP} & \\[-0.5mm]
      &\qquad \qquad \phantom{{}\mpMove{}} \ \mpP\subst{\mpFmt{x_1}}{\mpV[1]}%
            \ldots%
            \subst{\mpFmt{x_n}}{\mpV[n]}%
            \subst{\mpFmt{y_1}}{\mpChanRole{\mpS[1]}{\roleP[1]}}
            \ldots
            \subst{\mpFmt{y_m}}{\mpChanRole{\mpS[m]}{\roleP[m]}} \mpPar \mpQ
      & \\
      \inferrule{\iruleMPRedCtx} \ \ %
      &\mpP \;\;\mpMove\;\; \mpPi%
      \;\;\text{implies}\;\;%
      \mpCtxApp{\mpCtx}{\mpP} \;\;\mpMove\;\; \mpCtxApp{\mpCtx}{\mpPi} & 
      \\
    \inferrule{\iruleMPRedCongr} \ \ 
    &\mpPi \equiv \mpP \;\;\mpMove\;\; \mpQ \equiv \mpQi
    \;\;\text{implies}\;\;
    \mpPi \;\;\mpMove\;\; \mpQi  & 
	\\
    \inferrule{\iruleMPIfTrue} \ \ 
    &\mpIf{e}{\mpP}{\mpQ}
    \;\;\mpMove\;\;
      \mpP
      & \text{\footnotesize if $e \downarrow$ true}
	\\ 
    \inferrule{\iruleMPIfFalse} \ \ 
    &\mpIf{\mpE}{\mpP}{\mpQ}
      \;\;\mpMove\;\;
      \mpQ
      \;\; 
      & \text{\footnotesize if $\mpE \downarrow$ false} 
\end{align*}

where $\mpE \downarrow$ is an evaluation for expressions:

\begin{definition}[Evaluation rules for expressions]%
  The evaluation operator $\downarrow$ is defined as expected: \\
  \label{def:expr-eval}
  \centerline{\(
  \begin{array}{c}
    \inference[]{}{\mpV \downarrow \mpV} \qquad 
    \inference[]{\mpE[1] \downarrow \text{true}}{
      \neg \mpE[1] \downarrow \text{false}
    } \qquad
    \inference[]{\mpE[1] \downarrow \text{false}}{
      \neg \mpE[1] \downarrow \text{true}
    } \\[2mm]
    \inference[]{\mpE[1] \downarrow \mpV[1] \quad \mpE[2] \downarrow \mpV[2] \quad \mpV[1] \leq \mpV[2]}{
      \mpE[1] \leq \mpE[2] \downarrow \text{true}
    } \qquad 
    \inference[]{\mpE[1] \downarrow \mpV[1] \quad \mpE[2] \downarrow \mpV[2] \quad \mpV[1] > \mpV[2]}{
      \mpE[1] \leq \mpE[2] \downarrow \text{false}
    }
    \\[2mm]
    \inference[]{\mpE[1] \downarrow \mpV[1] & \mpE[2] \downarrow \mpV[2]}{
      (\mpE[1] + \mpE[2]) \downarrow (\mpV[1] + \mpV[2])
    }
  \end{array}\)}
\end{definition}


The rules $\inferrule{\iruleMPRedCommExp}$ and $\inferrule{\iruleMPRedCommCh}$ allow two processes to communicate by sending an expression and a channel respectively. The notation $\mpP \subst{x}{\mpV}$ means that every \emph{free} occurence of $x$ in $\mpP$ is replaced by $\mpV$. The rule $\inferrule{\iruleMPRedCall}$ calls the process $\mpX$ by replacing the parameters with their corresponding arguments. $\inferrule{\iruleMPRedCtx}$ allows a subprocess to reduce and $\inferrule{\iruleMPRedCongr}$ allows reduction up-to structural congruence. Finally, the rule $\inferrule{\iruleMPErrLabel}$ states that a process ends in error if the receiver receives a label that it does not expect.

In the next section, we will define the  syntax and semantics of multiparty session types, and demonstrate the rules for assigning types to processes in the $\pi$-calculus.

\section{Multiparty Session Types}

The key observation underlying session-types is that message-passing programs are a well-structured sequence of sending and receiving messages. This structure can easily be abstracted by a type, which is then used to ensure conformance to the desired protocol. For example, the \hyperref[eg-arith-service]{arithmetic service} described in the previous section can be abstracted by the following type:

\smallskip
\centerline{\(
    \gtG = 
  \gtCommRaw{\roleC}{\roleS}{
    \begin{array}{l}%
      \gtCommChoice{add}{\stFmtC{int}}{%
        \gtCommSingle{\roleC}{\roleS}{add}{\stFmtC{int}}{%
          \gtCommSingle{\roleS}{\roleC}{sum}{\stFmtC{int}}{%
            \gtEnd%
          }%
        }%
      }%
      \\%
      \gtCommChoice{mult}{\stFmtC{int}}{%
        \gtCommSingle{\roleC}{\roleS}{mult}{\stFmtC{int}}{%
          \gtCommSingle{\roleS}{\roleC}{product}{\stFmtC{int}}{%
            \gtEnd%
        }%
      }%
      }
    \end{array}
  }
  \smallskip
  \)}

This is known as a \emph{global type} because it describes the system as a whole. When we implement the $\roleC$lient and $\roleS$erver separately, we want to ensure that their composition adheres to our global type. From their perspective(s), the type of our service is: 

\smallskip
\centerline{\(
 \begin{array}{c@{\vspace{0.5em}}}
    \stT[\roleC] =
      \stIntSum{\roleS}{}{%
        \begin{array}{@{\hskip 0mm}l@{\hskip 0mm}}%
          \stChoice{\stLabFmt{add}}{\stFmtC{int}} \stSeq%
          \stOut{\roleS}{\stChoice{\stLabFmt{add}}{\stFmtC{int}}}{}
           \stSeq \roleS \stFmt{\&}
          \stFmtC{\stLabFmt{sum}(\stFmtC{int})} \stSeq \stEnd \\
          \stChoice{\stLabFmt{mult}}{\stFmtC{int}} \stSeq%
          \stOut{\roleS}{\stChoice{\stLabFmt{mult}}{\stFmtC{int}}}{}
          \stSeq \roleS \stFmt{\&}
          \stFmtC{\stLabFmt{product}(\stFmtC{int})} \stSeq \stEnd
        \end{array}
      } \\ 
       \stT[\roleS]  =%
      \stExtSum{\roleC}{}{%
        \begin{array}{@{\hskip 0mm}l@{\hskip 0mm}}%
          \stChoice{\stLabFmt{add}}{\stFmtC{int}} \stSeq%
        \roleC \stFmt{\&} 
        \stChoice{\stLabFmt{add}}{\stFmtC{int}} \stSeq%
          \stOut{\roleC}{%
            \stChoice{\stLabFmt{sum}}{\stFmtC{int}} \stSeq \stEnd%
          }{}
          \\%
          \stChoice{\stLabFmt{mult}}{\stFmtC{int}} \stSeq%
        \roleC \stFmt{\&} 
        \stChoice{\stLabFmt{mult}}{\stFmtC{int}} \stSeq%
          \stOut{\roleC}{%
            \stChoice{\stLabFmt{product}}{\stFmtC{int}} \stSeq \stEnd
          }{}
        \end{array}
      }%
 \end{array}
\)}
\smallskip

$\stT[\roleC]$ and $\stT[\roleS]$ are what we call \emph{local types}. Formally,

\begin{definition}[Syntax of Types]
\label{def:syntax-types-intro}
\begin{align*}
  \tyGround &\defeq \tyInt \bnfsep \tyBool \bnfsep \tyReal & \mbox{\footnotesize(basic types)} \\ 
  \tyS &\defeq \tyGround \bnfsep \tyT & \mbox{\footnotesize(basic types or channel types)} \\
  \gtG &\defeq \gtComm{\roleP}{\roleQ}{i \in I}{\gtLab[i]}{\tyS[i]}{\gtG[i]} & 
  \mbox{\footnotesize(Transmission)} \\ 
  &\bnfsep \gtRec{\gtRecVar}{\gtG} \bnfsep \gtRecVar \bnfsep \gtEnd & \mbox{\footnotesize(Recursion, type variable, termination)} \\
  \tyT &\defeq \ \stExtSum{\roleP}{i \in I}{\stChoice{\stLab[i]}{\tyS[i]} \stSeq \stT[i]} & \mbox{\footnotesize(External choice)} \\
  &\bnfsep \stIntSum{\roleP}{i \in I}{\stChoice{\stLab[i]}{\tyS[i]} \stSeq \stT[i]} & \mbox{\footnotesize(Internal choice)} \\
  &\bnfsep \stRec{\stRecVar}{\tyT} \bnfsep \stRecVar & \mbox{\footnotesize(Recursion, type variable, termination)} 
\end{align*}
\end{definition}

Once again, $\stFmt{\oplus}$ represents \emph{internal choice} or \emph{selection} and $\stFmt{\&}$ represents \emph{external choice} or \emph{branching}. $\stRec{\stRecVar}{\tyT}$ is a recursive type, where $\stRec{\stRecVar}{\tyT}$ may be substituted for $\stRecVar$ in $\tyT$. Similarly, in the recursive global type $\gtRec{\gtRecVar}{\gtG}$, $\gtRecVar$ may be replaced by $\gtRec{\gtRecVar}{\gtG}$ in $\gtG$. For example, the types of our $\roleR$ecursive $\roleC$lient and $\roleS$erver are:

\smallskip
\centerline{\(
 \begin{array}{c@{\vspace{0.5em}}}
    \stT[\roleFmt{rc}] =
      \stRec{\stRecVar}{\stIntSum{\roleS}{}{%
        \begin{array}{@{\hskip 0mm}l@{\hskip 0mm}}%
          \stChoice{\stLabFmt{add}}{\stFmtC{int}} \stSeq%
          \stOut{\roleS}{\stChoice{\stLabFmt{add}}{\stFmtC{int}}}{}
           \stSeq \roleS \stFmt{\&}
          \stFmtC{\stLabFmt{sum}(\stFmtC{int})} \stSeq \stRecVar \\
          \stChoice{\stLabFmt{mult}}{\stFmtC{int}} \stSeq%
          \stOut{\roleS}{\stChoice{\stLabFmt{mult}}{\stFmtC{int}}}{}
          \stSeq \roleS \stFmt{\&}
          \stFmtC{\stLabFmt{product}(\stFmtC{int})} \stSeq \stRecVar
        \end{array}
      }} \\ 
       \stT[\roleFmt{rs}]  =%
      \stRec{\stRecVar}{\stExtSum{\roleC}{}{%
        \begin{array}{@{\hskip 0mm}l@{\hskip 0mm}}%
          \stChoice{\stLabFmt{add}}{\stFmtC{int}} \stSeq%
        \roleC \stFmt{\&} 
        \stChoice{\stLabFmt{add}}{\stFmtC{int}} \stSeq%
          \stOut{\roleC}{%
            \stChoice{\stLabFmt{sum}}{\stFmtC{int}} \stSeq \stRecVar%
          }{}
          \\%
          \stChoice{\stLabFmt{mult}}{\stFmtC{int}} \stSeq%
        \roleC \stFmt{\&} 
        \stChoice{\stLabFmt{mult}}{\stFmtC{int}} \stSeq%
          \stOut{\roleC}{%
            \stChoice{\stLabFmt{product}}{\stFmtC{int}} \stSeq \stRecVar
          }{}
        \end{array}
      }}%
 \end{array}
\)}

Notice that the type $\stIntSum{\roleP}{}{\stChoice{\stLab}{\tyInt} \stSeq \stRec{\stRecVar}{\stIntSum{\roleP}{}{\stChoice{\stLab}{\tyInt} \stSeq \stRecVar}}}$ is the same as $\stRec{\stRecVar}{\stIntSum{\roleP}{}{\stChoice{\stLab}{\tyInt} \stSeq \stRecVar}}$ - both send an indefinite amount of integers to $\roleP$. This is known as a \emph{unfolding} a type.

\begin{definition}[Unfolding \cite{lessIsMore}] 
  \label{def-unfold}
  This operator expands a recursive type and leaves non-recursive types unchanged. \\
  $\unfoldOne{\stRec{\stRecVar}{\stT}} = \stT \subst{\stRecVar}{\stRec{\stRecVar}{\stT}}$ and $\unfoldOne{\stT} = \stT$ if $\stT \neq \stRec{\stRecVar}{\stTi}$. \\
  $\unfoldN{n}{\stT}$ is the \emph{n-step unfolding} of session $\stT$: \\
  $\unfoldN{0}{\stT} = \unfoldOne{\stT}$ and $\unfoldN{n}{\stT} = \unfoldOne{\unfoldN{n-1}{\stT}}$ \\
  $\unfold{\stT}$ is the \emph{complete unfolding} of session $\stT$: \\
  $\unfold{\stT} = \unfoldN{n}{\stT}$ for the smallest $n$ such that $\unfoldN{n}{\stT} = \unfoldN{n+1}{\stT}$
\end{definition}

As with processes, we need to identify types that may represent the same thing. However, we do not have a notion as strong as congruence. Instead, we have \emph{subtyping}. The intuition is that $\tyS$ is a subtype of $\tySi$ iff a \emph{process} of type $\tyS$ may be used instead of a \emph{process} of type $\tySi$. This is known as the \textbf{process-oriented} approach. The full subtyping relation is defined in \ref{def:subtyping-intro}. \label{proc-orient}

\begin{definition}[Subtyping]
    \label{def:subtyping-intro}
     Given a standard subtyping $\tyGroundSub$ for basic types
      (\eg including $\tyInt \tyGroundSub \tyReal$),
      the \emph{session subtyping relation $\stSub$} is \emph{coinductively} defined: 
    
    \smallskip
    \centerline{\(
    \begin{array}{c}
    \cinference[\iruleStSubIn]{
      \forall i \in I
      &
      \left\{ \begin{array}{cl}
        \tyS[i] \stSub \tySi[i] & \text{if } \tyS[i] \text{ and } \tySi[i] \text{ are channel types} \\
        \tySi[i] \tyGroundSub \tyS[i] & \text{if } \tyS[i] \text{ and } \tySi[i] \text{ are basic types}
      \end{array}  \right\}
      &
      \stT[i] \stSub \tyTi[i]
    }{
      \stExtSum{\roleP}{i \in I\cup{}J}{\stChoice{\stLab[i]}{\tyS[i]} \stSeq \stT[i]}
      \stSub
      \stExtSum{\roleP}{i \in I}{\stChoice{\stLab[i]}{\tySi[i]} \stSeq \stTi[i]}
    }
    \\[2ex]
    \cinference[\iruleStSubOut]{
      \forall i \in I
      &
      \left \{ \begin{array}{cl}
        \tySi[i] \stSub \tyS[i] & \text{if } \tyS[i] \text{ and } \tySi[i] \text{ are channel types} \\
        \tyS[i] \tyGroundSub \tySi[i] & \text{if } \tyS[i] \text{ and } \tySi[i] \text{ are basic types} \\
      \end{array} \right \}
      &
      \stT[i] \stSub \stTi[i]
    }{
      \stIntSum{\roleP}{i \in I}{\stChoice{\stLab[i]}{\tyS[i]} \stSeq \tyT[i]}
      \stSub
      \stIntSum{\roleP}{i \in I \cup J}{\stChoice{\stLab[i]}{\tySi[i]} \stSeq \tyTi[i]}
    }
    \\[2ex]
    \cinference[\iruleStSubEnd]{}{
      \stEnd \stSub \stEnd
    }
    \qquad
    \cinference[\iruleStSubRecL]{
      \stT{}[\stRec{\stRecVar}{\stT}/\stRecVar] \stSub \stTi
    }{
      \stRec{\stRecVar}{\stT} \stSub \stTi
    }
    \qquad
    
    \cinference[\iruleStSubRecR]{
      \stTi \stSub \stT{}[\stRec{\stRecVar}{\stT}/\stRecVar]
    }{
      \stTi \stSub \stRec{\stRecVar}{\stT}
    }
    \end{array}
    \)}
\end{definition}

The rules $\inferrule{\iruleStSubRecL}$ and $\inferrule{\iruleStSubRecR}$ are simple: unfolding a type does not change its meaning. Thus, if $\unfoldOne{\stRec{\stRecVar}{\tyT}}$ is a subtype (or supertype) of some type $\tyTi$, then so is $\stRec{\stRecVar}{\tyT}$. Unfolding is also the reason we define $\stSub$ \emph{coinductively}: $\stSub$ is the \emph{largest} relation that satisfies the rules above. This allows us to derive subtyping relations between recursive types, that may be infinite in nature. 

The rules for selction and branching are more subtle, explained with the help of an example.


Imagine we have a $\roleFmt{n}$ew $\roleS$erver that supports an `equality' check, and can add floats instead of just integers. The process looks like:

\smallskip
\centerline{\(
\begin{array}{c}
    \mpP[\roleFmt{ns}] = {\mpBranchRaw{\mpChanRole{\mpS}{\roleS}}{\roleC}{
        \left\{\!
        \begin{array}{l}
            \mpChoice{add}{x}{
                \mpBranchSingle{\mpChanRole{\mpS}{\roleS}}{\roleC}{add}{z}{\mpSel{y}{\roleC}{sum}{x+z}{
                    \hpNil
                }}
            } \\
            \mpChoice{mult}{x}{
                \mpBranchSingle{\mpChanRole{\mpS}{\roleS}}{\roleC}{mult}{z}{\mpSel{y}{\roleC}{product}{x*z}{
                    \hpNil
                }}
            } \\
            \mpChoice{eq}{x}{
                \mpBranchSingle{\mpChanRole{\mpS}{\roleS}}{\roleC}{eq}{z}{\mpSel{y}{\roleC}{result}{x==z}{
                    \hpNil
                }}
            }
        \end{array}
        \right\}}}
    \\ 
    
\end{array}
\)}  
\smallskip

If our client can safely interact with the original $\roleS$erver, it should be able to interact with the new $\roleFmt{n}$ew $\roleS$erver as well, because it is not affected by the added functionality. The $\roleC$lient will simply never use the equality service. Thus, the old server $\mpP[\roleFmt{s}]$ (of type $\tyT[\roleS]$) could be replaced by the new server $\mpP[\roleFmt{ns}]$ (of type $\tyT[\roleFmt{ns}]$). Thus, $\tyT[\roleFmt{ns}] \stSub \tyT[\roleFmt{s}]$ We say branching is \emph{contravariant} in labels because the \emph{bigger} type has a \emph{smaller} set of labels. Moreover, the subtype can receive a broader range of messages when it comes to basic types, for example, receiving floats instead of integers. 

Dually, if we want to replace $\mpP[\roleFmt{s}]$ with $\mpP[\roleFmt{ns}]$, we should allow $\mpP[\roleFmt{ns}]$ to be typed by $\tyT[\roleFmt{s}]$ (the type of $\mpP[\roleFmt{s}]$). Thus, as we will see later, a process typed by $\tyS$ should also be typed by its supertype $\tySi$ (i.e., $\tyS \stSub \tySi$). This reasoning will become clearer when the concepts of consistency and safety are introduced, but it is important to mention this in order to understand the subtyping in the context of channel passing.

As for channel-passing, imagine that the client creates a private session and sends it to the server. All further communication occurs over this new channel:

\medskip
\centerline{\(
\begin{array}{c}
    \mpP[\roleFmt{ns}] = \mpBranchSingle{\mpChanRole{\mpS}{\roleS}}{\roleC}{\mpLabFmt{chan}}{c}{{\mpBranchRaw{c}{\roleC}{
        \left\{\!
        \begin{array}{l}
            \mpChoice{add}{x}{
                \mpBranchSingle{c}{\roleC}{add}{z}{\mpSel{c}{\roleC}{sum}{x+z}{
                    \mpNil
                }}
            } \\
            \mpChoice{mult}{x}{
                \mpBranchSingle{c}{\roleC}{mult}{z}{\mpSel{c}{\roleC}{product}{x*z}{
                    \mpNil
                }}
            } \\
            \mpChoice{eq}{x}{
                \mpBranchSingle{c}{\roleC}{eq}{z}{\mpSel{c}{\roleC}{result}{x==z}{
                    \mpNil
                }}
            }
        \end{array}
        \right\}}}}
    \\ 
    \mpP[\roleC] = \mpRes{\mpSi}{\mpSel{\mpChanRole{\mpS}{\roleC}}{\roleS}{\mpLabFmt{chan}}{\mpChanRole{\mpSi}{\roleS}}{
        \mpSel{\mpChanRole{\mpSi}{\roleC}}{\roleS}{add}{5}{\mpSel{
            \mpChanRole{\mpSi}{\roleC}}{\roleS}{add}{10}{\mpBranchSingle{
                \mpChanRole{\mpSi}{\roleC}}{\roleS}{sum}{y}{\mpNil}
            }}}}
\end{array}\\[2mm]
\)}

The client expects to interact with a server of type $\tyT[\roleFmt{s}]$. Thus, $\mpChanRole{\mpSi}{\roleS}$ has type $\tyT[\roleS]$ and $\mpChanRole{\mpS}{\roleC}$ has type $\stIntSum{\roleS}{}{\mpChoice{\stLabFmt{chan}}{\tyT[\roleFmt{s}]}{\stEnd}}$. The $\roleS$erver, on the other hand, provides 3 services and therefore $c$ has type $\tyT[\roleFmt{ns}]$. We already stated that $c$ could be typed by $\tyT[\roleFmt{s}]$ instead, making the send type equal to the receive type. Dually, we also allow $\mpChanRole{\mpS}{\roleC}$ to have type $\stIntSum{\roleS}{}{\mpChoice{\stLabFmt{chan}}{\tyT[\roleFmt{ns}]}{\stEnd}}$. By our definition, this makes $\stIntSum{\roleS}{}{\mpChoice{\stLabFmt{chan}}{\tyT[\roleFmt{ns}]}{\stEnd}}$ a supertype of $\stIntSum{\roleS}{}{\mpChoice{\stLabFmt{chan}}{\tyT[\roleFmt{s}]}{\stEnd}}$. We say that selection is \emph{contravariant} in message type (but only for channel types).

In contrast, the rules also state that selection is \emph{covariant} in labels and branching is \emph{covariant} in message types (for channels). This can easily be understood if we think of replacing $\tyT[\roleC]$ with a smaller type, and have the $\roleS$erver send a fresh channel instead of the $\roleC$lient.

\begin{definition}[Typing Contexts]
    $\mpEnv$ is a mapping from variables to basic types, as well as processes to n-tuples of types. $\stEnv$ is a mapping from channels or channel variables to channel types: 
    \begin{align*}
    \mpEnv &\defeq \phi \bnfsep \mpEnv \mpEnvComp \mpEnvMap{\mpX}{\procXargslist} \bnfsep \mpEnv \mpEnvComp \mpEnvMap{x}{\tyGround}  \\
    \stEnv &\defeq \ \phi \bnfsep \stEnv \stEnvComp \stEnvMap{\mpChanRole{\mpS}{\roleP}}{\tyT} \bnfsep \stEnv \stEnvComp \stEnvMap{y}{\tyT}
    \end{align*} 
\end{definition}

Two typing contexts $\stEnv[1]$ and $\stEnv[2]$ may be composed to form $\stEnv[1] \stEnvComp \stEnv[2]$ iff $\dom{\stEnv[1]} \cap \dom{\stEnv[2]} = \emptyset$. This is to ensure linearity of channels, so each channel is used only once. Otherwise, it may lead to race conditions. $\stEnv \stSub \stEnvi$ iff $\dom{\stEnv} = \dom{\stEnvi}$, and for every $\mpC \in \dom{\stEnv}$, $\stEnvApp{\stEnv}{\mpC} \stSub \stEnvApp{\stEnvi}{\mpC}$.

Typing contexts reduce via a transition relation. Intuitively, this represents the message exchanges that may occur over the channels typed by them.  

\begin{definition}[Reduction of typing contexts]
  \label{def:tyctxred-intro}
   The transition relation $\stEnvMove$ is defined inductively: \\
       \centerline{\(%
      \begin{array}{c}
        \inference[\iruleTCtxOut]{%
          k \in I%
        }{%
          \stEnvMap{%
            \mpChanRole{\mpS}{\roleP}%
          }{%
            \stIntSum{\roleQ}{i \in I}{\mpChoice{\stLab[i]}{\stS[i]}{\stT[i]}}
          }%
          \,\stEnvMoveOutAnnot{\roleP}{\roleQ}{\stChoice{\stLab[k]}{\stS[k]}}\,%
          \stEnvMap{%
            \mpChanRole{\mpS}{\roleP}%
          }{\stT[k]}%
        }
        \\[2mm]
        \inference[\iruleTCtxIn]{%
          k \in I%
        }{%
          \stEnvMap{%
            \mpChanRole{\mpS}{\roleP}%
          }{%
            \stExtSum{\roleQ}{i \in I}{\stChoice{\stLab[i]}{\stS[i]} \stSeq \stT[i]}%
          }%
          \,\stEnvMoveInAnnot{\roleP}{\roleQ}{\stChoice{\stLab[k]}{\stS[k]}}\,%
          \stEnvMap{%
            \mpChanRole{\mpS}{\roleP}%
          }{\stT[k]}%
        }%
        \\[2mm]
        \inference[\iruleTCtxCom]{%
          \stEnv[1]%
          \stEnvMoveOutAnnot{\roleP}{\roleQ}{\stChoice{\stLab}{\stS}}%
          \stEnvi[1]%
          &%
          \stEnv[2]%
          \stEnvMoveInAnnot{\roleQ}{\roleP}{\stChoice{\stLab}{\stSi}}%
          \stEnvi[2]%
          &%
          \begin{array}{cl}
            \stS \!\stSub\! \stSi & \text{if } \stS \text{ and } \stSi \text{ are basic types} \\
            \stSi \!\stSub\! \stS & \text{if } \stS \text{ and } \stSi \text{ are channel types} \\
          \end{array}%
        }{%
          \stEnv[1] \stEnvComp \stEnv[2]%
          \,\stEnvMoveCommAnnot{\mpS}{\roleP}{\roleQ}{\stLab}\,%
          \stEnvi[1] \stEnvComp \stEnvi[2]%
        }%
        \\[2mm]
        \inference[\iruleTCtxCong]{%
          \stEnv \stEnvMoveGenAnnot \stEnvi%
        }{%
          \stEnv \stEnvComp \stEnvii
          \stEnvMoveGenAnnot
          \stEnvi \!\stEnvComp \stEnvii
        } 
        \qquad 
        \inference[\iruleTCtxRec]{%
          \stEnvMap{%
            \mpChanRole{\mpS}{\roleP}%
          }{%
            \stT\subst{\stRecVar}{\stRec{\stRecVar}{\stT}}%
          }%
          \stEnvMoveGenAnnot \stEnvi%
        }{%
          \stEnvMap{%
            \mpChanRole{\mpS}{\roleP}%
          }{%
            \stRec{\stRecVar}{\stT}%
          }%
          \stEnvMoveGenAnnot \stEnvi%
        }%
         \end{array}\)} \\[5pt]
   We say $\stEnv \stEnvMove \stEnvi$ iff  $\stEnv \stEnvMoveCommAnnot{\mpS}{\roleP}{\roleQ}{\stLab} \stEnvi$ for some label $\stLab$. We use $\stEnvMoveStar$ to denote the reflexive, transitive closure of $\stEnvMove$.
\end{definition}

The rules $\inferrule{\iruleTCtxOut}$ and $\inferrule{\iruleTCtxIn}$ are simple: if a choice $\stLab[k]$ is made, the type moves on to the corresponding continuation $\tyT[k]$. For a typing context to reduce as a whole, like in $\inferrule{\iruleTCtxCom}$, the external choice and internal choice must match. $\inferrule{\iruleTCtxCong}$ states that if two types communicate with each other and reduce, the rest of the typing context is unchanged. Finally, $\inferrule{\iruleTCtxRec}$ allows a recursive type to reduce in accordance with its unfolded definition.




\section{Typing rules}

Processes and types can be related by what we call a typing judgement. The notation

\centerline{\( \stPJudge{\mpEnv}{\mpP}{\stEnv} \)}

means that if variables and processes have types as per $\mpEnv$, then the channels and channel variables in $\mpP$ have types in accordance with $\stEnv$.

Typing judgements are derived inductively as shown in \Cref{fig:ty-judge-intro}, where $\stEnvEndP{\stEnv}$ iff $\stEnvApp{\stEnv}{\mpC}$ = $\stEnd$ for every channel $\mpC$ in $\dom{\stEnv}$.

\begin{figure}[h]
  \centerline{\(
  \begin{array}{c}
    \inference[\iruleMPx]{}{
      \mpEnvEntails{\mpEnv \mpEnvComp \mpEnvMap{x}{\tyGround}}{x}{\tyGround}
    }
    \qquad 
    \inference[\iruleMPEnd]{
      \forall \mpC \in \dom{\stEnv}
      &
      \stEnvApp{\stEnv}{\mpC} = \stEnd
      }{
        \stPJudge{\mpEnv}{\mpNil}{\stEnv}
      }
      \\[1mm]
    \inference[\iruleMPPar]{
      \stPJudge{\mpEnv}{\mpP[1]}{\stEnv[1]}
      &
      \stPJudge{\mpEnv}{\mpP[2]}{\stEnv[2]}%
    }{
      \stPJudge{\mpEnv}{\mpP[1] \mpPar \mpP[2]}
      {\stEnv[1] \stEnvComp \stEnv[2]}
    }
    \\[1mm]
    \inference[\iruleMPCall]{
        \mpEnv \vdash
        \mpEnvMap{\mpE[1]}{\tyGround[1]},\ldots,\mpEnvMap{\mpE[n]}{\tyGround[n]}
        &
        \stEnvEndP{\stEnv}
    }{
      \stPJudge{\mpEnv \mpEnvComp \mpEnvMap{X}{\tyGround[1],\ldots,\tyGround[n],\tyT[1],\ldots,\tyT[m]}}{
        \mpCall{\mpX}{\mpE[1],\ldots,\mpE[n],\mpC[1],\ldots,\mpC[m]}
      }{
        \stEnv \stEnvComp
        \stEnvMap{\mpC[1]}{\tyT[1]},\ldots,\stEnvMap{\mpC[m]}{\tyT[m]}
      }
    }
    \\[1mm]
    \inference[\iruleMPDef]{
      \begin{array}{c}
        \stPJudge{
          \mpEnv \mpEnvComp
          \mpEnvMap{\mpX}{\tyGround[1],\ldots,\tyGround[n], \tyT[1],\ldots,\tyT[m]} \mpEnvComp
          \stEnvMap{x_1}{\tyGround[1]}, \ldots, \stEnvMap{x_1}{\tyGround[n]}
        }{
          \mpP
        }{
          \stEnvMap{y_1}{\stT[1]}
          \stEnvComp \ldots \stEnvComp
          \stEnvMap{y_m}{\tyT[m]}
        }
        \\
        \stPJudge{
          \mpEnv \mpEnvComp
          \mpEnvMap{\mpX}{\tyGround[1],\ldots,\tyGround[n], \tyT[1],\ldots,\tyT[m]}
        }{
          \mpQ
        }{
          \stEnv
        }
      \end{array}
    }{
      \stPJudge{\mpEnv}{
        \mpDef{\mpX}{
          x_1,\ldots,x_n,
          y_1,\ldots,y_m
        }{\mpP}{\mpQ}
      }{
        \stEnv
      }
    }
    \\[1mm]
    \inference[\iruleMPCond]{
        \stEnvEntails{\mpEnv}{\mpE}{\tyBool}
        &
        \stPJudge{\mpEnv}{\mpP}{\stEnv}
        &
        \stPJudge{\mpEnv}{\mpQ}{\stEnv}
    }{
      \stPJudge{\mpEnv}{
        \mpIf{\mpE}{\mpP}{\mpQ}
      }{
        \stEnv
      }
    }
    \\[1mm]
    \inference[\iruleMPBranch]{
        \forall i \!\in\! I
        &
        \left\{
          \begin{array}{@{\hskip 0mm}l@{\hskip 0mm}r@{\hskip 0mm}}%
        \stPJudge{\mpEnv \mpEnvComp \mpEnvMap{y_i}{\tyGround}}{
          \mpP[i]
        }{
          \stEnv \stEnvComp
          \stEnvMap{\mpC}{\stT[i]}
        } & \text{   if } \tyS[i] = \tyGround
	\\
          \stPJudge{\mpEnv}{
          \mpP[i]
        }{
          \stEnv \stEnvComp
          \stEnvMap{y_i}{\tyT} \stEnvComp
          \stEnvMap{\mpC}{\stT[i]}
        } & \text{   if } \tyS[i] = \tyT
        \end{array}
        \right\}
    }{
      \stPJudge{\mpEnv}{
        \mpBranch{\mpC}{\roleQ}{i \in I}{\mpLab[i]}{y_i}{\mpP[i]}{}
      }{
        \stEnv \stEnvComp \stEnvMap{\mpC}{
          \stExtSum{\roleQ}{i \in I}{\stChoice{\stLab[i]}{\tyS[i]} \stSeq \stT[i]}%
        }
      }
    }
      \\[1mm]
    \inference[\iruleMPSel]{
          \begin{array}{llr}%
        \mpEnvEntails{\mpEnv}{\mpD}{\tyGround} & \text{ and  }
        \stPJudge{\mpEnv}{
          \mpP
        }{
          \stEnv \stEnvComp
          \stEnvMap{\mpC}{\stT}
        } & \text{   if } \tyS[i] = \tyGround
	\\
        \stEnvApp{\stEnv}{\mpD} = \tyT & \text{ and  }
          \stPJudge{\mpEnv}{
          \mpP
        }{
          (\stEnv \setminus \{\stEnvMap{\mpD}{\tyT}\}) \stEnvComp
          \stEnvMap{\mpC}{\stT[i]}
        } & \text{   if } \tyS[i] = \tyT
        \end{array}
    }{
      \stPJudge{\mpEnv}{ 
        \mpSel{\mpC}{\roleQ}{\mpLab}{\mpD}{\mpP}
      }{
        \stEnv \stEnvComp \stEnvMap{\mpC}{
            \stIntSum{\roleQ}{}{\mpChoice{\stLab}{\stS}{\stT}}
        }
      }
    }
    \qquad
   \\[1mm]  
    \inference[\iruleMPSub]{
      \stPJudge{\mpEnv}{\mpP}{\stEnv} & \stEnv \stSub \stEnvi
    }{
      \stPJudge{\mpEnv}{\mpP}{\stEnvi} 
    }
\qquad 
\inference[\iruleMPSafeRes]{
    \stEnvi = \{\stEnvMap{\mpChanRole{\mpS}{\roleP}}{\tyS[\roleP]}\}_{\roleP \in I} \quad \predPApp{\stEnvi} \quad \mpS \not\in \stEnvi \quad \stPJudge{\mpEnv}{\mpP}{\stEnv \stEnvComp \stEnvi}
 }{
   \stPJudge{\mpEnv}{
     \mpRes{\stEnvMap{\mpS}{\stEnvi}}\mpP
   }{
     \stEnv
   }
 }
  \end{array}
  \)}%
  %
  %
  %
  %
  \caption{
    Typing rules for classic MPST processes. 
    %
    %
    %
  }
  \label{fig:ty-judge-intro}
  \vspace{-2ex}
\end{figure}

The rule $\inferrule{\iruleMPNil}$ types a terminated process by checking that every channel in the domain of $\stEnv$ has indeed terminated. The rule $\inferrule{\iruleMPCall}$ ensures that the process variable $\mpX$ is known by $\mpEnv$ and that its arguments have the expected type. Note that the basic variables ($x_i$'s) are typed by $\mpEnv$ and the channel variables ($y_i$'s) are typed by $\stEnv$. 
The rule $\inferrule{\iruleMPDef}$ types a process definition by checking that the processes $\mpP$ and $\mpQ$ respect the type of $\mpX$ and its arguments. For typing and selection both, the continuation $\tyT[i]$ must be typed correctly by the premise. As for the payload, its typing depends on whether it is a basic type or not. If $\tyS[i]$ is basic it should be typed correctly by $\mpEnv$ and if it is a channel type, it should be typed correctly by $\stEnv$. $\inferrule{\iruleMPPar}$ types two processes in parallel by composing their typing contexts. The rule  $\inferrule{\iruleMPSub}$ allows us to replace a type with its supertype. $\inferrule{\iruleMPSafeRes}$ will be discussed in detail in the next section. We conclude this section with a typing derivation for the $\roleR$ecursive arithmetic $\roleS$erver.

\begin{example}
\label{ex:recursive-server}
  Recall that \\
\(\begin{array}{c}
    \mpP[\roleFmt{rs}] = \mpDef{\mpY}{y}{\mpBranchRaw{y}{\roleC}{
        \left\{\!
        \begin{array}{l}
            \mpChoice{add}{x}{
                \mpBranchSingle{y}{\roleC}{add}{z}{\mpSel{y}{\roleC}{sum}{x+z}{
                    \mpCall{\mpY}{y}
                }}
            } \\
            \mpChoice{mult}{x}{
                \mpBranchSingle{y}{\roleC}{mult}{z}{\mpSel{y}{\roleC}{product}{x*z}{
                    \mpCall{\mpY}{y}
                }}
            }
        \end{array}
        \right\}
    }}{\mpCall{\mpY}{\mpChanRole{\mpS}{\roleS}}} \\
    \text{ and } \stT[\roleFmt{rs}]  =%
    \stRec{\stRecVar}{\stExtSum{\roleC}{}{%
      \begin{array}{@{\hskip 0mm}l@{\hskip 0mm}}%
        \stChoice{\stLabFmt{add}}{\stFmtC{int}} \stSeq%
      \roleC \stFmt{\&} 
      \stChoice{\stLabFmt{add}}{\stFmtC{int}} \stSeq%
        \stOut{\roleC}{%
          \stChoice{\stLabFmt{sum}}{\stFmtC{int}} \stSeq \stRecVar%
        }{}
        \\%
        \stChoice{\stLabFmt{mult}}{\stFmtC{int}} \stSeq%
      \roleC \stFmt{\&} 
      \stChoice{\stLabFmt{mult}}{\stFmtC{int}} \stSeq%
        \stOut{\roleC}{%
          \stChoice{\stLabFmt{product}}{\stFmtC{int}} \stSeq \stRecVar
        }{}
      \end{array}
    }}
\end{array}\)
    We use the shorthand notation: \\
    $\mpEnv = \mpEnvMap{x}{\tyInt} \mpEnvComp \mpEnvMap{z}{\tyInt}$ \\
    $\mpP[\text{def}] = \mpBranchRaw{y}{\roleC}{
        \left\{\!
        \begin{array}{l}
            \mpChoice{add}{x}{
                \mpBranchSingle{y}{\roleC}{add}{z}{\mpSel{y}{\roleC}{sum}{x+z}{
                    \mpCall{\mpY}{y}
                }}
            } \\
            \mpChoice{mult}{x}{
                \mpBranchSingle{y}{\roleC}{mult}{z}{\mpSel{y}{\roleC}{product}{x*z}{
                    \mpCall{\mpY}{y}
                }}
            }
        \end{array}
        \right\}
    }$ \\[2mm]
Note that manually constructing a derivation for a recursive type involves a degree of intuitive speculation, by observing its shape (in order to apply the rule $\inferrule{\iruleMPCall}$) \\[2mm]
  \(\begin{array}{c}
  \begin{prooftree}
    \infer0[$\inferrule{\iruleMPCall}$]{
      \stPJudge{\mpEnv \mpEnvComp \mpEnvMap{\mpY}{\tyT[\roleFmt{rs}]}}{\mpCall{\mpY}{\mpChanRole{\mpS}{\roleS}}}{\stEnvMap{\mpChanRole{\mpS}{\roleS}}{\tyT[\roleFmt{rs}]}}
    }
    \hypo{\ \vdots \ }
    \infer0[$\inferrule{\iruleMPCall}$]{
      \stPJudge{\mpEnv \mpEnvComp \mpEnvMap{\mpY}{\tyT[\roleFmt{rs}]}}{\mpCall{\mpY}{y}}{\stEnvMap{y}{\tyT[\roleFmt{rs}]}}
    }
    \infer1[$\inferrule{\iruleMPSel}$]{
      \stPJudgeFmt{
        \mpEnv \mpEnvComp \mpEnvMap{\mpY}{\tyT[\roleFmt{rs}]}
      }{
        \mpSel{y}{\roleC}{sum}{x+z}{\mpCall{\mpY}{y}}
      }{
        \stEnvMap{y}{
      \stOut{\roleC}{%
        \stChoice{\stLabFmt{sum}}{\stFmtC{int}} \stSeq \tyT[\roleFmt{rs}]}{}%
      }}
    } 
    \infer1[$\inferrule{\iruleMPBranch}$]{
      \stPJudgeFmt{
        \mpEnv \mpEnvComp \mpEnvMap{\mpY}{\tyT[\roleFmt{rs}]}
      }{
        \mpBranchSingle{y}{\roleC}{add}{z}{\mpSel{y}{\roleC}{sum}{x+z}{\mpCall{\mpY}{y}}}
      }{
        \stEnvMap{y}{\roleC \stFmt{\&} 
    \stChoice{\stLabFmt{add}}{\stFmtC{int}} \stSeq%
      \stOut{\roleC}{%
        \stChoice{\stLabFmt{sum}}{\stFmtC{int}} \stSeq \tyT[\roleFmt{rs}]}{}%
      }}
    }
    \infer2[$\inferrule{\iruleMPBranch}$]{
      \stPJudge{\mpEnv \mpEnvComp \mpEnvMap{\mpY}{\tyT[\roleFmt{rs}]}}{\mpP[\text{def}]}{\stEnvMap{y}{\tyT[\roleFmt{rs}]\subst{\stRecVar}{\tyT[\roleFmt{rs}]}}}
    }
    \infer1[$\inferrule{\iruleMPSub}$]{
      \stPJudge{\mpEnv \mpEnvComp \mpEnvMap{\mpY}{\tyT[\roleFmt{rs}]}}{\mpP[\text{def}]}{\stEnvMap{y}{\tyT[\roleFmt{rs}]}}
    }
    \infer2[$\inferrule{\iruleMPDef}$]{
      \stPJudge{\mpEnv}{\mpP[\roleFmt{rs}]}{\stEnvMap{\mpChanRole{\mpS}{\roleS}}{\tyT[\roleFmt{rs}]}}
    }
  \end{prooftree} 
  \end{array}
  \)

where the ellipsis represents the derivation for the multiplication branch. It is derived identically to the addition branch, except it uses the label $\stLabFmt{mult}$ instead of $\stLabFmt{add}$.
\end{example}

\chapter{\label{ch-safetyandcons}Top-down vs Bottom-up approaches to MPSTs}
In this chapter, we answer the question: once we have derived a typing judgement $\stPJudge{\mpEnv}{\mpP}{\stEnv}$, how do we ensure that $\mpP$ is indeed error-free? 

Intuitively, we want to prove that if a process is well-typed, then it cannot go wrong. To show this, we need a statement of the form: 

\centerline{if $\stPJudge{\mpEnv}{\mpP}{\stEnv}$ and $\mpP \stEnvMove \mpPi$ then $\exists \stEnvi$ such that $\stPJudge{\mpEnv}{\mpPi}{\stEnvi}$}

i.e., if process is assigned a typed by a specific typing context, any reduction of that process should be mirrored by a corresponding reduction in the typing context. This will ensure that the resulting process remains correctly typed within the updated typing context. Note that this statement does not hold for any $\stEnv$. Consider the obviously incorrect process:

\centerline{\(
   \mpBranch{\mpChanRole{\mpS}{\roleP}}{\roleQ}{}{foo}{y}{\mpNil}{} \mpPar \mpSel{\mpChanRole{\mpS}{\roleQ}}{\roleP}{bar}{2}{\mpNil}
\)}

This process is typed, for instance, by the environments $\stEnv = \{\stEnvMap{\mpChanRole{\mpS}{\roleP}}{\stExtSum{\roleQ}{}{\stChoice{foo}{int}\stSeq\stEnd}}$, $\stEnvMap{\mpChanRole{\mpS}{\roleP}}{\stIntSum{\roleQ}{}{\stChoice{bar}{int}\stSeq\stEnd}}\}$ and $\mpEnv = \mpEnvMap{x}{\stFmtC{int}}$.

Thus, we must impose a condition $\predP$ on $\stEnv$ to guarantee that it is error free. Then we can show that $\mpP$ is error-free too. The same property must be imposed on a restricted session, as in rule $\inferrule{\iruleMPSafeRes}$. Observing the rule $\inferrule{\iruleMPSafeRes}$, restricted sessions are assigned types by $\stEnvi$ and not $\stEnv$. Thus, it is not enough to ensure $\stEnv$ is correct, we need to check that $\stEnvi$ is correct as well. There are two approaches to define $\predP$.

\section{Top-down approach}

In classic MPST theory \cite{introToCoherency}, the typing environment must satisfy a property called \emph{coherency} or \emph{consistency}. The idea is:

\begin{enumerate}
    \item Write a Global Type $\gtG$ that formalises the process we wish to type-check.
    \item \label{def-proj} \emph{Project} this global type onto every participant to obtain local types.
    \item \emph{Project} each local type onto every other participant to obtain \emph{partial projections}.
    \item Check if the obtained partial projections are \emph{coherent}.
\end{enumerate}

This method is referred to as the top-down approach. Our study, however, concentrates on the bottom-up approach. Therefore, we will forgo some formal definitions and instead provide a general overview and conceptual understanding of the top-down approach via an example.

Consider the following global type reperesenting a $\roleS$erver, a $\roleC$lient and an $\roleA$uthorisation service. The $\roleS$erver asks the $\roleC$lient to login or end the communication. In the first case, the $\roleC$lient must send his password to the $\roleA$uthorisation service, who in turns informs the $\roleS$erver if the password was correct or not. In the second case, the $\roleC$lient passes on the `cancel' request to the $\roleA$uthorisation service. Message types are omitted when irrelevant. \label{eg-authserver} 

\smallskip
\centerline{\(
    \gtG[\roleFmt{auth}] = 
  \gtCommRaw{\roleS}{\roleC}{
    \begin{array}{l}%
      \gtCommChoice{login}{}{%
        \gtCommSingle{\roleC}{\roleA}{password}{\stFmtC{str}}{%
          \gtCommSingle{\roleA}{\roleS}{auth}{\stFmtC{bool}}{%
            \gtEnd%
          }%
        }%
      }%
      \\%
      \gtCommChoice{cancel}{}{%
        \gtCommSingle{\roleC}{\roleA}{quit}{}{%
            \gtEnd%
        }%
      }%
    \end{array}
  }
\)}
\smallskip

The projection of $\gtG[\roleFmt{auth}]$ onto any participant $\roleP$, denoted $\gtProj{\gtG}{\roleP}{}$, simply extracts the relevant interactions for $\roleP$ and ignores everything else. We use the notation $\tyS[\roleP]$ to represent $\gtProj{\gtG}{\roleP}{}$, for each $\roleP \in \{\roleS, \roleC, \roleA\}$. The projections $\tyS[\roleS]$ and $\tyS[\roleC]$ are easy to understand:

\smallskip
\centerline{\(
\begin{array}{cc}
    \tyS[\roleS] =
      \stIntSum{\roleC}{}{%
        \begin{array}{@{\hskip 0mm}l@{\hskip 0mm}}%
          \stChoice{\stLabFmt{login}}{} \stSeq%
          \roleA \stFmt{\&} 
        \stChoice{\stLabFmt{auth}}{\stFmtC{bool}} 
           \stSeq \stEnd \\
          \stChoice{\stLabFmt{cancel}}{} \stSeq \stEnd
        \end{array}
      } &
      \tyS[\roleC] =%
      \stExtSum{\roleS}{}{%
        \begin{array}{@{\hskip 0mm}l@{\hskip 0mm}}%
          \stChoice{\stLabFmt{login}}{} \stSeq%
        \roleA \stFmt{\oplus} 
        \stChoice{\stLabFmt{password}}{\stFmtC{str}} \stSeq \stEnd%
          \\%
          \stChoice{\stLabFmt{cancel}}{} \stSeq%
        \roleA \stFmt{\oplus} 
        \stChoice{\stLabFmt{quit}}{} \stSeq \stEnd
        \end{array}
      }%
\end{array}\)}

The choice to login or cancel is made by the $\roleS$erver, thus $\gtProj{\gtG}{\roleS}{}$ is a selection type while $\gtProj{\gtG}{\roleC}{}$ is a branching type. The continuations are projected inductively, with the $\roleS$erver ignoring interactions between the $\roleC$lient and $\roleA$uthorisation service.

The projection onto $\roleFmt{a}$ - $\gtProj{\gtG}{\roleA}{}$ - is more subtle. $\roleFmt{a}$ is not part of the initial exchange between $\roleS$ and $\roleC$. Thus, we ignore this interaction and examine the possible continuations. We must find a way to \emph{merge} these continuations. In the first case, $\roleA$ receives a password from $\roleC$ and in the second case, it receives a `quit' message. Overall, $\roleA$ should be prepared to receive both and continue according to the global type. Thus, we combine both received labels into one branching type:

\smallskip
\centerline{\(
    \tyS[\roleA]  =%
      \stExtSum{\roleC}{}{%
        \begin{array}{@{\hskip 0mm}l@{\hskip 0mm}}%
          \stChoice{\stLabFmt{password}}{\stFmtC{int}} \stSeq%
        \roleS \stFmt{\oplus} 
        \stChoice{\stLabFmt{auth}}{\stFmtC{bool}} \stSeq \stEnd%
          \\%
          \stChoice{\stLabFmt{quit}}{} \stSeq%
        \stEnd
        \end{array}
      }\)}

Importantly, we are able to merge both continuations as they both are branching types.

Next, the partial projections are obtained by projecting each local type onto every other participant in a similar manner. For example, 

\smallskip
\centerline{\(
\begin{array}{cc}
    \stProj{\tyS[\roleS]}{\roleC} =
      \parIntSum{%
        \begin{array}{@{\hskip 0mm}l@{\hskip 0mm}}%
          \parChoice{login}{} \parSeq \parEnd
          \\%
          \parChoice{cancel}{} \parSeq \parEnd
        \end{array}
      }{} &
      \stProj{\tyS[\roleC]}{\roleS}  =%
      \parExtSum{%
        \begin{array}{@{\hskip 0mm}l@{\hskip 0mm}}%
          \parChoice{login}{} \parSeq \parEnd \\ 
          \parChoice{cancel}{} \parSeq \parEnd
        \end{array}
      }{}
\end{array}\)}

$\stProj{\tyS[\roleS]}{\roleC}$ and $\stProj{\tyS[\roleC]}{\roleS}$ are what we call \emph{dual types}. Everything that $\roleS$ sends, $\roleC$ receives. This is denoted by $\overline{\stProj{\tyS[\roleS]}{\roleC}} = \stProj{\tyS[\roleC]}{\roleS}$. 

Once again, $\stProj{\tyS[\roleC]}{\roleA}$ is more complex. The $\roleC$lient either sends its password or cancels the interaction, depending on what the $\roleS$erver chooses. In the partial projection of $\tyS[\roleC]$ onto $\roleA$, we will \emph{merge} these two possibilities into one selection type. $\stProj{\tyS[\roleA]}{\roleC}$ is standard:

\smallskip
\centerline{\(
\begin{array}{cc}
    \stProj{\tyS[\roleC]}{\roleA}  =%
      \parIntSum{%
        \begin{array}{@{\hskip 0mm}l@{\hskip 0mm}}%
          \parChoice{password}{\parFmtC{str}} \parSeq \parEnd \\ 
          \parChoice{quit}{} \parSeq \parEnd
        \end{array}}{} &
    \stProj{\tyS[\roleA]}{\roleC}  =
    \parExtSum{%
    \begin{array}{@{\hskip 0mm}l@{\hskip 0mm}}%
        \parChoice{password}{\parFmtC{str}} \parSeq \parEnd \\ 
        \parChoice{quit}{} \parSeq \parEnd
    \end{array}}{}
\end{array}\)}
\smallskip

We have $\overline{\stProj{\tyS[\roleC]}{\roleA}} = \stProj{\tyS[\roleA]}{\roleC}$. To reiterate, we only \emph{merge} projections iff they are of the same type. In the case $\stProj{\tyS[\roleC]}{\roleA}$, we combined two selection types $\stIntSum{}{}{\stChoice{password}{\stFmtC{str}}\stSeq\stEnd}$ and $\stIntSum{}{}{\stChoice{quit}{}\stSeq\stEnd}$.

Finally, we define the notion of coherency.

\begin{definition}[Coherency]
    A typing environment $\stEnv = \{\stEnvMap{\mpChanRole{\mpS}{\roleP}}{\tyS[\roleP]}\}_{\roleP \in I}$ is said to be \emph{coherent} iff $\forall \mpS, \ \roleP \neq \roleQ \in I$, $\overline{\stProj{\stEnvApp{\stEnv}{\mpChanRole{\mpS}{\roleP}}}{\roleQ}} \stSub \stProj{\stEnvApp{\stEnv}{\mpChanRole{\mpS}{\roleQ}}}{\roleP}$.
\end{definition}

Note that the condition is $\overline{\stProj{\stEnvApp{\stEnv}{\mpChanRole{\mpS}{\roleP}}}{\roleQ}} \stSub \stProj{\stEnvApp{\stEnv}{\mpChanRole{\mpS}{\roleQ}}}{\roleP}$, not $\overline{\stProj{\stEnvApp{\stEnv}{\mpChanRole{\mpS}{\roleP}}}{\roleQ}} = \stProj{\stEnvApp{\stEnv}{\mpChanRole{\mpS}{\roleQ}}}{\roleP}$. This is because it is safe for a participant to expect more labels than it actually receives.

It turns out our example is \emph{not} coherent. The partial projections of $\tyS[\roleS]$ and $\tyS[\roleA]$ are undefined. This is because the output from $\roleA$ to $\roleS$ depends on the interaction between $\roleC$ and $\roleS$. If $\roleS$ chooses to send a login request to $\roleC$, then $\roleA$ interacts with $\roleS$. However, if $\roleS$ chooses to cancel communication with $\roleC$, then $\roleA$ does \emph{not} interact with $\roleS$. This dependency of $\roleA$ on other interactions \emph{cannot} be captured by the definition of coherency, which is syntactic in nature. Thus, coherency may reject simple and correct protocols. The researchers in \cite{lessIsMore} discovered that this limitation has previously resulted in faulty type-safety proofs, such as the one presented in \cite{wrongProoflessismore}.

\section{Bottom-up approach}



In the bottom-up approach, we do not rely on global types. The typing context $\stEnv$ is defined in the same way. However, the property $\varphi$ is known as the \emph{safety invariant}. Intuitively, it checks the possibile reductions of $\stEnv$ and ensures they are error-free.

\begin{definition}[Safety invariant]
    A property $\predP$ of typing contexts is said to be $\stEnvSafePred$ iff 
    \begin{enumerate}
        \item \label{safe-comm} If $\predPApp{\stEnv \stEnvComp \stEnvMap{\mpChanRole{\mpS}{\roleP}}{
            \stIntSum{\roleQ}{i \in I}{\stChoice{\stLab[i]}{\stS[i]} \stSeq \stSi[i]}} \stEnvComp \stEnvMap{\mpChanRole{\mpS}{\roleQ}}{
                \stExtSum{\roleP}{i \in J}{\stChoice{\stLab[i]}{\tyT[i]} \stSeq \stTi[i]}%
            }}$ then $I \subseteq J$ and $\forall i$ either:
            \begin{enumerate}
                \item $\tyS[i]$ and $\tyT[i]$  are basic types and $\tyS[i] \stSub \tyT[i]$ 
                \item $\tyS[i]$ and $\tyT[i]$ are channel types and $\tyT[i] \stSub \tyS[i]$
            \end{enumerate} 
        \item \label{safe-red} If $\predPApp{\stEnv}$ and $\stEnv \stEnvMove \stEnvi$ then $\predPApp{\stEnvi}$.
        \item \label{safe-rec} If $\predPApp{\stEnv \stEnvComp \stEnvMap{\mpC}{\stRec{\stRecVar}{\stT}}}$ then $\predPApp{\stEnv \stEnvComp \stEnvMap{\mpC}{\stT\subst{\stRecVar}{\stRec{\stRecVar}{\tyT}}}}$
    \end{enumerate}
\end{definition}

A typing context $\stEnv$ is $\stEnvSafePred$ iff there exists a safety property $\predP$ such that $\predPApp{\stEnv}$ holds. \Cref{safe-comm} ensures that a receiver is equipped to handle any potential message labels from the sender. Case (a) straightforward. For example, if $\roleP$ sends $\roleQ$ an integer when $\roleQ$ expected a float, this will not cause any errors. Thus, the send type is smaller than the receive type. On the other hand, suppose $\roleP$ sends the channel $\mpChanRole{\mpS}{\roleR}$, where $\stEnvApp{\stEnv}{\mpChanRole{\mpS}{\roleR}} = \tyT[\roleR] = \stIntSum{\roleRi}{i \leq 2}{\stChoice{\stLab[i]}{int} \stSeq \stEnd}$.

If $\stEnv$ is safe, then $\mpChanRole{\mpS}{\roleRi}$ will be prepared to receive $\stLab[1]$ and $\stLab[2]$. $\roleQ$ must expect a channel of type $\stEnvApp{\stEnv}{\mpChanRole{\mpS}{\roleR}}$ or \emph{smaller}. Otherwise, $\mpChanRole{\mpS}{\roleR}$ may be used to send a message $\stLab[3]$ that $\roleRi$ is not prepared to receive. For example, the following typing context is \emph{unsafe}:
\[\stEnv = \{
  \stEnvMap{\mpChanRole{\mpS}{\roleP}}{\stIntSum{\roleQ}{}{\stChoice{\stLab}{\tyT[\roleR]} \stSeq \stEnd}},
  \stEnvMap{\mpChanRole{\mpS}{\roleQ}}{\stExtSum{\roleP}{}{\stChoice{\stLab}{\tyTi[\roleR]} \stSeq \stEnd}},
  \stEnvMap{\mpChanRole{\mpS}{\roleR}}{\tyT[\roleR]},
  \stEnvMap{\mpChanRole{\mpS}{\roleRi}}{\stExtSum{\roleR}{i \leq 2}{\stChoice{\stLab[i]}{int} \stSeq \stEnd}}
\}\]

where $\tyTi[\roleR] = \stIntSum{\roleR}{i \leq 3}{\stChoice{\stLab[i]}{int} \stSeq \stEnd}$, giving $\tyT[\roleR] \stSub \tyTi[\roleR]$.

$\stEnv$ can be used to type the following incorrect process:

\(\begin{array}{c}
  \mpP =
\mpSel{\mpChanRole{\mpS}{\roleP}}{\roleQ}{\stLab}{\mpChanRole{\mpS}{\roleR}}{\mpNil} \mpPar
\mpBranch{\mpChanRole{\mpS}{\roleQ}}{\roleP}{}{\stLab}{x}{
  \mpSel{x}{\roleRi}{\stLab[3]}{int}{\mpNil}
}{} \mpPar
\mpBranch{\mpChanRole{\mpS}{\roleRi}}{\roleR}{i \leq 2}{\stLab[i]}{int}{\mpNil}{} \\[1mm]
\mpMove \mpSel{\mpChanRole{\mpS}{\roleR}}{\roleRi}{\stLab[3]}{int}{\mpNil} \mpPar
\mpBranch{\mpChanRole{\mpS}{\roleRi}}{\roleR}{i \leq 2}{\stLab[i]}{int}{\mpNil}{} \mpMove \mpErr 
\end{array}\)

\Cref{safe-red} ensures that safety is preserved under reductions. This is necessary to ensure that a well-typed process \emph{never} errors, even after multiple reductions. \Cref{safe-rec}  simply unfolds a type to check its possible reductions. 

This definition of safety is different from the one in \cite{lessIsMore}. This is because we follow the conventional \textbf{process-oriented} approach \cite{standardTyping}, explained in Chapter \ref{proc-orient}. We saw that subtyping provides flexibility by allowing stricter types to be replaced by their relaxed counterparts. The typing rule $\inferrule{\iruleMPSub}$ then complements this definition in such a way that safe substitution is allowed in our typing judgments. Similarly, the definition of $\varphi$ must complement the typing rules to ensure safe reductions. This definition may now be used in other MPST frameworks. 

We conclude the chapter by showing that the inconsistent authorisation server from \ref{eg-authserver} is safe. 

\begin{example}
\label{eg-safety}
Let $\stEnv = \{\stEnvMap{\mpChanRole{\mpS}{\roleS}}{\tyS[\roleS]}$, $\stEnvMap{\mpChanRole{\mpS}{\roleC}}{\tyS[\roleC]}$, $\stEnvMap{\mpChanRole{\mpS}{\roleA}}{\tyS[\roleA]}\}$. Define $\operatorname{red}(\stEnv)$ to be the set of reductums of $\stEnv$, $\operatorname{red}(\stEnv) = \{\stEnvi \ | \ \stEnv \stEnvMoveStar \stEnvi\}$. We can show that $\stEnv$ is safe by defining $\varphi$ such that $\varphi(\stEnvi)$ iff $\stEnvi \in \operatorname{red}(\stEnv)$. Clearly, $\stEnv \in \operatorname{red}(\stEnv)$ so $\stEnv$ is safe as long as $\varphi$ satisfies the criteria to be a safety invariant. There are no recursive types so \Cref{safe-rec} is vacuously satisfied. \Cref{safe-red} is satisfied by definition of $\operatorname{red}(\cdot)$. Manual inspection shows that \Cref{safe-comm} is also satisfied, as the $\roleC$lient is prepared to receive both `login' and `cancel' requests from the $\roleS$erver, the $\roleA$uthorisation service is prepared to receive both `password' and `quit' requests from the $\roleC$lient and the $\roleS$erver is prepared to receive the `auth' boolean from the $\roleA$uthorisation server.
\end{example}

\chapter{\label{ch-probpi}Probabilistic Multiparty Session Types}
In this chapter, we extend the $\pi$-calculus 
with probabilities to derive the Probabilistic Multiparty Session $\pi$-Calculus.

\begin{definition}[Syntax of Probabilistic Multiparty Session $\pi$-Calculus]%
    \label{def:syntax-mpst}
    The multiparty session $\pi$-calculus syntax is defined as follows: \\
    \smallskip
\smallskip
\renewcommand{\arraystretch}{1.2}
\centerline{\(
\begin{array}{r@{\hskip 3mm}c@{\hskip 3mm}l@{\hskip 5mm}l}
  \textstyle%
  \mpV 
  &\defeq&
  \mpFmt{i} \bnfsep \mpFmt{r} \bnfsep \text{true} \bnfsep \text{false}
  & \mbox{\footnotesize(basic values: integers, reals, booleans)}
  \\
  \mpE,\mpEi
  &\defeq& 
  \mpFmt{x} \bnfsep \mpV \bnfsep \neg\mpE \bnfsep \mpE \leq \mpEi \bnfsep \mpE < \mpEi 
  & \mbox{\footnotesize(variables, basic values or expressions)}
  \\
  \mpC
  &\defeq&%
  \mpFmt{y} \bnfsep \mpChanRole{\mpS}{\roleP}%
  & \mbox{\footnotesize(variable or channel for session $\mpS$ with role $\roleP$)}
  \\
  \mpD
  &\defeq&
  \mpE \bnfsep \mpC
  & \mbox{\footnotesize(expression, variable, or channel with role)}
  \\
  \mpP, \mpQ
  &\defeq&%
  \mpNil
    \bnfsep \mpRes{\mpS}{\mpP}%
  &
  \mbox{\footnotesize(inaction, restriction)}
  \\
  &&
  \bnfsep \mpPSel{\mpC}{\roleQ}{i \in I}{\mpLab[i]}{\mpD[i]}{\mpP[i]}{}{p_i}
  &
  \mbox{\footnotesize(selection towards role $\roleQ$)}
  \\
  &&
  \bnfsep \mpBranch{\mpC}{\roleQ}{i \in I}{\mpLab[i]}{x_i}{\mpP[i]}{}%
  &
  \mbox{\footnotesize(branching from role $\roleQ$ with an index set $I \neq \emptyset$)}
  \\
  &&
  \bnfsep \mpDefAbbrev{\mpDefD}{\mpP}%
  \bnfsep%
 \mpCallSmall{\mpX}{\widetilde{\mpD}}
%
  %
  &
  \mbox{\footnotesize(process definition, process call)} 
  \\
   && 
   \bnfsep \mpIf{\mpE}{\mpP}{\mpQ}
   &  
   \mbox{\footnotesize(conditional)}
   \\
  &&
  \bnfsep \mpP \mpPar \mpQ
  \bnfsep
   \mpErr
   &
   \mbox{\footnotesize(parallel composition, error)}
  \\
  \mpDefD%
  &\defeq&%
  \mpJustDef{\mpX}{\widetilde{x}}{P}
  &
  \mbox{\footnotesize(declaration of process variable $\mpX$)}  
\end{array}
\)}

\end{definition}

The Probabilistic $\pi$-calculus largely retains the syntactic structure of \hyperref[def:syntax-mpst-intro]{its deterministic counterpart}. The key distinction lies in the enhanced selection operator, which now accommodates a probabilistic dimension. This refined operator accepts a set of potential continuations, each paired with its corresponding probability. Branching continues to exhibit non-deterministic behaviour, because the process receiving labeled messages remains agnostic to the decision making process behind the choices.

The definitions of \hyperref[def:mpst-pi-congruence]{structural congruence} and \hyperref[def:red-con]{reduction contexts} remain unchanged. 

\begin{definition}[Semantics of Multiparty Session $\pi$-Calculus]%
    \label{def:sem-prob-mpst}
    The reduction relation is inductively defined (up to structural congruence) as in \Cref{fig:mpst-pi-sem}. A process $P$ is said to have an error iff $P = \mpCtxApp{\mpCtx}{\mpErr}$ for some $\mpCtx$.
\end{definition}

\begin{figure}[h]
  \centerline{\(%
  \begin{array}{r@{\hskip 3mm}l@{\hskip 3mm}l@{\hskip 5mm}l}
      \inferrule{\iruleMPRedCommExp}& %
      \mpBranch{\mpChanRole{\mpS}{\roleP}}{\roleQ}{i \in J}{%
        \mpLab[i]}{x_i}{\mpP[i]}{}
      \,\mpPar\,%
      \mpPSel{\mpChanRole{\mpS}{\roleQ}}{\roleP}{i \in I}{%
      \mpLab[i]}{\mpD[i]}{\mpQ[i]}{}{p_i} & \\
      & \qquad \;\;\mpMoveAnnotProb{\mpS}{\roleQ}{\roleP}{\stLab[k]}{p_k}\;\;%
      \mpP[k]\subst{\mpFmt{x_k}}{\mpV}
      \,\mpPar\,%
      \mpQ[k]%
      \;\; & \hspace{-2mm} 
      \text{\footnotesize{}if\, $k \!\in\! I \cap J$ and $\mpD[k] \downarrow v$}%
      \\[2mm]%
      \inferrule{\iruleMPRedCommCh}& %
      \mpBranch{\mpChanRole{\mpS}{\roleP}}{\roleQ}{i \in J}{%
        \mpLab[i]}{x_i}{\mpP[i]}{}%
      \,\mpPar\,%
      \mpPSel{\mpChanRole{\mpS}{\roleQ}}{\roleP}{i \in I}{%
      \mpLab[i]}{\mpD[i]}{\mpQ[i]}{}{p_i} & \\
      & \qquad \;\;\mpMoveAnnotProb{\mpS}{\roleQ}{\roleP}{\stLab[k]}{p_k}\;\;%
      \mpP[k]\subst{\mpFmt{x_k}}{\mpChanRole{\mpS}{\roleR}}
      \,\mpPar\,%
      \mpQ[k]%
      \;\; & \hspace{-2mm} 
      \text{\footnotesize{}if\, $k \!\in\! I \cap J$ and $\mpD[k] = \mpChanRole{\mpS}{\roleR}$}%
      \\[2mm]%
      \inferrule{\iruleMPErrLabel}&%
      \mpBranch{\mpChanRole{\mpS}{\roleP}}{\roleQ}{i \in J}{%
        \mpLab[i]}{x_i}{\mpP[i]}{}%
      \,\mpPar\,%
      \mpPSel{\mpChanRole{\mpS}{\roleQ}}{\roleP}{i \in I}{%
      \mpLab[i]}{\mpD[i]}{\mpQ[i]}{}{p_i} & \\
      & \qquad \;\;\mpMoveAnnotProb{\mpS}{\roleQ}{\roleP}{\stLab[k]}{p_k}\;\;%
      \mpErr%
      \;\; & \hspace{-2mm} 
      \text{\footnotesize{}if\, $k \!\in\! I \setminus J$}%
      \\[2mm]%
      \inferrule{\iruleMPRedCall} & %
      \mathbf{def} \ \mpJustDef{\mpX}{x_1,\ldots,x_n,y_1,\ldots,y_m}{\mpP} \\
      & \mathbf{in } \ {%
        \mpCall{\mpX}{%
          \mpV[1], \ldots,%
          \mpV[n]%
	  ,\mpChanRole{\mpS[1]}{\roleP[1]},\ldots,\mpChanRole{\mpS[m]}{\roleP[m]}
        }%
        \,\mpPar\,%
        \mpQ%
      } & \\
      & 
      \;\mpMoveLabelProb{}{1}\;%
      \mathbf{def} \ \mpJustDef{\mpX}{x_1,\ldots,x_n,y_1,\ldots,y_m}{\mpP} & \\ 
      & \hspace{8mm} \mathbf{in } \ {%
        \mpP\subst{\mpFmt{x_1}}{\mpV[1]}%
        \cdots%
        \subst{\mpFmt{x_n}}{\mpV[n]}%
	\subst{\mpFmt{y_1}}{\mpChanRole{\mpS[1]}{\roleP[1]}}
	\cdots
	\subst{\mpFmt{y_m}}{\mpChanRole{\mpS[m]}{\roleP[m]}}
        \,\mpPar\,%
          \mpQ%
      } & 
      \\[2mm]%
      \inferrule{\iruleMPRedCtx}&%
      \mpP \mpMoveLabelProb{\alpha}{p} \mpPi%
      \;\;\text{implies}\;\;%
      \mpCtxApp{\mpCtx}{\mpP} \mpMoveLabelProb{\alpha}{p} \mpCtxApp{\mpCtx}{\mpPi} & 
      \\[2mm]
    \inferrule{\iruleMPRedCongr} &
    \mpPi \equiv \mpP \mpMoveLabelProb{\alpha}{p} \mpQ \equiv \mpQi
    \;\;\text{implies}\;\;
    \mpPi \mpMoveLabelProb{\alpha}{p} \mpQi & 
	\\[2mm] 
    \inferrule{\iruleMPIfTrue} & 
    \mpIf{e}{\mpP}{\mpQ}
      \;\;\mpMoveLabelProb{}{1}\;\;%
      \mpP
      \;\; 
      \text{if $e \downarrow$ true}
	\\[2mm] 
    \inferrule{\iruleMPIfFalse} & 
    \mpIf{\mpE}{\mpP}{\mpQ}
      \;\;\mpMoveLabelProb{}{1}\;\;%
      \mpQ
      \;\; 
      \text{if $\mpE \downarrow$ false}
    \end{array}
   \)}
     \caption{%
    Operational semantics of probabilistic multiparty session $\pi$-calculus.}
  \label{fig:mpst-pi-sem}%
\end{figure}

\label{change:bogdan} Our operational semantics diverges from \cite{intervalsjour} in the $\inferrule{\iruleMPRedCtx}$ rule, as noted in Section \ref{rel-work-bogdan}. In \cite{intervalsjour}, this rule normalizes $p$ by the total number of possible reductions. For instance, consider the process:
 
\centerline{\(
    \mpPSel{\mpChanRole{\mpS}{\roleP}}{\roleQ}{}{m}{2}{\mpNil}{}{1} \mpPar \mpPSel{\mpChanRole{\mpS}{\roleS}}{\roleR}{}{n}{3}{\mpNil}{}{1} \mpPar \mpBranchSingle{\mpChanRole{\mpS}{\roleQ}}{\roleP}{m}{x}{\mpNil} \mpPar \mpBranchSingle{\mpChanRole{\mpS}{\roleR}}{\roleS}{n}{y}{\mpNil} 
\)}

In their approach, this process has a 50\% chance of reducing to either:
\begin{itemize} 
    \item $\mpPSel{\mpChanRole{\mpS}{\roleP}}{\roleQ}{}{m}{2}{\mpNil}{}{1} \mpPar \mpChanRole{\mpS}{\roleS}:\mpNil \mpPar \mpBranchSingle{\mpChanRole{\mpS}{\roleQ}}{\roleP}{m}{x}{\mpNil} \mpPar \mpChanRole{\mpS}{\roleR}:\mpNil$ (if $\roleR$ and $\roleS$ communicate) or 
    \item $\mpChanRole{\mpS}{\roleP}:\mpNil \mpPar \mpPSel{\mpChanRole{\mpS}{\roleS}}{\roleR}{}{n}{3}{\mpNil}{}{1} \mpPar \mpChanRole{\mpS}{\roleQ}:\mpNil \mpPar \mpBranchSingle{\mpChanRole{\mpS}{\roleR}}{\roleS}{n}{y}{\mpNil}$. (if $\roleP$ and $\roleQ$ communicate). 
\end{itemize}

Implicitly, the authors of \cite{intervalsjour} assume that both reductions occur with equal probability. However, session types model reductions \emph{non-deterministically}, keeping in mind the importance of liveness or fairness in concurrent programs \cite{liveness1, liveness2}. \emph{Liveness}, a typical property checked by session type systems, gurantees that every output is eventually received. Let's examine the process $\mpP = \mpP[\roleP\roleQ] \mpPar \mpP[\roleR] \mpPar \mpP[\roleS]$, where:

\centerline{\(
\begin{array}{c}
    \mpP[\roleP\roleQ] = \mpPSel{\mpChanRole{\mpS}{\roleP}}{\roleQ}{}{m}{2}{\mpNil}{}{1} \mpPar \mpBranchSingle{\mpChanRole{\mpS}{\roleQ}}{\roleP}{m}{x}{\mpNil} \\
    \mpP[\roleR] = \mpDef{\mpX}{x}{\mpPSel{x}{\roleS}{}{n}{2}{\mpCall{\mpX}{x}}{}{1}}{\mpCall{\mpX}{\mpChanRole{\mpS}{\roleR}}} \\
    \mpP[\roleS] = \mpDef{\mpY}{y}{\mpBranchSingle{y}{\roleR}{n}{x}{\mpCall{\mpY}{y}}}{\mpCall{\mpY}{\mpChanRole{\mpS}{\roleS}}}
\end{array}
\)}
\smallskip

It is possible that $\roleQ$ never receives the message $\mpLabFmt{m}$ because roles $\roleR$ and $\roleS$ interact indefinitely. We say that $\roleQ$ is indefinitely \emph{starved} and the process is not live. However, by the semantics in \cite{intervalsjour}, the probability of performing the reduction between $\roleR$ and $\roleS$ indefinitely is $\lim\limits_{n \to \infty}(0.5)^n$ = 0. Thus, the probability of $\roleQ$ being starved is 0. In our semantics, we maintain the labels and do not normalise probabilities.

\section{Probabilistic Typing system}

Mirroring the extension from $\pi$-calculus to Probabilistic $\pi$-calculus, we develop Multiparty Session Types to their probabilistic counterpart. The core modification remains consistent: the selection operator now incorporates probabilistic choices, replacing its previous non-deterministic behavior. We use probability intervals rather than strict values to allow more flexibility and model uncertainty when exact probabilities are unknown. Moreover, we require recursive types to be \emph{closed}, i.e., for any type $\stRec{\stRecVar}{\tyT}$, we \emph{cannot} have $\tyT = \stRecVari$ for any type variable $\stRecVari$.

\begin{definition}[Probabilistic Session Types]
    Let $\probInterval[i]$ represent a probability interval of the form $[l_i, u_i]$, where $0 \leq l_i \leq u_i \leq 1$. A session type $\tyS$ can represent a basic type $\tyGround$ or a channel type $\tyT$: \\
    $\tyS \defeq \tyGround \bnfsep \tyT$ \\
    $\tyGround \defeq \tyInt \bnfsep \tyBool \bnfsep \tyReal \bnfsep \tyUnit \bnfsep \ldots$ \\
    $\tyT \defeq \ \stExtSum{\roleP}{i \in I}{\stChoice{\stLab[i]}{\tyS[i]} \stSeq \stT[i]} \bnfsep \stIntPSum{\roleP}{i \in I}{\probInterval[i]}{\stLab[i]}{\stS[i]}{\stT[i]} \bnfsep \stRec{\stRecVar}{\stT} \bnfsep \stRecVar$
\end{definition}

Let $\mathcal{I} = \{\probInterval[i]\}_{i \in I}$ be a set of probability intervals. We denote the set of probability distributions that can be constructed from $\mathcal{I}$ as $\mathcal{P}_{\mathcal{I}}$.

\centerline{\(
    \mathcal{P}_{\mathcal{I}} = \left\{ \{p_i\}_{i \in I} \ | \ \forall i \in I: l_i \leq p \leq u_i, \sum\limits_{i \in I} p_i = 1  \right\}
\)}

$\mathcal{I}$ needs to satisfy two key properties:

\textbf{Realizability.} Consider 2 choices $\stLab[1]$ and $\stLab[2]$ with probabilities [0.5, 0.6] and [0.7, 0.9]. $\mathcal{P}_{\mathcal{I}}$ is empty, because the lower limits are too large, i.e., 0.5+0.7 > 1. There cannot exist any probability distribution $p$ within these intervals such that $p(\stLab[1]) + p(\stLab[2]) = 1$.

\textbf{Reachability.} It is also useful to ensure that intervals are practical. For example, the intervals $\probInterval[1] = [0.4, 0.6]$ and $\probInterval[2] = [0.1, 0.9]$ are not accurate. For any distribution $p$, $p(\stLab[2])$ can have a maximum value of 0.6 because $p(\stLab[1])$ is lower-bounded by 0.4. 

\begin{definition}[Proper and reachable intervals]
    Consider a set of probability intervals $\mathcal{I} = \{\probInterval[i]\}_{i \in I}$, where $\probInterval[i] = [l_i, u_i]$ with $0 \leq l_i \leq u_i \leq 1$  $\forall i \in I$. $\mathcal{I}$ is 
    \begin{enumerate}
    \item \textbf{proper} iff $\sum\limits_{i \in I} l_i \leq 1 \leq \sum\limits_{i \in I} u_i$.
    \item \textbf{reachable} iff $(\sum\limits_{i \neq j} l_i) + u_j \leq 1 \leq (\sum\limits_{i \neq j} u_i) + l_j$.
    \end{enumerate}
\end{definition}

\section{Subtyping}

In classic MPST theory, subtyping guarantees safe substitution. Applying the intuition from classic MPST subtyping, selection (resp. branching) remains \emph{covariant} (resp. \emph{contravariant}) in labels. The introduction of probabilities necessitates additional considerations: we must ensure reachability, verify the properness of intervals, and confirm that new intervals are constructed in a meaningful, rather than arbitrary, manner.

\begin{remark}
    This thesis focuses on (1) safety and (2) leveraging PRISM's capabilities to verify type-safety. With my supervisor's approval, the subtyping relation was adopted from another student's master's thesis, "Top-Down Multiparty Session Types - Subject Reduction Theorem and Probabilities" \cite{ionas}. Specifically, Definitions \ref{def:remove} to \ref{def:subtypingN}, along with rule $\inferrule{\iruleMPSel}$, have been incorporated from this work. Consequently, our work only provides an overview of subtyping without delving into extensive details. However, some rules were modified and others added; these changes are elaborated in \ref{rem-changestoIonas}.
\end{remark}

The subtype of a selection type not only contains less labels, but also less intervals. We need an operation to \emph{remove} intervals we no longer need.

\begin{definition}[Remove] 
    \label{def:remove}
    $\removeInterval{\{\probInterval[i]\}_{i \in I}}{K}$ removes the intervals with indices in $K$ and distributes their probabilities evenly among the remaining choices. Let $\probInterval[i] = [l_i, u_i]$. Then,
    \begin{align*}
      \removeInterval{\{\probInterval[i]\}_{i \in I}}{\emptyset} &= \{\probInterval[i]\}_{i \in I} \\[2mm]
      \removeInterval{\{\probInterval[i]\}_{i \in I \cup \{k\}}}{\{k\}} &= \left\{ [l_i + \frac{l_k}{|I|}, u_i + \frac{u_k}{|I|}] \right\}_{i \in I} \\[3mm]
      \removeInterval{\{\probInterval[i]\}_{i \in I \cup \{k\}}}{\{k\} \cup J} &= \removeInterval{\removeInterval{\{\probInterval[i]\}_{i \in I \cup \{k\}}}{\{k\}}}{J}
    \end{align*}
\end{definition}

It is very easy to see that $\removeIntervalNoArgs$ is well-defined because the order in which we remove intervals does not matter. Intuitively, when one interval is removed, some fraction of it is added to each of the remaining intervals. When the second interval is removed, a fraction of it, along with a fraction of the first interval, is added to every remaining interval. Ultimately, both intervals are evenly distributed among the remaining intervals: 

\begin{lemma}
  Let $J$ and $K$ be singleton sets containing $j$ and $k$ respectively (for some $j, k \in I$ and $j \neq k$). Then, $\removeInterval{\removeInterval{\setOfIntervals{\probInterval}}{K}}{J}$ = $\removeInterval{\removeInterval{\setOfIntervals{\probInterval}}{J}}{K}$.
\end{lemma}

A formal proof can be found in \ref{lem-rem-int}.

\begin{example}
  Let our set of intervals be: \\
  $\mathcal{I}$ = {\LARGE$\left\{[\frac{3}{10}, \frac{5}{10}], [\frac{1}{10}, \frac{2}{10}], [\frac{2}{10}, \frac{2}{10}], [\frac{1}{10}, \frac{3}{10}]\right\}$}. \\
  This set is both proper and reachable. Let $\mathcal{I}_{i,j}$ be the set of intervals obtained by removing indices $i$ and $j$, in that order. Thus, \\
  $\mathcal{I}_{4}$ = {\LARGE$\left\{[\frac{1}{3}, \frac{3}{5}], [\frac{2}{15}, \frac{3}{10}], [\frac{7}{30}, \frac{3}{10}]\right\}$} and $\mathcal{I}_{4,3}$ = {\LARGE$\left\{[\frac{9}{20}, \frac{3}{4}], [\frac{1}{4}, \frac{9}{20}]\right\}$}. \\
  On the other hand, \\
  $\mathcal{I}_{3}$ = {\LARGE$\left\{[\frac{11}{30}, \frac{17}{30}], [\frac{1}{6}, \frac{4}{16}], [\frac{1}{6}, \frac{11}{30}]\right\}$} and $\mathcal{I}_{3,4}$ = {\LARGE$\left\{[\frac{9}{20}, \frac{3}{4}], [\frac{1}{4}, \frac{9}{20}]\right\}$}.
\end{example}

As expected, $\mathcal{I}_{4,3} = \mathcal{I}_{3,4}$. Moreover, the resulting intervals remain proper because the sum of the lower and upper limits does not change. However, the resulting intervals are no longer reachable. We introduce a new operation called $\narrowIntervalNoArgs$ to convert them back to reachable intervals. Since we only remove the part of the inervals that cannot be reached, this operation ensures that $\mathcal{P}_{\mathcal{I'}}$ = $\mathcal{P}_{\mathcal{I}}$, where $\mathcal{I'} = \narrowInterval{\mathcal{I}}$

\begin{definition}[Narrow]
    \label{def:narrow}
    $\narrowInterval{\{\probInterval[i]\}_{i \in I}} = \{\probIntervali[i]\}_{i \in I}$, \\
    where $l'_i = \max{(l_i, 1 - \sum_{j \neq i}u_j)}$ and $u'_i = \min{(u_i, 1 - \sum_{j \neq i}l_j)}$.
\end{definition}

Unfortunately, the order in which intervals are removed and narrowed does matter: 

\begin{example}
  This time let $\mathcal{I}_{i,j}$ represent the set of intervals obtained by performing remove \emph{and} $\narrowIntervalNoArgs$ on index $i$, followed by index $j$. Thus, 
  $\mathcal{I}_{i,j} = \narrowInterval{\removeInterval{\narrowInterval{\removeInterval{\mathcal{I}}{i}}}{j}}$. 
  Let 
  $\mathcal{I}$ = {\LARGE$\left\{[\frac{1}{10}, \frac{2}{10}], [\frac{1}{10}, \frac{3}{10}], [\frac{2}{10}, \frac{5}{10}], [\frac{3}{10}, \frac{4}{10}]\right\}$}. \\
  $\mathcal{I}_{4}$ = {\LARGE$\left\{[\frac{2}{10}, \frac{1}{3}], [\frac{2}{10}, \frac{13}{30}], [\frac{3}{10}, \frac{6}{10}]\right\}$} and $\mathcal{I}_{4,3}$ = {\LARGE$\left\{[\frac{21}{60}, \frac{38}{60}], [\frac{22}{60}, \frac{39}{60}]\right\}$}. \\
  On the other hand, \\
  $\mathcal{I}_{3}$ = {\LARGE$\left\{[\frac{5}{3}, \frac{11}{30}], [\frac{5}{3}, \frac{14}{30}], [\frac{11}{30}, \frac{17}{30}]\right\}$} and $\mathcal{I}_{3,4}$ = {\LARGE$\left\{[\frac{21}{60}, \frac{39}{60}], [\frac{21}{60}, \frac{39}{60}]\right\}$}. \\
  We have $\mathcal{I}_{3,4} \neq \mathcal{I}_{3,4}$.
\end{example}

Now suppose we had a selection type with this set of intervals, i.e., 

\centerline{\(
\tyT = \stIntPSum{\roleP}{i \in I}{\probInterval[i]}{\stLab[i]}{\stS[i]}{\stT[i]}
\)}

where $\mathcal{I} = \setOfIntervals{\probInterval}$. Let $\tyT[\mathcal{I}]$ denote the type that uses $\mathcal{I}$ as its set of intervals.

As a result, if we defined subtyping such that $\tyT[\mathcal{I_{K}}] \stSub \tyT[\mathcal{I}]$ for any index set $K$, then the subtyping relation would not be transitive. We would have, for example, $\tyT[\mathcal{I}_{3}] \stSub \tyT[\mathcal{I}]$ and $\tyT[\mathcal{I}_{3,4}] \stSub \tyT[\mathcal{I}_{3}]$. However, it is not necessary that $\tyT[\mathcal{I}_{3,4}] \stSub \tyT[\mathcal{I}]$, as we do not know in what order to remove the intervals. To solve this, we will \emph{not} use our subtyping relation directly in the typing rules (like \hyperref[fig:ty-judge-intro]{$\inferrule{\iruleMPSub}$} in Classic MPST). Instead, we incorporate the $\removeIntervalNoArgs$ and $\narrowIntervalNoArgs$ operations into the typing rules themselves. 

From this point on, we forgo the $\tyGroundSub$ on basic types for the sake of simplicity, but it may be orthogonally added without changing any of the results.

Finally, our subtyping relation is defined in two steps. First, we define a subtyping relation $\stSubP$ that only removes intervals in \ref{def:subtypingP}. Second, we narrow all intervals that are not reachable in \ref{def:subtypingN}.


\begin{definition}[Subtyping ($\stSubP$)]
  \label{def:subtypingP}
   The \emph{probabilistic subtyping relation $\stSubP$} is coinductively defined: 
  
  \smallskip
  \centerline{\(
  \begin{array}{c}
  \cinference[\iruleStSubIn]{
    \forall i \in I
    &
    \tyS[i] \stSubP \tySi[i]
    &
    \stT[i] \stSubP \tyTi[i]
  }{
    \stExtSum{\roleP}{i \in I\cup{}J}{\stChoice{\stLab[i]}{\tyS[i]} \stSeq \stT[i]}
    \stSubP
    \stExtSum{\roleP}{i \in I}{\stChoice{\stLab[i]}{\tySi[i]} \stSeq \stTi[i]}
  } \qquad \qquad
  \cinference[\iruleStSubGround]{}{\tyGround \stSubP \tyGround}
  \\[2ex]
  \cinference[\iruleStSubOut]{
    \forall i \in I
    &
    \tySi[i] \stSubP \tyS[i] 
    &
    \stT[i] \stSubP \stTi[i]
    &
    \{\probInterval[i]\}_{i \in I} =  \removeInterval{\{\probIntervali[i]\}_{i \in I \cup J}}{J}
  }{
    \stIntPSum{\roleP}{i \in I}{\probInterval[i]}{\stLab[i]}{\stS[i]}{\stT[i]}
    \stSub
    \stIntPSum{\roleP}{i \in I \cup J}{\probIntervali[i]}{\stLab[i]}{\stSi[i]}{\stTi[i]}
  } 
  \\[2ex]
  \cinference[\iruleStSubEnd]{}{
    \stEnd \stSubP \stEnd
  }
  \cinference[\iruleStSubRecR]{
    \stT \stSubP \stTi{}[\stRec{\stRecVar}{\stTi}/\stRecVar]
  }{
    \stT \stSubP \stRec{\stRecVar}{\stTi}
  }
  \cinference[\iruleStSubRecL]{
    \stT{}[\stRec{\stRecVar}{\stT}/\stRecVar] \stSubP \stTi
  }{
    \stRec{\stRecVar}{\stT} \stSubP \stTi
  }
  \end{array}
  \)}
\end{definition}


The definition aligns with \hyperref[def:subtyping-intro]{the one} in traditional MPST, diverging only in the $\inferrule{\iruleStSubOut}$ case, where intervals undergo the $\removeIntervalNoArgs$ operation. 

Next, we define an operation $\narrowTypeNoArgs$, that accepts a type and returns a reachable type.

\begin{definition}[Narrow operator for types]
  \label{def:narrowType}
  Given a type $\tyT$, the function $\narrowType{\cdot}$ narrows all intervals in $\tyT$ that are not reachable. It is inductively defined as follows:
  \begin{align*}
    \narrowType{\stExtSum{\roleP}{i \in I}{\stChoice{\stLab[i]}{\tyS[i]} \stSeq \stT[i]}} &= \stExtSum{\roleP}{i \in I}{\stChoice{\stLab[i]}{\textcolor{black}{\narrowTypeNoArgs}(\tyS[i])} \stSeq \textcolor{black}{\narrowTypeNoArgs}({\stT[i]})} \\
    \narrowType{\stIntPSum{\roleP}{i \in I}{\probInterval[i]}{\stLab[i]}{\stS[i]}{\stT[i]}} &= \stIntPSum{\roleP}{i \in I}{\probIntervali[i]}{\stLab[i]}{\textcolor{black}{\narrowTypeNoArgs}(\stS[i])}{\textcolor{black}{\narrowTypeNoArgs}({\stT[i]})} \\
    \narrowType{\stRec{\stRecVar}{\stT}} &= \stRec{\stRecVar}{\textcolor{black}{\narrowTypeNoArgs}(\stT)} \\
    \narrowType{\stEnd} &= \stEnd \\
    \narrowType{\stRecVar} &= \stRecVar \\
    \narrowType{\tyGround} &= \tyGround
  \end{align*}
where $\setOfIntervals{\probIntervali} = \narrowInterval{\setOfIntervals{\probInterval}}$
\end{definition}

Finally, we can define a subtyping relation with narrowing. 

\begin{definition}[Subtyping with Narrowing ($\stSubN$)] 
\label{def:subtypingN} \phantom{bla} \\
$\tyT \stSubN \tyTi$ iff $\exists \tyTii$ such that $\tyT = \narrowType{\tyTii}$ and $\tyTii \stSubP \tyTi$.
\end{definition}

Typing contexts retain their definition from classic MPSTs. $\tyT$ now represents a probabilistic session type.

\begin{definition}[Typing Contexts]
    $\mpEnv$ is a mapping from variables to basic types, as well as processes to n-tuples of types. $\stEnv$ is a mapping from channels to channel types: \\
    $\mpEnv \defeq \phi \bnfsep \mpEnv \mpEnvComp \mpEnvMap{\mpX}{\procXargslist} \bnfsep \mpEnv \mpEnvComp \mpEnvMap{x}{\tyGround}$ \\
    $\stEnv \defeq \ \phi \bnfsep \stEnv \stEnvComp \stEnvMap{\mpChanRole{\mpS}{\roleP}}{\tyT} \bnfsep \stEnv \stEnvComp \stEnvMap{y}{\tyT}$ 
\end{definition}

The jugement $\stPJudge{\mpEnv}{\mpP}{\stEnv}$ also retains its meaning: if variables and processes have types as per $\mpEnv$, then the channels in $\mpP$ have types in accordance with $\stEnv$.

The typing judgement is inductively defined in  \Cref{fig:ty-judge}

\begin{figure}[t]
  \centerline{\(
  \begin{array}{c}
    \inference[\iruleMPx]{}{
      \mpEnvEntails{\mpEnv \mpEnvComp \mpEnvMap{x}{\tyGround}}{x}{\tyGround}
    }
    \qquad 
    \inference[\iruleMPEnd]{
      \forall \mpC \in \dom{\stEnv}
      &
      \stEnvApp{\stEnv}{\mpC} = \hpNil
      }{
        \stPJudge{\mpEnv}{\mpNil}{\stEnv}
      }
      \\[2mm]
    \inference[\iruleMPPar]{
      \stPJudge{\mpEnv}{\mpP[1]}{\stEnv[1]}
      &
      \stPJudge{\mpEnv}{\mpP[2]}{\stEnv[2]}%
    }{
      \stPJudge{\mpEnv}{\mpP[1] \mpPar \mpP[2]}
      {\stEnv[1] \stEnvComp \stEnv[2]}
    }
    \\[2mm]
    \inference[\iruleMPCall]{
        \mpEnv \vdash
        \mpEnvMap{\mpE[1]}{\tyGround[1]},\ldots,\mpEnvMap{\mpE[n]}{\tyGround[n]}
        &
        \forall \mpC \in \dom{\stEnv} :
      \stEnvApp{\stEnv}{\mpC} = \hpNil
    }{
      \stPJudge{\mpEnv \mpEnvComp \mpEnvMap{X}{\tyGround[1],\ldots,\tyGround[n],\tyT[1],\ldots,\tyT[m]}}{
        \mpCall{\mpX}{\mpE[1],\ldots,\mpE[n],\mpC[1],\ldots,\mpC[m]}
      }{
        \stEnv \stEnvComp
        \stEnvMap{\mpC[1]}{\tyT[1]},\ldots,\stEnvMap{\mpC[m]}{\tyT[m]}
      }
    }
    \\[2mm]
    \inference[\iruleMPDef]{
      \begin{array}{l}
        \stPJudge{
          \mpEnv \mpEnvComp
          \mpEnvMap{\mpX}{\tyGround[1],\ldots,\tyGround[n], \tyT[1],\ldots,\tyT[m]} \mpEnvComp
          \stEnvMap{x_1}{\tyGround[1]}, \ldots, \stEnvMap{x_1}{\tyGround[n]}
        }{
          \mpP
        }{
          \stEnvMap{y_1}{\stT[1]}
          \stEnvComp \ldots \stEnvComp
          \stEnvMap{y_m}{\tyT[m]}
        }
        \\
        \stPJudge{
          \mpEnv \mpEnvComp
          \mpEnvMap{\mpX}{\tyGround[1],\ldots,\tyGround[n], \tyT[1],\ldots,\tyT[m]}
        }{
          \mpQ
        }{
          \stEnv
        } 
      \end{array}
    }{
      \stPJudge{\mpEnv}{
        \mpDef{\mpX}{
          x_1,\ldots,x_n,
          y_1,\ldots,y_m
        }{\mpP}{\mpQ}
      }{
        \stEnv
      }
    }
    \\[2mm]
    \inference[\iruleMPCond]{
        \stEnvEntails{\mpEnv}{\mpE}{\tyBool}
        &
        \stPJudge{\mpEnv}{\mpP}{\stEnv}
        &
        \stPJudge{\mpEnv}{\mpQ}{\stEnv}
    }{
      \stPJudge{\mpEnv}{
        \mpIf{\mpE}{\mpP}{\mpQ}
      }{
        \stEnv
      }
    }
    \\[2mm]
    \inference[\iruleMPBranch]{
        \forall i \in I
        &
        \left\{
          \begin{array}{@{\hskip 0mm}l@{\hskip 0mm}r@{\hskip 0mm}}%
        \stPJudge{\mpEnv \mpEnvComp \mpEnvMap{y_i}{\tyGround}}{
          \mpP[i]
        }{
          \stEnv \stEnvComp
          \stEnvMap{\mpC}{\stT[i]}
        } & \text{   if } \tyS[i] = \tyGround
	\\
          \stPJudge{\mpEnv}{
          \mpP[i]
        }{
          \stEnv \stEnvComp
          \stEnvMap{y_i}{\tyT} \stEnvComp
          \stEnvMap{\mpC}{\stT[i]}
        } & \text{   if } \tyS[i] = \tyT 
        \end{array}
        \right\}
        & J \subseteq I
    }{
      \stPJudge{\mpEnv}{
        \mpBranch{\mpC}{\roleQ}{i \in I}{\mpLab[i]}{y_i}{\mpP[i]}{}
      }{
        \stEnv \stEnvComp \stEnvMap{\mpC}{
          \stExtSum{\roleQ}{i \in J}{\stChoice{\stLab[i]}{\tyS[i]} \stSeq \stT[i]}%
        }
      }
    }
      \\[2mm]
  \inference[\iruleMPSel]{
            \begin{array}{c}
              \forall i \in I \quad 
              \left\{
              \begin{array}{cll}
                \mpEnvEntails{\mpEnv}{\mpD[i]}{\tyGround} &
                \stPJudge{\mpEnv}{\mpP[i]}{\stEnv \stEnvComp \stEnvMap{\mpC}{\stT[i]}} & \text{if }\tyS[i] = \tyGround \\
                \stEnvApp{\stEnv}{\mpD[i]} = \tyT &
                \stPJudge{\mpEnv}{\mpP[i]}{(\stEnv \setminus \{\stEnvMap{\mpD[i]}{\tyT}\}) \stEnvComp \stEnvMap{\mpC}{\stT[i]}} & \text{if } \tyS[i] = \tyT
              \end{array}\right\} \\[2mm]
              p_i \in \probInterval[i] \quad
              I \subseteq J \quad 
              \{\probInterval[i]\}_{i \in I} = \narrowInterval{\removeInterval{\{\probIntervali[i]\}_{i \in J}}{J \setminus I}}
            \end{array}
          }{%
            \stPJudge{\mpEnv}{%
              \mpPSel{\mpC}{\roleQ}{i \in I}{\mpLab[i]}{
                \mpD[i]
              }{\mpP[i]}{}{p_i}%
            }{%
              \stEnv \stEnvComp \stEnvMap{\mpC}{
                \stIntPSum{\roleQ}{i \in J}{\probIntervali[i]}{\stLab[i]}{\stS[i]}{\stT[i]}
              }
            }%
          }%
   \\[2mm]  
\inference[\iruleMPSafeRes]{
    \stEnvi = \{\stEnvMap{\mpChanRole{\mpS}{\roleP}}{\tyS[\roleP]}\}_{\roleP \in I} \quad \stEnvSafeP{\stEnvi} \quad \mpS \not\in \stEnv \quad \stPJudge{\mpEnv}{\mpP}{\stEnv \stEnvComp \stEnvi}
 }{
   \stPJudge{\mpEnv}{
     \mpRes{\stEnvMap{\mpS}{\stEnvi}}\mpP
   }{
     \stEnv
   }
 }
 \\[2mm]  
\inference[\iruleMPUnfL]{
  \stPJudge{\mpEnv}{
    \mpP
  }{
    \stEnv \stEnvComp {\stEnvMap{\mpC}{\tyT}}
  }
 }{
   \stPJudge{\mpEnv}{
     \mpP
   }{
    \stEnv \stEnvComp {\stEnvMap{\mpC}{\unfoldOne{\tyT}}}
   }
 } \qquad 
 \\[2mm]  
\inference[\iruleMPUnfR]{
  \stPJudge{\mpEnv}{
    \mpP
  }{
    \stEnv \stEnvComp {\stEnvMap{\mpC}{\unfoldOne{\tyT}}}
  }
 }{
   \stPJudge{\mpEnv}{
     \mpP
   }{
    \stEnv \stEnvComp {\stEnvMap{\mpC}{\tyT}}
   }
 }
  \end{array}
  \)}%
  %
  %
  %
  %
  \caption{
    Typing rules for processes. 
    %
    %
    %
  }
  \label{fig:ty-judge}
  \vspace{-2ex}
\end{figure}


Most rules are identically defined to their classic MPST counterparts. Unsurpisingly, $\inferrule{\iruleMPSel}$ is the key distinction. Unlike classic MPST, our system requires type-checking a \emph{set} of message types. We check every message type separately: if it is a basic type, it should be correctly typed by $\mpEnv$. Channel types should be used correctly in \emph{every} continuation. This is due to our linear treatment of channels, which requires that each channel is be consumed \emph{exactly once}. For example, consider a process that randomly chooses between two channels $\mpChanRole{\mpS}{\roleP[1]}$ and $\mpChanRole{\mpS}{\roleP[2]}$ to send, continuing with $\mpP[1]$ and $\mpP[2]$ respectively. In this case, $\mpP[1]$ should be well-typed with respect to the type of $\mpChanRole{\mpS}{\roleP[2]}$ and vice-versa. Each $\mpP[i]$ is correctly typed by $\stEnv \setminus \{\stEnvMap{\mpD[i]}{\tyT}\}$, i.e., \emph{only} the type of $\mpD[i]$ is excluded. Second, we allow a selection process to be typed by a selection type with \emph{more} labels. The probability intervals must be related by the \hyperref[def:narrow]{narrow} and \hyperref[def:remove]{remove} operations. Analagously, $\inferrule{\iruleMPBranch}$ allows a branching process with labels $I$ to be typed by a branching type with labels $J$ for $J \subseteq I$, as long as the entries with labels $I$ are correctly typed as per the \hyperref[fig:ty-judge-intro]{classic MPST rules}. Intuitively, applying this rule is equivalent to applying the rule $\inferrule{\iruleMPBranch}$ followed by the rule $\inferrule{\iruleMPSub}$ in classic MPST. In both cases, we force the subtyping relation to be applied only \emph{once}, at the top-level selection/branching operators. Thus, non-transitivity does not pose a problem.
 
Next, recall that subtyping proved beneficial when dealing with recursive types (\Cref{ex:recursive-server}). We introduce rules $\inferrule{\iruleMPUnfL}$ and $\inferrule{\iruleMPUnfR}$ to handle unfolding of recursive types. Conceptually, $\unfoldOne{\tyT}$ and $\tyT$ denote the same type. Consequently, a process typed by $\unfoldOne{\tyT}$ should also be typed by $\tyT$ and vice versa. In traditional MPST, this scenario is handled by the subtyping relation (specifically rules $\inferrule{\iruleStSubRecL}$ and $\inferrule{\iruleStSubRecR}$) combined with $\inferrule{\iruleMPSub}$. In the probabilistic case, we have observed that the $\narrowIntervalNoArgs$ breaks transitivity. Nevertheless, rules $\inferrule{\iruleStSubRecL}$ and $\inferrule{\iruleStSubRecR}$ remain applicable to PMPSTs without compromising transitivity, as they simply unfold a type without modifying any probability intervals. Rules $\inferrule{\iruleMPUnfL}$ and $\inferrule{\iruleMPUnfR}$ can be regarded as a less powerful version of rule $\inferrule{\iruleMPSub}$.

\begin{remark}
\label{rem-changestoIonas}
This is where our rules differ from \cite{ionas}. In \cite{ionas}, unfolding is incorporated into the rule $\inferrule{\iruleMPDef}$. This is achieved by allowing $\mpP$ to be typed by $\{\stEnvMap{y_i}{\tyTi[i]}\}_{1 \leq i \leq m}$, where $\tyTi[i] \sim \tyT[i]$, $\forall i$. $\sim$ is a binary relation called bisimilarity, which determines whether two types exhibit the same behavior. Intuitively, two types are considered bisimilar if they can perform identical reductions, meaning they are behaviorally equivalent. We have chosen not to use bisimilarity in our approach. Instead, we aim to keep the typing rules as syntactic as possible, avoiding the introduction of semantic notions.
\end{remark}

The reduction relation of typing contexts is defined below. Our transitions are now probabilistic. 

\begin{definition}[Reduction of typing contexts]
   The transition relation $\stEnvMoveAnnotProb{\alpha}{p}$ is defined inductively as shown in \Cref{fig:tc-red-rules}. 
   We say $\stEnv \stEnvMoveRolesProb{\roleP}{\roleQ}{p} \stEnvi$ iff  $\stEnv \stEnvMoveCommAnnotProb{\mpS}{\roleP}{\roleQ}{\stLab}{p} \stEnvi$ for some session $\mpS$ and label $\stLab$. We use the notation $\stEnvMoveStar$ for the reflexive, transitive closure of $\stEnvMoveAnnotProb{\alpha}{p}$, when the labels and probabilities are irrelevant. We also define $\stEnvMoveAnnotProb{}{[1,1]}$ to be a purely reflexive relation on $\stEnv$.
   \begin{figure}[h]
    \centerline{\(%
      \begin{array}{c}
        \inference[\iruleTCtxOut]{%
          k \in I%
        }{%
          \stEnvMap{%
            \mpChanRole{\mpS}{\roleP}%
          }{%
            \stIntPSum{\roleQ}{i \in I}{\probInterval[i]}{\stLab[i]}{\stS[i]}{\stT[i]}
          }%
          \,\stEnvMoveOutAnnotProb{\roleP}{\roleQ}{\stLab[k]}{\stS[k]}{\probInterval[i]}\,%
          \stEnvMap{%
            \mpChanRole{\mpS}{\roleP}%
          }{\stT[k]}%
        }
        \\[2mm]
        \inference[\iruleTCtxIn]{%
          k \in I%
        }{%
          \stEnvMap{%
            \mpChanRole{\mpS}{\roleP}%
          }{%
            \stExtSum{\roleQ}{i \in I}{\stChoice{\stLab[i]}{\stS[i]} \stSeq \stT[i]}%
          }%
          \,\stEnvMoveInAnnot{\roleP}{\roleQ}{\stChoice{\stLab[k]}{\stS[k]}}\,%
          \stEnvMap{%
            \mpChanRole{\mpS}{\roleP}%
          }{\stT[k]}%
        }%
        \\[2mm]
        \inference[\iruleTCtxCom]{%
          \stEnv[1]%
          \stEnvMoveOutAnnotProb{\roleP}{\roleQ}{\stLab}{\stS}{\probInterval[i]}%
          \stEnvi[1]%
          &%
          \stEnv[2]%
          \stEnvMoveInAnnot{\roleQ}{\roleP}{\stChoice{\stLab}{\stSi}}%
          \stEnvi[2]%
          &%
          \stSi \!\stSubN\! \stS 
        }{%
          \stEnv[1] \stEnvComp \stEnv[2]%
          \,\stEnvMoveCommAnnotProb{\mpS}{\roleP}{\roleQ}{\stLab}{\probInterval[i]}\,%
          \stEnvi[1] \stEnvComp \stEnvi[2]%
        }%
        \\[2mm]
        \inference[\iruleTCtxCong]{%
          \stEnv \stEnvMoveGenAnnotProb{\probInterval[i]} \stEnvi%
        }{%
          \stEnv \stEnvComp \stEnvii
          \stEnvMoveGenAnnotProb{\probInterval[i]}%
          \stEnvi \!\stEnvComp \stEnvii
        } 
        \qquad 
        \inference[\iruleTCtxRec]{%
          \stEnvMap{%
            \mpChanRole{\mpS}{\roleP}%
          }{%
            \stT\subst{\stRecVar}{\stRec{\stRecVar}{\stT}}%
          }%
          \stEnvMoveGenAnnotProb{\probInterval[i]} \stEnvi%
        }{%
          \stEnvMap{%
            \mpChanRole{\mpS}{\roleP}%
          }{%
            \stRec{\stRecVar}{\stT}%
          }%
          \stEnvMoveGenAnnotProb{\probInterval[i]} \stEnvi%
        }%
         \end{array}
      \)}
      \caption{Typing context reduction rules.}
      \label{fig:tc-red-rules}
\end{figure}
\end{definition}



The rule $\inferrule{\iruleTCtxCom}$ is intrinsically linked to ensuring safety. It's imperative that whenever the application of $\inferrule{\iruleTCtxCom}$ is feasible, we meet the condition $\tySi \stSubN \tyS$. This requirement is encapsulated in condition \ref{safe-prob-red} within the \hyperref[def:probsafe]{safety} definition. Moreover, we want to rule out every possibility of an error occuring - no matter how small the probability is. When defining $\predP$, we do not take probabilities into account. 

\begin{definition}[Safety invariant]
    \label{def:probsafe}
    A property $\predP$ of typing contexts is said to be $\stEnvSafePred$ iff 
    \begin{enumerate}
        \item \label{safe-prob-red} If $\predPApp{\stEnv \stEnvComp \stEnvMap{\mpChanRole{\mpS}{\roleP}}{
            \stIntPSum{\roleQ}{i \in I}{\probInterval[i]}{\stLab[i]}{\stS[i]}{\stSi[i]}} \stEnvComp \stEnvMap{\mpChanRole{\mpS}{\roleQ}}{
                \stExtSum{\roleP}{j \in J}{\stChoice{\stLab[i]}{\tyT[i]} \stSeq \stTi[i]}%
            }}$ then $I \subseteq J$ and $\forall i$: $\tyT[i] \stSubN \tyS[i]$
        \item If $\predPApp{\stEnv}$ and $\stEnv \stEnvMoveGenAnnotProb{\probInterval} \stEnvi$ then $\predPApp{\stEnvi}$.
        \item If $\predPApp{\stEnv \stEnvComp \stEnvMap{\mpC}{\stRec{\stRecVar}{\stT}}}$ then $\predPApp{\stEnv \stEnvComp \stEnvMap{\mpC}{\stT\subst{\stRecVar}{\stRec{\stRecVar}{\tyT}}}}$
    \end{enumerate}
\end{definition}

Now we are equipped to prove Subject Reduction. 

\section{Subject Reduction}

The following lemma is crucial for proving subject reduction.

\begin{lemma}[Substituition]
  \label{lem-sub}
    This lemma shows that an expression or channel may safely replace a variable of the same type. 
    \begin{enumerate}
        \item If $\stPJudge{\mpEnv \mpEnvComp \mpEnvMap{x}{\tyGround}}{\mpP}{\stEnv}$ and $\mpEnvEntails{\mpEnv}{\mpV}{\tyGround}$ then $\stPJudge{\mpEnv}{\mpP\subst{x}{\mpV}}{\stEnv}$
        \item If $\stPJudge{\mpEnv}{\mpP}{\stEnv \stEnvComp \stEnvMap{y}{\tyT}}$ then $\stPJudge{\mpEnv}{\mpP\subst{y}{\mpChanRole{\mpS}{\roleR}}}{\stEnv \stEnvComp \stEnvMap{\mpChanRole{\mpS}{\roleR}}{\tyT}}$
    \end{enumerate}
\end{lemma}

\begin{proof}
    The proof is by induction on the typing derivation of $\mpP$. We only show the case for $\inferrule{\iruleMPSel}$. The rest are analagous. Moreover, they are identical to same lemma(s) in classic MPST \cite{lessIsMore,veryGentleIntro} as the typing judgement is the same.

    We have $\mpP = \mpPSel{\mpChanRole{\mpS}{\roleQ}}{\roleP}{i \in I}{\mpLab[i]}{
        \mpD[i]
      }{\mpP[i]}{}{\probInterval[i]}$, \quad $\mpP\subst{x}{\mpV} = \mpPSel{\mpChanRole{\mpS}{\roleQ}}{\roleP}{i \in I}{\mpLab[i]}{
        \mpD[i]\subst{x}{\mpV}
      }{\mpP[i]\subst{x}{\mpV}}{}{\probInterval[i]}$ and \\
     \(\stEnv = \stEnv[1] \stEnvComp \stEnvMap{\mpChanRole{\mpS}{\roleQ}}{
          \stIntPSum{\roleP}{i \in I'}{\probIntervali[i]}{\stLab[i]}{\stS[i]} {\stT[i]}
        }\) by inversion of $\inferrule{\iruleMPSel}$.

    \begin{enumerate}
    \item Suppose $\stPJudge{\mpEnv \mpEnvComp \mpEnvMap{x}{\tyGround}}{\mpP}{\stEnv}$ and $\mpEnvEntails{\mpEnv}{\mpV}{\tyGround}$.

    By inversion of $\inferrule{\iruleMPSel}$,
    \\[1mm]
    \centerline{
    \(
    \inference[\iruleMPSel]{
      \begin{array}{c}
        \forall i \in I \quad 
        \left\{
        \begin{array}{ccl}
          \mpEnvEntails{\mpEnv \mpEnvComp \mpEnvMap{x}{\tyGround}}{\mpD[i]}{\tyGround[i]} &
          \stPJudge{\mpEnv \mpEnvComp \mpEnvMap{x}{\tyGround} }{\mpP[i]}{\stEnv[1] \stEnvComp \stEnvMap{\mpChanRole{\mpS}{\roleQ}}{\stT[i]}} & \text{if }\tyS[i] = \tyGround[i] \\[0.8mm]
          \stEnvApp{\stEnv[1]}{\mpD[i]} = \tyTi[i] &
          \stPJudge{\mpEnv \mpEnvComp \mpEnvMap{x}{\tyGround}}{\mpP[i]}{(\stEnv[1] \setminus \{\stEnvMap{\mpD[i]}{\tyTi[i]}\}) \stEnvComp \stEnvMap{\mpChanRole{\mpS}{\roleQ}}{\stT[i]}} & \text{if } \tyS[i] = \tyTi[i]
        \end{array}\right\} \\[4mm]
        p_i \in \probInterval[i] \quad
        I \subseteq I' \quad 
        \{\probInterval[i]\}_{i \in I} = \narrowInterval{\removeInterval{\{\probIntervali[j]\}_{i \in I'}}{I' \setminus J}}
      \end{array}
    }{%
      \stPJudge{\mpEnv \mpEnvComp \mpEnvMap{x}{\tyGround}}{%
        \mpP
      }{%
        \stEnv
      }%
    }\)}
    For each $\mpD[i]$, if $\mpD[i] = x$ then $\mpD[i]\subst{\mpV}{x} = \mpV$ and $\mpEnvEntails{\mpEnv}{\mpD[i]\subst{x}{\mpV}}{\tyGround}$ follows from the premise. Otherwise, the premise $\mpEnvEntails{\mpEnv}{\mpD[i]\subst{x}{\mpV}}{\tyGround}$ follows from the inductive hypothesis.
    Applying the inductive hypothesis to the other premises gives us: \\ 
    \centerline{
    \(\begin{array}{c}
        \forall i \in I \quad 
        \left\{
        \begin{array}{ccl}
          \mpEnvEntails{\mpEnv}{\mpD[i]\subst{x}{\mpV}}{\tyGround[i]} &
          \stPJudge{\mpEnv}{\mpP[i]\subst{x}{\mpV}}{\stEnv[1] \stEnvComp \stEnvMap{\mpChanRole{\mpS}{\roleQ}}{\stT[i]}} & \text{if }\tyS[i] = \tyGround[i] \\[0.8mm]
          \stEnvApp{\stEnv[1]}{\mpD[i]} = \tyTi[i] &
          \stPJudge{\mpEnv}{\mpP[i]\subst{x}{\mpV}}{(\stEnv[1] \setminus \{\stEnvMap{\mpD[i]}{\tyTi[i]}\}) \stEnvComp \stEnvMap{\mpChanRole{\mpS}{\roleQ}}{\stT[i]}} & \text{if } \tyS[i] = \tyTi[i]
        \end{array}\right\} 
      \end{array}\)}

      Applying the rule $\inferrule{\iruleMPSel}$ gives us the desired result.

      \item Suppose $\stPJudge{\mpEnv}{\mpP}{\stEnv \stEnvComp \stEnvMap{y}{\tyT}}$. 
      
      This time let \(\stEnv \stEnvComp \stEnvMap{y}{\tyT} = \stEnv[1] \stEnvComp \stEnvMap{\mpChanRole{\mpS}{\roleQ}}{
          \stIntPSum{\roleP}{i \in I'}{\probIntervali[i]}{\stLab[i]}{\stS[i]} {\stT[i]}
        }\).

        We use the inversion of $\inferrule{\iruleMPSel}$ again to get: \\[1mm]
      \centerline{\(
    \inference[\iruleMPSel]{
      \begin{array}{c}
        \forall i \in I \quad 
        \left\{
        \begin{array}{ccl}
          \mpEnvEntails{\mpEnv}{\mpD[i]}{\tyGround[i]} &
          \stPJudge{\mpEnv}{\mpP[i]}{\stEnv[1] \stEnvComp \stEnvMap{\mpChanRole{\mpS}{\roleQ}}{\stT[i]}} & \text{if }\tyS[i] = \tyGround[i] \\[0.8mm]
          \stEnvEntails{\stEnv[1]}{\mpD[i]}{\tyTi[i]} &
          \stPJudge{\mpEnv}{\mpP[i]}{(\stEnv[1] \setminus \{\stEnvMap{\mpD[i]}{\tyTi[i]}\}) \stEnvComp \stEnvMap{\mpChanRole{\mpS}{\roleQ}}{\stT[i]}} & \text{if } \tyS[i] = \tyTi[i]
        \end{array}\right\} \\[4mm]
        p_i \in \probInterval[i] \quad
        I \subseteq I' \quad 
        \{\probInterval[i]\}_{i \in I} = \narrowInterval{\removeInterval{\{\probIntervali[j]\}_{i \in I'}}{I' \setminus J}}
      \end{array}
    }{%
      \stPJudge{\mpEnv}{%
        \mpP
      }{%
        \stEnv
      }%
    }\)} 
    We must have $\stEnv[1] =  \stEnvMap{y}{\tyT} \stEnvComp \stEnv[3]$. Note that if $\tyS[i] = \tyGround[i]$ then $y \not\in \fv{\mpD}$. Apply the inductive hypothesis to rest of the premises to get: \\[1mm]
    $\stPJudge{\mpEnv}{\mpP[i]\subst{y}{\mpChanRole{\mpS}{\roleR}}}{\stEnv[3] \stEnvComp \stEnvMap{\mpChanRole{\mpS}{\roleR}}{\tyT}  \stEnvComp \stEnvMap{\mpChanRole{\mpS}{\roleQ}}{\tyT[i]}}$ (if $\tyS[i] = \tyGround[i]$). \\[1mm]
    $\stPJudge{\mpEnv}{\mpP[i]\subst{y}{\mpChanRole{\mpS}{\roleR}}}{(\stEnv[3] \stEnvComp \stEnvMap{\mpChanRole{\mpS}{\roleR}}{\tyT} \setminus \{\stEnvMap{\mpD[i]}{\tyTi[i]}\}) \stEnvComp \stEnvMap{\mpChanRole{\mpS}{\roleQ}}{\tyT[i]}}$ (if $\tyS[i] = \tyTi[i]$) \\[1mm]
    As for $\stEnvEntails{\stEnv[1]}{\mpD[i]}{\tyTi[i]}$, there are two possibilites. If $\mpD[i] = y$, then $\tyTi[i] = \tyT$ and $\mpD[i]\subst{y}{\mpChanRole{\mpS}{\roleR}} = \mpChanRole{\mpS}{\roleR}$. Clearly, $\stEnvEntails{\stEnv[3] \stEnvComp \stEnvMap{\mpChanRole{\mpS}{\roleR}}{\tyT}}{\mpD[i]}{\tyTi[i]}$. Otherwise, $\mpD[i]$ is unaffected by the substitution, and we have $\stEnvEntails{\stEnv[3] \stEnvComp \stEnvMap{\mpChanRole{\mpS}{\roleR}}{\tyT}}{\mpD[i]}{\tyTi[i]}$.

    Apply $\inferrule{\iruleMPSel}$ to get the desired result.
 
    \end{enumerate}

\end{proof}

The next two intermediate lemmas are also used to prove subject reduction.

\begin{lemma}
  \label{lem:unsafe-implies-mistmach}
      If $\stEnv$ is not safe, then there exists $\stEnvi, \stEnvStar, \ \ \roleP$ and $\roleQ$ such that $\stEnv \stEnvMoveStar \stEnvStar$, $\stEnvStar = \stEnvi, \stEnvMap{\mpChanRole{\mpS}{\roleP}}{\stIntPSum{\roleQ}{i \in I}{\probInterval[i]}{\stLab[i]}{\tyS[i]}{\stSi[i]}}, \stEnvMap{\mpChanRole{\mpS}{\roleQ}}{\stExtSum{\roleP}{j \in J}{\stChoice{\stLab[j]}{\tyT[j]} \stSeq \stTi[j]}}$ and either $I \nsubseteq J$ or $\tyS[i] \not\stSubN \tyT[i]$ for some $i \in I$. 
\end{lemma}

\begin{lemma}
  \label{lem-safe-split}
      If $\stEnv,\stEnvi$ is safe, then $\stEnv$ is safe.
\end{lemma}

Here we only provide an explanation for both lemmas, full proofs can be found in \ref{pf-lem-unsafe-implies-mistmach} and \ref{pf-lem-safe-split} respectively. \Cref{lem:unsafe-implies-mistmach} states that an unsafe environment must occur due to a communication mismatch, because we can always define a $\varphi$ that contains all reductions and unfoldings of $\stEnv$, forcing $\varphi$ to satisfy $\inferrule{\iruleSafeRec}$ and $\inferrule{\iruleMove}$. \Cref{lem-safe-split} states every subset $\stEnvi$ of a safe $\stEnv$ is safe. This is because if it were not, $\stEnv$ would not be safe either. 

We may now state and prove subject reduction theorem. 

\begin{theorem}
\label{thm:subred}
    If $\stPJudge{\mpEnv}{\mpP}{\stEnv}$, $\mpP \mpMoveAnnotProb{\mpS}{\roleP}{\roleQ}{m}{p} \mpPi$ and $\stEnvSafeP{\stEnv}$ then $\exists \stEnvi$ such that $\stEnvSafeP{\stEnvi}$, $\stEnv \stEnvMoveAnnotProb{\alpha}{\probInterval} \stEnvi$ and $\stPJudge{\mpEnv}{\mpP}{\stEnvi}$. Moreover, $\exists \stEnvii \stSubN \stEnv$ such that $\stEnvii \stEnvMoveAnnotProb{\alpha}{\probIntervali} \stEnvi$ with $p \in \probIntervali$.
\end{theorem}

Unfortunately, we cannot provide the strong guarantee $p \in \probInterval$. This limitation occurs as a consequence of incorporating subtyping. However, there are some pros to this approach.
\begin{enumerate}
    \item The definition of safety does \emph{not} rely on probabilities. This theorem still guarantees $\mpP$ is error-free.
    \item Some other important properties, such as deadlock-freedom also do not rely on probabilites and can be proved, as shown in \ref{ch-runtime}.
    \item The stronger theorem that guarantees $p \in \probInterval$ is a special case of this statement, in the case where every instance of $\inferrule{\iruleMPSel}$ in the typing derivation is \emph{only} applied with $I = J$. Our type system can easily be adjusted to accomodate this. 
\end{enumerate}

In general, it is difficult to find a $\removeIntervalNoArgs$ operation on a set of intervals $\setOfIntervals{\probInterval}$, that will guarantee that our new set of intervals $\{\probIntervali[i]\}_{i \in J}$ (where $J \subseteq I$) will satisfy (1) $\probInterval[i] \subseteq \probIntervali[i]$ (2) properness and (3) reachability. Even an intuitive approach, such as normalization, does not guarantee (1) and (3). Depending on our use-case, we must forgo one of these properties or remove subtyping. Our work focuses on safety and deadlock-freedom. Thus, we forgo (1) and maintain the flexibility that subtyping provides. 

The intuition of the proof is as follows. We perform an induction on the possible reductions of $\mpP$. By observing a reduction rule we can deduce the structure of $\mpP$ and the typing rule applied. Finally, we obtain the shape of $\stEnv$ and show that it can mirror this reduction. In case of $\inferrule{\iruleMPRedCtx}$, a further structural induction is performed on the context $\mpCtx$.

\begin{proof}
    By rule induction on $\mpP \mpMoveAnnotProb{\mpS}{\roleP}{\roleQ}{\mpLab[k]}{p} \mpPi$. We only show the interesting cases of $\inferrule{\iruleMPRedCommCh}$ and $\inferrule{\iruleMPRedCtx}$. The other cases can be found in \ref{contproof-subjred}

        Case $\inferrule{\iruleMPRedCommCh}$: $\mpP = \mpBranch{\mpChanRole{\mpS}{\roleQ}}{\roleP}{i \in I}{%
        \mpLab[i]}{x_i}{\mpP[i]}{}%
        \,\mpPar\,%
        \mpPSel{\mpChanRole{\mpS}{\roleP}}{\roleQ}{j \in J}{\mpLab[j]}{\mpD[i]}{\mpQ[j]}{}{p_j}{}$ and \\
        $\phantom{{}Case \inferrule{\iruleMPRedCommExp}:{}} \mpPi = \mpP[k]\subst{\mpFmt{x_k}}{\mpChanRole{\mpS}{\roleR}}
              \,\mpPar\,%
              \mpQ[k]$  where $\mpD[k] = \mpChanRole{\mpS}{\roleR}$. \\
        $\mpP \mpMoveAnnotProb{\mpS}{\roleP}{\roleQ}{\stLab[k]}{p_k} \mpPi$
        \begin{adjustwidth}{-12pt}{-12pt}
        \setlength{\arraycolsep}{1pt}
        \begin{align}
          &\begin{array}{l}
          \stEnv = \stEnv[\stExtC] \stEnvComp \stEnv[\stIntC]
          \quad\text{such that}\quad%
          \\[1mm]
          \inference[\iruleMPPar]{%
            \begin{array}{l}
              \stPJudge{\mpEnv}{%
                \mpBranch{\mpChanRole{\mpS}{\roleQ}}{\roleP}{i \in I}{%
                  \mpLab[i]}{x_i}{\mpP[i]}{}
              }{%
                \stEnv[\stExtC]%
              }%
              \\%
              \stPJudge{\mpEnv}{%
                \mpPSel{\mpChanRole{\mpS}{\roleP}}{\roleQ}{j \in J}{\mpLab[j]}{\mpD[j]}{\mpQ[j]}{}{\probInterval[j]}{}
              }{%
                \stEnv[\stIntC]%
              } \\[0.8mm]
            \end{array}
          }{%
            \stPJudge{\mpEnv}{%
              \mpP%
            }{%
              \stEnv%
            }%
          }%
          \end{array} 
          & \text{\footnotesize
            (by inversion of $\inferrule{\iruleMPPar}$)  
          } \\[4mm]
          &\label{subredbranchinvch}
          \begin{array}{l}
              \stEnv[\stExtC] = \stEnv[1] \stEnvComp \stEnvMap{\mpChanRole{\mpS}{\roleP}}{\stExtSum{\roleQ}{i \in I'}{\stChoice{\stLab[i]}{\stS[i]} \stSeq \stT[i]}}
          \quad\text{such that}\quad%
          \\[1mm]
          \inference[\iruleMPBranch]{
            \begin{array}{lr}
              \forall i \in I%
          \left\{
            \begin{array}{@{\hskip 0.5mm}l@{\hskip 0mm}r@{\hskip 0mm}}
              \stPJudge{\mpEnv \mpEnvComp \mpEnvMap{x_i}{\tyGround}}{
                \mpP[i]
              }{
              \stEnv[1] \stEnvComp
                \stEnvMap{\mpChanRole{\mpS}{\roleQ}}{\stT[i]}
              } & \text{   if } \tyS[i] = \tyGround
          \\
                \stPJudge{\mpEnv}{
                \mpP[i]
              }{
              \stEnv[1] \stEnvComp
                \stEnvMap{x_i}{\tyT} \stEnvComp
                \stEnvMap{\mpChanRole{\mpS}{\roleQ}}{\stT[i]}
              } & \text{   if } \tyS[i] = \tyT
            \end{array}
      \right\} & I' \subseteq I
          \end{array} 
          \vspace{1mm}
          }{%
            \stPJudge{\mpEnv}{%
              \mpBranch{\mpChanRole{\mpS}{\roleQ}}{\roleP}{i \in I}{\mpLab[i]}{x_i}{\mpP[i]}{}
            }{%
              \stEnv[\stExtC]%
            }%
          }%
          \hspace{-0mm}%
          \end{array}
          & \text{\footnotesize
            (by inversion of $\inferrule{\iruleMPBranch}$)%
          }%
          \\[5mm]
          &\label{subredsel1invch}%
          \begin{array}{l}
              \stEnv[\stIntC] = \stEnv[2] \stEnvComp  \stEnvMap{\mpChanRole{\mpS}{\roleP}}{
                \stIntPSum{\roleQ}{j \in J'}{\probIntervali[j]}{\stLab[j]}{\stSi[j]} {\stTi[j]}
              }
          \;\;\text{such that}\;\;%
          \\[1mm]
          \inference[\iruleMPSel]{
            \begin{array}{c}
              \forall j \in J \quad 
              \left\{
              \begin{array}{llr}
                \mpEnvEntails{\mpEnv}{\mpD[j]}{\tyGround} \ & \
                \stPJudge{\mpEnv}{\mpQ[j]}{\stEnv[2] \stEnvComp \stEnvMap{\mpChanRole{\mpS}{\roleP}}{\stTi[j]}} & \tySi[j] = \tyGround \\[0.8mm]
                \stEnvApp{\stEnv[2]}{\mpD[j]} = \tyT \ & \ 
                \stPJudge{\mpEnv}{\mpQ[j]}{(\stEnv[2] \setminus \{\stEnvMap{\mpD[j]}{\tyT}\}) \stEnvComp \stEnvMap{\mpChanRole{\mpS}{\roleP}}{\stTi[j]}} & \tySi[j] = \tyT
              \end{array}\right\} \\[4mm]
              p_j \in \probInterval[j] \quad
              J \subseteq J' \quad 
              \{\probInterval[j]\}_{j \in J} = \narrowInterval{\removeInterval{\{\probIntervali[j]\}_{j \in J'}}{J' \setminus J}}
            \end{array}
          }{%
            \stPJudge{\mpEnv}{%
              \mpPSel{\mpChanRole{\mpS}{\roleP}}{\roleQ}{j \in J'}{\mpLab[j]}{
                \mpD[j]
              }{\mpQ[j]}{}{p_j}%
            }{%
              \stEnv[\stIntC]%
            }%
          }%
          \end{array}
          \hspace{-35mm}%
          & \begin{array}{c}
            \text{\footnotesize (by inversion} \\
            \text{\footnotesize of $\inferrule{\iruleMPSel}$)}%
        \end{array}
          \\[5mm]
          &\label{subredcompch}%
          \begin{array}{l}
          \stEnv = \stEnv[1] \stEnvComp \stEnvMap{\mpChanRole{\mpS}{\roleP}}{\stExtSum{\roleQ}{i \in I'}{\stChoice{\stLab[i]}{\stS[i]} \stSeq \stT[i]}}
          \stEnvComp \\
          \phantom{{}\stEnv\ = \ {}} \stEnv[2] \stEnvComp \stEnvMap{\mpChanRole{\mpS}{\roleQ}}{
            \stIntPSum{\roleP}{j \in J'}{\probIntervali[j]}{\stLab[j]}{\stSi[j]} {\stTi[j]}}
          \end{array} 
          & \text{\footnotesize
            (by (\textcolor{blue}{4.1}), %
            \eqref{subredbranchinvch}, %
            and \eqref{subredsel1invch})%
          }%
          \\[3mm]
          &\label{subredsafech}%
          k \in J \subseteq J' \subseteq I' \subseteq I
          \quad\text{and}\quad%
          \stS[k] \stSubN \stSi[k]
          & \text{\footnotesize
            ($\stEnv$ safe, \Cref{subredbranchinvch} and \Cref{subredsel1invch})
          }%
          \\%
          &\label{subredmovech}%
          \stEnv \stEnvMoveCommAnnotProb{\mpS}{\roleP}{\roleQ}{\stLab[k]}{\probIntervali[k]} \stEnvi = \stEnv[1] \stEnvComp%
          \stEnvMap{\mpChanRole{\mpS}{\roleP}}{\stT[k]} \stEnvComp%
          \stEnv[2] \stEnvComp 
          \stEnvMap{\mpChanRole{\mpS}{\roleQ}}{\stTi[k]}%
          & \text{\footnotesize
            (by \inferrule{\iruleTCtxCom})%
          }%
        \end{align}
      \end{adjustwidth}
        Now we use $\stEnvi$ to type $\mpPi$:
      \begin{equation}
        \label{subrednewenvch}.
        \inference[\iruleMPPar]{
          \begin{array}{lr}
          \stPJudge{\mpEnv}{%
            \mpP[k]\subst{\mpFmt{x_k}}{
              \mpChanRole{\mpS}{\roleR}
            }
          }{%
            \stEnv[1] \stEnvComp \stEnvMap{\mpChanRole{\mpS}{\roleR}}{\stS[k]} \stEnvComp
            \stEnvMap{\mpChanRole{\mpS}{\roleP}}{\stT[k]}%
          }%
          & \text{\footnotesize
            (by \eqref{subredbranchinvch}, \Cref{lem-sub})%
          }%
          \\
          \stPJudge{\mpEnv}{%
            \mpQ[k]
          }{%
            (\stEnv[2] \setminus \{\stEnvMap{\mpChanRole{\mpS}{\roleR}}{\tyS[k]}\}) \stEnvComp%
            \stEnvMap{\mpChanRole{\mpS}{\roleQ}}{\stTi[k]}%
          }%
          & \text{\footnotesize
            (by \Cref{subredsel1invch})%
          }%
          \end{array}}
          {\stPJudge{\mpEnv}{%
              \mpPi%
            }{%
              \stEnvi
        }}
        \end{equation}

        Now observe \Cref{subredsel1invch}. We can define $\stEnvi[\stIntC] = \stEnv[2] \stEnvComp  \stEnvMap{\mpChanRole{\mpS}{\roleQ}}{
          \stIntPSum{\roleP}{j \in J}{\probInterval[j]}{\stLab[j]}{\stSi[j]} {\stTi[j]}
      }$. Note that $\stEnvi[\stIntC] \stSubN \stEnv[\stIntC]$ by definition. Moreover, $\stEnvi[\stIntC]$ types $\mpPSel{\mpChanRole{\mpS}{\roleQ}}{\roleP}{j \in J}{\mpLab[j]}{\mpD[j]}{\mpQ[j]}{}{\probInterval[j]}{}$ by $\inferrule{\iruleMPSel}$: $\stPJudge{\mpEnv}{\mpPSel{\mpChanRole{\mpS}{\roleQ}}{\roleP}{j \in J}{\mpLab[j]}{\mpD[j]}{\mpQ[j]}{}{\probInterval[j]}{}}{\stEnvi[\stIntC]}$. Set $\stEnvii = \stEnvi[\stIntC] \stEnvComp \stEnv[\stExtC]$. Then $\stEnvii \stEnvMoveCommAnnotProb{\mpS}{\roleP}{\roleQ}{\stLab[k]}{\probInterval[k]} \stEnvi$ by \Cref{subredbranchinvch}, \Cref{subredsafech}, \Cref{subredmovech} and $p_k \in \probInterval[k]$ by \Cref{subredsel1invch}. 
      
          \item Case \inferrule{\iruleMPRedCtx}: We know that subject reduction holds for
        \begin{align}
          &\mpP \mpMoveAnnotProb{\mpS}{\roleP}{\roleQ}{\stLab[k]}{p_k} \mpPi & \text{(inductive hypothesis)}
        \end{align}
        We have to prove that it holds for $\mpCtxApp{\mpCtx}{\mpP} \mpMoveAnnotProb{\mpS}{\roleP}{\roleQ}{\stLab[k]}{p_k} \mpCtxApp{\mpCtx}{\mpPi}$. We proceed by a second, structural induction on $\mpCtx$, considering the following cases:
        
        \begin{itemize}
          \item $\mpCtx = \mpCtxi \mpPar \mpQ$
          \item $\mpCtx = \hpRes{\mpS}{\mpCtxi}$
          \item $\mpCtx = \mpDef{\mpX}{\mappings{x}{\tyGround}{n} \stEnvComp \mappings{y}{\tyT}{m}}{\mpQ}{\mpCtxi}$
        \end{itemize}
          
        In each case, the \textbf{inductive hypothesis} states that subject reduction holds for $\mpCtxApp{\mpCtxi}{\mpP}$, i.e., if $\mpCtxApp{\mpCtxi}{\mpP} \mpMoveAnnotProb{\mpS}{\roleP}{\roleQ}{\stLab[k]}{p_k} \mpCtxApp{\mpCtxi}{\mpPi}$ and $\stPJudge{\mpEnv}{\mpCtxApp{\mpCtxi}{\mpP}}{\stEnv}$, then $\exists \stEnvi$ such that $\stEnv \stEnvMoveCommAnnotProb{\mpS}{\roleP}{\roleQ}{\stLab[k]}{\probInterval[k]} \stEnvi$ and $\stPJudge{\mpEnv}{\mpCtxApp{\mpCtxi}{\mpPi}}{\stEnvi}$. Moreover, $\exists \stEnvii \stSubN \stEnv$ such that $\stEnvii \stEnvMoveCommAnnotProb{\mpS}{\roleP}{\roleQ}{\stLab[k]}{\probIntervali[k]} \stEnvi$ with $p_k \in \probIntervali[k]$.
        
        Case $\mpCtx = \mpCtxi \mpPar \mpQ: \qquad 
          \mpCtxApp{\mpCtx}{\mpP} = \mpCtxApp{\mpCtxi}{\mpP} \mpPar \mpQ$. \\ Assume $\stPJudge{\mpEnv}{\mpCtxApp{\mpCtx}{\mpP}}{\stEnv}$ for $\stEnvSafeP{\stEnv}$:
        
          \begin{align}
            &\stPJudge{\mpEnv}{\mpCtxApp{\mpCtxi}{\mpP} \mpPar \mpQ}{\stEnv} & \text{(by assumption)} \\[4mm]
            &\label{subredctx1split}
            \begin{array}{l}
            \stEnv = \stEnv[1] \stEnvComp \stEnv[2]
            \quad\text{such that}\quad%
            \\[1mm] \qquad
            \inference[\iruleMPPar]{%
              \begin{array}{l}
                \stPJudge{\mpEnv}{\mpCtxApp{\mpCtxi}{\mpP}}{\stEnv[1]}
                \\
                \stPJudge{\mpEnv}{\mpQ}{\stEnv[2]}
              \end{array} \vspace{1mm}
            }{
              \stPJudge{\mpEnv}{\mpCtxApp{\mpCtx}{\mpP}}{\stEnv}
            }
            \end{array}
            & \text{(by inversion of $\inferrule{\iruleMPPar}$)} \\[4mm]
            &\label{subredctx1ih2apply}
            \begin{array}{l}
            \exists \stEnvi[1] \text{ such that } \stEnv[1] \stEnvMoveCommAnnotProb{\mpS}{\roleP}{\roleQ}{\stLab[k]}{\probInterval[k]} \stEnvi[1] \text{ and}
            \\[1mm] \qquad
            \stPJudge{\mpEnv}{\mpCtxApp{\mpCtxi}{\mpPi}}{\stEnvi[1]}
            \end{array}
            & \text{(by inductive hypothesis)} \\[4mm]
            &\label{subredctx1envred} 
            \stEnv = \stEnv[1] \stEnvComp \stEnv[2] \stEnvMoveCommAnnotProb{\mpS}{\roleP}{\roleQ}{\stLab[k]}{\probInterval[k]} \stEnvi[1] \stEnvComp \stEnv[2] = \stEnvi & \text{(by \inferrule{\iruleTCtxCong})} \\
            &\stPJudge{\mpEnv}{\mpCtxApp{\mpCtx}{\mpPi} \mpPar \mpQ}{\stEnvi} & \text{(by \eqref{subredctx1split}, \eqref{subredctx1ih2apply} and $\inferrule{\iruleMPPar}$)}
          \end{align}

          Now we prove the second part of the theorem. From the inductive hypothesis, $\exists \stEnvii[1] \stSubN \stEnv[1]$ such that $\stEnvii[1] \stEnvMoveCommAnnotProb{\mpS}{\roleP}{\roleQ}{\stLab[k]}{\probIntervali[k]} \stEnvi[1]$ with $p_k \in \probIntervali[k]$. $\stEnvii[1] \stSubN \stEnv[1]$ implies $\stEnvii[1] \stEnvComp \stEnv[2] \stSubN \stEnv$, and $\stEnvii[1] \stEnvComp \stEnv[2] \stEnvMoveCommAnnotProb{\mpS}{\roleP}{\roleQ}{\stLab[k]}{\probIntervali[k]} \stEnvi[1] \stEnvComp \stEnv[2] = \stEnvi$.
          
          Case $\mpCtx = \hpRes{\mpS}{\mpCtxi}: \quad \mpCtxApp{\mpCtx}{\mpP} = \hpRes{\mpS}{\mpCtxApp{\mpCtxi}{\mpP}}.$ \\
      
          Assume $\stPJudge{\mpEnv}{\mpCtxApp{\mpCtx}{\mpP}}{\stEnv}$, $\stEnvSafeP{\stEnv}$ and $\mpP \mpMoveAnnotProb{\mpS}{\roleP}{\roleQ}{\stLab[k]}{p_k}$ implies $\mpCtxApp{\mpCtx}{\mpP} \stEnvMoveCommAnnotProb{\mpS}{\roleP}{\roleQ}{\stLab[k]}{\probInterval[k]} \mpCtxApp{\mpCtx}{\mpPi}$.
      
          \begin{align}
            &\stPJudge{\mpEnv}{\hpRes{\mpS}{\mpCtxApp{\mpCtx'}{\mpP}}}{\stEnv} & \text{\footnotesize (by assumption)} \\[4mm]
            &\label{subredctxresassume2}
            \begin{array}{c}
              \mpP \mpMoveAnnotProb{\mpS}{\roleP}{\roleQ}{\stLab[k]}{p_k} \mpPi \Rightarrow \\ 
              \hpRes{\mpS}{\mpCtxApp{\mpCtx'}{\mpP}} \stEnvMoveCommAnnotProb{\mpS}{\roleP}{\roleQ}{\stLab[k]}{\probInterval[k]} \hpRes{\mpS}{\mpCtxApp{\mpCtx'}{\mpPi}}  
            \end{array} 
            & \text{\footnotesize (by assumption)} \\[5mm]
            &\label{subredctxresredinv}
            \mpCtxApp{\mpCtx'}{\mpP} \stEnvMove \mpCtxApp{\mpCtx'}{\mpPi} & \text{\footnotesize (by inversion of $\inferrule{\iruleMPRedCtx}$ and \eqref{subredctxresassume2})} \\[4mm]
            &\label{subredctxresinv}
            \inference[\iruleMPSafeRes]{
            \left\{\begin{array}{c}
             \stEnv[0] = \{\stEnvMap{\mpChanRole{\mpS}{\roleP}}{\tyS[\roleP]}\}_{\roleP \in I} \quad \stEnvSafeP{\stEnv[0]} \\[0.5mm]
             \mpS \not\in \stEnv[1] \quad \stPJudge{\mpEnv}{\mpCtxApp{\mpCtx'}{\mpP}}{\stEnv[0] \stEnvComp \stEnv[1]} \vspace{1mm}
            \end{array}\right\}
          }{
            \stPJudge{\mpEnv}{
              \mpRes{\stEnvMap{\mpS}{\stEnv[0]}}{\mpCtxApp{\mpCtx'}{\mpP}}
            }{
              \stEnv[1]
            }
          } & \text{\footnotesize (by inversion of $\inferrule{\iruleMPSafeRes}$)} \\[4mm]
          &\label{applyihres}
          \begin{array}{c}
            \stEnv[0] \stEnvComp \stEnv[1] \stEnvMoveCommAnnotProb{\mpS}{\roleP}{\roleQ}{\stLab[k]}{\probInterval[k]} \stEnvi[0] \stEnvComp \stEnvi[1] \text{ such that } \\ \stPJudge{\mpEnv}{\mpCtxApp{\mpCtx'}{\mpPi}}{\stEnvi[0] \stEnvComp \stEnvi[1]}
          \end{array} & \text{\footnotesize (by inductive hypothesis)} 
          \end{align}

          Reductions do not change the domain of a typing context, so we have $\stEnvi[0] = \{\stEnvMap{\mpChanRole{\mpS}{\roleP}}{\tySi[\roleP]}\}_{\roleP \in I}$ and $\mpS \not\in \stEnv[1]$. They also preserve safety, so $\stEnvSafeP{\stEnvi[0]}$. Applying $\inferrule{\iruleMPSafeRes}$ to these premises and \eqref{applyihres}, we get $\stPJudge{\mpEnv}{\mpRes{\stEnvMap{\mpS}{\stEnvi[0]}}{\mpCtxApp{\mpCtx'}{\mpPi}}}{\stEnvi[1]}$.
      
          Second claim: from the inductive hypothesis, $\exists \stEnvii[0] \stEnvComp \stEnvii[1] \stSubN \stEnv[0] \stEnvComp \stEnv[1]$ such that $\stEnvii[0] \stEnvComp \stEnvii[1] \stEnvMoveCommAnnotProb{\mpS}{\roleP}{\roleQ}{\stLab[k]}{\probIntervali[k]} \stEnviii[0] \stEnvComp \stEnviii[1]$ and $\stPJudge{\mpEnv}{\mpCtxApp{\mpCtxi}{\mpPi}}{\stEnvi[0] \stEnvComp \stEnvi[1]}$, with $p_k \in \probIntervali[k]$. 
          
          Case $\mpCtx = \mpDef{\mpX}{\mappings{x}{\tyGround}{n} \stEnvComp \mappings{y}{\tyT}{m}}{\mpQ}{\mpCtxApp{\mpCtxi}{\mpP}}$: \\
          
          Assume $\stPJudge{\mpEnv}{\mpCtxApp{\mpCtx}{\mpP}}{\stEnv}$, $\stEnvSafeP{\stEnv}$ and $\mpCtxApp{\mpCtx}{\mpP} \mpMoveAnnotProb{\mpS}{\roleP}{\roleQ}{\stLab[k]}{p_k} \mpCtxApp{\mpCtx}{\mpPi}$. \\
          Let $\widetilde{x}: \widetilde{\tyGround}$ = $\mappings{x}{\tyGround}{n}$ and $\widetilde{y}: \widetilde{\tyT}$ = $\mappings{y}{\tyT}{m}$. \\

          \begin{align}
            &\stPJudge{\mpEnv}{\mpDef{\mpX}{\expandafter\mpXArgs}{\mpQ}{\mpCtxApp{\mpCtxi}{\mpP}}}{\stEnv} & \text{\footnotesize (by assumption)} \\[4mm]
            &\label{subredctxdefassume2}
            \begin{array}{l}
            \mpDef{\mpX}{\mpXArgs}{\mpQ}{\mpCtxApp{\mpCtxi}{\mpP}} \\[2mm]
            \mpMoveAnnotProb{\mpS}{\roleP}{\roleQ}{\stLab[k]}{p_k} \mpDef{\mpX}{\mpXArgs}{\mpQ}{\mpCtxApp{\mpCtxi}{\mpPi}}
            \end{array} 
            & \text{\footnotesize (by assumption)} \\[4mm]
            &\label{subredctxdefinv}
            \begin{array}{l}
              \stPJudge{\mpEnv \mpEnvComp \mpEnvMap{\mpX}{\widetilde{\tyGround} \mpEnvComp \widetilde{\tyT}} \mpEnvComp \mpXArgsG}{\mpQ}{\mpXArgsT} \\
              \stPJudge{\mpEnv \mpEnvComp \mpEnvMap{\mpX}{\widetilde{\tyGround} \mpEnvComp \widetilde{\tyT}}}{\mpCtxApp{\mpCtxi}{\mpP}}{\stEnv} 
            \end{array}
            & \text{\footnotesize (by inversion of $\inferrule{\iruleMPDef}$)} \\[4mm]
            &\label{subredctxdefapplyih}
            \begin{array}{l}
            \exists \stEnvi \text{ such that } \stEnv \stEnvMoveCommAnnotProb{\mpS}{\roleP}{\roleQ}{\stLab[k]}{\probInterval[k]} \stEnvi \text{ and } \\
            \quad \stPJudge{\mpEnv \mpEnvComp \mpEnvMap{\mpX}{\widetilde{\tyGround}, \widetilde{\tyT}}}{\mpCtxApp{\mpCtxi}{\mpPi}}{\stEnvi}
            \end{array} & \text{\footnotesize (by inductive hypothesis and \eqref{subredctxdefinv})} \\[4mm]
            &\stPJudge{\mpEnv}{\mpDef{\mpX}{\mpXArgs}{\mpQ}{\mpCtxApp{\mpCtxi}{\mpPi}}}{\stEnvi} & \text{\footnotesize (by \eqref{subredctxdefinv}, \eqref{subredctxdefapplyih} and $\inferrule{\iruleMPDef}$)}
          \end{align}

          Second claim follows directly from the inductive hypothesis.
\end{proof}

Subject Reduction tells us that well-typed terms can only reduce to well-typed terms. This leads to a neat corollary called Type safety, which states that well-typed terms cannot error. 

\begin{corollary}[Type Safety]
    \label{cor-tysafe}
    If $\stPJudge{\emptyset}{\mpP}{\stEnv}$ and $\mpP \mpMoveStar \mpPi$, then $\mpPi$ \emph{cannot} contain an \texttt{error}.
\end{corollary}

If a well-typed term could reduce to an error, then we would be able to derive the judgement $\stPJudge{\mpEnv}{\texttt{err}}{\stEnv}$ for a safe $\stEnv$, which is impossible in our typing system (\Cref{fig:ty-judge}). 

\section{Session Fidelity}


Having proved that a well-typed process cannot `go wrong', we wish to prove more interesting runtime properties via types. For this we need to establish a stronger correspondence between typing context reductions and process reductions. Subject Reduction tells us that if $\mpP$ is typed by a context $\stEnv$ and $\mpP$ reduces, then the context will simulate that reduction. The converse of this is called Session Fidelity and we will prove it now. However, session fidelity places some restrictions on the kind of process being typed. It requires the process to make some progress, for example, the process $\mpDef{\mpX}{x}{\mpCall{\mpX}{x}}{\mpCall{\mpX}{\mpChanRole{\mpS}{\roleQ}}}$, just reduces to itself infinitely. It is not productive and not something we wish to model. Thus, we need the process to satisfy the conditions below: 

\begin{definition}
    \label{def:guarded-singlerole}
    Assume $\stPJudge{\mpEnv}{\mpP}{\stEnv}$. We say that $\mpP$:
    \begin{enumerate}
        \item \textbf{has guarded definitions} iff in each subterm of the form $\mathbf{def}$ \ $\mpX(\mappings{x}{\tyGround}{m},$ $\ldots,\mappings{y}{\tyT}{n})$ = $\mpQ$ \ $\mathbf{in}$ $\mpPi$ for all $i \in 1\ldots n$, $\tyT[i] \not\stSubN \stEnd$ implies that a call $\mpCall{\mpY}{\ldots,x_i,\ldots}$ can only occur in $\mpQ$ after one of the y's is used at least once, i.e, as a subterm of $\mpBranch{y_i}{\roleQ}{i \in I}{\mpLab[i]}{z_i}{\mpP[i]}{}$ or $\mpPSel{y_i}{\roleQ}{i \in I}{\mpLab[i]}{\mpD[i]}{\mpP[i]}{}{p_i}$. 
        \label{def:onlyrole} \item \textbf{only plays role $\roleP$ in $\mpS$, by $\stEnv$}, iff (i) $\mpP$ has guarded definitions; (ii) $\fv{\mpP}=\emptyset$; (iii) $\stEnv = \stEnv[0] \stEnvComp \stEnvMap{\mpChanRole{\mpS}{\roleP}}{\tyS}$; with $\tyS \not\stSubN \stEnd$ and $\stEnvEndP{\stEnv[0]}$ (iv) in all subterms $\mpRes{\stEnvMap{\mpSi}{\stEnvi}}\mpPi$ of $\mpP$, we have $\stEnvi = \stEnvMap{\mpChanRole{\mpSi}{\rolePi}}{\stEnd}$ for some $\rolePi$. 
    \end{enumerate}
\end{definition}

We say ``$\mpP$ only plays role $\roleP$ in $\mpS$" iff $\exists \stEnv : \stPJudge{\emptyset}{\mpP}{\stEnv}$, and \Cref{def:onlyrole} holds.  Item \ref{def:onlyrole} represents the typical MPST scenario: an ensemble of processes communicate over a shared session $\mpS$, and each process plays a specific role $\roleP$. Such a process gives us the strong guarantee that it will mirror (to some extent) the reductions of $\stEnv$, a result we call \textbf{Session Fidelity}.

Before we can state and prove Session Fidelity, we need to establish some intermediate lemmas. In this section we only state and explain the intermediate lemmas, full proofs can be found in \Cref{app:sess-inv}. Unfortunately, due to time constraints, we were unable to complete the formal proof of Session Fidelity itself. We provide an intuition here along with a sketch. 

\begin{lemma}[Typing inversion]
    \label{ch-lem-ty-inv}
    If $\stPJudge{\mpEnv}{\mpP}{\stEnv}$ then $\exists n \geq 0. \ \stEnv[0] = \unfoldN{n}{\stEnv}$ or $\exists n \geq 0. \ \stEnv = \unfoldN{n}{\stEnv}$ such that: \\
    \begin{enumerate}[itemsep=-4pt]
        \item $\mpP = \mpNil$ implies $\stEnvEndP{\stEnv}$.
        \item $\mpP = \mpDef{\mpX}{\mappings{x}{\tyGround}{n} \mpEnvComp \mappings{y}{\tyT}{m}}{\mpQ}{\mpPi}$ implies: 
            \begin{enumerate}[itemsep=-3pt, before=\vspace{-10pt}, after=\vspace{-5pt}]
                \item $\stPJudge{\mpEnv \mpEnvComp \mappings{x}{\tyGround}{n}}{\mpQ}{\mappings{y}{\tyT}{m}}$
                \item $\stPJudge{\mpEnvMap{\mpX}{\tyGround[1] \mpEnvComp \ldots \tyGround[n] \mpEnvComp \tyT[1] \ldots \tyT[m]}}{\mpPi}{\stEnv[0]}$
            \end{enumerate}
        \item $\mpP = \mpCall{\mpX}{\mpE[1], \ldots, \mpE[n], \ldots \mpC[1], \ldots, \mpC[m]}$ implies 
            \begin{enumerate}[itemsep=-3pt, before=\vspace{-10pt}, after=\vspace{-5pt}]
                \item $\mpEnv \vdash \mpEnvMap{\mpX}{\mpE[1], \ldots, \mpE[n], \ldots \mpC[1], \ldots, \mpC[m]}$
                \item $\stEnv[0] = \stEnvi[0] \stEnvComp \stEnv[1] \stEnvComp \ldots \stEnvComp \stEnv[n]$
                \item $\stEnvEndP{\stEnvi[0]}$
                \item $\mpEnv \vdash \mpEnvMap{\mpE}{\tyGround[1]},\ldots,\mpEnvMap{\mpE[n]}{\tyGround[n]}$
                \item $\forall i \in 1 \ldots m: \ \stEnvEntails{\stEnv[i]}{\mpC[i]}{\tyT[i]}$
            \end{enumerate}
        \item $\mpP = \mpRes{\stEnvMap{\mpS}{\stEnvi}}\mpPi$ implies 
            \begin{enumerate}[itemsep=-3pt, before=\vspace{-10pt}, after=\vspace{-5pt}]
                \item $\stPJudge{\mpEnv}{\mpP}{\stEnv[0] \stEnvComp \stEnvi}$
                \item $\predPApp{\stEnvi}$
                \item $\mpS \not\in \stEnv[0]$
                \item $\stEnvi = \{\stEnvMap{\mpChanRole{\mpS}{\roleP}}{\tyS[\roleP]}\}_{\roleP \in I}$
            \end{enumerate}
        \item $\mpP = \mpP[1] \mpPar \mpP[2]$ implies 
            \begin{enumerate}[itemsep=-3pt, before=\vspace{-10pt}, after=\vspace{-5pt}]
                \item $\stEnv[0] = \stEnv[1] \stEnvComp \stEnv[2]$
                \item $\stPJudge{\mpEnv}{\mpP[1]}{\stEnv[1]}$
                \item $\stPJudge{\mpEnv}{\mpP[2]}{\stEnv[2]}$
            \end{enumerate}
        \item $\mpP = \mpPSel{\mpC}{\roleQ}{i \in I}{\mpLab[i]}{\mpD[i]}{\mpP[i]}{}{p_i}$ implies 
            \begin{enumerate}[itemsep=-3pt, before=\vspace{-10pt}, after=\vspace{-5pt}]
                \item $\stEnv[0] = \stEnv[1] \stEnvComp \stEnvMap{\mpC}{\stIntPSum{\roleQ}{i \in I}{\probInterval[i]}{\stLab[i]}{\stS[i]}{\stT[i]}}$
                \item for all $i \in I$: 
                \begin{enumerate}[itemsep=-3pt, before=\vspace{-10pt}, after=\vspace{-5pt}]
                    \item If $\stS[i]$ is a basic type $\tyGround$ then $\mpEnvEntails{\mpEnv}{\mpD[i]}{\tyGround}$ and  $\stPJudge{\mpEnv}{\mpP[i]}{\stEnv[1] \stEnvComp \stEnvMap{\mpC}{\tyT[i]}}$
                    \item If $\stS[i]$ is a channel type $\tyT$ then $\stPJudge{\mpEnv}{\mpP[i]}{\stEnv[1] \stEnvComp \stEnvMap{\mpC}{\tyT[i]} \stEnvComp \stEnvMap{\mpD[i]}{\tyT}}$
                \end{enumerate} 
            \end{enumerate}
        \item  $\mpP = \mpBranch{\mpC}{\roleQ}{i \in I}{\mpLab[i]}{y_i}{\mpP[i]}{}$ implies 
        \begin{enumerate}[itemsep=-3pt, before=\vspace{-10pt}, after=\vspace{-5pt}]
            \item $\stEnv[0] = \stEnv[1] \stEnvComp \stEnvMap{\mpC}{\stExtSum{\roleQ}{i \in I}{\stChoice{\stLab[i]}{\tyS[i]} \stSeq \stT[i]}}$
            \item for all $i \in I$:
            \begin{enumerate}[itemsep=-3pt, before=\vspace{-10pt}, after=\vspace{-5pt}]
                \item if $\tyS[i]$ is a basic type $\tyGround$ then $\stPJudge{\mpEnv \mpEnvComp \mpEnvMap{y_i}{\tyGround}}{
                    \mpP[i]
                  }{
                    \stEnv[1] \stEnvComp
                    \stEnvMap{\mpC}{\stT[i]}
                }$
                \item  if $\tyS[i]$ is a channel type $\tyT$ then $\stPJudge{\mpEnv}{
                    \mpP[i]
                  }{
                    \stEnv[1] \stEnvComp
                    \stEnvMap{y_i}{\tyT} \stEnvComp
                    \stEnvMap{\mpC}{\stT[i]}
                }$
            \end{enumerate}
        \end{enumerate}
    \end{enumerate}
  \end{lemma}

  \begin{proof}
    Observe our typing rules (\Cref{fig:ty-judge}). In each case, exactly 3 typing rules apply: The two unfolding rules ($\inferrule{\iruleMPUnfL}$ and $\inferrule{\iruleMPUnfR}$), and the other is dependent on the case. I show the proof for Case 5, the rest are identical. Suppose $\stPJudge{\mpEnv}{\mpP[1] \mpPar \mpP[2]}{\stEnv}$. The last step in the derivation of this typing judgement must be $\inferrule{\iruleMPUnfL}$, $\inferrule{\iruleMPUnfR}$ or $\inferrule{\iruleMPPar}$. If the latter, we must have $\stPJudge{\mpEnv}{\mpP[i]}{\stEnv[i]}$ for $i \in \{1, \ 2\}$ and $\stEnv = \stEnv[1] \stEnvComp \stEnv[2]$, so we are done. If either of the unfolding rules was applied, we have $\stPJudge{\mpEnv}{\mpP}{\stEnv[0]}$ for $\stEnv[0] = \unfoldOne{\stEnv}$ or $\stEnv = \unfoldOne{\stEnv[0]}$. Once again, the only rules that apply are the unfolding rules and $\inferrule{\iruleMPPar}$. If $\inferrule{\iruleMPPar}$, we have found $\stEnv[1]$ and $\stEnv[2]$ as before. If we unfold again, we get $\stPJudge{\mpEnv}{\mpP}{\stEnv[0,1]}$ for $\stEnv[0,1] = \unfoldOne{\stEnv[0]}$ or $\stEnv[0] = \unfoldOne{\stEnv[0,1]}$. Now notice that if the judgement $\stPJudge{\mpEnv}{\mpP}{\stEnv}$ is derivable, the typing derivation must be finite. Thus, we may apply the unfolding rules only a finite number of times to get $\stPJudge{\mpEnv}{\mpP}{\stEnv[0,k]}$. Thus, $\stEnv[0,k] = \unfoldN{n}{\stEnv}$ or $\stEnv = \unfoldN{n}{\stEnv[0,k]}$ for some $n$ and we can apply $\inferrule{\iruleMPPar}$ to get the required result. The other cases are identical, we apply unfolding a finite number of times until we choose to apply the desired rule to get the result.
  \end{proof}

  \begin{lemma}[Normal Form]
    \label{ch:lem-nf}
    For all processes $P$, $P \equiv \listres{\mpS}{\mpDefAbbrev{\listdef}{\mpP[1] \mpPar \ldots \mpPar \mpP[n]}}$, where each $\mpP[i]$ satisfies the following conditions:
    \begin{enumerate}[itemsep=-3pt, before=\vspace{-10pt}, after=\vspace{-5pt}]
      \item $\mpP[i]$ is a branching process.
      \item $\mpP[i]$ is a selection process.
      \item $\mpP[i]$ is a process call.
      \item $\mpP[i]$ is a conditional statement whose subterms satisfy conditions 1-4.
    \end{enumerate}
  \end{lemma}
  
  The proof is by structural induction on $\mpP$. In each case, we simply rename sessions or definitions with fresh names, and then shift them as needed. Full proof in \ref{lem-nf}. 
  
  \begin{lemma}
    \label{ch-subend}
    For all $\tyS$, $\tyS \stSubN \stEnd$ iff $\stEnd \stSubN \tyS$.
  \end{lemma}
  
    Clearly, both are only true iff $\tyS = \stEnd$, as $\stEnd \stSubP \stEnd$ is the only rule that applies to end, and $\narrowType{\stT} = \stEnd$ iff $\stT = \stEnd$. Formal proof in \ref{lem-subend}.
  
  \begin{lemma}
    \label{ch-lem:fc-typed}
    Assume $\stPJudge{\mpEnv}{\mpP}{\stEnv}$. Then: 
    \begin{enumerate}
        \item \label{ch-fcsubset} $\fc{\mpP} \subseteq \dom{\stEnv}$. 
        \item  \label{ch-fcend} $\forall \mpC \in (\dom{\stEnv} \setminus \fc{\mpP}): \stEnvApp{\stEnv}{\mpC} \stSubN \stEnd$.
        \item \label{ch-fpv} $\fpv{\mpP} \subseteq \dom{\mpEnv}$.
    \end{enumerate}
  \end{lemma}
  
By induction on typing derivation of $\stPJudge{\mpEnv}{\mpP}{\stEnv}$. The intuition is that: whenever a typing rule is applied to a process, it assigns a type to any free channel at the `top level'. For example, if we have the process $\mpPSel{\mpC}{\roleQ}{}{\stLab}{\mpC[1]}{\mpP[1]}{}{1}$, the typing rules must assign a type to $\mpC$ and $\mpC[1]$. Thus, free channels at top-level are in the domain of our typing context. As for free-channels in subterms (such as $\mpP[1]$ in this case), the thesis will follow from the inductive hypothesis. A similar induction proves \Cref{ch-fcend} and \Cref{ch-fpv}. The key observations are: For \Cref{ch-fcend}, in every step of a derivation, the typing rules only allow $\stEnv$ to assign types to the channels it observes at top-level. If a channel is not in $\fc{\mpP}$, it never occured in our term. The only way it is in the domain of our typing context is if it were added using rule $\inferrule{\iruleMPEnd}$, i.e., it has end type. As for \Cref{ch-fpv}, the only typing rule that types a process call is $\inferrule{\iruleMPCall}$, that forces the process variable to be contained in $\mpEnv$. The only time we remove a process variable from $\mpEnv$ is when we apply $\inferrule{\iruleMPDef}$, in which case the process variable is bound and no longer free. Full induction in \ref{lem:fc-typed}.
  
  \begin{lemma}
  \label{ch-twotypingenvs}
  If $\stPJudge{\mpEnv}{\mpP}{\stEnv}$ and $\stPJudge{\mpEnv}{\mpP}{\stEnvi}$, then 
  \begin{enumerate}
    \item \label{ch-domintersection} $\forall \mpC \in \dom{\stEnv} \cap \dom{\stEnvi}$: $\stEnvApp{\stEnv}{\mpC} = \stEnd$ iff $\stEnvApp{\stEnvi}{\mpC} = \stEnd$
    \item \label{ch-complement1} $\forall \mpC \in \dom{\stEnv} \setminus \dom{\stEnvi}: \stEnvApp{\stEnv}{\mpC} \stSubN \stEnd$
    \item \label{ch-complement2} $\forall \mpC \in \dom{\stEnvi} \setminus \dom{\stEnv}: \stEnvApp{\stEnvi}{\mpC} \stSubN \stEnd$
  \end{enumerate}
  \end{lemma}
  
  By rule induction on the derivation of $\stPJudge{\mpEnv}{\mpP}{\stEnv}$. The key idea is to invert each typing rule to obtain the shape of $\mpP$ and $\stEnv$. In each case, use \Cref{ch-lem-ty-inv} to obtain the shape of $\stEnvi$ up to unfolding. Then we compare $\stEnv$ and $\stEnvi$ to get the result. Full proof in \Cref{twotypingenvs}.
  
  \begin{lemma}
    Assume $\stPJudge{\mpEnv}{\mpP}{\stEnv}$ and $\stPJudge{\mpEnv}{\mpP}{\stEnvi}$. If $\mpP$ only plays role $\roleP$ in $\mpS$, by $\stEnv$, $\mpP$ only plays role $\roleP$ in $\mpS$, by $\stEnvi$. 
  \end{lemma}

  We will use the previous lemma (\Cref{ch-twotypingenvs}) to compare the structure of $\stEnv$ and $\stEnvi$, and show that they must agree on what channels are end-typed. Full proof in \Cref{twotypingenvs}.

  \begin{lemma}
    \label{ch-lem-struc-type}
    If $\stPJudge{\mpEnv}{\mpP}{\stEnv}$ and $\mpP \equiv \mpPi$ then $\stPJudge{\mpEnv}{\mpPi}{\stEnv}$. 
  \end{lemma}
  
  \begin{proof}
    By structural induction on $\equiv$. In each case, use type inversion derive the shape of $\stEnv$ and show that $\stEnv$ may also be used to type $\mpP$. 
  \end{proof}
  
  \begin{lemma}
    \label{ch-lem-sel-shape}
    Assume $\stPJudge{\mpEnv}{\mpP}{\stEnv}$ and $\stEnv = \stEnv[0] \stEnvComp \stEnvMap{\mpC}{\tyS}$ with $\stEnvEndP{\stEnv[0]}$ and $\stIntPSum{\roleQ}{j \in J}{\probInterval[j]}{\stLab[j]}{\tyS[j]}{\tyT[j]} = \tyS$. Further, assume that for each subterm $\mpRes{\stEnvMap{\mpSi}{\stEnvi}}\mpPi$ of $\mpP$, we have $\stEnvi = \stEnvMap{\mpChanRole{\mpSi}{\rolePi}}{\stEnd}$ for some $\rolePi$. Then, $\mpP$ $\equiv$ $\listres{\mpS}{\mpDefAbbrev{\widetilde{D}}{\mpP[1] \mpPar \ldots \mpP[n]}}$ where:
    \begin{enumerate}
      \item \label{ch-item-p-is-sel} There is exactly one $j \in 1\ldots n$, such that either:
      \begin{enumerate}
        \item \label{ch-item-selP} $\mpP[j] = \mpPSel{\mpC}{\roleQ}{i \in I}{\stLab[i]}{\mpD[i]}{\mpPi[\roleP]}{}{\probIntervali[i]}$ for $I \subseteq J$ and $\setOfIntervalsT{\probIntervali}{i \in J}$ = $\narrowInterval{\removeInterval{\setOfIntervalsT{\probInterval}{i \in J}}{I \setminus J}}$
        \item \label{ch-item-procX} $\mpP[j] = \mpCall{\mpX}{\mpD[1], \ldots, \mpD[l-1], \mpC, \mpD[l+1], \mpD[m]}$.
        \item \label{ch-item-ifX} $\mpP[j] = \mpIf{\mpE}{\mpP[j,1]}{\mpP[j,2]}$ where $\mpP[j,1]$ and ${\mpP[j,2]}$ satisfy \Cref{ch-item-p-is-sel}.
      \end{enumerate}
      \item \label{ch-item-procOrIf} for all $i \in 1\ldots n$ and $i \neq j$ (with $j$ from Item 1 above), either:
      \begin{enumerate}
        \item $\mpP[i] = \mpCall{X}{\mpD[i],\ldots,\mpD[m]}$.
        \item $\mpP[i] = \mpIf{\mpE}{\mpP[i,1]}{\mpP[i,2]}$, where $\mpP[i,1]$ and $\mpP[i,2]$ satisfy \Cref{ch-item-procOrIf}.
      \end{enumerate}
    \end{enumerate}
  \end{lemma}

  Use \Cref{ch-lem-ty-inv} and \Cref{ch:lem-nf} to obtain possible shapes for $\mpP$. Full proof in \Cref{lem-sel-shape}.
  
  \begin{lemma}
    \label{ch-branchshape}
    Assume $\stPJudge{\mpEnv}{\mpP}{\stEnv}$ and $\stEnv = \stEnv[0] \stEnvComp \stEnvMap{\mpC}{\tyS}$ with $\stEnvEndP{\stEnv[0]}$ and $\stExtSum{\roleQ}{j \in J}{\stChoice{\stLab[j]}{\tyS[j]} \stSeq {\tyT[j]}} = \tyS$. Further, assume that for each subterm $\mpRes{\stEnvMap{\mpSi}{\stEnvi}}\mpPi$ of $\mpP$, we have $\stEnvi = \stEnvMap{\mpChanRole{\mpSi}{\rolePi}}{\stEnd}$ for some $\rolePi$. Then, $\mpP$ $\equiv$ $\listres{\mpS}{\mpDefAbbrev{\widetilde{D}}{\mpP[1] \mpPar \ldots \mpP[n]}}$ where:
    \begin{enumerate}
      \item \label{ch-item-p-is-branch} There is exactly one $j \in 1\ldots n$, such that either:
      \begin{enumerate}
        \item \label{ch-item-branch} $\mpP[j] = \mpBranch{\mpC}{\roleQ}{i \in I}{\stLab[i]}{\mpD[i]}{\mpPi[\roleP]}{}$ for $J \subseteq I$
        \item \label{ch-item-procX-b} $\mpP[j] = \mpCall{\mpX}{\mpD[1], \ldots, \mpD[l-1], \mpC, \mpD[l+1], \mpD[m]}$.
        \item \label{ch-item-ifX-b} $\mpP[j] = \mpIf{\mpE}{\mpP[j,1]}{\mpP[j,2]}$ where $\mpP[j,1]$ and ${\mpP[j,2]}$ satisfy \Cref{ch-item-p-is-branch}.
      \end{enumerate}
      \item \label{ch-item-procOrIf-b} for all $i \in 1\ldots n$ and $i \neq j$ (with $j$ from Item 1 above), either:
      \begin{enumerate}
        \item $\mpP[i] = \mpCall{X}{\mpD[i],\ldots,\mpD[m]}$.
        \item $\mpP[i] = \mpIf{\mpE}{\mpP[i,1]}{\mpP[i,2]}$, where $\mpP[i,1]$ and $\mpP[i,2]$ satisfy \Cref{ch-item-procOrIf-b}.
      \end{enumerate}
    \end{enumerate}
  \end{lemma}
  
  Analagous to the previous lemma, with minor changes noted in \Cref{branchshape}.
  
  \begin{theorem}[Session inversion]
    \label{ch-thm:sess-inv}
    Assume $\stPJudge{\emptyset}{\mpBigPar{\roleP \in I}{\mpP[\roleP]}}{\stEnv}$ with each $\mpP[\roleP]$ either being $\mpNil$ (up-to $\equiv$), or playing role $\roleP$ in $\mpS$. Then, $\stEnv = \stEnv[0] \stEnvComp \{\stEnvMap{\mpChanRole{\mpS}{\roleP}}{\tyS[\roleP]}\}_{\roleP \in I'}$ (for some I') with $\stEnvEndP{\stEnv[0]}$. Moreover, $\forall \roleP \in I'$: 
    \begin{enumerate}
      \item \label{ch-sessinv-sel} if $\stIntPSum{\roleQ}{j \in J}{\probInterval[i]}{\stLab[j]}{\tyS[j]}{\tyT[j]}$ = $\tyS[\roleP]$, then $\roleP \in I$ and for some $\mpCtx$, $\mpCtxi$, $K \subseteq J$, and $\setOfIntervalsT{\probIntervali}{i \in K} = \narrowInterval{\removeInterval{\setOfIntervalsT{\probInterval}{i \in J}}{J \setminus K}}$, either:
      \begin{enumerate}
        \item $\mpP[\roleP] \equiv \mpCtxApp{\mpCtx}{\mpPSel{\mpChanRole{\mpS}{\roleP}}{\roleQ}{i \in K}{\stLab[i]}{\mpD[i]}{\mpPi[\roleP]}{}{\probIntervali[i]}}$ or
        \item $\mpP[\roleP] \equiv \mpCtxApp{\mpCtx}{
          \begin{array}{c}
            \mathbf{def \ } \mpX(\mpXArgs) = \mpCtxApp{\mpCtxi}{\mpPSel{y_l}{\roleQ}{i \in K}{\stLab[i]}{\mpD[i]}{\mpPi[\roleP]}{}{\probInterval[i]}} \mathbf{ \ in \ }\\
            \mpCall{\mpX}{\widetilde{\mpV},\mpChanRole{\mpSi[1]}{\roleR[1]},\ldots,\mpChanRole{\mpSi[1]}{\roleR[1]},\ldots,\mpChanRole{\mpSi[l-1]}{\roleR[l-1]},\mpChanRole{\mpS}{\roleP},\mpChanRole{\mpSi[l+1]}{\roleR[l+1]},\ldots,\mpChanRole{\mpSi[n]}{\roleR[n]}} 
          \end{array}}$ or
          \item $\mpP[\roleP] \equiv \mpCtxApp{\mpCtx}{\mpIf{\mpE}{\mpP[\roleP ,1]}{\mpP[\roleP ,2]}}$, where each $\mpP[\roleP ,i]$ satisfies \Cref{ch-sessinv-sel}.
      \end{enumerate}
      \item if \label{ch-sessinv-branch} $\stExtSum{\roleQ}{j \in K}{\mpChoice{\stLab[j]}{\tyS[j]}{\tyT[j]}}$ = $\tyS[\roleP]$, then $\roleP \in I$ and for some $\mpCtx$, $\mpCtxi$, $J \subseteq K$, either:
      \begin{enumerate}
        \item $\mpP[\roleP] \equiv \mpCtxApp{\mpCtx}{\mpBranch{\mpChanRole{\mpS}{\roleP}}{\roleQ}{i \in K}{\stLab[i]}{z_i}{\mpPi[\roleP]}{}}$ or
        \item $\mpP[\roleP] \equiv \mpCtxApp{\mpCtx}{
          \begin{array}{c}
            \mathbf{def \ } \mpX(\mpXArgs) = \mpCtxApp{\mpCtxi}{\mpBranch{y_l}{\roleQ}{i \in K}{\stLab[i]}{z_i}{\mpPi[\roleP]}{}} \mathbf{ \ in \ }\\
            \mpCall{\mpX}{\widetilde{\mpV},\mpChanRole{\mpSi[1]}{\roleR[1]},\ldots,\mpChanRole{\mpSi[1]}{\roleR[1]},\ldots,\mpChanRole{\mpSi[l-1]}{\roleR[l-1]},\mpChanRole{\mpS}{\roleP},\mpChanRole{\mpSi[l+1]}{\roleR[l+1]},\ldots,\mpChanRole{\mpSi[n]}{\roleR[n]}}
          \end{array}}$ or
          \item $\mpP[\roleP] \equiv \mpCtxApp{\mpCtx}{\mpIf{\mpE}{\mpP[\roleP ,1]}{\mpP[\roleP ,2]}}$, where each $\mpP[\roleP ,i]$ satisfies \Cref{ch-sessinv-branch}.
      \end{enumerate}
      \item if $\stEnd \stSubN \tyS[\roleP]$ then $\roleP \in I$ implies $\mpP \equiv \mpNil$.
      \item $\forall \roleP \in I \setminus I'$: $\mpP[\roleP] \equiv \mpNil$.
    \end{enumerate}
  \end{theorem}

  We use the definition of `only plays role $\roleP$ in $\mpS$' and \Cref{ch-lem:fc-typed} to determine the shape of each $\stEnv[p]$, and  \Cref{ch-lem-sel-shape} and \Cref{ch-branchshape} to obtain the shape of each $\mpP[\roleP]$. Full proof in \Cref{thm:sessinv}. 
  
  Finally, we state and provide a proof sketch of the main session fidelity theorem.

  \begin{theorem}[Session Fidelity]
    \label{thm:sess-fid}
      Suppose $\stEnvSafeP{\stEnv}$, $\stPJudge{\emptyset}{\mpP}{\stEnv}$, $\mpP \equiv \mpBigPar{\roleP \in I}{\mpP[\roleP]}$, and $\stEnv = \bigcup\limits_{\roleP \in I}\stEnv[\roleP]$, such that $\stPJudge{\emptyset}{\mpP[\roleP]}{\stEnv[\roleP]}$ for every role $\roleP$. Further, assume that each $\mpP[\roleP] \equiv \mpNil$ or only plays role $\roleP$ in $\mpS$, by $\stEnv[\roleP]$. Then, $\stEnv \stEnvMoveStar$ implies $\exists \stEnvi$ and $\mpPi$ such that $\stEnv \stEnvMove \stEnvi$, $\mpP \mpMoveStar \mpPi$ and $\stPJudge{\emptyset}{\mpPi}{\stEnvi}$. Moreover, $\stEnvSafeP{\stEnvi}$, $\mpPi \equiv \mpBigPar{\roleP \in I}{\mpPi[\roleP]}$, and $\stEnvi = \bigcup\limits_{\roleP \in I}\stEnvi[\roleP]$, such that for every role $\roleP$, $\stPJudge{\emptyset}{\mpPi[\roleP]}{\stEnvi[\roleP]}$ and $\mpPi[\roleP] \equiv \mpNil$ or only plays role $\roleP$ in $\mpS$, by $\stEnvi[\roleP]$.
  \end{theorem} 
    
    \begin{proof}
    (Sketch) \\
    We know that $\stEnv$ is safe and it reduces. Suppose its reduction is induced by two entries $\stEnvMap{\mpChanRole{\mpS}{\roleP}}{\tyS} \stEnvComp \stEnvMap{\mpChanRole{\mpS}{\roleQ}}{\tyT}$. Then $\stEnv = \stEnv[0] \stEnvComp \stEnvMap{\mpChanRole{\mpS}{\roleP}}{\tyS} \stEnvComp \stEnvMap{\mpChanRole{\mpS}{\roleQ}}{\tyT}$, $\tyS = \stIntPSum{\roleQ}{i \in I'}{\probInterval[i]}{\stLab[i]}{\tyS[i]}{\tySi[i]}$ and $\tyT = \stExtSum{\roleQ}{j \in J'}{\stChoice{\stLab[j]}{\tyT[j]} \stSeq \tyTi[j]}$. We also know $I \subseteq J$ and $\tyS[i] \stSubN \tyT[i]$ for all $i \in I$, because $\stEnv$ is safe. Now we apply Session Inversion (\Cref{ch-thm:sess-inv}) to deduce the possible shapes of $\mpP$. Each of $\mpP[\roleP]$ and $\mpP[\roleQ]$ has 3 possibilities: (1) a selection at $\mpChanRole{\mpS}{\roleP}$ (resp. branching at $\mpChanRole{\mpS}{\roleQ}$) within a context, (2) a process call within a context, or (3) a conditional statement of the form $\mathbf{if}$ \ $\mpE$ \ $\mathbf{then}$ \ $\mpP[\roleP,1]$ \ $\mathbf{else}$ \ $\mpP[\roleP,2]$ where \emph{both} branches must satisfy (1) or (2). The total number of possibilites for the shape of $\mpP$ is then 3 x 3 = 9. The proof proceeds by a case analysis on each possibility and we sketch one case here. The rest are similar. Let $\mpP$ be equivalent to the following process with $p_i \in \probIntervali[i]$, where $\setOfIntervals{\probIntervali} = \narrowInterval{\removeInterval{\setOfIntervalsT{\probInterval}{i \in I'}}{I' \setminus I}}$:
    \begin{align}
      \label{eq:sess-inv-og}
        \begin{array}{l}
        \mpCtxApp{\mpCtx[\roleP]}{\mpPSel{\mpChanRole{\mpS}{\roleP}}{\roleQ}{i \in I}{\stLab[i]}{\mpD[i]}{\mpPi[\roleP i]}{}{p_i}} \mpPar \\[2mm]
        \mpCtxApp{\mpCtx[\roleQ]}{
            \begin{array}{c}
                \mathbf{def \ } \mpX(\mpXArgsG, y_{i'}: \tyT[i']) = \mpCtxApp{\mpCtxi[\roleQ]}{\mpBranch{y_l}{\roleP}{i \in J}{\stLab[i]}{z_i}{\mpPi[\roleQ i]}{}} \mathbf{ \ in \ }\\
                \mpCall{\mpX}{\widetilde{\mpV},\mpChanRole{\mpSi[1]}{\roleR[1]},\ldots,\mpChanRole{\mpSi[1]}{\roleR[1]},\ldots,\mpChanRole{\mpSi[l-1]}{\roleR[l-1]},\mpChanRole{\mpS}{\roleQ},\mpChanRole{\mpSi[l+1]}{\roleR[l+1]},\ldots,\mpChanRole{\mpSi[n]}{\roleR[n]}}
              \end{array}}
        \mpPar \mpQ
        \end{array}
      \end{align}



    First, we note that $\mpP$ reduces to $\mpPi$ using the rules $\inferrule{\iruleMPRedCall}$ and $\inferrule{\iruleMPRedCtx}$, where $\mpPi \equiv$ 

    \smallskip
    \centerline{\(
        \begin{array}{l}
        \mpCtxApp{\mpCtx[\roleP]}{\mpPSel{\mpChanRole{\mpS}{\roleP}}{\roleQ}{i \in I}{\stLab[i]}{\mpD[i]}{\mpPi[\roleP i]}{}{p_i}} \mpPar \\[2mm]
        \mpCtxApp{\mpCtx[\roleQ]}{ 
            \begin{array}{c}
                \mathbf{def \ } \mpX(\mpXArgsG, y_{i'}: \tyT[i']) = \mpCtxApp{\mpCtxi[\roleQ]}{\mpBranch{y_l}{\roleP}{i \in J}{\stLab[i]}{z_i}{\mpPi[\roleQ i]}{}} \mathbf{ \ in \ }\\
                \mpCtxApp{\mpCtxi[\roleQ]}{\mpBranch{\mpChanRole{\mpS}{\roleQ}}{\roleP}{i \in J}{\stLab[i]}{z_i}{\mpPi[\roleQ i]\subst{\widetilde{x}}{\widetilde{\mpV}}\subst{y_{i'}}{\mpChanRole{\mpSi[i']}{\roleR[i']}}}{}} 
              \end{array}}
        \mpPar \mpQ
        \end{array}\\[5mm]
    \)}

    Note that $\mpPi$ is still typed by the same context, because $\mpX$ is a closed variable and no channels were used in the reduction.

    Using \Cref{ch:lem-nf} again, we will see that $\mpPi$ is equivalent to: \vspace{2mm}
    
    \centerline{\(
      \mpCtxApp{\mpCtx[\roleP\roleQ]}{
        \begin{array}{c}
        \mpPSel{\mpChanRole{\mpS}{\roleP}}{\roleQ}{i \in I}{\stLab[i]}{\mpD[i]}{\mpPi[\roleP i]}{}{p_i} \mpPar \\[2mm]
        \mpBranch{\mpChanRole{\mpS}{\roleQ}}{\roleP}{i \in J}{\stLab[i]}{z_i}{\mpPi[\roleQ i]\subst{\widetilde{x}}{\widetilde{\mpV}}\subst{y_{i'}}{\mpChanRole{\mpSi[i']}{\roleR[i']}}}{}
        \end{array}} \\[2mm]
  \)}
    
  By induction on $\mpCtx[\roleP\roleQ]$ and inversion of $\inferrule{\iruleMPPar}$: \\

\begin{adjustwidth}{-15pt}{-15pt}
\(\begin{array}{c}
\begin{prooftree}
  \hypo{\ \vdots \ }
  \infer1[$\inferrule{\iruleMPSel}$]{
    \stPJudge{\mpEnv}{
        \mpPSel{\mpChanRole{\mpS}{\roleP}}{\roleQ}{i \in I}{\stLab[i]}{\mpD[i]}{\mpPi[\roleP i]}{}{p_i} 
    }{\stEnv[\roleP]}
}
\hypo{\ \vdots \ }
\infer1[$\inferrule{\iruleMPBranch}$]{
        \stPJudge{\mpEnv}{
            \mpBranch{\mpChanRole{\mpS}{\roleQ}}{\roleP}{i \in J}{\stLab[i]}{z_i}{\mpPi[\roleQ i]\subst{\widetilde{x}}{\widetilde{\mpV}}\subst{y_{i'}}{\mpChanRole{\mpSi[i']}{\roleR[i']}}}{}
        }{\stEnv[\roleQ]}
    }
    \infer2[$\inferrule{\iruleMPPar}$]{
        \stPJudge{\mpEnv}{
          \begin{array}{c}
            \mpPSel{\mpChanRole{\mpS}{\roleP}}{\roleQ}{i \in I}{\stLab[i]}{\mpD[i]}{\mpPi[\roleP i]}{}{p_i} \ \mpPar \\[2mm]
            \mpBranch{\mpChanRole{\mpS}{\roleQ}}{\roleP}{i \in J}{\stLab[i]}{z_i}{\mpPi[\roleQ i]\subst{\widetilde{x}}{\widetilde{\mpV}}\subst{y_{i'}}{\mpChanRole{\mpSi[i']}{\roleR[i']}}}{}
            \end{array}
        }{\stEnv[\roleP] \stEnvComp \stEnv[\roleQ]}
    }
\end{prooftree} 
\end{array}\\[2mm] \) 
\end{adjustwidth}

We already know that $\stEnvApp{\stEnv[\roleP]}{\mpChanRole{\mpS}{\roleP}}$ = $\tyS$ = $\stIntPSum{\roleQ}{i \in I'}{\probInterval[i]}{\stLab[i]}{\tyS[i]}{\tySi[i]}$ and $\stEnvApp{\stEnv[\roleQ]}{\mpChanRole{\mpS}{\roleQ}}$ $\tyT$ = $\stExtSum{\roleP}{j \in J'}{\stChoice{\stLab[j]}{\tyT[j]} \stSeq \tyTi[j]}$ from the hypothesis. Inverting the rules $\inferrule{\iruleMPSel}$ and $\inferrule{\iruleMPBranch}$ tells us that $I \subseteq I'$, $J' \subseteq J$, and that the continuations $\mpP[\roleP i]$ and $\mpP[\roleQ i]$ are well-typed by the types $\tySi[i]$ and $\tyTi[i]$ respectively. Then, $\mpPi \mpMoveAnnotProb{\mpS}{\roleQ}{\roleP}{\stLab[k]}{p_k} \mpPii$ of the form: 

\centerline{\(
\mpCtxApp{\mpCtx[\roleP \roleQ]}{\mpPi[\roleQ k]\subst{\widetilde{x}}{\widetilde{v}}\subst{y_1}{\mpChanRole{\mpSi[1]}{\roleR[1]}}\ldots \subst{y_m}{\mpChanRole{\mpSi[m]}{\roleR[m]}} \subst{z_k}{\mpChanRole{\mpSii}{\roleRii}} \mpPar \mpPi[\roleP k]}
\)}

Since $\stEnv$ is safe, we know $I' \subseteq J'$, implying $I \subseteq I' \subseteq J' \subseteq J$. Thus, $k \in I' \subseteq J'$. Finally, we see $\stEnv \stEnvMoveCommAnnotProb{\mpS}{\roleQ}{\roleP}{\stLab[k]}{\probInterval[i]} \stEnv[0] \stEnvComp \stEnvMap{\mpChanRole{\mpS}{\roleP}}{\tySi[k]} \stEnvComp \stEnvMap{\mpChanRole{\mpS}{\roleQ}}{\tyTi[k]}$ = $\stEnvi$. We know $\stEnvi$ is safe as reductions preserve safety by definition.

We would then apply standard typing rules and the substitution lemma (\Cref{lem-sub}), to get $\stPJudge{\mpEnv}{\mpPii}{\stEnvi}$. 

We are left to prove:

\begin{enumerate}
    \item $\mpPi = \mpBigPar{\roleR \in I}{\mpPi[\roleR]}$: proved by once again separating the context $\mpCtx[\roleP \roleQ]$ into $\mpCtx[\roleP]$ and $\mpCtx[\roleQ]$. We get the process in its original form (\Cref{eq:sess-inv-og}), except the selection and branching processes are replaced by their continuations.
    \item each $\mpPi[\roleR]$ has guarded definitions: true trivially because definitions do not change.
    \item each $\mpPi[\roleR]$ is either equivalent to $\mpNil$ or only plays role in $\mpS$: we only consider the terms inside $\mpCtx[\roleP]$ and $\mpCtx[\roleQ]$, as everything else is unchanged. For $\mpCtx[\roleP]$, if $\mpPi[\roleP k] \equiv \mpNil$ we are done. Otherwise, notice that the continutaion $\mpPi[\roleP k]$ is typed by $\stEnvi[\roleP]$, which is exactly the same as $\stEnv[\roleP]$, \textbf{except} (1) it does not contain the mapping $\stEnvMap{\mpD[k]}{\mpC}$ for some channel $\mpC$ and (2) it maps $\mpChanRole{\mpS}{\roleP}$ to ${\tyTi[k]}$, instead of $\tyT$. We know every other channel in $\stEnv[\roleP]$ is end-typed. Thus, every other channel in $\stEnvi[\roleP]$ is also end-typed and $\mpPi[\roleP k]$ only plays role $\roleP$ in $\mpS$. The case for $\mpCtx[\roleQ]$ is similar.
\end{enumerate}

    \end{proof}

Let's revisit the question we asked at the beginning of the chapter: ``Once we show that a process is well-typed, how do we ensure that it is indeed error-free?'' We proved that Subject Reduction and \hyperref[cor-tysafe]{Type Safety} address this concern. Then what is the motivation behind Session Fidelity? The answer is that Session Fidelity is the key theorem that allows us to harness the power of model-checking to statically enforce behavioural or dynamic properties. It is important to recognize that safety alone provides a relatively weak guarantee: a typing context is safe as long as it satisfies \emph{some} safety invariant $\varphi$.  Interestingly, we can also define and verify stronger properties such as liveness, fairness and deadlock-freedom. In this thesis, we explore deadlock-freedom. Deadlocks occur when one or more participants are waiting to send or receive a message, but they are unable to do so because other participants are also waiting. A process is deadlock-free if it can only stop progressing by reaching $\mpNil$, i.e., when all participants have completed their communication. Analagously, a typing context is deadlock-free if it only stops reducing once all of its channels are end-typed. 

\begin{definition}[Deadlock-freedom for processes]
  A process $\mpP$ is \textbf{deadlock-free}, denoted $\df{\mpP}$, iff $\mpP \mpMoveStar \mpNotMoveP{\mpPi}$ implies $\mpPi \equiv \mpNil$. 
\end{definition}

\begin{definition}[Deadlock-freedom for typing contexts]
  A typing context $\stEnv$ is \textbf{deadlock-free}, denoted $\df{\stEnv}$, iff $\stEnv \stEnvMoveStar \stEnvNotMoveP{\stEnvi}$ implies $\stEnvEndP{\stEnvi}$. 
\end{definition}

Session fidelity will help us establish a correspondence between $\stEnv$ and $\mpP$.

\begin{theorem}
  Suppose $\stPJudge{\emptyset}{\mpP}{\stEnv}$ with $\stEnv$ safe, $\mpP \equiv \mpBigPar{\roleP \in I}{\mpP[\roleP]}$, each $\mpP[\roleP]$ having guarded definitions and either being $\mpNil$ (up-to $\equiv$) or only playing role $\roleP$ in $\mpS$. Then, $\df{\stEnv}$ implies $\df{\mpP}$.
\end{theorem}

\begin{proof}
  First, assume the hypothesis and that $\df{\stEnv}$. Next, assume for contradcition that $\mpP$ is \emph{not} deadlock-free. By definition, there exists some process $\mpPi$ such that $\mpP \mpMoveStar \mpNotMoveP{\mpPi}$ where $\mpPi \not\equiv \mpNil$. By the subject reduction theorem, we know that $\stEnv$ will mirror this reduction, i.e., $\exists \stEnvi$ such that $\stEnv \stEnvMoveStar \stEnvi$ and $\stPJudge{\mpEnv}{\mpPi}{\stEnvi}$. By the contrapositive of session fidelity, $\stEnvi$ does not reduce: $\stEnvNotMoveP{\stEnvi}$. Since $\stEnv$ is deadlock-free, we must have that $\stEnvEndP{\stEnvi}$. Therefore, $\mpP \equiv \mpNil$, a contradiction.
\end{proof}

This is a powerful result. It tells us that if we can show that a typing context is deadlock-free, then the process it types is also deadlock-free. In the upcoming chapter, we develop methods to verify the deadlock-freedom and safety of typing contexts.

\chapter{\label{ch-runtime}Using types to verify runtime properties of processes}
\section{Overview of PRISM and Markov Decision Processes}

Now that we have a clear understanding of the relationship between typing contexts and processes, we can turn our attention to the next exciting challenge: finding a fast and effective way to verify the interesting properties of typing contexts. Given that our typing contexts exhibit \hyperref[fig:tc-red-rules]{LTS-like semantics}, it is natural to employ a model-checker. Our model-checker of choice is PRISM \cite{prismOG}, a tool based on a probabilistic variant of the Reactive Modules \cite{reactMods} theory. This theory models concurrent systems by composing individual components called \emph{modules}. PRISM's architecture of combining local modules that synchronise to form a comprehensive system resonates with our bottom-up approach. In our approach, we too do not rely on a global type. Instead, local types govern the behaviour of the typing environment $\stEnv$, and by extension the entire process. This chapter starts with an overview of PRISM and Interval Markov Decision Processes (IMDPs), the structure we used to model our typing environments. We then explain the syntax and semantics of PCTL, the logic used to represent properties such as safety. Finally, we define a translation from session types to PRISM modules. PRISM can represent many finite state systems, including DTMCs (Discrete-Time Markov Chains), CTMCs (Continuous-Time Markov Chains), MDPs (Markov Decision Processes) and IMDPs (Interval Markov Decision Processes). All models consist of an underlying labelled transition system augmented with probabilities (or rates) in some way. Session-types most naturally correspond to IMDPs, that allow for both non-deterministic and probabilistic choices. The non-determinism corresponds to the order of reductions, while the probabilistic choices correspond to the probabilistic choice operator $\stFmt{\oplus}$. 

\begin{example}
\label{eg-mdp}
Consider the following typing context as an example.\\
\centerline{\(
    \begin{array}{cl}
    \stEnv = & 
    \stEnvMap{\mpChanRole{\mpS}{\roleP}}{\stExtSum{\roleQ}{}{%
        \begin{array}{@{\hskip 0mm}l@{\hskip 0mm}}%
          \stChoice{\stLab[1]}{\stFmtC{int}} \stSeq \stEnd %
          \\%
          \stChoice{\stLab[2]}{\stFmtC{int}} \stSeq \stEnd %
        \end{array}
    }} \stEnvComp 
    \stEnvMap{\mpChanRole{\mpS}{\roleQ}}{\stIntSum{\roleP}{}{%
    \begin{array}{@{\hskip 0mm}l@{\hskip 0mm}}%
        [0.4,0.5]: \stChoice{\stLab[1]}{\stFmtC{int}} \stSeq \stEnd \\\relax
        [0.5,0.6]: \stChoice{\stLab[2]}{\stFmtC{int}} \stSeq \stEnd
    \end{array}
    }} \stEnvComp \\
    & \stEnvMap{\mpChanRole{\mpS}{\roleR}}{\stExtSum{\roleS}{}{%
        \begin{array}{@{\hskip 0mm}l@{\hskip 0mm}}%
          \stChoice{\stLab[3]}{\stFmtC{bool}} \stSeq \stEnd %
        \end{array}
    }} \stEnvComp 
    \stEnvMap{\mpChanRole{\mpS}{\roleS}}{\stIntSum{\roleR}{}{%
    \begin{array}{@{\hskip 0mm}l@{\hskip 0mm}}%
      [1,1]: \stChoice{\stLab[3]}{\stFmtC{bool}} \stSeq \stEnd 
    \end{array}
    }}   
    \end{array}
\)} 

$\roleQ$ can choose to communicate with $\roleP$ by sending label $\stLab[1]$ with probability $p \in [0.4,0.5]$ or label $\stLab[2]$ with probability $p \in [0.5,0.6]$ ($\stEnv \stEnvMoveCommAnnotProb{\mpS}{\roleQ}{\roleP}{\stLab[i]}{\probInterval[i]}$). At the same time, $\roleS$ can send label $\stLab[3]$ to $\roleR$ ($\stEnv \stEnvMoveCommAnnotProb{\mpS}{\roleS}{\roleR}{\stLab[3]}{[1,1]}$). Whether the context reduces by communication between $\roleP$ and $\roleQ$ or $\roleR$ and $\roleS$ depends on the environment, i.e, it is a non-deterministic (external) choice. In IMDP terms, we represent this choice by two \emph{actions} $\roleQ . \roleP$ and $\roleS . \roleR$. The following IMDP represents $\stEnv$ (The probability [1,1] is omitted for clarity):

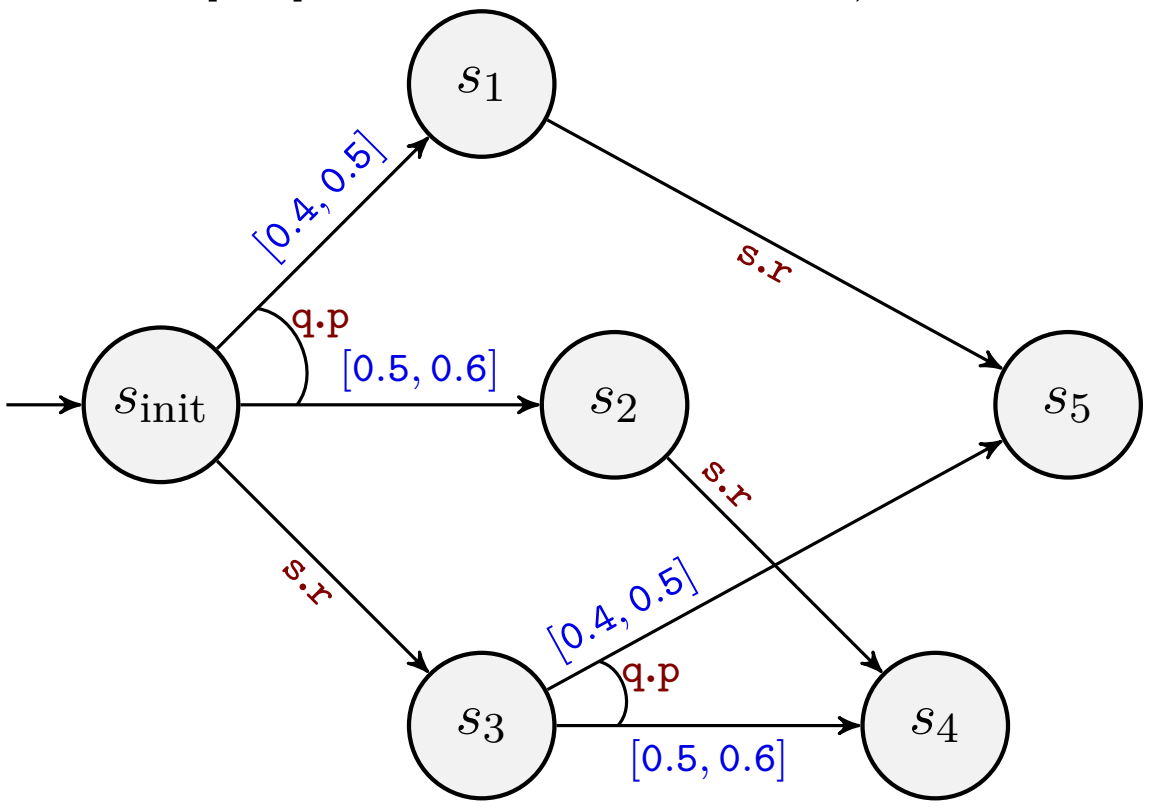
\centering
\begin{tikzpicture}[>=stealth', auto, node distance=3cm, semithick]

    \node[state, initial] (s0) {$s_\text{init}$};
    \node[state] (s2) [right of=s0] {$s_2$};
    \node[state] (s1) [above right of=s0] {$s_1$};
    \node[state] (s3) [below right of=s0] {$s_3$};
    \node[state] (s4) [below right of=s2] {$s_4$};
    \node[state] (s5) [right of=s2] {$s_5$};
  
    \path[->] 
      (s0) edge node[font=\scriptsize, above, sloped, pos=0.6, yshift=-0.5mm] {$\stLabFmt{[0.4,0.5]}$} (s1)
      (s0) edge node[font=\scriptsize,  above, sloped, pos=0.6, yshift=-0.5mm] {$\stLabFmt{[0.5,0.6]}$} (s2)
      (s0) edge node[font=\scriptsize, below, sloped, pos=0.5, yshift=0.5mm] {$\roleFmt{s.r}$} (s3)
      (s2) edge node[font=\scriptsize, above, sloped, pos=0.2, yshift=-0.5mm] {$\roleFmt{s.r}$} (s4)
      (s1) edge node[font=\scriptsize, below, sloped, pos=0.5, yshift=0.5mm] {$\roleFmt{s.r}$} (s5)
      (s3) edge node[font=\scriptsize, below, sloped, pos=0.5, yshift=0.5mm] {$\stLabFmt{[0.5,0.6]}$} (s4)
      (s3) edge node[font=\scriptsize, above, sloped, pos=0.2, yshift=-0.6mm] {$\stLabFmt{[0.4,0.5]}$} (s5);

    \path[bend left=60] ($(s0)!0.3!(s1)$) edge node[font=\scriptsize, above, pos=0.6, xshift=1mm] (advPQ) {$\roleFmt{q.p}$} ($(s0)!0.3!(s2)$);
    \path[bend left=60] ($(s3)!0.2!(s5)$) edge node[font=\scriptsize, above, pos=0.8, xshift=1.7mm] (advPQ) {$\roleFmt{q.p}$} ($(s3)!0.3!(s4)$);
  
\end{tikzpicture}
\end{example}

The outgoing transitions for \emph{each} action correspond to a distinct probability distribution, mapping each state to a probability interval. To illustrate, let us consider the outgoing transitions from $s_0$. For action $\roleFmt{q.p}$, the corresponding probability distribution is $\{s_1 \mapsto [0.4,0.5], s_2 \mapsto [0.5,0.6], s_i \mapsto [0,0]\}$ for every other state ($i \neq 1, 2$). This means that when the action $\roleFmt{q.p}$ is taken from state $s_0$, the probability of transitioning to state $s_1$ lies within the interval $[0.4,0.5]$, while the probability of transitioning to state $s_2$ falls within the interval $[0.5,0.6]$. Similarly, for action $\roleFmt{s.r}$, outgoing transitions from $s_0$ form the distribution $\{s_3 \mapsto [1,1], s_i \mapsto [0,0]\}$ for every other state ($i \neq 3$). 

\begin{definition}[Interval Markov Decision Processes \cite{introToIMDPs}]
    An IMDP $M$ is a tuple $\langle \mathcal{S}, s_{\text{init}}, \mdpSteps, \mdpAct, AP, L\rangle$ where:
    \begin{itemize}
        \item $S$ is a finite set of states called the \emph{state space}.
        \item $s_{\text{init}} \in S$ is the initial state.
        \item $\mdpAct$ is a set of actions.
        \item $\mdpSteps : S \rightarrow 2^{\mdpAct \times \mdpDist{\mathcal{S}}}$, where $\mdpDist{\mathcal{S}}$ is a set of probability distributions over $\mathcal{S}$.
        \item $AP$ is a set of atomic propositions.
        \item $L : S \rightarrow 2^{AP}$ is a labeling function that assigns to each state a set of atomic propositions.
    \end{itemize}
\end{definition}

In Example \ref{eg-mdp}, we presented a typing context with only two possible reductions, resulting in just two orderings or interleavings. When dealing with larger processes, the number of potential interleavings grows significantly, making manual construction of each possibility impractical. This is where PRISM's reaction modules structure proves invaluable. By simply describing the behavior of each role in a  \textbf{module}, we can leverage PRISM to automatically construct an Interval Markov Decision Process (IMDP) for us, greatly simplifying the analysis of complex systems. Let us delve into the formal syntax and semantics of PRISM. 

\section{Syntax and Semantics of PRISM}

\begin{definition}[Syntax of PRISM]
    Let $A$ be a set of strings called \textbf{labels}. 
\begin{align*}
    v &\coloneq i \bnfsep b & (\text{integer or boolean}) \\
    u &\coloneq x' = v & (\text{update}) \\
    C &\coloneq \prismcommandgeneric{\alpha}{g}{i \in I}{\lambda_i}{u_i} & (\text{command}) \\ 
    M, N &\coloneq \phantom{\bnfsep} \mpNil & (\text{empty module}) \\
    &\phantom{\coloneq} \bnfsep \prismmodule{p}{C_i}{i \in I} & (\text{module}) \\
    &\phantom{\coloneq} \bnfsep \prismmodulecomp{M}{A}{N} & (\text{module composition}) \\
\end{align*}

\end{definition} 

A PRISM network is defined as parallel composition of \textbf{modules}, which in turn are made up of \textbf{commands}. \textbf{Module} composition is defined over a set of \textbf{labels} $A$. Consider a network $\mathcal{N}$ composed of modules $M_i$ for $1 \leq i \leq n$, i.e, $\mathcal{N} = \prismmodulecomp{M_1}{A}{\prismmodulecomp{M_2}{A}{\prismmodulecomp{\ldots}{A}{M_n}}}$. We use the shoarthand notation $\mathcal{N} = \prismbigcomp{A}{i \in I}{M_i}$. Suppose the command $C = \prismcommandgeneric{\alpha}{g}{i \in I}{\lambda_i}{u_i}$ is in module $M_k$ for some $k \in \{1,2,\ldots,n\}$. Then:

\begin{itemize}
    \item $g$ is known as the \textbf{guard}. $C$ may be executed only if the guard $g$ is true.
    \item $\alpha$ is known as the \textbf{synchronization label}. If $\alpha \in A$, then all modules \emph{synchronize} on $\alpha$. This means that for \textit{every} other module $M'$ in $\mathcal{N}$, if $M'$ contains a command $C'$ labelled with  $\alpha$, $C'$ must be executed \emph{concurrently} with $C$. 
    \item $u_i$'s represent \textbf{updates}. During execution, update $u_i$ is performed with probability $p_i \in \lambda_i$. 
    \item Updates take the form $x' = v$, where $x'$ represents the \emph{new} value of variable $x$. For example, an update $x' = x + 1$ means that the value of $x$ \emph{after} the command is executed is 1 more than it was before. 
\end{itemize}

This is formally defined in \Cref{def:op-sem-prism} (semantics for PRISM). The semantics are split into two: The first two rules dictate how commands are activated at network level, and the other is a relation on states that defines transitions. While \cite{prismSem} defines a denotational semantics for PRISM, we define an operational semantics here. This will be useful if we wish to prove an operational correspondence between typing contexts and PRISM modules in future work.

\begin{definition}[Semantics for PRISM]
    \label{def:op-sem-prism}
    Let $S$ be a map from variables to values. $S[x = v]$ is a state such that $S[x=v](y)$ = $S[y]$ if $y \neq x$ and $S[x=v](x)$ = $v$. Let $\mathcal{N} = \prismbigcomp{A}{i \in I}{M_i}$  The reduction relation $\rightsquigarrow$ is the smallest relation satisfying the following rules:\\[2mm]
    \centerline{\(
    \begin{array}{c}
    \inference[\irulePRISMsync]{
        \begin{array}{c}
        C = \prismcommandgeneric{\alpha}{g}{i \in I}{\lambda_i}{u_i} \in M_1 \\
        C' = \prismcommandgeneric{\alpha}{g'}{j \in J}{\lambda'_j}{u'_j} \in M_2
        \end{array} 
        \qquad 
        \alpha \in A 
    }{
        \prismcommandgeneric{\alpha}{g \land g'}{i,j}{\lambda_i * \lambda'_j}{u_i \land u'_j} \in
        \prismmodulecomp{M_1}{A}{M_2}
    }\\[2mm]
    \inference[\irulePRISMnosync]{
        C = \prismcommandgeneric{\alpha}{g}{i \in I}{\lambda_i}{u_i} \in M_1 
        \qquad 
        \alpha \not\in A 
    }{
        \prismcommandgeneric{\alpha}{g}{i \in I}{\lambda_i}{u_i} \in
        \prismmodulecomp{M_1}{A}{M_2}
    } 
    \\[2mm]
    \inference[\irulePRISMstmove]{
        C = \prismcommandgeneric{\alpha}{g}{i \in I}{\lambda_i}{u_i} \in \prismbigcomp{A}{i \in I}{M_i} \qquad S \vdash g 
    }{
        (\mathcal{N}, S) \PRISMmove{\alpha}{\lambda_i} (\mathcal{N}, S[u_i])
    }\\[2mm]
    \end{array}
    \)}


\end{definition}

where multiplication of two intervals $\lambda_i = [l_i, u_i]$ is defined as $\lambda_i \times \lambda_j = [l_i \cdot l_j, u_i \cdot u_j]$. 

The rules $\inferrule{\irulePRISMsync}$ and $\inferrule{\irulePRISMnosync}$ define the commands in the composite module $\prismmodulecomp{M_1}{A}{M_2}$. When $\alpha \in A$, any command $C \in M_1$ must synchronize with other commands in $M_2$ that are labeled $\alpha$. In this framework, updates are treated as independent events. Consequently, the probability of both updates $u_i$ and $u_j$ occurring is calculated as the product of their individual probabilities. On the other hand, if $\alpha \not\in A$, then the command is added to $\prismmodulecomp{M_1}{A}{M_2}$ without modification. 

\begin{example}
    Suppose the following commands are in modules $M_1$ and $M_2$ respectively:
    \begin{align*}
    &[\alpha] g \rightarrow [0.2,0.3]: x'=1 + [0.7,0.8]: x'=3  & \in M_1 \\
    &[\alpha] g' \rightarrow [0.4,0.5]: y'=1 + [0.5,0.6]: y'=3 & \in M_2 
    \end{align*}
    Then, the corresponding command in $\prismmodulecomp{M_1}{A}{M_2}$ is: \\[2mm]
    \centerline{\(\begin{array}{cll}
        [\alpha] \ g \land g' \rightarrow \ & [0.08,0.15]: & x'=1 \land y'=1 + \\
        & [0.1,0.18]: & x'=1 \land y'=3 \ + \\
        & [0.28,0.4]: & x'=3 \land y'=1 \ + \\
        & [0.35,0.48]: & x'=3 \land y'=3
    \end{array}\)}
\end{example}

Once all commands in $\mathcal{N}$ are defined, they are executed non-deterministically. Any command whose guard is satisfied may be executed via $\inferrule{\irulePRISMstmove}$. The update $u_i$ is performed with the corresponding probability $p \in \lambda_i$. 

Having established a way of representing and constructing IMDPs in PRISM, we now turn our attention to verifying properties of these models. Properties are expressed in what we call the Probabilistic Computation Tree Logic (PCTL).

\section{Probabilistic Computation Tree Logic}

PCTL is a powerful temporal logic used for specifying properties of probabilistic systems \cite{prismNotes}. It extends the Computation Tree Logic (CTL) with probabilistic operators, allowing for the expression of both qualitative and quantitative properties of probabilistic systems. In this section we explore its syntax and semantics with respect to Interval Markov Decision Processes (IMDPs).

\begin{definition}[Path in IMDP \cite{prismNotes}]
    A \emph{path} in an IMDP is a sequence $\omega = s_0, (a_0,\mu_0)$, $s_1$, $(a_1,\mu_1), s_2 \ldots$, where $(a_i,\mu_i) \in \mdpStepsArgs{s_i}$ and $\mu_i(s_{i+1}) \neq [0,0]$ for all $i \geq 0$. We denote by $\operatorname{Path}(s)$ the set of all paths starting in state $s$ and by $\omega[i]$ the ith state of the path $\omega$. (we start indexing from 0).
\end{definition}

\begin{definition}[Adversaries \cite{prismNotes}]
    An \emph{adversary} $\sigma$ resolves non-deterministic choice in an IMDP. Formally, $\sigma$ is a function that maps a path $s_0, (a_0,\mu_0)$, $s_1, \ldots, s_n$ to an element of $\mdpStepsArgs{s_n}$. We denote by $\operatorname{Path}^{\sigma}(s_0)$ the set of all paths starting in $s_0$ where non-deterministic choices are resolved by $\sigma$. Formally, $\operatorname{Path}^{\sigma}(s_0) = \{ s_0,(a_0,\mu_0),s_1$, $\ldots \in \operatorname{Path}(s_0) \ | \ \forall i \geq 0. \ \sigma(s,(a_0,\mu_0),\ldots,s_i) = (a_i, \mu_i) \}$.
\end{definition}

\begin{example}
\label{eg-adversaries}
Referring to \Cref{eg-mdp}, $s_0$ is the only state where a non-deterministic choice is available. There are exactly two possible actions to choose from, and therefore, two possible adversaries: $\sigma_{\roleQ.\roleP}$, that chooses action $\roleQ.\roleP$ in $s_0$, and $\sigma_{\roleS.\roleR}$, that chooses action $\roleS.\roleR$ in $s_0$.
\end{example}

\begin{definition}[Paths and Probabilities \cite{prismNotes}]
    Given a path $\omega = s_0$, $(a_0,\mu_0)$, $s_1$, $(a_1,\mu_1)$, $s_2 \ldots$, the probability of $\omega$ is $\operatorname{Pr}(\omega) = \prod_{i \geq 0} \mu_i(s_{i+1})$.
    Given a set of paths \textit{Paths}, the probability of \textit{Paths} is the sum of the probability of its elements: $\operatorname{Pr}$(\textit{Paths}) = $\sum\limits_{\omega \in \textit{Paths}} \operatorname{Pr}(\omega)$.
\end{definition}

\begin{definition}[Syntax of PCTL \cite{prismNotes}]
    The syntax of PCTL is defined as follows:
    \begin{align*}
        \phi_1, \phi_2 &\coloneq \texttt{true} \bnfsep \text{a} \bnfsep \phi_1 \land \phi_2 \bnfsep \neg\phi \bnfsep \pctlProb{\sim}{p}{\psi} & (\text{state formulae}) \\
        \psi &\coloneq \pctlNext \phi_1 \bnfsep \pctlUntilBound{\phi_1}{k}{\phi_2} \bnfsep \pctlUntil{\phi_1}{\phi_2} & (\text{path formulae})
    \end{align*}
    where
    \begin{itemize}
    \item $a$ is an atomic proposition.
    \item $p \in [0,1]$ is a probability bound.
    \item ${\sim} \in \{<, \leq, \geq, >\}$ is a comparison operator.
    \end{itemize}
\end{definition}

As expected, state formulae are interpreted over the states of an IMDP, whereas path formulae are interpreted over paths. We write $s \models \phi$ iff $\phi$ is true in state $s$. Similarly, we write $\omega \models \psi$ to denote that path $\omega$ satisfies path formula $\psi$.

The basic state formula $\texttt{true}$ is always true, and atomic proposition $a$ is true in state s iff $a \in L(s)$. Conjunction and negation have their usual logical interpretations. The probability formula $\pctlProb{\sim}{p}{\psi}$ is true in state $s$ iff the probability that an outgoing path from $s$ satisfies $\psi$ is related to $p$ by the comparison operator $\sim$, \emph{for all} adversaries $\sigma$.

The path formula $\pctlNext \phi_1$ is true in a path $\omega$ iff $\phi_1$ holds in the 2nd state of $\omega$. $\pctlUntilBound{\phi_1}{k}{\phi_2}$ asserts that $\phi_2$ holds within $k$ steps of a path and $\phi_1$ holds in all state before it, and $\pctlUntil{\phi_1}{\phi_2}$, asserts that $\phi_2$ holds eventually along a path and $\phi_1$ holds in all states before it.

\begin{definition}[Semantics of PCTL]
    The semantics of PCTL is defined over an IMDP $M = (S, s_0, \mdpSteps, L)$. For a state $s \in S$ and a PCTL state formula $\phi$:
    \begin{itemize}
    \item $s \models \texttt{true}$ for all $s \in S$
    \item $s \models a$ iff $a \in L(s)$
    \item $s \models \neg \phi$ iff $s \not\models \phi$
    \item $s \models \phi_1 \wedge \phi_2$ iff $s \models \phi_1$ and $s \models \phi_2$
    \item $s \models \pctlProb{\sim}{p}{\psi}$ iff $Pr(\{\omega \in \text{Path}^{\sigma}(s) \ | \ \omega \models \psi\}) \sim p$, $\forall$ adversaries $\sigma$.
    \end{itemize}
    For a path $\omega$ and a PCTL path formula $\psi$:
    \begin{itemize}
    \item $\omega \models \pctlNext \phi$ iff $\omega[1] \models \phi$
    \item $\omega \models \psi_1 \mathbf{U} \psi_2$ iff $\exists i \geq 0 : \omega[i] \models \psi_2$ and $\forall 0 \leq j < i : \omega[j] \models \psi_1$.
    \item $\omega \models \pctlUntilBound{\psi_1}{k}{\psi_2}$ iff $\exists 0 \leq i \leq k : \omega[i] \models \psi_2$ and $\forall 0 \leq j < i : \omega[j] \models \psi_1$.
    \end{itemize}
\end{definition}

Additional operators can be derived from these basic ones:
\begin{itemize}
    \item $\mathbf{F} \phi \equiv \texttt{true} \ \mathbf{U} \ \phi$ ($\phi$ is \emph{eventually} true)
    \item $\mathbf{G} \phi \equiv \neg \mathbf{F} \neg \phi$ ($\phi$ is \emph{always} true)
\end{itemize}

\begin{example}[PCTL semantics]
    Assume that the IMDP from \Cref{eg-mdp} has a labelling function $L$ such that $L(s_i) = s_i$ (i.e. every state is labelled by its name). The formula $\pctlProb{<}{0.6}{\pctlNext s_2}$ asks ``for any adversary $\sigma$, is the probability of reaching state $s_2$ in the next step strictly less than 0.6?'' This is true for adversary $\sigma_{\roleFmt{s.r}}$, as the probability of moving to $s_2$ is 0. However, for adversary $\sigma_{\roleFmt{q.p}}$, the probability of moving to $s_2$ is anywhere between 0.5 and 0.6. Thus, in the worst case, there is a possibility that the probability is \emph{equal} to 0.6, and not strictly less than it. Therefore $\pctlProb{<}{0.6}{\pctlNext s_2}$ does \emph{not} hold in state $s_0$. On the other hand, the formula $\pctlProb{\geq}{1}{\pctlFin (s_4 \lor s_5)}$ does hold in state $s_0$. Let $p$ be a probability distribution such that $p_1 \in [0.4,0.5]$ and $p_2 \in [0.5,0.6]$. Then, $\sigma_{\roleFmt{q.p}}$ will take path $s_{\text{init}}, s_1, s_5$ with probability $p_1$ and path $s_{\text{init}}, s_2, s_4$ with probability $p_2$. Similarly, $\sigma_{\roleFmt{s.r}}$ takes paths $s_{\text{init}}, s_3, s_5$ and $s_{\text{init}}, s_3, s_4$ with probabilities $p_1$ and $p_2$ respectively. In all cases, we get $\pctlFin (s_4 \lor s_5)$ = $p_1 + p_2 = 1$. 
\end{example}

In the following section, we define an encoding from typing contexts to PRISM modules. 

\section{Translating Typing Contexts to PRISM Modules} 

Naturally, every role in a typing context corresponds to a module in PRISM. Let us go back to Example \ref{eg-mdp}. Let $s_i$ represent the state of role $i$ in $\stEnv$. A naive attempt to represent role $\roleQ$ may look like:

\begin{lstlisting}
module q
    [q.p] (s_q = 0) -> [0.4,0.5] : (s_q' = 1) + [0.5,0.6] : (s_q' = 2);
end module 
\end{lstlisting}

We must have module $\roleP$ sync with module $\roleQ$ on action $\roleFmt{q.p}$. One way to do this is:

\begin{lstlisting}
module p
    [q.p] (s_p = 0) -> [1,1] : (s_p' = 1);
end module 
\end{lstlisting}

However, now $\roleP$ has no way of knowing which label $\roleQ$ sent. We can use synchronisation labels in PRISM to communicate the message labels [$\stLab[i]$]. This means that \emph{each} possible label is represented by its own command, like so:

\begin{lstlisting}
module q
    [q.p] (s_q = 0) -> [0.4,0.5] : (s_q' = 1) + [0.5,0.6] : (s_q' = 2);
    [q.p.m1] (s_q = 1) -> [1,1] : (s_q' = 3);
    [q.p.m2] (s_q = 2) -> [1,1] : (s_q' = 4);
end module
\end{lstlisting}

$\roleQ$ first makes its (probabilistic) choice in the command [q.p], and then communicates its choice to $\roleP$ in the command [q.p.m1] or [q.p.m2]. The corresponding module for $\roleP$ is: 

\begin{lstlisting}
    module p
        [q.p] (s_p = 0) -> [1,1] : (s_p' = 1);
        [q.p.m1] (s_p = 1) -> [1,1] : (s_p' = 2);
        [q.p.m2] (s_p = 1) -> [1,1] : (s_p' = 3);
    end module
\end{lstlisting}

Before we define this translation formally, we need two auxillary definitions. The first one generates all synchronization labels, and the second one will help us meaningfully calculate the values of variables $s_i$'s. 

\begin{definition}[Labels]
    Each label consists of the two roles involved and the message label sent, with the sender being first and the receiver second. 
    \begin{align*}
        \messagelabels{\stEnv} &= \bigcup_{\mpChanRole{\mpS}{\roleP} \in \dom{\stEnv}} \labelsWithRole{\roleP}{\stEnvApp{\stEnv}{\mpChanRole{\mpS}{\roleP}}} \\[2mm]
        \labelsWithRole{\roleP}{\stExtSum{\roleQ}{i \in I}{\stChoice{\stLab[i]}{\tyS[i]} \stSeq \stT[i]}} &= \{\roleQ.\roleP\} \ \cup \{\roleQ.\roleP.\stLab[i] \, | \, i \in I\} \ \cup \ \bigcup_{i \in I}\labelsWithRole{\roleP}{\tyT[i]} \\[2mm]
        \labelsWithRole{\roleP}{\stIntPSum{\roleQ}{i \in I}{\probInterval[i]}{\stLab[i]}{\stS[i]}{\stT[i]}} &= \{\roleP.\roleQ\} \ \cup \{\roleP.\roleQ.\stLab[i] \, | \, i \in I\} \ \cup \ \bigcup_{i \in I}\labelsWithRole{\roleP}{\tyT[i]} \\[2mm]
        \labelsWithRole{\roleP}{\stRec{\stRecVar}{\stT}} &= \labelsWithRole{\roleP}{\tyT} \\
        \labelsWithRole{\roleP}{\stRecVar} &= \emptyset
    \end{align*}
\end{definition}

\begin{definition}[Nodes]
    \begin{align*}
        \nodes{\stExtSum{\roleP}{i \in I}{\stChoice{\stLab[i]}{\tyS[i]} \stSeq \stT[i]}} &= 1 + \sum_{i \in I}\nodes{\tyT[i]} \\[2mm]
        \nodes{\stIntPSum{\roleP}{i \in I}{\probInterval[i]}{\stLab[i]}{\stS[i]}{\stT[i]}} &= 1 + \sum_{i \in I}\nodes{\tyT[i]} \\[2mm]
        \nodes{\stRec{\stRecVar}{\stT}} &= \nodes{\tyT} \\
        \nodes{\stRecVar} &= 0 \\
        \nodes{\stEnd} &= 1
    \end{align*}
\end{definition}

Intuitively, nodes calculate the size of a session type. We will see how they are used in \ref{def:proj}.



Finally, given a typing context $\stEnv$, we define a translation $\proj{\stEnv}$ that maps $\stEnv$ to a PRISM network. The interval [1,1] is omitted for conciseness.

\begin{definition}[Projection]
    \label{def:proj}
    Let $\stEnv = \bigcup\limits_{\roleP \in I}\{\stEnv[\roleP]\}$ and $A = \messagelabels{\stEnv}$. Then, $\proj{\stEnv}$ = $\prismbigcomp{A}{i \in I}{M_i}$, where $(M_{\roleP}, S) = \projWithRole{\roleP}{\stEnv[\roleP], 0, -1}$, $S(s_{\roleP}) = 0$ for all $\roleP \in I$. 
    \begin{align*}
        \projWithRole{\roleP}{\stEnd, k, r} \ &= \ \emptyset \\[3mm]
        \projWithRole{\roleP}{\stIntPSum{\roleQ}{1 \leq i \leq n}{\probInterval[i]}{\stLab[i]}{\stS[i]}{\stT[i]}, k, r} &= \\[2mm]
        &\hspace{-12em} \phantom{{}\cup{}} \ \left\{\prismcommand{\roleP.\roleQ}{
            \begin{array}{c}
                (s_{\roleP} = k) \land \neg\prismSend \\
                 \land \neg\prismPending
            \end{array}}
            {\sum\limits_{1 \leq i \leq n} \probInterval[i]: (s'_{\roleP} = k + i) \ \land \ (\prismLab{\roleP}' = i)\ \land \ (\prismLabType{\roleP} = \tyS[i])} \right\} \\[4mm]
        &\hspace{-12em} \cup \ \left\{\prismcommand{\prismLabel{\roleP}{\roleQ}{\stLab[i]}}{(s_{\roleP} = k + i)}{s'_{\roleP}} = k + n + i + \sum\limits_{1 \leq j < i} \nodes{\tyT[i]}\right\}_{1 \leq i \leq n \text{ and } \tyT[i] \neq \stRecVar} \\[4mm]
        &\hspace{-12em} \cup \ \left\{\prismcommand{\prismLabel{\roleP}{\roleQ}{\stLab[i]}}{(s_{\roleP} = k + i)}{s'_{\roleP} = r}\right\}_{1 \leq i \leq n \text{ and } \tyT[i] = \stRecVar} \\[4mm]
        &\hspace{-12em} \cup \ \bigcup\limits_{1 \leq i \leq n}  \projWithRole{\roleP}{\tyT[i], k + n + 1 + \sum\limits_{1 \leq j < i}\nodes{\tyT[i]}, r} \\[6mm]
        \projWithRole{\roleP}{\stExtSum{\roleQ}{1 \leq i \leq n}{\stChoice{\stLab[i]}{\stS[i]} \stSeq \stT[i]}, k, r} &= \\[2mm]
        &\hspace{-12em} \phantom{{}\cup{}} \ \left\{\prismcommand{\roleQ.\roleP}{(s_{\roleP} = k)}{s'_{\roleP} = k + 1}\right\} \\[3mm]
        &\hspace{-12em} \cup \ \left\{\prismcommand{\prismLabel{\roleQ}{\roleP}{\stLab[i]}}{
            \begin{array}{c}
                (s_{\roleP} = k + 1) \land (\prismLab{\roleQ} = i) \\
                \land (\prismLabType{\roleQ} = \tyS[i])
            \end{array}}{s'_{\roleP}} = k + n + 1 + \sum\limits_{1 \leq j < i} \nodes{\tyT[i]}\right\}_{\large \leq i \leq n \text{ and } \tyT[i] \neq \stRecVar} \\[4mm]
        &\hspace{-12em} \cup \ \left\{\prismcommand{\prismLabel{\roleQ}{\roleP}{\stLab[i]}}{
            \begin{array}{c}
                (s_{\roleP} = k + 1) \land (\prismLab{\roleQ} = i) \\
                \land (\prismLabType{\roleQ} = \tyS[i])
            \end{array}}{s'_{\roleP} = r}\right\}_{1 \leq i \leq n \text{ and } \tyT[i] = \stRecVar} \\[4mm]
        &\hspace{-12em} \cup \ \bigcup\limits_{1 \leq i \leq n} \projWithRole{\roleP}{\tyT[i], k + n + 1 + \sum\limits_{1 \leq j < i}\nodes{\tyT[i]}, r} \\[3mm]
        \projWithRole{\roleP}{\stRec{\stRecVar}{\stT}, k, r} &= \projWithRole{\roleP}{\stT, k, k} \\[3mm]
        \projWithRole{\roleP}{\stRecVar, k, r} &= \emptyset 
    \end{align*}
\end{definition}

The projection is inductively defined. First let us forget the auxiliary variables $\prismSend$ and $\prismPending$ and focus on how to calculate the value of $s_i$. The parameter `$k$' represents the current state. In a selection type, the sender first makes a probabilistic choice of which label to send. This is represented by the command labelled $\roleFmt{sender}.\roleFmt{receiver}$. The sender then syncs with the receiver to communicate which label was selected via the synchronisation label $\roleFmt{sender}.\roleFmt{receiver}.\stLab[i]$. Then each continuation is projected, starting at the state where the last projection ended. We want to increment $s_{\roleFmt{sender}}$ each time we project, and we use the $\operatorname{nodes}$ function to calculate what the next available value of $s_{\roleFmt{sender}}$ is. The values are assigned in a depth-first manner, best illustrated by an example.

\begin{example}
    Let $\stEnvApp{\stEnv}{\mpChanRole{\mpS}{\roleP}}$ = 
 \(\begin{array}{c@{\vspace{0.5em}}}
      \stIntSum{\roleQ}{}{%
        \begin{array}{@{\hskip 0mm}l@{\hskip 0mm}}%
          \stFmt{[0.4,0.5]:} \ \stChoice{\stLab[1]}{\stFmtC{int}} 
           \stSeq \roleS \stFmt{\&}
          \stFmtC{\stLab[3](\stFmtC{int})} \stSeq \stEnd \\
          \stFmt{[0.5,0.6]:} \ \stChoice{\stLab[2]}{\stFmtC{int}} \stSeq \stEnd
        \end{array}}   
 \end{array}\) \\
 The projected module $\roleP$ will start with the simple command 
 \begin{lstlisting}
[q.p] (s_p = 0) -> [0.4,0.5]: (s_p' = 1) & (m_p' = 1) + 
                   [0.5,0.6]: (s_p' = 2) & (m_p' = 2);
 \end{lstlisting}
 Now we add a command for each label. In the case of $\stLab[1]$, we can see that the next available value for $s_p$ is 3. To calculate this value using the definition of projection, notice that $\stLab[1]$ is the first label, so there are no projections/continuations before it to consider, i.e. $\sum\limits_{1 \leq j < 1} \nodes{\tyT[i]}$ = 0 and $s'_p = 0 + 2 + 1 = 3$. Going further down the depth-first approach, we project the continuation $\roleS \stFmt{\&} \stFmtC{\stLab[3](\stFmtC{int})} \stSeq \stEnd$ starting at $s_p = 3$. We do not demonstrate the entire projection, but note that $\nodes{\roleS \stFmt{\&} \stFmtC{\stLab[3](\stFmtC{int})} \stSeq \stEnd}$ = 1+1 = 2, meaning that the projection is going to use 2 more values of $s_p'$. Backtracking to the command for $\stLab[2]$, the next available value for $s_p$ is 0+2+2+2 = 6. Thus, the 2 commands are:
 \begin{lstlisting}
[q.p_m1] (s_p = 1) -> (s_p' = 3);
[q.p_m2] (s_p = 1) -> (s_p' = 6);
 \end{lstlisting}
\end{example}
The projection for a branching type is analagous. The key distinction is the first command $\roleFmt{sender.receiver}$. $s_{\roleFmt{receiver}}$ is simply incremented by 1, because the receiver does not know the label selected at this point. 

When we come across a recursive type $\stRec{\stRecVar}{\tyT}$, we simply project its body $\tyT$. This is the only time when the parameter `$r$' is updated. $r$ keeps track of where the recursive type started. When we come across a recursive variable $\stRecVar$, we know that $s_i = r$ is the point we must go back to. Thus, in both branching and selection types, when we come across a continuation that is $\stRecVar$, we simply send $s_i$ back to $r$. In this way, $\stRecVar$ does not create any new states and its projection is the empty set. Hence, we have $\nodes{\stRecVar} = 0$.

Notice that our projection uses \emph{two} PRISM commands in the sender/receiver's module to model \emph{one} reduction step in the typing context. It is natural to ensure these two commands are executed together. For example, we may have the following commands executed one after the other:

\begin{lstlisting}
[q.p] (s_q = 0) -> (s_q' = 1);
[s.r] (s_s = 0) -> (s_s' = 1);
\end{lstlisting}

In that case, both $\roleQ$ and $\roleP$ have started their communication but not ended it, and so have $\roleS$ and $\roleR$. This is inconvenient if we want to model-check properties such as safety and deadlock-freedom, as we will see shortly.

If $\roleP$ is sending one of `n' labels to $\roleQ$, then the command:

\centerline{\(
    \prismcommand{\roleP.\roleQ}{s_{\roleP} = k_{\roleP}}{s'_{\roleP} = \sum\limits_{1 \leq i \leq n} \probInterval[i]: (s'_{\roleP} = k_{\roleP} + i) \land (m_{\roleP} = i)}
\)}

chooses which one of the `n' labels to send. When $s_{\roleP} = k_{\roleP}+i$ for any $1 \leq i \leq n$, $\roleP$ is ready to send label $i$. Thus, we mark these states as `send' states. `send' is also used as a guard to ensure that no other role begins sending messages until $\roleP$ and $\roleQ$ finish this communication. Meanwhile, $\roleQ$ gets ready to receive some label via the command:

\centerline{\(
    \prismcommand{\roleP\roleQ}{s_{\roleQ} = k_{\roleQ}}{s'_{\roleQ} = k_{\roleQ} + 1}
\)}

We mark $s_{\roleQ}$ as a `pending' state: $\roleQ$ is ready to receive a message from $\roleP$ but has not received it yet. Thus, define
\begin{align*}
    \prFmt{send}_{\roleP} &= \{ k+i \ | \ \exists \roleQ, n \geq 1 \text{ such that } \prismcommand{\roleP\roleQ}{s_{\roleP}=k}{\sum\limits_{1 \leq i \leq n} \probInterval[i]: s'_{\roleP} = k + i} \in \commands{M_{\roleP}}\} \\[2mm]
    \prFmt{pending}_{\roleP} &= \{ k+1 \ | \ \exists \roleQ, n \geq 1 \text{ such that } \prismcommand{\roleQ\roleP}{s_{\roleP}=k}{s'_{\roleP}=k+1} \in \commands{M_{\roleP}}\}
\end{align*}



Finally, the overall module is said to be in a `send' (resp. `pending') state if any of its roles is in a `send' (resp. `pending') state. Note that, due to the guard $\neg\prFmt{send}$ (resp. $\neg \prFmt{pending}$), only one of its roles can be in a `send' (resp. $\prFmt{pending}$) state at a time. 

We add the following formulae in the generated PRISM Modules File:
\begin{align*}
    \prFmt{send} &= \mathop{\bigvee}_{\roleR \in \rolesEnv{\stEnv}}s_{\roleR} \in \prFmt{send}_{\roleR} \\[2mm]
    \prFmt{pending} &= \mathop{\bigvee}_{\roleR \in \rolesEnv{\stEnv}}s_{\roleR} \in \prFmt{pending}_{\roleR} \\
\end{align*}
Next, we want to identify states where a role has ended its execution, i.e., $\stEnvApp{\stEnv}{\roleP} = \stEnd$. Using our definition of projection, an end state can be identified by the fact that there are no existing outgoing transitions from this state:
\begin{align*}
    \prFmt{end}_{\roleP} &= \{ k \ | \ \forall \roleQ, n \geq 1, \alpha, k' \neq k. \ \prismcommand{\alpha}{s_{\roleP}=k}{\sum\limits_{1 \leq i \leq n} \probInterval[i]: s'_{\roleP} = k'} \not\in \commands{M_{\roleP}}\} 
\end{align*} 
The global `end' state is defined differently to the `send' and `pending' states. When checking deadlock-freedom, we are interested in whether \emph{all} roles have ended their execution. Thus, we define the global end state as the conjunction of all individual end states:
\begin{align*}
    \prFmt{end} &= \mathop{\bigwedge}_{\roleR \in \rolesEnv{\stEnv}}s_{\roleR} \in \prFmt{end}_{\roleR} 
\end{align*}

The last two auxiliary variables we have used in our projection are $\prismLab{\roleP}$ and $\prismLabType{\roleP}$, representing the message label and type sent by role $\roleP$. $\prismLab{\roleP}$ is used to ensure that the sender and receiver agree on the label being sent, and $\prismLabType{\roleP}$ ensures the receiver was expecting the correct type. Although the synchronisation labels attempt to achieve this, there is a caveat: consider a scenario where $\roleP$ only sends label $\stLab[1]$ to $\roleQ$, but $\roleQ$ only expects label $\stLab[2]$. Then, there is a command labelled $\roleP.\roleQ.\stLab[1]$ in $\roleP$'s module, but no corresponding command in $\roleQ$'s module. Similalrly, there is a command labelled $\roleQ.\roleP.\stLab[2]$ in $\roleQ$'s module, but no corresponding command in $\roleP$'s module. Both commands will be executed independently, and the error will go unnoticed. We could accommodate this case in our PCTL formula for safety, adding a condition that $\prFmt{send}$ and $\prFmt{pending}$ remain consistent globally (at every point in our path). However, this approach will flag paths where the receiver takes a step without the sender (e.g., $\roleQ$ receives $\stLab[2]$ even though $\roleP$ has not sent it) as errors. This behaviour is not an error in our context because $\roleQ$ is allowed to expect \emph{more} labels than $\roleP$ plans on sending. To avoid confusion, we introduce this auxiliary var $\prismLab{\roleP}$ that will prevent a receiver from receiving a message that was never sent. 

The last thing we need to define safety and deadlock-freedom in PCTL is the PRISM-defined notion of a `deadlock' state. According to \cite{davesThesis}, PRISM automatically identifies states with no outgoing transitions as `deadlocked'. We make use of this in-built feature in our definitions of safety and deadlock-freedom.

\begin{definition}[Properties of PRISM states]
    \label{def:prismprops} 
    \phantom{bla} \\
    $\prismSafe[s]$ iff $s \models \pctlProb{\leq}{0}{\pctlFin \ (\prFmt{deadlock} \land \prFmt{pending})}$. \\
    $\prismDf[s]$ iff $s \models \pctlProb{\leq}{0}{\pctlFin \ (\prFmt{deadlock} \land \neg\prFmt{end})}$
\end{definition}

To understand the above definitions, let us review the definition of safety (\Cref{def:probsafe}). Item 1 guarantees that there no communication mismatches between sender and receiver. Item 2 and Item 3 simply ensures that safety is preserved by reductions, i.e., a communication mismatch cannot occur at \emph{any} point in a reduction path of our typing context. To model-check safety, we consider all reduction paths and check if a communication mismatch occurs. Safety of a typing context is violated when: at some point along the reduction path, a sender $\roleP$ sends either (1) a message \emph{label} or (2) a message \emph{type} that the receiver $\roleQ$ was not prepared to receive. In this case, our PRISM module will deadlock because there is a mismatch between the values of $\prFmt{send}$ and $\prFmt{pending}$. Note that any new communication requires both $\prFmt{send}$ and $\prFmt{pending}$ to be false. If either of them is true, the whole system will deadlock. Thus, we use the values of auxiliary variables $\prFmt{send}$ and $\prFmt{pending}$ to track states where label or type mismatches occur. Assume that $\roleP$ is trying to send a message to $\roleQ$, but the system is in a $\prFmt{deadlock}$ due to some error. Let's examine every possible of combination of $\prFmt{send}$ and $\prFmt{pending}$ in this case:

\begin{itemize}
    \item $\prFmt{send} \land \prFmt{pending}$: The initial sync command $\roleP.\roleQ$ has occured, but the second one has not. If $\roleP$ cannot execute any command labelled $\roleP.\roleQ.\stLab[i]$, it means all labels \emph{do} occur in $\roleQ$'s module, but for some reason $\roleQ$ cannot execute them. This will only happen if the guard is not satisfied. The message label variable $\prismLab{\roleP}$ must have the right value by definition. $s_{\roleQ}$ having the wrong value is unlikely, but will happen if $\roleQ$ did not expect $\stLab[i]$ in \emph{this} particular interaction, but some other interaction between $\roleP$ and $\roleQ$. This is a mismatch of labels, violating safety. $\prismLabType{\roleP}$ having an incorrect value is a type mismtach, also violating safety. 
    \item $\neg\prFmt{send} \land \prFmt{pending}$: The initial sync command $\roleP.\roleQ$ was executed, after which the sender was able to execute $\roleP.\roleQ.\stLab[i]$ but not the receiver. This means the command $\roleP.\roleQ.\stLab[i]$ did not even occur in $\roleQ$. This is clearly an error, as $\roleQ$ was not prepared to receive 
    $\stLab[i]$.
    \item $\prFmt{send} \land \neg\prFmt{pending}$: This is the opposite of the case above. The receiver executed $\roleP.\roleQ.\stLab[i]$ but not the sender: this is okay, as the receiver is allowed to expect more labels than the sender plans on sending. However, as pointed out before, this communication poses other problems. For example, the sender may execute another command $\roleP.\roleQ.\stLab[j]$ without the receiver, which is unsafe. Then, the receiver executes $\roleQ.\roleP.\stLab[i]$ and the system continues without a deadlock. The communication mismatch was not detected. We use the auxillary variable $\prismLab{\roleP}$ to disallow this, so such a state cannot occur.
    \item $\neg\prFmt{send} \land \neg\prFmt{pending}$: This is the typical deadlock scenario. The initial sync $\roleP.\roleQ$ did not occur, meaning all roles are waiting to send or receive a message, but their desired receiver or sender is not ready. It is also possible that the protocol has terminated. In any case, this is not an error that violates safety.
\end{itemize}

We see that an error happens if the system is deadlocked and $\prFmt{pending}$ is true (Cases 1 and 2). In PCTL terms, $\pctlFin \ (\prFmt{deadlock} \land \prFmt{pending})$. Since we want to ensure that this \emph{never} occurs, we use the formula $\pctlProb{\leq}{0}{\pctlFin \ (\prFmt{deadlock} \land \prFmt{pending})}$. Technically speaking, this formula \emph{does not} say that an error never occurs, it just tells us that the probability of taking a path where an error occurs is essentially 0. The following example illustrates the difference between the two.

\begin{example}[Infinite Paths]
    Consider the following transition system: \\[1mm]
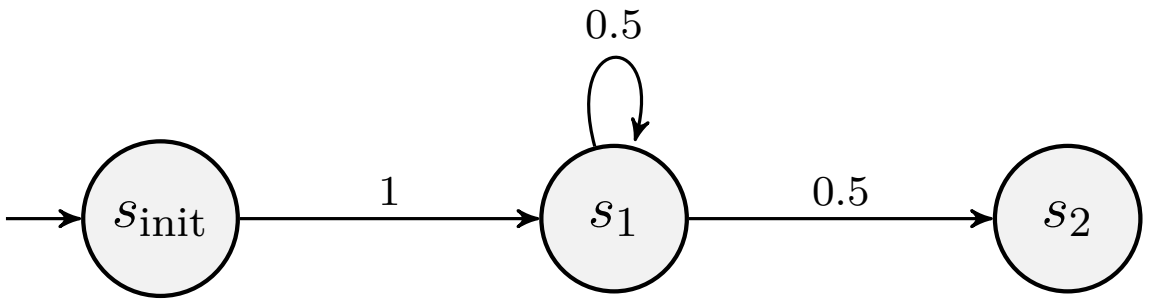
    \begin{tikzpicture}[>=stealth', auto, node distance=3cm, semithick]

        \node[state, initial] (s0) {$s_\text{init}$};
        \node[state] (s1) [right of=s0] {$s_1$};
        \node[state] (s2) [right of=s1] {$s_2$};
      
        \path[->] 
          (s0) edge node[font=\scriptsize, above, sloped, pos=0.5, yshift=-0.5mm] {1} (s1)
          (s1) edge[loop above] node[font=\scriptsize, above] {0.5}
          (s1) edge node[font=\scriptsize, above, sloped, pos=0.5, yshift=-0.5mm] {0.5} (s2);
      
    \end{tikzpicture}\\[1mm]
    Assume all states are labelled with their own names. The formula $\pctlProb{\leq}{0}{\pctlGlobal \ \neg s_2$} is \emph{true} in the intial state, even though there exists a path $s_{\text{init}}, (s_1)^{\omega}$ that never reaches $s_2$. This is because the probability of this path is $\lim\limits_{{n \to \infty}} 1 \times (0.5)^n$ = 0.
\end{example}

Notice that this subtlety only arises due to the existence of infinite paths. In our case, both deadlock-freedom and safety are properties of finite paths. Any time an unsafe communication occurs, the whole system deadlocks. Thus, any path violating safety or deadlock-freedom \emph{must} be finite, i.e., it cannot have probability 0. 

More formally, consider the negation of $\pctlFin (\prFmt{deadlock} \land \prFmt{pending})$. It is $\pctlGlobal \neg(\prFmt{deadlock} \land \prFmt{pending})$, i.e., an error \emph{does not} occur. $\pctlGlobal \neg(\prFmt{deadlock} \land \prFmt{pending})$ is what we call a safety property. Note that this is \textbf{not} the same as the safety invariant or $\prismSafe$ defined for session types, it is purely in the context of model-checking. A safety-property $\theta$, in model-checking terms, is a property of paths such that any path not satisfying $\theta$ must have a finite prefix that does not satisfy $\theta$. Any violation of $\pctlGlobal \neg(\prFmt{deadlock} \land \prFmt{pending})$ involves a path where $\prFmt{deadlock} \land \prFmt{pending}$ are true at the same time in some state. Such a path is finite and cannot have probability 0. 

Coming back to \Cref{def:prismprops}, the definition of $\prismDf$ is straight-forward. Deadlock-freedom requires that the only state with no outgoing transitions is an end state. Thus, the probability of reaching a state that is in a \prFmt{deadlock} but \emph{not} \prFmt{end} should be 0 for a deadlock-free system.


\section{A small caveat}

Unfortunately, there is a small error in our translation due to a tricky edge case. Time limitations prevented us from correcting this issue in the actual implementation. This section describes the error and suggests two potential ways to resolve it.

What we missed: there is a possibility that $\roleP$ is trying to send a message to $\roleQ$, but $\roleQ$ does not expect to receive a message from $\roleP$ \emph{at all}. This means the type of $\roleQ$ does not contain a branching towards $\roleP$ at any point along its reduction path. Therefore, the label $\roleP.\roleQ$ does not exist in $\roleQ$'s module. In this case, module $\roleP$ will execute the command $\roleP.\roleQ$ on its own. It will also execute the command $\roleP.\roleQ.\stLab[i]$ for some $i$.

\begin{example}
Consider the deadlocked typing context $\stEnv = \stEnvMap{\mpChanRole{\mpS}{\roleP}}{\stIntPSum{\roleQ}{}{[1,1]}{\stLab[1]}{\stLabFmt{int}}{\stEnd}} \stEnvComp$ $\stEnvMap{\mpChanRole{\mpS}{\roleQ}}{\stEnd}$. The projection $M_{\roleP}$ contains the commands labelled $\roleP.\roleQ$ and $\roleP.\roleQ.\stLab[1]$, while the projection $M_{\roleQ}$ is empty. $\roleP.\roleQ$ and $\roleP.\roleQ.\stLab[1]$ are executed in order, reducing the typing context to $\stEnv = \stEnvMap{\mpChanRole{\mpS}{\roleP}}{\stEnd} \stEnvComp \stEnvMap{\mpChanRole{\mpS}{\roleQ}}{\stEnd}$ without detecting the deadlock. 
\end{example}

We can think of 2 possible work-arounds for this, with the first one being very easy to implement:

\begin{enumerate}
    \item Update the definition of projection (\Cref{def:proj}) as follows: \\
    Let Let $\stEnv = \bigcup\limits_{\roleP \in I}\stEnv[\roleP]$ and $A = \messagelabels{\stEnv}$. Then, $\proj{\stEnv}$ = $\prismbigcomp{A}{i \in I}{M_i}$, where $(M_{\roleP}, S) = \dummy{\roleP, I} \cup \projWithRole{\roleP}{\stEnv[\roleP], 0, -1}$, $S(s_{\roleP}) = 0$ for all $\roleP \in I$, and: 
    \[ \dummy{\roleP, I} = \{ \ \prismcommand{\roleP.\roleQ}{\texttt{false}}{\_} \ | \ \roleQ \in I, \ \roleQ \neq \roleP\}\] The blank \_ can be any update, it will never be executed. The definition of $\projWithRole{\roleP}{\tyT, k, r}$ does not change. Essentially, we add a dummy command in $\roleP$'s module for every other role $\roleQ$. This command will never be executed, but it will stop $\roleQ$ from receiving messages that $\roleP$ never sent.
    \item Work with a different version of PRISM that allows synchronised commands to be executed iff they synchronise with at least one other command. This would also disallow the commands $\roleP.\roleQ.\stLab[i]$ from being executed in isolation. Thus, we would not have to consider every combination of $\prFmt{send}$ and $\prFmt{pending}$, possibly simplfying the definition of safety in PCTL.
\end{enumerate}

Despite this error, we believe that our translation is a step in the right direction. We have shown that it is possible to model-check session types using PRISM, and identified a potential solution that can be implemented in future work. We conclude this chapter with a brief description of the implementation of \Cref{def:proj} and usage instructions. 

\section{Implementation}

All relevant code for the thesis can be found at \href{https://github.com/grouptheoryiscool/prism-mpst}{Github}. 

We want our implementation to:
\begin{enumerate}
    \item Parse a typing context $\stEnv$ and a list of properties $\mpP$ (could contain safety, deadlock-freedom, or both)
    \item Translate $\stEnv$ into a PRISM modules file, and $\mpP$ into a PRISM properties file.
    \item Use PRISM to model-check required properties. 
\end{enumerate}

In order to perform step 3, PRISM will first parse and convert the modules into their abstract representation. This means we parse twice: once from typing contexts to a text file containing PRISM modules, and once from this text file to the abstract representation. To avoid double parsing, we simply extend the PRISM command line interface with the ability to reason about PMPSTs directly. Here we provide a summary of the implementation. 

\textbf{Parser.} PRISM uses the Java Compiler Compiler (JCC) to parse module and property files to their abstract representations. We extended the parser to include the new syntax for PMPSTs, which can be found in the /parser/PrismParser.jj file. We also introduced abstract syntax trees for PMPSTs and typing contexts in /parser/ast/.

\textbf{Translation.} The translation was implemented as a single pass, depth-first algorithm, exactly following \Cref{def:proj}. 

\textbf{Labels.} We use an integer $i$ to represent the label $\stLab[i]$, because PRISM does not support string variables. Thus, the implementation automatically assigns an integer to each label. This is a part of the encoding process that does not affect the end-user. You may use any labels you wish.

Full instructions on how to use the encoding can be found in the README of the submitted repository. A quick overview:

\begin{enumerate}
    \item Enter the prism directory and run the command `make' to compile the PRISM model checker:
    \begin{lstlisting}
cd prism && make
    \end{lstlisting}
    \item Run the PRISM CLI with the option `-mpst':
    \begin{lstlisting}
./bin/prism -mpst <path-to-ctx-file> <path-to-prop-file>
    \end{lstlisting}
    where `\texttt{<path-to-ctx-file>}' is the path to the file containing the typing context, and `\texttt{<path-to-prop-file>}' is the path to the file containing the properties you want to check.
\end{enumerate}

The syntax to be used in the context and properties files can be found in the README and examples can be found in pmpst/examples.   

\begin{remark}
    As of now, we do not support channel-passing. If you try to pass a channel as a message, PRISM will terminate the current run, stating the reason.  
\end{remark}

This concludes our last contribution.

\chapter{\label{ch-conc}Conclusion}
\section{Summary of Contributions}

\textbf{Probabilistic Multiparty Session Types.} The primary focus of this work was to create a new version of Probabilistic Multiparty Session Types (PMPSTs) that relies exclusively on local types, drawing inspiration from the bottom-up methodology presented in \cite{lessIsMore}. This approach is more flexible as it does not require a global type. To the best of our knowledge, this research represents the first attempt to integrate the bottom-up approach to MPSTs with probabilistic components. We initiated our work by modifying the safety definition from \cite{lessIsMore} to fit within a more traditional typing system, as described in \Cref{ch-safetyandcons}. Subsequently, we expanded the bottom-up approach to MPSTs to encompass PMPSTs. 

In contrast to \cite{lessIsMore}, our approach is based on a more expressive version of the $\pi$-calculus, that incorporates expression evaluation and conditionals. In our research, we established the semantics and typing rules for Probabilistic Multiparty Session Types (PMPSTs), focusing on the selection operator as the primary differentiating factor. We modified the selection operator to make probabilistic choices instead of non-deterministic ones. This modification was also reflected in the typing rules, which utilize probability intervals rather than fixed values to accommodate uncertainties present in real-world scenarios. We took additional precautions to guarantee that the linearity property remained intact when defining the typing rule for selection. Our definition of semantics deviated slightly from earlier efforts, such as \cite{intervalsjour}, due to the inclusion of non-determinism in the reduction process. We demonstrated that purely probabilistic reductions were not sufficient to capture the essence of PMPSTs by examining liveness and fairness properties. Lastly, subtyping took on a new, non-transitive form. This was necessary to ensure that the probability intervals were constructed in a meaningful way. This change led to a less traditional proof for the Subject Reduction Theorem, which we proved in \Cref{ch-probpi}. Subject Reduction guarantees that well-typed processes cannot go wrong. 

Next, we investigated the Session Fidelity theorem, which ensures that a process is capable of mirroring reductions of its assigned (safe) typing context. A corollary of Session Fidelity is that process typed by a deadlock-free typing context is also deadlock-free. This powerful result helps us establish a dynamic property through types. Due to the more expressive nature of our calculus (i.e. using conditionals), the Session Fidelity theorem proved to be more challenging. We proved all the intermediate lemmas leading up to the theorem, but only provided a sketch of the main result. Unfortunately, we were unable to guarantee that a process and its associated typing context reduce with compatible probabilities. This was a trade-off for the increased flexibility afforded by subtyping. We decided to prioritize flexibility, as probabilities did not impact safety and deadlock-freedom. However, by simply changing the selection rule, we can guarantee that the probabilities are compatible. This means that if the typing context reduces with a certain probability interval, the process will reduce with some probability in this interval. We may choose which approach we want to take depending on the type of property we wish to verify. Verification brings us to the next contribution.

\textbf{PRISM implementation.} We introduced a projection mechanism that translates typing contexts into PRISM modules, enabling the direct verification of type-theoretic properties. By expressing  deadlock-freedom and safety in PCTL, we made it possible to model-check these properties using PRISM. This approach effectively combines type-checking with model-checking, empowering users to enforce runtime properties at compile-time. Although a comparable encoding was presented in \cite{chorPrism}, our work distinguishes itself by not relying on global types. Furthermore, our implementation captures the non-deterministic aspects of session types via PRISM's Interval Markov Decision Processes (IMDPs), while \cite{chorPrism} focuses solely on probabilistic choice, i.e., Discrete-Time Markov Chains (DTMCs) or Continuous-Time Markov Chains (CTMCs). 

\section{Future Work}

\textbf{Theoretical Extensions.} In this work, we formally defined the properties of deadlock-freedom and safety within the context of PMPSTs. However, \textbf{liveness} and \textbf{termination} are equally crucial properties that warrant further investigation. The probability of termination could be checked using the formula $\pctlFin \ \prFmt{end}$. We can also attempt to use a more sophisticated, user-defined notion of `successful' termination. \textbf{Liveness} is more subtle. It requires a process to make progress or sometimes, every component of a system to make progress. Liveness, although crucial in concurrent systems \cite{liveness1} too strict sometimes. Hence, the notion of fairness is introduced to place some restrictions on the execution paths, only analysing behaviour along paths that are considered `fair'. It has been thoroughly examined in the context of Probabilistic Model Checking \cite{fairness1, fairness2}. For IMDPs, fairness is defined in terms of adversaries. For instance, we may define a `fair' adversary to be one that does not exclude any action forever. In our projection, there is a clear correspondence between adversaries and session type reductions. Exploring this correspondence further can lead to efficient verification of liveness and fairness of PMPSTs.

PRISM also offers support for \textbf{Reward Structures} \cite{rewardsPRISM}, which associate rewards with states or transitions. These structures are employed to model quantitative properties, such as the expected time to termination. Incorporating rewards into our framework would enable us to seamlessly encode them into PRISM. If we associate costs with transactions, we can use the reward structures to calculate the expected cost of a protocol. When it comes to financial protocols such as auctions/bidding or betting, we can approximate financial gain or loss. These scenarios have been explored in the context of Binary Session Types in \cite{prast, ankushThesis}. Particularly, \cite{ankushThesis} focuses on smart contracts and blockchain. It would be interesting to extend it to MPSTs and PMPSTs. A first attempt would simply attach a cost to each message sent, along with the label and message type.  

Our next suggestion is about the trade-off between subtyping and strong probabilistic guarantees. Recall that, forgoing the subtyping relation will allow us to answer questions like ``What is the probability of a deadlock?'' rather than simply answering ``Is there a deadlock?''. It is worth investigating a subtyping relation or a selection rule that will guarantee compatible probabilities between a selection process and its selection type. One possibility is to use a sub-distribution, a generalization of a probability distribution that requires probabilities over possible outcomes to sum to \emph{less than or equal to} 1.

Lastly, proving an operational correspondence between our typing context and PRISM's IMDPs would be a significant step towards establishing the correctness of our encoding. As a first step, we believe a bisimulation could be established between a context and its projections from any given starting state. The difficult part is to show that all possible projections for a given context are equivalent.

\textbf{Practical Considerations.} Now that we have established the theory and implemented our encoding, we want to take steps toward making our tool practical. The first thing that comes to mind is Scribble \cite{scribble}. It is a tool that generates real-world, skeleton code from a protocol specification. We could extend Scribble with probabilities to generate code in a language like Java or OCaml from a PMPST. This would allow us to use the generated code in a real-world application. There are other options, such as implementing a type checker to automatically derive a typing judgement for a process. It is not immediately clear how the probabilities would be inferred. This requires further investigation.

\textbf{Concluding Remarks.} Type-checking offers some advantages over typical verification techniques. First, model checkers rely on an abstract representation of code, causing some loss of information. As a result, they tend to under or over-approximate errors. Type-checking provides a stronger guarantee of correctness, provided that a process is well-typed. Of course, this comes at the cost of being less expressive than a typical model checker. We believe the work presented in this thesis is a first step toward bridging this gap by expressing and efficiently verifying behavioural properties at compile-time. 

\startappendices
\chapter{\label{app:ints}Properties of Intervals}
\begin{lemma}
\label{lem-rem-int}
    Let $J$ and $K$ be singleton sets containing $j$ and $k$ respectively (for some $j, k \in I$ and $j \neq k$). Then, $\removeInterval{\removeInterval{\setOfIntervals{\probInterval}}{K}}{J}$ = $\removeInterval{\removeInterval{\setOfIntervals{\probInterval}}{J}}{K}$.
\end{lemma}  

\begin{proof}
Removing $K$ first and then $J$:
  \begin{align*}
    &\phantom{{}={}} \removeInterval{\removeInterval{\setOfIntervals{\probInterval}}{K}}{J} \\[3mm]
    &= \removeInterval{\left\{ [l_i + \frac{l_k}{|I|-1}, u_i + \frac{u_k}{|I|-1}] \right\}_{i \in I \setminus \{k\}}}{J} \\[3mm]
    &= \left\{ [l_i + \frac{l_k}{|I|-1} + \left(l_j + \frac{l_k}{|I|-1}\right)*\left(\frac{1}{|I|-2}\right), u_i + \frac{u_k}{|I|-1} + \left(u_j + \frac{u_k}{|I|-1}\right)*\left(\frac{1}{|I|-2}\right)] \right\}_{i \in I \setminus \{j, k\}} \\[3mm]
    &= \left\{ [l_i + \frac{l_k*(|I|) - 2l_k + l_k}{(|I|-1)*(|I|-2)} + \frac{l_j}{|I|-2}, u_i + \frac{u_k*(|I|) - 2u_k + u_k}{(|I|-1)*(|I|-2)} + \frac{u_j}{|I|-2}] \right\}_{i \in I \setminus \{j, k\}} \\[3mm]
    &= \left\{ [l_i + \frac{l_k*(|I|-1)}{(|I|-1)*(|I|-2)} + \frac{l_j}{|I|-2}, u_i + \frac{u_k*(|I| - 1)}{(|I|-1)*(|I|-2)} + \frac{u_j}{|I|-2}] \right\}_{i \in I \setminus \{j, k\}} \\[3mm]
    &= \left\{ [l_i + \frac{l_k}{|I|-2} + \frac{l_j}{|I|-2}, u_i + \frac{u_k}{(|I|-2)} + \frac{u_j}{|I|-2}] \right\}_{i \in I \setminus \{j, k\}}
  \end{align*} 

  Removing $J$ first and then $K$:
  \begin{align*}
    &\phantom{{}={}} \removeInterval{\removeInterval{\setOfIntervals{\probInterval}}{J}}{K} \\[3mm]
    &= \removeInterval{\left\{ [l_i + \frac{l_j}{|I|-1}, u_i + \frac{u_j}{|I|-1}] \right\}_{i \in I \setminus \{j\}}}{K} \\[3mm]
    &= \left\{ [l_i + \frac{l_j}{|I|-1} + \left(l_k + \frac{l_j}{|I|-1}\right)*\left(\frac{1}{|I|-2}\right), u_i + \frac{u_j}{|I|-1} + \left(u_k + \frac{u_j}{|I|-1}\right)*\left(\frac{1}{|I|-2}\right)] \right\}_{i \in I \setminus \{j, k\}} \\[3mm]
    &= \left\{ [l_i + \frac{l_j*(|I|) - 2l_j + l_j}{(|I|-1)*(|I|-2)} + \frac{l_k}{|I|-2}, u_i + \frac{u_j*(|I|) - 2u_j + u_j}{(|I|-1)*(|I|-2)} + \frac{u_k}{|I|-2}] \right\}_{i \in I \setminus \{j, k\}} \\[3mm]
    &= \left\{ [l_i + \frac{l_j*(|I|-1)}{(|I|-1)*(|I|-2)} + \frac{l_k}{|I|-2}, u_i + \frac{u_j*(|I| - 1)}{(|I|-1)*(|I|-2)} + \frac{u_k}{|I|-2}] \right\}_{i \in I \setminus \{j, k\}} \\[3mm]
    &= \left\{ [l_i + \frac{l_j}{|I|-2} + \frac{l_k}{|I|-2}, u_i + \frac{u_j}{(|I|-2)} + \frac{u_k}{|I|-2}] \right\}_{i \in I \setminus \{j, k\}}
  \end{align*}

  In either case, the sums $\frac{l_j}{|I|-2} + \frac{l_k}{|I|-2}$ and $u_i + \frac{u_j}{|I|-2} + \frac{u_k}{|I|-2}$ are added to each lower and upper bound respectively.
  
\end{proof}

\chapter{\label{app:subred}Subject Reduction Proof}
\begin{lemma}
\label{pf-lem-unsafe-implies-mistmach}
        If $\stEnv$ is not safe, then there exists $\stEnvi, \stEnvStar, \ \ \roleP$ and $\roleQ$ such that $\stEnv \stEnvMoveStar \stEnvStar$, $\stEnvStar = \stEnvi, \stEnvMap{\mpChanRole{\mpS}{\roleP}}{\stIntPSum{\roleQ}{i \in I}{\probInterval[i]}{\stLab[i]}{\tyS[i]}{\stSi[i]}}, \stEnvMap{\mpChanRole{\mpS}{\roleQ}}{\stExtSum{\roleP}{j \in J}{\stChoice{\stLab[j]}{\tyT[j]} \stSeq \stTi[j]}}$ and either $I \nsubseteq J$ or $\tyS[i] \not\stSubN \tyT[i]$ for some $i \in I$. 
\end{lemma}
        
\begin{proof}
        Define a property $\varphi$ in the following way:
        \begin{enumerate}
            \item $\varphi(\stEnv)$. 
            \item If $\varphi(\stEnv[1], \stEnvMap{\mpChanRole{\mpS}{\roleP}}{\stRec{\stRecVar}{\stS}})$ then $\varphi(\stEnv[1], \stEnvMap{\mpChanRole{\mpS}{\roleP}}{\stT{}[\stRec{\stRecVar}{\stS}/\stRecVar]})$, $\forall \stEnv[1]$.
            \item If $\varphi(\stEnv[1])$ and $\stEnv[1] \!\stEnvMove\! \stEnv[2]$, then $\varphi(\stEnv[2])$, $\forall \stEnv[1]$.
        \end{enumerate}
        Define $\varphi$ to be the smallest relation satisfying the above. By definition, $\varphi$ satisfies clauses $\inferrule{\iruleSafeRec}$ and $\inferrule{\iruleMove}$ of \Cref{def:probsafe}. However, $\varphi$ cannot be a safety property by assumption.  Thus, there must exist $\stEnvStar$ and $\stEnvi$  such that $\varphi(\stEnvStar)$ and $\stEnvStar = \stEnvi$, $\stEnvMap{\mpChanRole{\mpS}{\roleP}}{\stIntPSum{\roleQ}{i \in I}{\probInterval[i]}{\stLab[i]}{\tyS[i]}{\stSi[i]}}$, $\stEnvMap{\mpChanRole{\mpS}{\roleQ}}{\stExtSum{\roleP}{j \in J}{\stChoice{\stLab[j]}{\tyT[j]} \stSeq \stTi[j]}}$ and either $I \nsubseteq J$ or $\tyS[i] \not\stSubN \tyT[i]$ for some $i \in I$. Moreover, $\varphi(\stEnvStar)$ implies that such a $\stEnvStar$ is obtained by a series of reductions and unfoldings $\stEnv$. Thus, $\stEnv \stEnvMoveStar \stEnvStar$. 
    \end{proof}

    \begin{lemma}
        \label{pf-lem-safe-split}
            If $\stEnv,\stEnvi$ is safe, then $\stEnv$ is safe.
        \end{lemma}
    
    \begin{proof}
        Assume, for contradiction that $\stEnv$ is not safe. By \Cref{lem:unsafe-implies-mistmach}, there must exist $\stEnvStar$ such that $\stEnv \!\stEnvMoveStar\! \stEnvStar$ and $\stEnvStar$ violates $\inferrule{\iruleSafeComm}$. By $\inferrule{\iruleTCtxCong}$, if $\stEnv \!\stEnvMoveStar\! \stEnvStar$ then $\stEnv, \stEnvi \!\stEnvMoveStar\! \stEnvStar, \stEnvi$ and so $\stEnv,\stEnvi$ is unsafe, a contradiction. 
    \end{proof}

\begin{theorem}[Subject Reduction]
    \label{contproof-subjred}
    If $\stPJudge{\mpEnv}{\mpP}{\stEnv}$, $\mpP \mpMoveAnnotProb{\mpS}{\roleP}{\roleQ}{m}{p} \mpPi$ and $\stEnvSafeP{\stEnv}$ then $\exists \stEnvi$ such that $\stEnvSafeP{\stEnvi}$, $\stEnv \stEnvMoveAnnotProb{\alpha}{\probInterval} \stEnvi$ and $\stPJudge{\mpEnv}{\mpP}{\stEnvi}$. Moreover, $\exists \stEnvii \stSubN \stEnv$ such that $\stEnvii \stEnvMoveAnnotProb{\alpha}{\probIntervali} \stEnvi$ with $p \in \probIntervali$.
\end{theorem}

\begin{proof}
    (Continued from \ref{thm:subred}) \\
    Case $\inferrule{\iruleMPRedCommExp}$: $\mpP = \mpBranch{\mpChanRole{\mpS}{\roleP}}{\roleQ}{i \in I}{%
    \mpLab[i]}{x_i}{\mpP[i]}{}%
    \,\mpPar\,%
    \mpPSel{\mpChanRole{\mpS}{\roleQ}}{\roleP}{j \in J}{\mpLab[j]}{\mpE[j]}{\mpQ[j]}{}{\probInterval[j]}{}$ and \\
    $\phantom{{}Case \inferrule{\iruleMPRedCommExp}:{}} \mpPi = \mpP[k]\subst{\mpFmt{x_k}}{\mpV}
          \,\mpPar\,%
          \mpQ[k]$  where $\mpE[k] \downarrow \mpV$.
    \begin{adjustwidth}{-25pt}{-25pt}
    \setlength{\arraycolsep}{1pt}
    \begin{align}
      &\begin{array}{l}
      \stEnv = \stEnv[\stExtC] \stEnvComp \stEnv[\stIntC]
      \quad\text{such that}\quad%
      \\[1mm]
      \inference[\iruleMPPar]{%
        \begin{array}{l}
          \stPJudge{\mpEnv}{%
            \mpBranch{\mpChanRole{\mpS}{\roleP}}{\roleQ}{i \in I}{%
              \mpLab[i]}{x_i}{\mpP[i]}{}
          }{%
            \stEnv[\stExtC]%
          }%
          \\%
          \stPJudge{\mpEnv}{%
            \mpPSel{\mpChanRole{\mpS}{\roleQ}}{\roleP}{j \in J}{\mpLab[j]}{\mpD[j]}{\mpQ[j]}{}{\probInterval[j]}{}
          }{%
            \stEnv[\stIntC]%
          } \\[0.8mm]
        \end{array}
      }{%
        \stPJudge{\mpEnv}{%
          \mpP%
        }{%
          \stEnv%
        }%
      }%
      \end{array} 
      & \text{\footnotesize
        (by inversion of $\inferrule{\iruleMPPar}$)  
      } \\[4mm]
      &\label{subredbranchinvexp}
      \begin{array}{l}
          \stEnv[\stExtC] = \stEnv[1] \stEnvComp \stEnvMap{\mpChanRole{\mpS}{\roleP}}{\stExtSum{\roleQ}{i \in I'}{\stChoice{\stLab[i]}{\stS[i]} \stSeq \stT[i]}}
      \quad\text{such that}\quad%
      \\[1mm]
      \inference[\iruleMPBranch]{
        \begin{array}{lr}
          \forall i \in I%
      \left\{
        \begin{array}{@{\hskip 0.5mm}l@{\hskip 0mm}r@{\hskip 0mm}}
          \stPJudge{\mpEnv \mpEnvComp \mpEnvMap{x_i}{\tyGround}}{
            \mpP[i]
          }{
          \stEnv[1] \stEnvComp
            \stEnvMap{\mpChanRole{\mpS}{\roleP}}{\stT[i]}
          } & \text{   if } \tyS[i] = \tyGround
      \\
            \stPJudge{\mpEnv}{
            \mpP[i]
          }{
          \stEnv[1] \stEnvComp
            \stEnvMap{x_i}{\tyT} \stEnvComp
            \stEnvMap{\mpChanRole{\mpS}{\roleP}}{\stT[i]}
          } & \text{   if } \tyS[i] = \tyT
        \end{array}
  \right\} & I' \subseteq I
      \end{array} 
      \vspace{1mm}
      }{%
        \stPJudge{\mpEnv}{%
          \mpBranch{\mpChanRole{\mpS}{\roleP}}{\roleQ}{i \in I}{\mpLab[i]}{x_i}{\mpP[i]}{}
        }{%
          \stEnv[\stExtC]%
        }%
      }%
      \hspace{-0mm}%
      \end{array}
      & \text{\footnotesize
        (by inversion of $\inferrule{\iruleMPBranch}$)%
      }%
      \\[5mm]
      &\label{subredsel1invexp}%
      \begin{array}{l}
          \stEnv[\stIntC] = \stEnv[2] \stEnvComp  \stEnvMap{\mpChanRole{\mpS}{\roleQ}}{
            \stIntPSum{\roleP}{j \in J'}{\probIntervali[j]}{\stLab[j]}{\stSi[j]} {\stTi[j]}
          } 
      \;\;\text{such that}\;\;%
      \\[1mm]
      \inference[\iruleMPSel]{
        \begin{array}{c}
          \forall j \in J \quad 
          \left\{
          \begin{array}{llr}
            \mpEnvEntails{\mpEnv}{\mpD[j]}{\tyGround} \ & \ 
            \stPJudge{\mpEnv}{\mpQ[j]}{\stEnv[2] \stEnvComp \stEnvMap{\mpChanRole{\mpS}{\roleQ}}{\stTi[j]}} & \text{if }\tySi[j] = \tyGround \\[0.8mm]
            \stEnvApp{\stEnv[2]}{\mpD[j]} = \tyT \ & \ 
            \stPJudge{\mpEnv}{\mpQ[j]}{(\stEnv[2] \setminus \{\stEnvMap{\mpD[i]}{\tyT}\}) \stEnvComp \stEnvMap{\mpChanRole{\mpS}{\roleQ}}{\stTi[j]}} & \text{if } \tySi[j] = \tyT
          \end{array}\right\} \\[4mm]
          p_j \in \probInterval[j] \quad
          J \subseteq J' \quad 
          \{\probInterval[j]\}_{j \in J} = \narrowInterval{\removeInterval{\{\probIntervali[j]\}_{j \in J'}}{J' \setminus J}}
        \end{array}
      }{%
        \stPJudge{\mpEnv}{%
          \mpPSel{\mpChanRole{\mpS}{\roleQ}}{\roleP}{j \in J'}{\mpLab[j]}{
            \mpD[j]
          }{\mpQ[j]}{}{\probInterval[j]}%
        }{%
          \stEnv[\stIntC]%
        }%
      }%
      \end{array}
      \hspace{-15mm}%
      & \text{\footnotesize
        (by inversion of $\inferrule{\iruleMPSel}$)%
      }%
      \\[5mm]
      &\label{subredcompexp}%
      \begin{array}{l}
      \stEnv = \stEnv[1] \stEnvComp \stEnvMap{\mpChanRole{\mpS}{\roleP}}{\stExtSum{\roleQ}{i \in I'}{\stChoice{\stLab[i]}{\stS[i]} \stSeq \stT[i]}}
      \stEnvComp \\
      \phantom{{}\stEnv\ = \ {}} \stEnv[2] \stEnvComp \stEnvMap{\mpChanRole{\mpS}{\roleQ}}{
        \stIntPSum{\roleP}{j \in J'}{\probIntervali[j]}{\stLab[j]}{\stSi[j]} {\stTi[j]}}
      \end{array} 
      & \text{\footnotesize
        (by (\textcolor{blue}{B.1}), %
        \eqref{subredbranchinvexp}, %
        and \eqref{subredsel1invexp})%
      }%
      \\[3mm] 
      &\label{subredsafeexp}%
      k \in J \subseteq J' \subseteq I' \subseteq I
      \quad\text{and}\quad%
      \stS[k] \stSubN \stSi[k]
      & \text{\footnotesize
        ($\stEnv$ safe, \eqref{subredbranchinvexp} and \eqref{subredsel1invexp})
      }%
      \\[2mm]
      &\label{subredmoveexp}%
      \stEnv \stEnvMoveCommAnnotProb{\mpS}{\roleP}{\roleQ}{\stLab[k]}{\probIntervali[k]} \stEnvi = \stEnv[1] \stEnvComp%
      \stEnvMap{\mpChanRole{\mpS}{\roleP}}{\stT[k]} \stEnvComp%
      \stEnv[2] \stEnvComp 
      \stEnvMap{\mpChanRole{\mpS}{\roleQ}}{\stTi[k]}%
      & \text{\footnotesize
        (by \inferrule{\iruleTCtxCom})%
      }%
    \end{align}
  \end{adjustwidth}
    Now we use $\stEnvi$ to type $\mpPi$:  \\
    \begin{equation}
        \label{subrednewenvexp}
    \inference[\iruleMPPar]{
      \begin{array}{lr}
      \stPJudge{\mpEnv}{%
        \mpP[k] \subst{x}{v}%
      }{%
        \stEnv[1] \stEnvComp 
        \stEnvMap{\mpChanRole{\mpS}{\roleP}}{\stT[k]}%
      }%
      & \text{\footnotesize
        (by \eqref{subredbranchinvexp} and \Cref{lem-sub})%
      }%
      \\
      \stPJudge{\mpEnv}{%
        \mpQ[k]
      }{%
        \stEnv[2] \stEnvComp%
        \stEnvMap{\mpChanRole{\mpS}{\roleQ}}{\stTi[k]}%
      }%
      & \text{\footnotesize
        (by \Cref{subredsel1invexp})%
      }%
      \end{array}}
      {\stPJudge{\mpEnv}{%
          \mpPi%
        }{%
          \stEnvi
    }}
    \end{equation}

    Now observe \Cref{subredsel1invexp}. We can define $\stEnvi[\stIntC] = \stEnv[2] \stEnvComp  \stEnvMap{\mpChanRole{\mpS}{\roleQ}}{
        \stIntPSum{\roleP}{j \in J}{\probInterval[j]}{\stLab[j]}{\stSi[j]} {\stTi[j]}
    }$. Note that $\stEnvi[\stIntC] \stSubN \stEnv[\stIntC]$ by definition. Moreover, $\stEnvi[\stIntC]$ types $\mpPSel{\mpChanRole{\mpS}{\roleQ}}{\roleP}{j \in J}{\mpLab[j]}{\mpD[j]}{\mpQ[j]}{}{\probInterval[j]}{}$ by $\inferrule{\iruleMPSel}$: $\stPJudge{\mpEnv}{\mpPSel{\mpChanRole{\mpS}{\roleQ}}{\roleP}{j \in J}{\mpLab[j]}{\mpD[j]}{\mpQ[j]}{}{\probInterval[j]}{}}{\stEnvi[\stIntC]}$. Set $\stEnvii = \stEnvi[\stIntC] \stEnvComp \stEnv[\stExtC]$. Then $\stEnvii \stEnvMoveAnnotProb{\alpha}{\probInterval[k]} \stEnvi$ by \Cref{subredbranchinvexp}, \Cref{subredsafeexp}, \Cref{subredmoveexp} and $p_k \in \probInterval[k]$ by \Cref{subredsel1invexp}. We have already shown $\stPJudge{\mpEnv}{\mpP}{\stEnvi}$ in \Cref{subrednewenvexp}.

    \item Case \inferrule{\iruleMPRedCall}: 
          $P = \mpDef{\mpX}{x_1,.\;.\;,x_n,y_1,.\;.\;,y_m}{\mpQ[1]}
          {\mpR \mpPar \mpQ[2]}$ and \\
          $P' = \mpDef{\mpX}{x_1,.\;.\;,x_n,y_1,.\;.\;,y_m}{\mpQ[1]}
          {\mpRi
           \mpPar \mpQ[2]}$ where \\
           $\mpR = \mpCall{\mpX}{\mpV[1],.\;.\;,\mpV[n],\mpChanRole{\mpS[1]}{\roleP[1]},.\;.\;,\mpChanRole{\mpS[m]}{\roleP[m]}}$ and \\
          $\mpRi = \mpQ[1] \subst{\mpFmt{x_1}}{\mpV[1]} \dots \subst{\mpFmt{x_n}}{\mpV[n]} 
              \subst{\mpFmt{y_1}}{\mpChanRole{\mpS[1]}{\roleP[1]}} \dots \subst{\mpFmt{y_m}}{\mpChanRole{\mpS[m]}{\roleP[m]}}$ \\
        Let $\mpEnvi = \mpEnv \mpEnvComp \mpEnvMap{\mpX}{\procXargslist}$
        \begin{adjustwidth}{-15pt}{-15pt}
         \begin{align}
          &\inference[\iruleMPDef]{%
            \begin{array}{l}
              \stPJudge{
                \mpEnvi \mpEnvComp
                \stEnvMap{x_1}{\tyGround[1]}, .\;.\;, \stEnvMap{x_1}{\tyGround[n]}
              }{
                \mpQ[1]
              }{
                \stEnvMap{y_1}{\stT[1]}
                \stEnvComp .\;.\; \stEnvComp
                \stEnvMap{y_m}{\tyT[m]}
              }
              \\
              \stPJudge{
                \mpEnvi 
              }{
                \mpCall{\mpX}{\mpV[1],.\;.\;,\mpV[n],\mpChanRole{\mpS[1]}{\roleP[1]},.\;.\;,\mpChanRole{\mpS[m]}{\roleP[m]}} \mpPar \mpQ[2]
              }{
                  \stEnv
              }
            \end{array} \vspace{1mm}
          }{%
            \stPJudge{\mpEnv}{
              \mpDef{\mpX}{
                  x_1,.\;.\;,x_n,
                  y_1,.\;.\;,y_m
              }{
              \mpQ[1]}{\mpR \mpPar \mpQ[2]}
              }{
                  \stEnv
              }
          } & \text{\footnotesize (by inversion of $\inferrule{\iruleMPDef}$)}
          \\[5mm]
          &\label{subredcallparinv}
          \begin{array}{l}
            \stEnv = \stEnv[1] \stEnvComp \stEnv[2]
            \text{ such that}
            \\[1mm] \quad
            \inference[\iruleMPPar]{%
              \begin{array}{l}
                \stPJudge{
                \mpEnvi
              }{
                \mpR
              }{
                  \stEnv[1]
              }
              \\
              \stPJudge{
                \mpEnvi 
              }{
                \mpQ[2]
              }{
                  \stEnv[2]
              }
              \end{array} \vspace{1mm}
            }{
              \stPJudge{
                \mpEnvi 
              }{
                \mpR \mpPar \mpQ[2]
              }{
                  \stEnv
              } 
            }
            \end{array} & \text{\footnotesize (by inversion of $ \inferrule{\iruleMPPar}$)}
            \\[5mm]
            &\label{subredcallinv}
            \begin{array}{l}
             \stEnv[1] = \stEnv[3] \stEnvComp \stEnvMap{\mpChanRole{\mpS}{\roleP[1]}}{\tyT[1]}, .\;.\;, \stEnvMap{\mpChanRole{\mpS}{\roleP[m]}}{\tyT[m]} 
              \text{ such that} \quad%
              \\[1mm] 
              \inference[\iruleMPCall]{%
                \mpEnv \vdash \mpEnvMap{\mpV[1]}{\tyGround[1]},.\;.\;,\mpEnvMap{\mpV[n]}{\tyGround[n]} \quad \forall c \in \dom{\stEnv[3]} : \stEnvApp{\stEnv}{\mpC} = \hpNil
              }{
                \stPJudge{
                \mpEnvi
              }{
                \mpR
              }{
                  \stEnv[3] \stEnvComp \stEnvMap{\mpChanRole{\mpS}{\roleP[1]}}{\tyT[1]}, .\;.\;, \stEnvMap{\mpChanRole{\mpS}{\roleP[m]}}{\tyT[m]} 
              } 
              } 
            \end{array}
              & \text{\footnotesize (by inversion of $\inferrule{\iruleMPCall}$)}
            \\[5mm]
            &\label{subredcallinv2}
            \stEnv = \stEnv[3] \stEnvComp \stEnvMap{\mpChanRole{\mpS}{\roleP[1]}}{\tyT[1]}, .\;.\;, \stEnvMap{\mpChanRole{\mpS}{\roleP[m]}}{\tyT[m]} \stEnvComp \stEnv[2] & \text{\footnotesize (by \eqref{subredcallparinv} and \eqref{subredcallinv})} \\[5mm]
            &\label{subredcallq1subst}
            \begin{array}{l}
                \mpEnvi \vdash \mpQ[1]\subst{x_1}{\mpV[1]} .\;.\; \subst{x_n}{\mpV[n]} .\;.\; \subst{y_1}{\mpChanRole{\mpS}{\roleP[1]}} .\;.\; \subst{y_m}{\mpChanRole{\mpS}{\roleP[m]}} \\
                \phantom{{}\mpEnvi \vdash{}} \mathrel{\triangleright} \stEnvMap{\mpChanRole{\mpS}{\roleP[1]}}{\tyT[1]} .\;.\; \stEnvMap{\mpChanRole{\mpS}{\roleP[m]}}{\tyT[m]} 
            \end{array} & \text{\footnotesize (by \Cref{lem-sub} and (\textcolor{blue}{B.8}))} 
        \end{align}
      \end{adjustwidth}
        We can now use $\stEnv$ to type $\mpPi$: \\
\centerline{\( 
          \inference[\iruleMPDef]{
            \begin{array}{lr}
              \stPJudge{\mpEnvi}{\mpQ[1]\subst{x_1}{\mpV[1]} .\;.\; \subst{x_n}{\mpV[n]} .\;.\; \subst{y_1}{\mpChanRole{\mpS}{\roleP[1]}} .\;.\; \subst{y_m}{\mpChanRole{\mpS}{\roleP[m]}} \mpPar \mpQ[2]}{\stEnv} & \text{\footnotesize (by \eqref{subredcallinv}, \eqref{subredcallq1subst}, \eqref{subredcallparinv} $\inferrule{\iruleMPPar}$)} \\
              \stPJudge{\mpEnvi}{\mpQ[1]}{\stEnvMap{y_1}{\tyT[1]} .\;.\; \stEnvMap{y_m}{\tyT[m]}} & \text{\footnotesize (by (\textcolor{blue}{B.8}))}
            \end{array}
          }{
            \stPJudge{\mpEnv}{\mpDef{\mpX}{x_1 .\;.\; x_n, y_1 .\;.\; y_m}{\mpQ[1]}{\mpQ[1]\subst{x_1}{\mpV[1]} .\;.\; \subst{x_n}{\mpV[n]} .\;.\; \subst{y_1}{\mpChanRole{\mpS}{\roleP[1]}} .\;.\; \subst{y_m}{\mpChanRole{\mpS}{\roleP[m]}} \mpPar \mpQ[2]}}{\stEnv}
          }\)}
        
    We have $\mpP \mpMoveLabelProb{}{1} \mpPi$ and $\stPJudge{\mpEnv}{\mpP}{\stEnv}$. We know $\stEnv \stEnvMoveAnnotProb{}{[1,1]} \stEnv$ and we have shown $\stPJudge{\mpEnv}{\mpPi}{\stEnv}$. The second claim is satisfied trivially as $1 \in [1,1]$.

    Cases $\inferrule{\iruleMPRedCongr}$, $\inferrule{\iruleMPIfTrue}$ and $\inferrule{\iruleMPIfFalse}$ follow immediately from the inductive hypothesis, while $\inferrule{\iruleMPErrLabel}$ is vacuously true.

    \end{proof}

\chapter{\label{app:sess-inv}Session Fidelity Proof}
\begin{lemma}[Typing inversion]
  \label{lem-ty-inv}
  If $\stPJudge{\mpEnv}{\mpP}{\stEnv}$. Then: \\
  \begin{enumerate}[itemsep=-4pt]
      \item $\mpP = \mpNil$ implies $\stEnvEndP{\stEnv}$.
      \item $\mpP = \mpDef{\mpX}{\mappings{x}{\tyGround}{n} \mpEnvComp \mappings{y}{\tyT}{m}}{\mpQ}{\mpPi}$ implies: 
          \begin{enumerate}[itemsep=-3pt, before=\vspace{-10pt}, after=\vspace{-5pt}]
              \item $\stPJudge{\mpEnv \mpEnvComp \mappings{x}{\tyGround}{n}}{\mpQ}{\mappings{y}{\tyT}{m}}$
              \item $\stPJudge{\mpEnvMap{\mpX}{\tyGround[1] \mpEnvComp \ldots \tyGround[n] \mpEnvComp \tyT[1] \ldots \tyT[m]}}{\mpPi}{\stEnv[0]}$
          \end{enumerate}
      \item $\mpP = \mpCall{\mpX}{\mpE[1], \ldots, \mpE[n], \ldots \mpC[1], \ldots, \mpC[m]}$ implies 
          \begin{enumerate}[itemsep=-3pt, before=\vspace{-10pt}, after=\vspace{-5pt}]
              \item $\mpEnv \vdash \mpEnvMap{\mpX}{\mpE[1], \ldots, \mpE[n], \ldots \mpC[1], \ldots, \mpC[m]}$
              \item $\stEnv[0] = \stEnvi[0] \stEnvComp \stEnv[1] \stEnvComp \ldots \stEnvComp \stEnv[n]$
              \item $\stEnvEndP{\stEnvi[0]}$
              \item $\mpEnv \vdash \mpEnvMap{\mpE}{\tyGround[1]},\ldots,\mpEnvMap{\mpE[n]}{\tyGround[n]}$
              \item $\forall i \in 1 \ldots m: \ \stEnvEntails{\stEnv[i]}{\mpC[i]}{\tyT[i]}$
          \end{enumerate}
      \item $\mpP = \mpRes{\stEnvMap{\mpS}{\stEnvi}}\mpPi$ implies 
          \begin{enumerate}[itemsep=-3pt, before=\vspace{-10pt}, after=\vspace{-5pt}]
              \item $\stPJudge{\mpEnv}{\mpP}{\stEnv[0] \stEnvComp \stEnvi}$
              \item $\predPApp{\stEnvi}$
              \item $\mpS \not\in \stEnv[0]$
              \item $\stEnvi = \{\stEnvMap{\mpChanRole{\mpS}{\roleP}}{\tyS[\roleP]}\}_{\roleP \in I}$
          \end{enumerate}
      \item $\mpP = \mpP[1] \mpPar \mpP[2]$ implies 
          \begin{enumerate}[itemsep=-3pt, before=\vspace{-10pt}, after=\vspace{-5pt}]
              \item $\stEnv[0] = \stEnv[1] \stEnvComp \stEnv[2]$
              \item $\stPJudge{\mpEnv}{\mpP[1]}{\stEnv[1]}$
              \item $\stPJudge{\mpEnv}{\mpP[2]}{\stEnv[2]}$
          \end{enumerate}
      \item $\mpP = \mpPSel{\mpC}{\roleQ}{i \in I}{\mpLab[i]}{\mpD[i]}{\mpP[i]}{}{p_i}$ implies 
          \begin{enumerate}[=-3pt, before=\vspace{-10pt}, after=\vspace{-5pt}]
              \item $\stEnv[0] = \stEnv[1] \stEnvComp \stEnvMap{\mpC}{\stIntPSum{\roleQ}{i \in I}{\probInterval[i]}{\stLab[i]}{\stS[i]}{\stT[i]}}$
              \item for all $i \in I$: 
              \begin{enumerate} 
                  \item If $\stS[i]$ is a basic type $\tyGround$ then $\mpEnvEntails{\mpEnv}{\mpD[i]}{\tyGround}$ and  $\stPJudge{\mpEnv}{\mpP[i]}{\stEnv[1] \stEnvComp \stEnvMap{\mpC}{\tyT[i]}}$
                  \item If $\stS[i]$ is a channel type $\tyT$ then $\stPJudge{\mpEnv}{\mpP[i]}{\stEnv[1] \stEnvComp \stEnvMap{\mpC}{\tyT[i]} \stEnvComp \stEnvMap{\mpD[i]}{\tyT}}$
              \end{enumerate} 
          \end{enumerate}
      \item  $\mpP = \mpBranch{\mpC}{\roleQ}{i \in I}{\mpLab[i]}{y_i}{\mpP[i]}{}$ implies 
      \begin{enumerate}[itemsep=-3pt, before=\vspace{-10pt}, after=\vspace{-5pt}]
          \item $\stEnv[0] = \stEnv[1] \stEnvComp \stEnvMap{\mpC}{\stExtSum{\roleQ}{i \in I}{\stChoice{\stLab[i]}{\tyS[i]} \stSeq \stT[i]}}$
          \item for all $i \in I$:
          \begin{enumerate}[itemsep=-3pt, before=\vspace{-10pt}, after=\vspace{-5pt}]
              \item if $\tyS[i]$ is a basic type $\tyGround$ then $\stPJudge{\mpEnv \mpEnvComp \mpEnvMap{y_i}{\tyGround}}{
                  \mpP[i]
                }{
                  \stEnv[1] \stEnvComp
                  \stEnvMap{\mpC}{\stT[i]}
              }$
              \item  if $\tyS[i]$ is a channel type $\tyT$ then $\stPJudge{\mpEnv}{
                  \mpP[i]
                }{
                  \stEnv[1] \stEnvComp
                  \stEnvMap{y_i}{\tyT} \stEnvComp
                  \stEnvMap{\mpC}{\stT[i]}
              }$
          \end{enumerate}
      \end{enumerate}
  \end{enumerate}
\end{lemma}

\begin{lemma}[Normal Form]
  \label{lem-nf}
  For all processes $P$, $P \equiv \listres{\mpS}{\mpDefAbbrev{\listdef}{\mpP[1] \mpPar \ldots \mpPar \mpP[n]}}$, where each $\mpP[i]$ satisfies the following conditions:
  \begin{enumerate}[itemsep=-3pt, before=\vspace{-10pt}, after=\vspace{-5pt}]
    \item $\mpP[i]$ is a branching process.
    \item $\mpP[i]$ is a selection process.
    \item $\mpP[i]$ is a process call.
    \item $\mpP[i]$ is a conditional statement whose subterms satisfy conditions 1-4.
  \end{enumerate}
\end{lemma}

\begin{proof}
\label{pf-lem-nf}
The proof is by structural induction on $\mpP$. \\
Base Case: $\mpP = \piNil$
\begin{align*}
  \mpP &= \piNil \\
  &\equiv \mpDefAbbrev{\mpDefD}{\piNil} \\
  &\equiv \mpDefAbbrev{\mpDefD}{\piNil} \mpPar \piNil \\
  &\equiv \mpDefAbbrev{\mpDefD}{\piNil} \mpPar \hpRes{\mpS}{\piNil} \\
  &\equiv \hpRes{\mpS}{\mpDefAbbrev{\mpDefD}{\piNil} \mpPar \piNil} \\
  &\equiv \hpRes{\mpS}{\mpDefAbbrev{\mpDefD}{\piNil}} 
\end{align*}

The inductive hypothesis states that the lemma holds for any proper subterm of $\mpP$.

Case: $\mpP = \hpRes{\mpS}{\mpPi}$ holds by the inductive hypothesis:
\begin{align*}
  \mpP &= \hpRes{\mpS}{\mpPi} & \\
  \mpP &= \hpRes{\mpS}{\listres{\mpS}{(\mpDefAbbrev{\listdef}{\listres{\mpS}{\mpP[1] \mpPar \ldots \mpPar \mpP[n]}})}} & (\text{by inductive hypothesis}) \\
  &\equiv \listres{\mpS[1]}{(\mpDefAbbrev{\listdef}{\mpP[1] \mpPar \ldots \mpPar \mpP[n]})} & (\text{where } \widetilde{\mpS[1]} = \{\mpS\} \cup \widetilde{\mpS}) \\
\end{align*}

Case: $\mpP = \mpPSel{\mpC}{\roleQ}{i \in I}{\mpLab[i]}{\mpD[i]}{\mpP[i]}{}{p_i}$
\begin{align*}
  \mpP &= \mpPSel{\mpC}{\roleQ}{i \in I}{\mpLab[i]}{\mpD[i]}{\mpP[i]}{}{p_i} & \\
  &\equiv \mpPSel{\mpC}{\roleQ}{i \in I}{\mpLab[i]}{\mpD[i]}{\mpP[i]}{}{p_i} \mpPar \piNil & \\
  &\equiv \mpPSel{\mpC}{\roleQ}{i \in I}{\mpLab[i]}{\mpD[i]}{\mpP[i]}{}{p_i} \mpPar \hpRes{\mpS}{\piNil} & (\text{for fresh } \mpS) \\
  &\equiv \hpRes{\mpS}{(\mpPSel{\mpC}{\roleQ}{i \in I}{\mpLab[i]}{\mpD[i]}{\mpP[i]}{}{p_i} \mpPar \piNil)} \\
  &\equiv \hpRes{\mpS}{(\mpPSel{\mpC}{\roleQ}{i \in I}{\mpLab[i]}{\mpD[i]}{\mpP[i]}{}{p_i} \mpPar \mpDefAbbrev{\mpDefD}{\piNil})} & (\text{for fresh } \mpDefD) \\
  &\equiv \hpRes{\mpS}{\mpDefAbbrev{\mpDefD}{(\mpPSel{\mpC}{\roleQ}{i \in I}{\mpLab[i]}{\mpD[i]}{\mpP[i]}{}{p_i} \mpPar \piNil)}} & \\
  &\equiv \hpRes{\mpS}{\mpDefAbbrev{\mpDefD}{\mpPSel{\mpC}{\roleQ}{i \in I}{\mpLab[i]}{\mpD[i]}{\mpP[i]}{}{p_i}}} & 
\end{align*}

Case: $\mpP = \mpBranch{\mpC}{\roleQ}{i \in I}{\mpLab[i]}{\mpD[i]}{\mpP[i]}{}$
\begin{align*}
  \mpP &= \mpBranch{\mpC}{\roleQ}{i \in I}{\mpLab[i]}{\mpD[i]}{\mpP[i]}{} & \\
  &\equiv \mpBranch{\mpC}{\roleQ}{i \in I}{\mpLab[i]}{\mpD[i]}{\mpP[i]}{} \mpPar \piNil & \\
  &\equiv \mpBranch{\mpC}{\roleQ}{i \in I}{\mpLab[i]}{\mpD[i]}{\mpP[i]}{} \mpPar \hpRes{\mpS}{\piNil} & (\text{for fresh } \mpS) \\
  &\equiv \hpRes{\mpS}{\mpBranch{\mpC}{\roleQ}{i \in I}{\mpLab[i]}{\mpD[i]}{\mpP[i]}{} \mpPar \piNil} & \\
  &\equiv \hpRes{\mpS}{\mpBranch{\mpC}{\roleQ}{i \in I}{\mpLab[i]}{\mpD[i]}{\mpP[i]}{} \mpPar \mpDefAbbrev{\mpDefD}{\piNil}} & (\text{for fresh } \mpDefD) \\
  &\equiv \hpRes{\mpS}{\mpDefAbbrev{\mpDefD}{\mpBranch{\mpC}{\roleQ}{i \in I}{\mpLab[i]}{\mpD[i]}{\mpP[i]}{} \mpPar \piNil}} & \\
  &\equiv \hpRes{\mpS}{\mpDefAbbrev{\mpDefD}{\mpBranch{\mpC}{\roleQ}{i \in I}{\mpLab[i]}{\mpD[i]}{\mpP[i]}{}}} & 
\end{align*}

Case: $\mpP = \mpDefAbbrev{\mpDefD}{\mpPi}$:
\begin{align*}
  \mpP &= \mpDefAbbrev{\mpDefD}{\listres{\mpS}{\mpDefAbbrev{\listdef}{\mpP[1] \mpPar \ldots \mpPar \mpP[n]}}} & (\text{by inductive hypothesis}) \\
  &= \mpDefAbbrev{\mpDefD}{\listres{\mpSi}{(\mpDefAbbrev{\listdef}{\mpP[1] \mpPar \ldots \mpPar \mpP[n]})\subst{\widetilde{\mpS}}{\widetilde{\mpS}'}}} & (\text{for fresh } \widetilde{\mpS}') \\
  &= \listres{\mpS'}{\mpDefAbbrev{\mpDefD}{(\mpDefAbbrev{\listdef}{\mpP[1] \mpPar \ldots \mpPar \mpP[n]})\subst{\widetilde{\mpS}}{\widetilde{\mpS}'}}} & \\
  &= \listres{\mpS'}{\mpDefAbbrev{\widetilde{\mpDefDi}}{\mpP[1] \mpPar \ldots \mpPar \mpP[n]}\subst{\widetilde{\mpS}}{\widetilde{\mpSi}}} & (\text{where } \widetilde{\mpDefDi} = \mpDefD, \listdef\subst{\widetilde{\mpS}}{\widetilde{\mpSi}}) 
\end{align*}

Case: $\mpP = \mpCallSmall{\mpX}{\widetilde{\mpD}}$ 
\begin{align*}
  \mpP &= \mpCallSmall{\mpX}{\widetilde{\mpD}} & \\
  &\equiv \mpDefAbbrev{\mpDefD}{\mpCallSmall{\mpX}{\widetilde{\mpD}}} & (\text{where } \mpX \not\in \dpv{\mpDefD}) \\
  &\equiv \mpDefAbbrev{\mpDefD}{\piNil \mpPar \mpCallSmall{\mpX}{\widetilde{\mpD}}} & \\
  &\equiv \mpDefAbbrev{\mpDefD}{\hpRes{\mpS}{\piNil} \mpPar \mpCallSmall{\mpX}{\widetilde{\mpD}}} & (\text{for fresh } \mpS) \\
  &\equiv \mpDefAbbrev{\mpDefD}{\hpRes{\mpS}{(\piNil \mpPar \mpCallSmall{\mpX}{\widetilde{\mpD}})}} & \\
  &\equiv \hpRes{\mpS}{\mpDefAbbrev{\mpDefD}{(\piNil \mpPar \mpCallSmall{\mpX}{\widetilde{\mpD}})}} & \\
  &\equiv \hpRes{\mpS}{\mpDefAbbrev{\mpDefD}{\mpCallSmall{\mpX}{\widetilde{\mpD}}}} & 
\end{align*}

Case: $\mpP = \mpIf{\mpE}{\mpP}{\mpQ}$:

\begin{align*}
  \mpP &= \mpIf{\mpE}{\mpP}{\mpQ} & \\
  &\equiv \mpIf{\mpE}{\mpP}{\mpQ} \mpPar \piNil \\
  &\equiv \mpIf{\mpE}{\mpP}{\mpQ} \mpPar \mpDefAbbrev{\mpDefD}{\piNil} & (\text{for fresh } \mpDefD) & \\
  &\equiv \mpDefAbbrev{\mpDefD}{(\mpIf{\mpE}{\mpP}{\mpQ} \mpPar {\piNil})}  & \\
  &\equiv \mpDefAbbrev{\mpDefD}{(\mpIf{\mpE}{\mpP}{\mpQ} \mpPar \hpRes{\mpS}{\piNil})} & (\text{for fresh } \mpS) \\
  &\equiv \mpDefAbbrev{\mpDefD}{\hpRes{\mpS}{\mpIf{\mpE}{\mpP}{\mpQ} \mpPar \piNil}} & \\
  &\equiv \hpRes{\mpS}{\mpDefAbbrev{\mpDefD}{\mpIf{\mpE}{\mpP}{\mpQ} \mpPar \piNil}} & \\
  &\equiv \hpRes{\mpS}{\mpDefAbbrev{\mpDefD}{\mpIf{\mpE}{\mpP}{\mpQ}}} &  
\end{align*}

Case: $\mpP = \mpP \mpPar \mpQ$:

\begin{align*}
  \mpP &= \begin{array}{l}
    \listres{\mpS[p]}{(\mpDefAbbrev{\listdefArg{p}}{\mpP[1] \mpPar \ldots \mpPar \mpP[n]})}  \\
    \ \mpPar \ \listres{\mpS[q]}{(\mpDefAbbrev{\listdefArg{q}}{\mpQ[1] \mpPar \ldots \mpPar \mpQ[n]})}
  \end{array}
   & \\[5mm]
  &\equiv \begin{array}{l}
    \listres{\mpS[p]}{(\mpDefAbbrev{\listdefArg{p}}{\mpP[1] \mpPar \ldots \mpPar \mpP[n]})} \\
    \ \mpPar \ \listres{\mpSi[q]}{(\mpDefAbbrev{\listdefArg{q}}{\mpQ[1] \mpPar \ldots \mpPar \mpQ[n]})\subst{\mpS[q]}{\mpSi[q]}} 
  \end{array}
  & (\text{for fresh $\mpSi[q]$}) \\[5mm]
  &\equiv \begin{array}{l}
    \listres{\mpS[p]}{\listres{\mpSi[q]}{\mpDefAbbrev{\listdefArg{p}}{\mpP[1] \ \mpPar \ \ldots \mpPar \mpP[n]}}} \\
    \ \mpPar \ (\mpDefAbbrev{\listdefArg{q}}{\mpQ[1] \mpPar \ldots \mpPar \mpQ[n]})\subst{\mpS[q]}{\mpSi[q]}
  \end{array}
   & \\[5mm]
  &\equiv \begin{array}{l}
    \listres{\mpS[p]}{\listres{\mpSi[q]}{\mpDefAbbrev{\listdefArg{p}}{\mpP[1] \mpPar \ldots \mpPar \mpP[n]}}} \\
    \ \mpPar \ (\mpDefAbbrev{\widetilde{\mpDefDi_{q}}}{\mpQ[1] \mpPar \ldots \mpPar \mpQ[n]})\subst{\mpS[q]}{\mpSi[q]}\subst{\listdefArg{q}}{\widetilde{\mpDefDi_{q}}} 
  \end{array} & (\text{for fresh $\widetilde{\mpDefDi_{q}}$}) \\[5mm]
  &\equiv \begin{array}{l}
  \listres{\mpS[p]}{\listres{\mpSi[q]}{\mpDefAbbrev{\widetilde{\mpDefD_{pq}}}{\mpP[1] \mpPar \ldots \mpPar \mpP[n]}}} \\
  \ \mpPar \ (\mpQ[1] \mpPar \ldots \mpPar \mpQ[n])\subst{\mpS[q]}{\mpSi[q]}\subst{\listdefArg{q}}{\widetilde{\mpDefDi_{q}}}
  \end{array} & (\widetilde{\mpDefD_{pq}} = \listdefArg{p}, \widetilde{\mpDefDi_{q}}) \\[5mm]
  &\equiv \begin{array}{l}
    \listres{\mpS[pq]}{\mpDefAbbrev{\widetilde{\mpDefD_{pq}}}{\mpP[1] \mpPar \ldots \mpPar \mpP[n]}} \\
    \ \mpPar \ (\mpQ[1] \mpPar \ldots \mpPar \mpQ[n])\subst{\mpS[q]}{\mpSi[q]}\subst{\listdefArg{q}}{\widetilde{\mpDefDi_{q}}}
  \end{array} & (\text{where } \widetilde{\mpS[pq]} = \widetilde{\mpS[p]}, \widetilde{\mpS[q]})
\end{align*}
\end{proof}

\begin{lemma}
  \label{lem-subend}
  For all $\tyS$, $\tyS \stSubN \stEnd$ iff $\stEnd \stSubN \tyS$.
\end{lemma}

\begin{proof}
  \begin{align*}
  &\phantom{\Leftrightarrow{}} \ \tyS \stSubN \stEnd & \\
  &\Leftrightarrow \exists \tySi: \tyS = \narrowType{\tySi} \land \tySi \stSubP \stEnd & (\text{\Cref{def:subtypingN}}) \\
  &\Leftrightarrow \tySi = \stEnd & (\text{Def. \ref{def:subtypingP}}) \\
  &\Leftrightarrow \tyS = \narrowType{\stEnd} & (\text{Def. \ref{def:narrowType}}) \\
  &\Leftrightarrow \tyS = \stEnd & \\
  &\Leftrightarrow \stEnd = \narrowType{\tyS} \text{ and } \stEnd \stSubP \tyS & (\text{Def. \ref{def:narrowType} and \ref{def:subtypingP}}) \\ 
  &\Leftrightarrow \stEnd \stSubN \tyS & (\text{Def. \ref{def:narrowType}}) \\ 
  \end{align*}
\end{proof}

\begin{lemma}
  \label{lem:fc-typed}
  Assume $\stPJudge{\mpEnv}{\mpP}{\stEnv}$. Then: 
  \begin{enumerate}
      \item \label{fcsubset} $\fc{\mpP} \subseteq \dom{\stEnv}$. 
      \item  \label{fcend} $\forall \mpC \in (\dom{\stEnv} \setminus \fc{\mpP}): \stEnvApp{\stEnv}{\mpC} \stSubN \stEnd$.
      \item \label{fpv} $\fpv{\mpP} \subseteq \dom{\mpEnv}$.
  \end{enumerate}
\end{lemma}

\begin{proof}
  By induction on typing derivation of $\stPJudge{\mpEnv}{\mpP}{\stEnv}$: \\
  Case $\inferrule{\iruleMPNil}$: \\
  $\mpP = \piNil \Rightarrow \fc{\mpP} = \emptyset = \fpv{\mpP}$, thus \Cref{fcsubset} and \Cref{fpv} are satisfied trivially. \Cref{fcend} is satisfied by inversion of $\inferrule{\iruleMPNil}$. \\
  Case $\inferrule{\iruleMPPar}$: \\
  \begin{align*}
      &\begin{array}{l}
          \mpP = \mpP[1] \mpPar \mpP[2] \\
          \stEnv = \stEnv[1] \stEnvComp \stEnv[2] \\
          \stPJudge{\mpEnv}{\mpP[i]}{\stEnv[i]} \ i \in \{1,2\}      
      \end{array} & (\text{inversion of } \inferrule{\iruleMPPar}) \\[5mm]
      &\fc{\mpP[i]} \subseteq \dom{\stEnv[i]} \ i \in \{1,2\} & (\text{inductive hypothesis}) \\
      &\forall \mpC \in (\dom{\stEnv[i]} \setminus \fc{\mpP[i]}): \stEnvApp{\stEnv[i]}{\mpC} \stSubN \stEnd & (\text{inductive hypothesis}) \\
      &\forall \fpv{\mpP[i]} \subseteq \dom{\mpEnv} & (\text{inductive hypothesis}) \\
  \end{align*}

  \begin{enumerate}
      \item $\fc{P} = (\fc{\mpP[1]} \cup \fc{\mpP[2]}) \subseteq (\dom{\stEnv[1]} \cup \dom{\stEnv[2]}) = \dom{\stEnv}$.
      \item  if $\mpC \in \dom{\stEnv} \setminus \fc{P}$, then $\mpC \in \dom{\stEnv[1]}$ or $\mpC \in \dom{\stEnv[2]}$, and $\mpC \not\in \fc{P[i]}$ for $i \in \{1,2\}$. Thus, $\mpC \in (\dom{\stEnv[i]} \setminus \fc{\mpP[i]})$ for $i$ = 1 or 2. In either case we get $\stEnvApp{\stEnv}{\mpC} \stSub \stEnd$.
      \item $\fpv{\mpP} = \fpv{\mpP[1]} \cup \fpv{\mpP[2]} \subseteq \dom{\mpEnv}$.
  \end{enumerate}

  Case $\inferrule{\iruleMPCall}$: \\
  \begin{align*}
      &\begin{array}{l}
          \mpP = \mpCall{\mpX}{\mpE[1],\ldots,\mpE[n],\mpC[1],\ldots,\mpC[m]} \\
          \stEnv = \stEnv[0] \stEnvComp \mappings{\mpC}{\tyT}{m} \\
          \stEnvEndP{\stEnv[0]} \\
          \mpEnv = \mpEnv[0] \mpEnvComp \mpEnvMap{X}{\tyGround[1],\ldots,\tyGround[n],\tyT[1],\ldots,\tyT[m]} \\
          \mpEnv[0] \vdash \mappings{\mpE}{\tyGround}{n}
      \end{array} & (\text{inversion of } \inferrule{\iruleMPCall}) \\
  \end{align*}

  \begin{enumerate}
      \item $\fc{\mpP} = \{\mpC[i] \ | \ 1 \leq i \leq m\}$ and $\dom{\stEnv}$ = $\dom{\stEnv[0]} \cup \{\mpC[i] \ | \ 1 \leq i \leq m\}$. Thus, $\fc{\mpP} \subseteq \dom{\stEnv}$.
      \item $\dom{\stEnv} \setminus \fc{\mpP} = \dom{\stEnv} \setminus \{\mpC[i] \ | \ 1 \leq i \leq m\} = \dom{\stEnv[0]}$. For any channel, $\mpC \in \dom{\stEnv} \setminus \fc{\mpP} \Rightarrow \stEnvApp{\stEnv}{\mpC} = \stEnvApp{\stEnv[0]}{\mpC} = \stEnd$.
      \item $\fpv{\mpP} = \mpX$ and $\mpX \in \dom{\mpEnv}$ by inductive hypothesis. 
  \end{enumerate}

  Case $\inferrule{\iruleMPDef}$: 
  \begin{align*}
      &\begin{array}{l}
          \mpP = \mpDef{\mpX}{x_1,\ldots,x_n,y_1,\ldots,y_m}{\mpQ[1]}{\mpQ[2]} \\
          \stPJudge{
              \mpEnv \mpEnvComp
              \mpEnvMap{\mpX}{\tyGround[1],\ldots,\tyGround[n], \tyT[1],\ldots,\tyT[m]} \mpEnvComp
              \stEnvMap{x_1}{\tyGround[1]}, \ldots, \stEnvMap{x_1}{\tyGround[n]}
          }{
              \mpQ[1]
          }{
              \stEnvMap{y_1}{\stT[1]}
              \stEnvComp \ldots \stEnvComp
              \stEnvMap{y_m}{\tyT[m]}
          } \\
          \stPJudge{
              \mpEnv \mpEnvComp
              \mpEnvMap{\mpX}{\tyGround[1],\ldots,\tyGround[n], \tyT[1],\ldots,\tyT[m]}
          }{
              \mpQ[2]
          }{
              \stEnv
          }
      \end{array} & (\text{inversion of } \inferrule{\iruleMPDef}) \\
  \end{align*}

  \begin{enumerate}
      \item By the inductive hypothesis, $\fc{\mpQ[1]} \subseteq \{y_i \ | \ 1 \leq i \leq m\}$ and $\fc{\mpQ[2]} \subseteq \dom{\stEnv}$. Thus, $\fc{\mpP}$ = $\fc{\mpQ[2]} \cup (\fc{\mpQ[1]}  \setminus \{y_i \ | \ 1 \leq y \leq m\})$ = $\fc{\mpQ[2]} \subseteq \dom{\stEnv}$.
      \item Take any $\mpC \in \dom{\stEnv} \setminus \fc{\mpP}$. We just saw that $\fc{\mpP}$ = $\fc{\mpQ[2]} \cup (\fc{\mpQ[1]}  \setminus \{y_i \ | \ 1 \leq y \leq m\})$ = $\fc{\mpQ[2]}$. Thus,
      $\mpC \in \dom{\stEnv} \setminus \fc{\mpQ[2]}$ and the result follows from the inductive hypothesis. 
      \item $\fpv{\mpP} = (\fpv{\mpQ[1]} \cup \fpv{\mpQ[2]}) \setminus \{\mpX\}.$ By the inductive hypothesis, $\fpv{\mpQ[i]} \subseteq \subseteq \dom{\mpEnv \mpEnvComp 
      \mpEnvMap{\mpX}{\tyGround[1],\ldots,\tyGround[n], \tyT[1],\ldots,\tyT[m]}}$ for each $i \in \{1,2\}$. Thus, $\fpv{\mpP} \subseteq \dom{\mpEnv}$. 
  \end{enumerate}

  The other cases are similar.
  
\end{proof}

\begin{lemma}
\label{twotypingenvs}
If $\stPJudge{\mpEnv}{\mpP}{\stEnv}$ and $\stPJudge{\mpEnv}{\mpP}{\stEnvi}$, then 
\begin{enumerate}
  \item \label{domintersection} $\forall \mpC \in \dom{\stEnv} \cap \dom{\stEnvi}$: $\stEnvApp{\stEnv}{\mpC} = \stEnd$ iff $\stEnvApp{\stEnvi}{\mpC} = \stEnd$
  \item \label{complement1} $\forall \mpC \in \dom{\stEnv} \setminus \dom{\stEnvi}: \stEnvApp{\stEnv}{\mpC} \stSubN \stEnd$
  \item \label{complement2} $\forall \mpC \in \dom{\stEnvi} \setminus \dom{\stEnv}: \stEnvApp{\stEnvi}{\mpC} \stSubN \stEnd$
\end{enumerate}
\end{lemma}

\begin{proof}
  By rule induction on the derivation of $\stPJudge{\mpEnv}{\mpP}{\stEnv}$. We only prove \Cref{domintersection} and \Cref{complement1}, as case \Cref{complement2} is symmetric. Note that here we work with $\stEnvi$ modulo unfolding, i.e., in each case we \emph{may} obtain the shape of $\unfoldN{n}{\stEnvi}$ instead of $\stEnvi$, but this is okay because unfolding does not affect the $\stEnd$ type, which is what we are dealing with here. 

  Case $\inferrule{\iruleMPNil}$: \\
  By inversion of $\inferrule{\iruleMPNil}$, we have $\mpP = \piNil$, $\stEnvEndP{\stEnv}$ and $\stEnvEndP{\stEnvi}$. Thus, $\stEnvApp{\stEnv}{\mpC}$ = $\stEnd$ for all $\mpC \in \dom{\stEnv}$ and $\stEnvApp{\stEnvi}{\mpC}$ = $\stEnd$ for all $\mpC \in \dom{\stEnv}$. All items hold because $\stEnd \stSubN \stEnd$. \\
  Case $\inferrule{\iruleMPPar}$: 
  \begin{align*}
      &\begin{array}{l}
          \mpP = \mpP[1] \mpPar \mpP[2] \\
          \stEnv = \stEnv[1] \stEnvComp \stEnv[2] \\
          \stPJudge{\mpEnv}{\mpP[i]}{\stEnv[i]} \text{ for } i \in \{1,2\}      
      \end{array} & (\text{inversion of } \inferrule{\iruleMPPar}) \\[3ex]
      &\begin{array}{l}
          \stEnvi = \stEnvi[1] \stEnvComp \stEnvi[2] \\
          \stPJudge{\mpEnv}{\mpP[i]}{\stEnvi[i]} \text{ for } i \in \{1,2\}      
      \end{array} & (\text{inversion of } \inferrule{\iruleMPPar}) \\[3ex]
      &\begin{array}{l}
          \text{for } i \in \{1,2\} \\
          \forall \mpC \in \dom{\stEnv[i]} \cap \dom{\stEnvi[i]}: \stEnvApp{\stEnv[i]}{\mpC} \stSubN \stEnvApp{\stEnvi[i]}{\mpC}$ or $\stEnvApp{\stEnvi[i]}{\mpC} \stSubN \stEnvApp{\stEnv[i]}{\mpC} \\
          \forall \mpC \in \dom{\stEnv[i]} \setminus \dom{\stEnvi[i]}: \stEnvApp{\stEnv[i]}{\mpC} \stSubN \stEnd 
      \end{array} & (\text{by inductive hypothesis}) \\[3ex]
  \end{align*}

  Take $\mpC \in \dom{\stEnv} \cap \dom{\stEnvi}$. If $\mpC \in \dom{\stEnv[i]} \cap \dom{\stEnvi[i]}$ for $i$ = 1 or 2, then the result follows from the inductive hypothesis. Otherwise, $\mpC \in \dom{\stEnv[i]} \setminus \dom{\stEnvi[i]}$ (for $i$ = 1 or 2). Then, $\stEnvApp{\stEnv[i]}{\mpC} \stSubN \stEnd$. Thus, $\stEnvApp{\stEnv}{\mpC} = \stEnd \stSubN \stEnvApp{\stEnvi}{\mpC}$. \\ 
  Now take $\mpC \in \dom{\stEnv} \setminus \dom{\stEnvi}$. We must have $\mpC \in \dom{\stEnv[i]} \setminus \dom{\stEnvi[i]}$ for $i$ = 1 or 2. The result follows from the inductive hypothesis. \\

  Case $\inferrule{\iruleMPCall}$: 
  \begin{align*}
      &\begin{array}{l}
          \mpP = \mpCall{\mpX}{\mpE[1],\ldots,\mpE[n],\mpC[1],\ldots,\mpC[m]} \\
          \stEnv = \stEnv[0] \stEnvComp \mappings{\mpC}{\tyT}{m} \\
          \stEnvEndP{\stEnv[0]} \\
          \mpEnv = \mpEnv[0] \mpEnvComp \mpEnvMap{X}{\tyGround[1],\ldots,\tyGround[n],\tyT[1],\ldots,\tyT[m]} \\
          \mpEnv[0] \vdash \mappings{\mpE}{\tyGround}{n}
      \end{array} & (\text{inversion of } \inferrule{\iruleMPCall}) \\[4mm]
      &\begin{array}{l}
          \stEnvi = \stEnvi[0] \stEnvComp \mappings{\mpC}{\tyTi}{m} \\
          \stEnvEndP{\stEnvi[0]} \\
          \mpEnv = \mpEnvi[0] \mpEnvComp \mpEnvMap{X}{\tyGroundi[1],\ldots,\tyGroundi[n],\tyTi[1],\ldots,\tyTi[m]} \\
          \mpEnv[0] \vdash \mappings{\mpE}{\tyGroundi}{n}
      \end{array} & (\text{by \Cref{lem-ty-inv}}) 
  \end{align*}

  Since $\mpEnv$ remains the same, we have $\tyTi[i]$ = $\tyT[i]$, for $i \in 1 \ldots m$ and $\tyGroundi[i]$ = $\tyGround[i]$, for $i \in 1 \ldots n$. 
  \begin{enumerate}
      \item For any $\mpC \in \dom{\stEnv} \cap \dom{\stEnvi}$, either $\mpC = \mpC[i]$ for some $i \in 1 \ldots m$ or $\mpC \in \dom{\stEnv[0]}$ and $\mpC \in \dom{\stEnvi[0]}$. In the first case, $\stEnvApp{\stEnv}{\mpC[i]} = \tyT = \stEnvApp{\stEnvi}{\mpC[i]}$. In the second case, $\stEnvApp{\stEnv}{\mpC} = \stEnd = \stEnvApp{\stEnvi}{\mpC}$. 
      \item If $\mpC \in \dom{\stEnv} \setminus \dom{\stEnvi}$, then $\mpC \neq \mpC[i]$ for any $i \in 1 \ldots m$. Thus, $\mpC \in \stEnv[0] \Rightarrow \stEnvApp{\stEnv}{\mpC} = \stEnd \stSub \stEnd$.  
  \end{enumerate}

  Case $\inferrule{\iruleMPDef}$: 
  \begin{align*}
      &\begin{array}{l}
          \mpP = \mpDef{\mpX}{x_1,\ldots,x_n,y_1,\ldots,y_m}{\mpQ[1]}{\mpQ[2]} \\
          \stPJudge{
              \mpEnv \mpEnvComp
              \mpEnvMap{\mpX}{\tyGround[1],\ldots,\tyGround[n], \tyT[1],\ldots,\tyT[m]} \mpEnvComp
              \stEnvMap{x_1}{\tyGround[1]}, \ldots, \stEnvMap{x_1}{\tyGround[n]}
          }{
              \mpQ[1]
          }{
              \stEnvMap{y_1}{\stT[1]}
              \stEnvComp \ldots \stEnvComp
              \stEnvMap{y_m}{\tyT[m]}
          } \\
          \stPJudge{
              \mpEnv \mpEnvComp
              \mpEnvMap{\mpX}{\tyGround[1],\ldots,\tyGround[n], \tyT[1],\ldots,\tyT[m]}
          }{
              \mpQ[2]
          }{
              \stEnv
          }
      \end{array} & (\text{inversion of } \inferrule{\iruleMPDef}) \\[4mm]
      &\begin{array}{l}
          \stPJudge{
              \mpEnv \mpEnvComp
              \mpEnvMap{\mpX}{\tyGroundi[1],\ldots,\tyGroundi[n], \tyTi[1],\ldots,\tyTi[m]} \mpEnvComp
              \stEnvMap{x_1}{\tyGroundi[1]}, \ldots, \stEnvMap{x_1}{\tyGroundi[n]}
          }{
              \mpQ[1]
          }{
              \stEnvMap{y_1}{\stTi[1]}
              \stEnvComp \ldots \stEnvComp
              \stEnvMap{y_m}{\tyTi[m]}
          } \\
          \stPJudge{
              \mpEnv \mpEnvComp
              \mpEnvMap{\mpX}{\tyGroundi[1],\ldots,\tyGroundi[n], \tyTi[1],\ldots,\tyTi[m]}
          }{
              \mpQ[2]
          }{
              \stEnvi
          }
      \end{array} & (\text{by \Cref{lem-ty-inv}}) 
  \end{align*}

  As in the last case, we have $\tyTi[i]$ = $\tyT[i]$, for $i \in 1 \ldots m$ and $\tyGroundi[i]$ = $\tyGround[i]$, for $i \in 1 \ldots n$ because $\mpEnv$ is constant.

  The inductive hypothesis proves the thesis.

  Case $\inferrule{\iruleMPCond}$:
  \begin{align*}
      &\begin{array}{l}
          \mpP = \mpIf{\mpE}{\mpQ[1]}{\mpQ[2]} \\
          \stPJudge{\mpEnv }{\mpQ[1]}{\stEnv} \\
          \stPJudge{\mpEnv }{\mpQ[2]}{\stEnv}
      \end{array} & (\text{inversion of } \inferrule{\iruleMPCond}) \\[4mm]
      &\begin{array}{l}
          \stPJudge{\mpEnv }{\mpQ[1]}{\stEnvi} \\
          \stPJudge{\mpEnv}{\mpQ[2]}{\stEnvi}
      \end{array} & (\text{by \Cref{lem-ty-inv}}) 
  \end{align*}

  The inductive hypothesis proves the thesis.

  Case $\inferrule{\iruleMPBranch}$: 
  \begin{align*}
      &\begin{array}{lc}
          \mpP = \mpBranch{\mpC}{\roleQ}{i \in I}{\stLab[i]}{y_i}{\mpP[i]}{} & \\
          \stEnv = \stEnv[0] \stEnvComp \stEnvMap{\mpC}{\stExtSum{\roleQ}{i \in K}{\stChoice{\stLab[i]}{\tyS[i]} \stSeq \stT[i]}} \\ 
          K \subseteq I \\
          \stPJudge{\mpEnv \mpEnvComp \mpEnvMap{y_i}{\tyGround}}{\mpP[i]}{\stEnv[0] \stEnvComp \stEnvMap{\mpC[i]}{\tyT[i]}} & \text{if } \tyS[i] = \tyGround \\
          \stPJudge{\mpEnv}{\mpP[i]}{\stEnv[0] \stEnvComp \stEnvMap{y_i}{\tyT} \stEnvComp \stEnvMap{\mpC[i]}{\tyT[i]}} & \text{if } \tyS[i] = \tyT 
      \end{array} & (\text{inversion of } \inferrule{\iruleMPBranch}) \\[4mm]
      &\begin{array}{lc}
          \stEnvi = \stEnvi[0] \stEnvComp \stEnvMap{\mpC}{\stExtSum{\roleQ}{j \in J}{\stChoice{\stLab[i]}{\tySi[i]} \stSeq \stTi[i]}} \\ 
          J \subseteq I \\
          \stPJudge{\mpEnv \mpEnvComp \mpEnvMap{y_i}{\tyGround}}{\mpP[i]}{\stEnvi[0] \stEnvComp \stEnvMap{\mpC[i]}{\tyTi[i]}} & \text{if } \tySi[i] = \tyGround \\
          \stPJudge{\mpEnv}{\mpP[i]}{\stEnvi[0] \stEnvComp \stEnvMap{y_i}{\tyT} \stEnvComp \stEnvMap{\mpC[i]}{\tyTi[i]}} & \text{if } \tySi[i] = \tyT 
      \end{array} & (\text{by \Cref{lem-ty-inv}}) 
  \end{align*}

  For each $i$, there are 4 cases to consider.

  \textbf{Case 1}: $\tyS[i]$ and $\tySi[i]$ are both basic types. \\
  From the inductive hypothesis, we get: \\
  $\forall \mpC \in (\dom{\stEnv[0]} \cup \{\mpC[i]\}) \cap (\dom{\stEnvi[0]} \cup \{\mpC[i]\}): \stEnvApp{\stEnv[0]}{\mpC} = \stEnd \text{ iff } \stEnvApp{\stEnvi[0]}{\mpC} = \stEnd$ \\
  $\forall \mpC \in (\dom{\stEnv[0]} \cup \{\mpC[i]\}) \setminus (\dom{\stEnvi[0]} \cup \{\mpC[i]\}) : \stEnvApp{\stEnv}{\mpC} \stSubN \stEnd$

  \textbf{Case 2}: $\tyS[i]$ and $\tySi[i]$ are both channel types (Symmetric to case 1).

  \textbf{Case 3}: $\tyS[i]$ is a basic type and $\tySi[i]$ is a channel type. \\
  From the inductive hypothesis, we get: \\
  $\forall \mpC \in (\dom{\stEnv[0]} \cup \{\mpC[i]\}) \cap (\dom{\stEnvi[0]} \cup \{\mpC[i]\} \cup \{y_i\}): \stEnvApp{\stEnv[0]}{\mpC} = \stEnd \text{ iff } \stEnvApp{\stEnvi[0]}{\mpC} = \stEnd$ \\
  $\forall \mpC \in (\dom{\stEnv[0]} \cup \{\mpC[i]\}) \setminus (\dom{\stEnvi[0]} \cup \{\mpC[i]\} \cup \{y_i\}) : \stEnvApp{\stEnv}{\mpC} \stSubN \stEnd$

  \textbf{Case 4}: $\tyS[i]$ is a channel type and $\tySi[i]$ is a basic type. (Symmetric to case 4).

  In all 4 cases we get: 
  \begin{align}
  &\label{ih1intdom} \forall \mpC \in \dom{\stEnv[0]} \cap \dom{\stEnvi[0]}: \stEnvApp{\stEnv[0]}{\mpC} = \stEnd \text{ iff } \stEnvApp{\stEnvi[0]}{\mpC} = \stEnd \\
  &\label{ih2intdom} \forall \mpC \in \dom{\stEnv[0]} \setminus \dom{\stEnvi[0]}: \stEnvApp{\stEnv}{\mpC} \stSub \stEnd.
  \end{align}
  
  Now take $\mpCi \in \dom{\stEnv} \cap \dom{\stEnvi}$. By inspection of $\stEnv$ and $\stEnvi$, either $\mpCi \in \dom{\stEnv[0]} \cap \dom{\stEnvi[0]}$, in which case the result follows from \Cref{ih1intdom}, or $\mpCi = \mpC$. In the latter case, both $\stEnvApp{\stEnv}{\mpC}$ and $\stEnvApp{\stEnvi}{\mpC}$ are branching types (i.e. not end-typed), and we are done. 
  
  Now take $\mpCi \in \dom{\stEnv} \setminus \dom{\stEnvi}$. Again, by inspection of $\stEnv$ and $\stEnvi$, we must have $\mpCi \in \dom{\stEnv[0]} \setminus \dom{\stEnvi[0]}$, and the result follows from \Cref{ih2intdom}.

  The other cases are similar.
  
\end{proof}

\begin{lemma}
  Assume $\stPJudge{\mpEnv}{\mpP}{\stEnv}$ and $\stPJudge{\mpEnv}{\mpP}{\stEnvi}$. If $\mpP$ only plays role $\roleP$ in $\mpS$, by $\stEnv$, $\mpP$ only plays role $\roleP$ in $\mpS$, by $\stEnvi$. 
\end{lemma}

\begin{proof}
  Assume $\mpP$ only plays role $\roleP$ in $\mpS$, by $\stEnv$. We need to show:
  \begin{enumerate}
      \item \label{item-guardef}  $\mpP$ has guarded definitions. 
      \item \label{item-fvP} $\fv{\mpP} = \emptyset$.
      \item \label{item-allend} $\stEnvi = \stEnvi[0] \stEnvComp \stEnvMap{\mpChanRole{\mpS}{\roleP}}{\tySi}$, with $\stEnvEndP{\stEnvi[0]}$ and $\tySi \not\stSubN \stEnd$. 
      \item \label{item-resend} In all subterms of $\mpP$ of the form $\mpRes{\mpEnvMap{\mpSi}{\stEnvii}}{\mpPi}$, we have $\stEnvii$ = $\stEnvMap{\mpChanRole{\mpSi}{\rolePi}}{\stEnd}$ for some $\rolePi$.
  \end{enumerate}
  \Cref{item-guardef}, \Cref{item-resend} and \Cref{item-fvP}  do not depend on $\stEnvi$. \Cref{item-guardef} and \Cref{item-resend} are about the structure of $\mpP$, while \Cref{item-fvP} depends on $\mpEnv$. We need only prove \Cref{item-allend}. Let $\stEnv = \stEnv[0] \stEnvComp \stEnvMap{\mpChanRole{\mpS}{\roleP}}{\tyS}$, where $\stEnvEndP{\stEnv[0]}$ and $\tyS \not\stSubN \stEnd$ by assumption. \\
  \Cref{item-allend}: First, note that if $\mpChanRole{\mpS}{\roleP} \not\in \dom{\stEnvi}$, then $\mpChanRole{\mpS}{\roleP} \in \dom{\stEnv} \setminus \dom{\stEnvi}$. By \Cref{twotypingenvs}, $\stEnvApp{\stEnv}{\mpChanRole{\mpS}{\roleP}} \stSubN \stEnd$, a contradiction. Thus, we must have $\mpChanRole{\mpS}{\roleP} \in \dom{\stEnvi}$. Moreover, we have $\tySi \not\stSubN \stEnd$: assume for contradiction that $\tySi \stSubN \stEnd$. We know $\tySi \stSubN \stEnd$ iff $\tyS \stSubN \stEnd$ by \Cref{twotypingenvs}. But $\tyS \not\stSubN \stEnd$ by assumption, a contradiction. We have $\tySi \not\stSubN \stEnd$ as required. 

  For any other $\mpC \neq \mpChanRole{\mpS}{\roleP}$, if $\mpC \in \dom{\stEnv}$ then $\stEnvApp{\stEnvi}{\mpC} \stSubN \stEnd$ iff $\stEnvApp{\stEnv}{\mpC} \stSubN \stEnd$ by \Cref{twotypingenvs}. By assumption, we have $\stEnvApp{\stEnv}{\mpC} \stSubN \stEnd \Rightarrow \stEnvApp{\stEnvi}{\mpC}$. On the other hand, if $\mpC \not\in \dom{\stEnv}$ then $\mpC \in \dom{\stEnvi} \setminus \dom{\stEnv}$. Again, apply \Cref{twotypingenvs} to get $\stEnvApp{\stEnvi}{\mpC} \stSubN \stEnd$.

  Thus, $\stEnvi = \stEnvi[0] \stEnvComp \stEnvMap{\mpChanRole{\mpS}{\roleP}}{\tySi}$, with $\stEnvEndP{\stEnvi[0]}$ and $\tySi \not\stSub \stEnd$.
  
\end{proof}

\begin{lemma}
  \label{lem-struc-type}
  If $\stPJudge{\mpEnv}{\mpP}{\stEnv}$ and $\mpP \equiv \mpPi$ then $\stPJudge{\mpEnv}{\mpPi}{\stEnv}$. 
\end{lemma}

\begin{proof}
  By structural induction on $\equiv$. In each case, use type inversion derive the shape of $\stEnv$ and show that $\stEnv$ may also be used to type $\mpP$. 
\end{proof}

\begin{lemma}
  \label{lem-sel-shape}
  Assume $\stPJudge{\mpEnv}{\mpP}{\stEnv}$ and $\stEnv = \stEnv[0] \stEnvComp \stEnvMap{\mpC}{\tyS}$ with $\stEnvEndP{\stEnv[0]}$ and $\stIntPSum{\roleQ}{j \in J}{\probInterval[j]}{\stLab[j]}{\tyS[j]}{\tyT[j]} = \tyS$. Further, assume that for each subterm $\mpRes{\stEnvMap{\mpSi}{\stEnvi}}\mpPi$ of $\mpP$, we have $\stEnvi = \stEnvMap{\mpChanRole{\mpSi}{\rolePi}}{\stEnd}$ for some $\rolePi$. Then, $\mpP$ $\equiv$ $\listres{\mpS}{\mpDefAbbrev{\widetilde{D}}{\mpP[1] \mpPar \ldots \mpP[n]}}$ where:
  \begin{enumerate}
    \item \label{item-p-is-sel} There is exactly one $j \in 1\ldots n$, such that either:
    \begin{enumerate}
      \item \label{item-selP} $\mpP[j] = \mpPSel{\mpC}{\roleQ}{i \in I}{\stLab[i]}{\mpD[i]}{\mpPi[\roleP]}{}{\probIntervali[i]}$ for $I \subseteq J$ and $\setOfIntervalsT{\probIntervali}{i \in J}$ = $\narrowInterval{\removeInterval{\setOfIntervalsT{\probInterval}{i \in J}}{I \setminus J}}$
      \item \label{item-procX} $\mpP[j] = \mpCall{\mpX}{\mpD[1], \ldots, \mpD[l-1], \mpC, \mpD[l+1], \mpD[m]}$.
      \item \label{item-ifX} $\mpP[j] = \mpIf{\mpE}{\mpP[j,1]}{\mpP[j,2]}$ where $\mpP[j,1]$ and ${\mpP[j,2]}$ satisfy \Cref{item-p-is-sel}.
    \end{enumerate}
    \item \label{item-procOrIf} for all $i \in 1\ldots n$ and $i \neq j$ (with $j$ from Item 1 above), either:
    \begin{enumerate}
      \item $\mpP[i] = \mpCall{X}{\mpD[i],\ldots,\mpD[m]}$.
      \item $\mpP[i] = \mpIf{\mpE}{\mpP[i,1]}{\mpP[i,2]}$, where $\mpP[i,1]$ and $\mpP[i,2]$ satisfy \Cref{item-procOrIf}.
    \end{enumerate}
  \end{enumerate}
\end{lemma}

\begin{proof}
  The congruence for $\mpP$ holds by \Cref{lem-nf}, from which we also know that each $\mpP[i]$ for $i \in 1 \ldots n$ is a branching, selection, process call or conditional. Moreover, $\listres{\mpS}{\mpDefAbbrev{\listdef}{\mpP[1] \mpPar \ldots \mpPar \mpP[n]}}$ is also typed by $\stEnv$ by \Cref{lem-struc-type}. First invert $\inferrule{\iruleMPSafeRes}$ to get $\stPJudge{\mpEnv}{\mpDefAbbrev{\listdef}{\mpP[1] \mpPar \ldots \mpPar \mpP[n]}}{\stEnv \stEnvComp \stEnv[1]}$, where $\stEnv[1]$ is the union of all $\stEnvi$ such that $\mpRes{\stEnvMap{\mpSi}{\stEnvi}}\mpPi$ is a subterm of $\mpP$. We know that $\stEnvEndP{\stEnv[1]}$ by assumption. Next, intervert $\inferrule{\iruleMPDef}$ to get $\stPJudge{\mpEnv}{\mpP[1] \mpPar \ldots \mpPar \mpP[n]}{\stEnv \stEnvComp \stEnv[1]}$. Finally, invert $\inferrule{\iruleMPPar}$ to get $\stPJudge{\mpEnv}{\mpP[i]}{\stEnv[i]}$, for all $i \in 1\ldots n$. By \Cref{lem-ty-inv}, $\mpC$ may occur in \emph{only one} of the $\stEnv[i]$'s, say $\stEnv[j]$. By extension, $\mpC$ \emph{only} occurs in $\mpP[j]$. By the contrapositive of \Cref{lem-ty-inv}, $\mpP[j]$ \emph{cannot} be a branching type. Thus, it is a selection, process call or conditional. If $\mpP[j]$ is a selection or process call, it satisfies \Cref{item-selP} or \Cref{item-procX} respectively, and we are done. If it is a conditional, \emph{both} $\mpP[{j,1}]$ and $\mpP[{j,2}]$ are typed by $\stEnv[j]$ (by inversion of $\inferrule{\iruleMPCond}$). Using the same argument as before, we deduce that each $\mpP[{j,1}]$ and $\mpP[{j,2}]$ is a selection, process call or conditional. Once again, if it is a selection or process call,  \Cref{item-selP} or \Cref{item-procX} will be satisfied, respectively. If it is a conditional, we repeat the process. Since the number of nested conditionals is finite (because the process is finite), we must eventually reach a selection or process call, finally satisfying \Cref{item-p-is-sel}.
  As for \Cref{item-procOrIf}, note that we showed $\stPJudge{\mpEnv}{\mpP[i]}{\stEnv[i]}$ with $\stEnvEndP{\stEnv[i]}$ for $i \neq j$. Thus, $\mpP[i]$ \emph{cannot} be a branching or selection process by contrapositive of \Cref{lem-ty-inv}. The only remaining possibilites satisfy \Cref{item-procOrIf}. In the case of conditionals, we will apply a similar recursive argument as above.
\end{proof}

\begin{lemma}
  \label{branchshape}
  Assume $\stPJudge{\mpEnv}{\mpP}{\stEnv}$ and $\stEnv = \stEnv[0] \stEnvComp \stEnvMap{\mpC}{\tyS}$ with $\stEnvEndP{\stEnv[0]}$ and $\stExtSum{\roleQ}{j \in J}{\stChoice{\stLab[j]}{\tyS[j]} \stSeq {\tyT[j]}} = \tyS$. Further, assume that for each subterm $\mpRes{\stEnvMap{\mpSi}{\stEnvi}}\mpPi$ of $\mpP$, we have $\stEnvi = \stEnvMap{\mpChanRole{\mpSi}{\rolePi}}{\stEnd}$ for some $\rolePi$. Then, $\mpP$ $\equiv$ $\listres{\mpS}{\mpDefAbbrev{\widetilde{D}}{\mpP[1] \mpPar \ldots \mpP[n]}}$ where:
  \begin{enumerate}
    \item \label{item-p-is-branch} There is exactly one $j \in 1\ldots n$, such that either:
    \begin{enumerate}
      \item \label{item-branch} $\mpP[j] = \mpBranch{\mpC}{\roleQ}{i \in I}{\stLab[i]}{\mpD[i]}{\mpPi[\roleP]}{}$ for $I \subseteq J$
      \item \label{item-procX-b} $\mpP[j] = \mpCall{\mpX}{\mpD[1], \ldots, \mpD[l-1], \mpC, \mpD[l+1], \mpD[m]}$.
      \item \label{item-ifX-b} $\mpP[j] = \mpIf{\mpE}{\mpP[j,1]}{\mpP[j,2]}$ where $\mpP[j,1]$ and ${\mpP[j,2]}$ satisfy \Cref{item-p-is-branch}.
    \end{enumerate}
    \item \label{item-procOrIf-b} for all $i \in 1\ldots n$ and $i \neq j$ (with $j$ from Item 1 above), either:
    \begin{enumerate}
      \item $\mpP[i] = \mpCall{X}{\mpD[i],\ldots,\mpD[m]}$.
      \item $\mpP[i] = \mpIf{\mpE}{\mpP[i,1]}{\mpP[i,2]}$, where $\mpP[i,1]$ and $\mpP[i,2]$ satisfy \Cref{item-procOrIf-b}.
    \end{enumerate}
  \end{enumerate}
\end{lemma}

\begin{proof}
  Analagous to \Cref{lem-sel-shape}, except we invert $\inferrule{\iruleMPBranch}$ or use \Cref{lem-ty-inv} for branching types instead of selection types.
\end{proof}

\begin{theorem}[Session inversion]
  \label{thm:sessinv}
  Assume $\stPJudge{\emptyset}{\mpBigPar{\roleP \in I}{\mpP[\roleP]}}{\stEnv}$ with each $\mpP[\roleP]$ either being $\mpNil$ (up-to $\equiv$), or playing role $\roleP$ in $\mpS$. Then, $\stEnv = \stEnv[0] \stEnvComp \{\stEnvMap{\mpChanRole{\mpS}{\roleP}}{\tyS[\roleP]}\}_{\roleP \in I'}$ (for some I') with $\stEnvEndP{\stEnv[0]}$. Moreover, $\forall \roleP \in I'$: 
  \begin{enumerate}
    \item if \label{sessinv-sel} $\stIntPSum{\roleQ}{j \in J}{\probInterval[i]}{\stLab[j]}{\tyS[j]}{\tyT[j]}$ = $\tyS[\roleP]$, then $\roleP \in I$ and for some $\mpCtx$, $\mpCtxi$, $K \subseteq J$, and $\setOfIntervalsT{\probIntervali}{i \in K} = \narrowInterval{\removeInterval{\setOfIntervalsT{\probInterval}{i \in J}}{J \setminus K}}$, either:
    \begin{enumerate}
      \item $\mpP[\roleP] \equiv \mpCtxApp{\mpCtx}{\mpPSel{\mpChanRole{\mpS}{\roleP}}{\roleQ}{i \in K}{\stLab[i]}{\mpD[i]}{\mpPi[\roleP]}{}{\probIntervali[i]}}$ or
      \item $\mpP[\roleP] \equiv \mpCtxApp{\mpCtx}{
        \begin{array}{c}
          \mathbf{def \ } \mpX(\mpXArgs) = \mpCtxApp{\mpCtxi}{\mpPSel{y_l}{\roleQ}{i \in K}{\stLab[i]}{\mpD[i]}{\mpPi[\roleP]}{}{\probInterval[i]}} \mathbf{ \ in \ }\\
          \mpCall{\mpX}{\widetilde{\mpV},\mpChanRole{\mpSi[1]}{\roleR[1]},\ldots,\mpChanRole{\mpSi[1]}{\roleR[1]},\ldots,\mpChanRole{\mpSi[l-1]}{\roleR[l-1]},\mpChanRole{\mpS}{\roleP},\mpChanRole{\mpSi[l+1]}{\roleR[l+1]},\ldots,\mpChanRole{\mpSi[n]}{\roleR[n]}}
        \end{array}}$ or
        \item $\mpP[\roleP] \equiv \mpCtxApp{\mpCtx}{\mpIf{\mpE}{\mpP[\roleP ,1]}{\mpP[\roleP ,2]}}$, where each $\mpP[\roleP ,i]$ satisfies \Cref{sessinv-sel}.
    \end{enumerate}
    \item if \label{sessinv-branch} $\stExtSum{\roleQ}{j \in K}{\mpChoice{\stLab[j]}{\tyS[j]}{\tyT[j]}}$ = $\tyS[\roleP]$, then $\roleP \in I$ and for some $\mpCtx$, $\mpCtxi$, $J \subseteq K$, either:
    \begin{enumerate}
      \item $\mpP[\roleP] \equiv \mpCtxApp{\mpCtx}{\mpBranch{\mpChanRole{\mpS}{\roleP}}{\roleQ}{i \in K}{\stLab[i]}{z_i}{\mpPi[\roleP]}{}}$ or
      \item $\mpP[\roleP] \equiv \mpCtxApp{\mpCtx}{
        \begin{array}{c}
          \mathbf{def \ } \mpX(\mpXArgs) = \mpCtxApp{\mpCtxi}{\mpBranch{y_l}{\roleQ}{i \in K}{\stLab[i]}{z_i}{\mpPi[\roleP]}{}} \mathbf{ \ in \ }\\
          \mpCall{\mpX}{\widetilde{\mpV},\mpChanRole{\mpSi[1]}{\roleR[1]},\ldots,\mpChanRole{\mpSi[1]}{\roleR[1]},\ldots,\mpChanRole{\mpSi[l-1]}{\roleR[l-1]},\mpChanRole{\mpS}{\roleP},\mpChanRole{\mpSi[l+1]}{\roleR[l+1]},\ldots,\mpChanRole{\mpSi[n]}{\roleR[n]}}
        \end{array}}$ or
        \item $\mpP[\roleP] \equiv \mpCtxApp{\mpCtx}{\mpIf{\mpE}{\mpP[\roleP ,1]}{\mpP[\roleP ,2]}}$, where each $\mpP[\roleP ,i]$ satisfies \Cref{sessinv-branch}.
    \end{enumerate}
    \item if $\stEnd \stSubN \tyS[\roleP]$ then $\roleP \in I$ implies $\mpP \equiv \mpNil$.
    \item $\forall \roleP \in I \setminus I'$: $\mpP[\roleP] \equiv \mpNil$.
  \end{enumerate}
\end{theorem}

\begin{proof}
  Assume the hypotheses:
    \begin{align}
      &\exists I: \stPJudge{\emptyset}{\mpBigPar{\roleP \in I}{\mpP[\roleP]}}{\stEnv} \\
      &\forall \roleP \in I, \text{ either: } \\
      &\quad \mpP[\roleP] \equiv \mpNil \text{ or } \\
      &\quad \mpP[\roleP] \text{ only plays role } \roleP \text{ in } \mpS
    \end{align}

  By \Cref{lem-ty-inv}, we have $\stEnv = \stEnv[\roleP_{1}] \stEnvComp \ldots \stEnvComp \stEnv[\roleP_{n}]$ such that $I = \{\roleP[1], \ldots, \roleP[n]\}$ and $\forall \roleP \in I: \stPJudge{\emptyset}{\mpP[\roleP]}{\stEnv[\roleP]}$. If $\mpP[\roleP]$ `only plays role $\roleP$ in $\mpS$', we have $\stEnv[\roleP] = \stEnvi[\roleP] \stEnvComp \stEnvMap{\mpChanRole{\mpS}{\roleP}}{\tyS[\roleP]}$ with $\stEnvEndP{\stEnvi[\roleP]}$ and $\tyS[\roleP] \not\stSubN \stEnd$, by Definition \ref{def:guarded-singlerole}.

  Combining all the $\stEnv[\roleP]$'s, we get: $\exists I', \ \stEnv[0]:$ \ $\stEnv = \stEnv[0] \stEnvComp \{\stEnvMap{\mpChanRole{\mpS}{\roleP}}{\tyS[\roleP]}\}_{\roleP \in I'}$ and $\stEnvEndP{\stEnv[0]}$. This satisifes the first part of the thesis. Now we prove each listed claim: \\
  
  \textbf{Claim 1}: If $\tyS[\roleP] \not\stSubN \stEnd$ for some $\roleP \in I'$, then $\roleP \in I$: Assume for contradiction that it is not. Since $\stEnv = \stEnv[\roleP_{1}], \stEnvComp \ldots \stEnvComp \stEnv[\roleP_{n}]$, we must have $\mpChanRole{\mpS}{\roleP} \in \stEnv[\roleP_{k}]$ for some k, with $1 \leq k \leq n$.  But $\stEnv[\roleP_{k}]$ = $\stEnvi[\roleP_{k}] \stEnvComp \stEnvMap{\mpChanRole{\mpS}{\roleP_{k}}}{\tyS[\roleP_{k}]}$, where $\stEnvEndP{\stEnvi[\roleP_{k}]}$. By assumption, $\roleP \not\in I$, so $\roleP \neq \roleP[k]$. Thus, $\mpChanRole{\mpS}{\roleP} \in \dom{\stEnvi[\roleP_{k}]}$ $\Rightarrow$ $\tyS[\roleP] = \stEnd$, a contradiction.

  Now we can examine the two cases for $\mpP[\roleP]$. Case 1 states that $\mpP \equiv \mpNil$, which is not possible. Assume for contradiction it is. Observe that $\mpChanRole{\mpS}{\roleP} \in \dom{\stEnv[\roleP]}$, thus $\mpChanRole{\mpS}{\roleP} \not\in \dom{\stEnv[\roleR]}$, for any $\roleR \neq \roleP$. By the contrapositive of \Cref{lem:fc-typed}, $\mpChanRole{\mpS}{\roleP} \not\in \fc{\mpP[\roleR]}$. If $\mpP \equiv \mpNil$, then $\mpChanRole{\mpS}{\roleP} \not\in \fc{\mpP[\roleP]}$ either, implying $\mpChanRole{\mpS}{\roleP} \not\in \fc{\mpBigPar{\roleP \in P}{\mpP[\roleP]}}$. By \Cref{lem:fc-typed}, $\tyS[\roleP] = \stEnd$, a contradiction
   
  Therefore, it must be the case that $\mpP[\roleP]$ only plays role $\roleP$ in $\mpS$. We apply \Cref{lem-sel-shape} to get the desired shape of $\mpP[\roleP]$: $\mpP[\roleP] \equiv \listres{\mpS}{\mpDefAbbrev{\widetilde{D}}{\mpP[1] \mpPar \ldots \mpP[n]}}$, where exactly 1 $\mpP[i]$ is a selection, process call or conditional statement containing the channel $\mpChanRole{\mpS}{\roleP}$. 
      
  If \Cref{item-selP} is true, then set $\mpCtx = \listres{\mpS}{\mpDefAbbrev{\widetilde{D}}{[] \mpPar \mpP[1] \mpPar \ldots \mpPar \mpP[n]}}$, giving us item (a) and concluding this case. 

  If \Cref{item-procX} is true, then $\mpP[\roleP] \equiv \listres{\mpS}{\mpDefAbbrev{\widetilde{D}}{\mpP[1] \mpPar \ldots \mpP[n]}}$, where exactly 1 $\mpP[i]$ is a process call $\mpX$, with one of its arguments being $\mpChanRole{\mpS}{\roleP}$. However, by \Cref{lem:fc-typed}, this $\mpX$ cannot be free. So it must be one of the definitions in $\widetilde{D}$, giving us:

  \centerline{\(
    \mpP[\roleP] \equiv \listres{\mpS}{\mpDefAbbrev{\widetilde{D_1}}{
      \mpDef{\mpX}{\mpXArgs}{\mpQ}{\mpDefAbbrev{\widetilde{\mpDefD[2]}}{
        \mpCall{\mpX}{\mpD[1], \ldots, \mpChanRole{\mpS}{\roleP}, \ldots \mpD[n]} \mpPar . \; . \mpPar \mpP[n]}}
      }}
  \)}

  If \Cref{item-ifX} is true, there are two possibilites. Suppose both $\mpP[\roleP,1]$ and $\mpP[\roleP,2]$ satisfy \Cref{item-selP} or \Cref{item-procX}. Then, our context $\mpCtx$ is the same as that of case 1. The fact that both $\mpP[\roleP,i]$'s (for $i = 1,2$) satisfy \Cref{sessinv-sel} follows from the cases above, and we are done. Now suppose one (or both) satisfy \Cref{item-ifX} itself. Our context $\mpCtx$ remains the same, but we must show that each $\mpP[\roleP, i]$ satisfies \Cref{sessinv-sel}. By assumption, $\mpP[\roleP, i]$ is a conditional, so we may apply the above argument to it. That is, if both branches of $\mpP[\roleP, i]$ satisfy \Cref{item-procX} or \Cref{item-selP}, our thesis follows from the 2 cases above. If either of them is a conditional, we reach the same point again. However, we are dealing with a finite process, with a finite number of nested conditionals. We keep applying the same argument until each nested branch is reduced to either a selection or process call, after which the conclusion follows from the proofs for \Cref{item-procX} and \Cref{item-selP}.
  
  By \Cref{def:guarded-singlerole}, one of the $y_i$'s \emph{must} be used for input or output in the definition of $\mpX$. In our case, every channel except $\mpChanRole{\mpS}{\roleP}$ is end-typed. So only $\mpChanRole{\mpS}{\roleP}$ may be used for input or output. In fact, it can only be used for output, by contrapositive of \Cref{lem-ty-inv}. 
  
  Next, we know the other $\mpP[i]$'s are either process calls or nested if statements (that only contain process calls at their roots). However, 
  by linearity and the fact that $\mpP[\roleP]$ only has guarded definitions, we cannot have any another process variable $\mpY$ in any of the $\mpP[i]$'s. This is because, if $\mpY$ is guarded, it must use one of its arguments for input or output. But all other channels are end-typed, so $\mpY$ must use $\mpChanRole{\mpS}{\roleP}$. This is not possible due to linearity, as $\mpChanRole{\mpS}{\roleP}$ is already used by $\mpX$. In fact, for the same reason, we cannot have multiple calls to $\mpX$ in parallel either, as this would also require multiple uses of $\mpChanRole{\mpS}{\roleP}$. This gives us a $\mpP[\roleP]$ of the form:

  \centerline{\(
    \begin{array}{c}
    \mpP[\roleP] \equiv \listres{\mpS}{} \ \mathbf{def} \ \widetilde{D_1} \mathbf{ \ in \ } \mathbf{def} \ \mpX(\mpXArgs) = \\[2mm]
     \mpCtxApp{\mpCtxi}{
      \mpPSel{y_l}{\roleQ}{i \in K}{\stLab[i]}{\mpD[i]}{\mpPi[\roleP]}{}{\probInterval[i]}
    } \mathbf{ \ in \ } \\[2mm]
    \mathbf{def} \ \widetilde{D_2} \mathbf{ \ in \ } 
    \mpCall{\mpX}{\mpD[1], \ldots, \mpChanRole{\mpS}{\roleP}, \ldots \mpD[n]}
    \end{array} \\[1mm]
  \)}

  for some context $\mpCtxi$. Lastly, observe that the definitions in $\mpDefD[2]$ are ununsed and we may remove them by the definition of $\equiv$. This means we satisfy \Cref{item-procX-b} for some $\mpCtxi$ and $\mpCtx = \listres{\mpS}{\mpDefAbbrev{\widetilde{\mpDefD[1]}}{[\ ]}}$ 

  \textbf{Claim 2}: The claim is analagous to Claim 1, except we use \Cref{branchshape} instead of \Cref{lem-sel-shape}. \\

  \textbf{Claim 3}: Assume $\stEnd \stSubN \stS[\roleP]$ and $\roleP \in I$. Note that this implies $\stS[\roleP] \stSubN \stEnd$ by \Cref{lem-subend}. The theorem gives us two possibilities: (1) $\mpP[\roleP] \equiv \mpNil$, in which case we are done, or (2) $\mpP[\roleP]$ only plays role $\roleP$ in $\mpS$. We show that the latter is not possible. Assume for contradiction that it is. By definition of `only plays role' (\Cref{def:onlyrole}), $\stEnv[\roleP] = \stEnvi[\roleP] \stEnvComp \stEnvMap{\mpChanRole{\mpS}{\roleP}}{\tyS[\roleP]}$ for $\stS[\roleP] \not\stSubN \stEnd$, a contradiction. \\ 

  \textbf{Claim 4}: Assume $\roleP \in I \setminus I'$. As before, we consider the two possibilities in the hypothesis: (1) $\mpP[\roleP] \equiv \mpNil$, in which case we are done, or (2) $\mpP[\roleP]$ only plays role $\roleP$ in $\mpS$. This case is once again, not possible. Assume for contradiction that it is. By definition of `only plays role' (\Cref{def:onlyrole}), $\stEnv[\roleP] = \stEnvi[\roleP] \stEnvComp \stEnvMap{\mpChanRole{\mpS}{\roleP}}{\tyS[\roleP]}$ for $\stS[\roleP] \not\stSubN \stEnd$. We have shown $\stEnv = \stEnv[0] \stEnvComp \{\stEnvMap{\mpChanRole{\mpS}{\roleP}}\}_{\roleP \in I'}$. Since $\stS[\roleP] \not\stSubN \stEnd$, we cannot have $\mpChanRole{\mpS}{\roleP} \in \dom{\stEnv[0]}$, and we must have $\roleP \in I'$, a contradiction. 
  \end{proof}

\setlength{\baselineskip}{0pt} 

{\renewcommand*\MakeUppercase[1]{#1}%
\printbibliography[heading=bibintoc,title={\bibtitle}]}

@article{lessIsMore,
author = {Scalas, Alceste and Yoshida, Nobuko},
title = {Less is more: multiparty session types revisited},
year = {2019},
issue_date = {January 2019},
publisher = {Association for Computing Machinery},
address = {New York, NY, USA},
volume = {3},
number = {POPL},
url = {https://doi.org/10.1145/3290343},
doi = {10.1145/3290343},
journal = {Proc. ACM Program. Lang.},
month = {jan},
articleno = {30},
numpages = {29}
}

@InProceedings{veryGentleIntro,
author="Yoshida, Nobuko
and Gheri, Lorenzo",
editor="Hung, Dang Van
and D{\textasciiacute}Souza, Meenakshi",
title="A Very Gentle Introduction to Multiparty Session Types",
booktitle="Distributed Computing and Internet Technology",
year="2020",
publisher="Springer International Publishing",
address="Cham",
pages="73--93",
isbn="978-3-030-36987-3"
}

@InProceedings{introToBST,
author="Honda, Kohei
and Vasconcelos, Vasco T.
and Kubo, Makoto",
editor="Hankin, Chris",
title="Language primitives and type discipline for structured communication-based programming",
booktitle="Programming Languages and Systems",
year="1998",
publisher="Springer Berlin Heidelberg",
address="Berlin, Heidelberg",
pages="122--138",
isbn="978-3-540-69722-0"
}

@article{gayAndHole,
  title={Subtyping for session types in the pi calculus},
  author={Simon J. Gay and Malcolm Hole},
  journal={Acta Informatica},
  year={2005},
  volume={42},
  pages={191-225},
  url={https://api.semanticscholar.org/CorpusID:25694318}
}

@article{consistency,
  TITLE = {{Parameterised Multiparty Session Types}},
  AUTHOR = {Pierre-Malo Denielou and Nobuko Yoshida and Andi Bejleri and Raymond Hu},
  URL = {https://lmcs.episciences.org/924},
  DOI = {10.2168/LMCS-8(4:6)2012},
  JOURNAL = {{Logical Methods in Computer Science}},
  VOLUME = {{Volume 8, Issue 4}},
  YEAR = {2012},
  MONTH = Oct,
}

@InProceedings{introToBST2,
author="Honda, Kohei",
editor="Best, Eike",
title="Types for dyadic interaction",
booktitle="CONCUR'93",
year="1993",
publisher="Springer Berlin Heidelberg",
address="Berlin, Heidelberg",
pages="509--523",
isbn="978-3-540-47968-0"
}

@InProceedings{introToBST3,
author="Takeuchi, Kaku
and Honda, Kohei
and Kubo, Makoto",
editor="Halatsis, Costas
and Maritsas, Dimitrios
and Philokyprou, George
and Theodoridis, Sergios",
title="An interaction-based language and its typing system",
booktitle="PARLE'94 Parallel Architectures and Languages Europe",
year="1994",
publisher="Springer Berlin Heidelberg",
address="Berlin, Heidelberg",
pages="398--413",
isbn="978-3-540-48477-6"
}

@article{introToMPST,
author = {Honda, Kohei and Yoshida, Nobuko and Carbone, Marco},
title = {Multiparty Asynchronous Session Types},
year = {2016},
issue_date = {March 2016},
publisher = {Association for Computing Machinery},
address = {New York, NY, USA},
volume = {63},
number = {1},
issn = {0004-5411},
url = {https://doi.org/10.1145/2827695},
doi = {10.1145/2827695},
journal = {J. ACM},
month = {mar},
articleno = {9},
numpages = {67}
}

@article{wrongProoflessismore,
title = {Lightening global types},
journal = {Journal of Logical and Algebraic Methods in Programming},
volume = {84},
number = {5},
pages = {708-729},
year = {2015},
issn = {2352-2208},
doi = {https://doi.org/10.1016/j.jlamp.2015.06.003},
url = {https://www.sciencedirect.com/science/article/pii/S235222081500053X},
author = {Tzu-Chun Chen}
}

@article{prast,
author = {Das, Ankush and Wang, Di and Hoffmann, Jan},
title = {Probabilistic Resource-Aware Session Types},
year = {2023},
issue_date = {January 2023},
publisher = {Association for Computing Machinery},
address = {New York, NY, USA},
volume = {7},
number = {POPL},
url = {https://doi.org/10.1145/3571259},
doi = {10.1145/3571259},
journal = {Proc. ACM Program. Lang.},
month = {jan},
articleno = {66},
numpages = {32}
}

@inproceedings{intervalsjour,
  author       = {Bogdan Aman and
                  Gabriel Ciobanu},
  editor       = {Agata Ciabattoni and
                  Elaine Pimentel and
                  Ruy J. G. B. de Queiroz},
  title        = {Interval Probability for Sessions Types},
  booktitle    = {Logic, Language, Information, and Computation - 28th International
                  Workshop, WoLLIC 2022, Ia{\c{s}}i, Romania, September 20-23, 2022,
                  Proceedings},
  series       = {Lecture Notes in Computer Science},
  volume       = {13468},
  pages        = {123--140},
  publisher    = {Springer},
  year         = {2022},
  url          = {https://doi.org/10.1007/978-3-031-15298-6\_8},
  doi          = {10.1007/978-3-031-15298-6\_8},
  bibsource    = {dblp computer science bibliography, https://dblp.org}
}

@InProceedings{inversoConcur2020,
  author =	{Inverso, Omar and Melgratti, Hern\'{a}n and Padovani, Luca and Trubiani, Catia and Tuosto, Emilio},
  title =	{{Probabilistic Analysis of Binary Sessions}},
  booktitle =	{31st International Conference on Concurrency Theory (CONCUR 2020)},
  pages =	{14:1--14:21},
  series =	{Leibniz International Proceedings in Informatics (LIPIcs)},
  ISBN =	{978-3-95977-160-3},
  ISSN =	{1868-8969},
  year =	{2020},
  volume =	{171},
  editor =	{Konnov, Igor and Kov\'{a}cs, Laura},
  publisher =	{Schloss Dagstuhl -- Leibniz-Zentrum f{\"u}r Informatik},
  address =	{Dagstuhl, Germany},
  URL =		{https://drops.dagstuhl.de/entities/document/10.4230/LIPIcs.CONCUR.2020.14},
  URN =		{urn:nbn:de:0030-drops-128264},
  doi =		{10.4230/LIPIcs.CONCUR.2020.14}
}

@conference{prismbio,
title = "Probabilistic model checking of complex biological pathways",
author = "John Heath and Marta Kwiatkowska and Gethin Norman and David Parker and Oksana Tymchyshyn",
year = "2006",
month = jan,
day = "1",
language = "English",
pages = "32--47",
note = "Proceedings of Computational Methods in Systems Biology (CMSB'06) ; Conference date: 01-01-2006",
}

@article{prismsec,
author = {Norman, Gethin and Shmatikov, Vitaly},
title = {Analysis of probabilistic contract signing},
year = {2006},
issue_date = {November 2006},
publisher = {IOS Press},
address = {NLD},
volume = {14},
number = {6},
issn = {0926-227X},
journal = {J. Comput. Secur.},
month = {nov},
pages = {561–589},
numpages = {29}
}

@article{introToCoherency,
  author       = {Pierre{-}Malo Deni{\'{e}}lou and
                  Nobuko Yoshida and
                  Andi Bejleri and
                  Raymond Hu},
  title        = {Parameterised Multiparty Session Types},
  journal      = {Log. Methods Comput. Sci.},
  volume       = {8},
  number       = {4},
  year         = {2012},
  url          = {https://doi.org/10.2168/LMCS-8(4:6)2012},
  doi          = {10.2168/LMCS-8(4:6)2012},
  bibsource    = {dblp computer science bibliography, https://dblp.org}
}

@article{probPiSecurity,
title = {A framework for analyzing probabilistic protocols and its application to the Partial Secrets Exchange},
journal = {Theoretical Computer Science},
volume = {389},
number = {3},
pages = {512-527},
year = {2007},
note = {Semantic and Logical Foundations of Global Computing},
issn = {0304-3975},
doi = {https://doi.org/10.1016/j.tcs.2007.09.006},
url = {https://www.sciencedirect.com/science/article/pii/S0304397507006652},
author = {Konstantinos Chatzikokolakis and Catuscia Palamidessi}
}

@InProceedings{chorPrism,
author="Carbone, Marco
and Veschetti, Adele",
editor="Castellani, Ilaria
and Tiezzi, Francesco",
title="A Probabilistic Choreography Language for PRISM",
booktitle="Coordination Models and Languages",
year="2024",
publisher="Springer Nature Switzerland",
address="Cham",
pages="20--37",
isbn="978-3-031-62697-5"
}

@INPROCEEDINGS{modelCheckProbPi,
  author={Norman, Gethin and Palamidessi, Catuscia and Parker, David and Wu, Peng},
  booktitle={Fourth International Conference on the Quantitative Evaluation of Systems (QEST 2007)}, 
  title={Model checking the probabilistic pi-calculus}, 
  year={2007},
  volume={},
  number={},
  pages={169-178},
  doi={10.1109/QEST.2007.31}
}

@online{sessPL,
  author = {Simon Fowler},
  title = {Session Types in Programming Languages: A Collection of Implementations},
  year = 2017,
  url = {https://groups.inf.ed.ac.uk/abcd/session-implementations.html},
}

@inproceedings{prismTool,
author={M. Kwiatkowska and G. Norman and D. Parker},
title={{PRISM} 4.0: Verification of Probabilistic Real-time Systems},
booktitle={Proc. 23rd International Conference on Computer Aided Verification (CAV'11)},
year={2011},
editor={G. Gopalakrishnan and S. Qadeer},
pages={585--591},
organization={},
publisher={Springer},
series={LNCS},
volume={6806},
address={},
month={},
note={},
key={}
}

@masterthesis{ionas,
title={Top-Down Multiparty Session Types - Subject Reduction Theorem and Probabilities},
author={Anonymous Author},
year={2024},
school={University of Oxford}
}

@article{standardTyping,
   title={Precise subtyping for synchronous multiparty sessions},
   volume={203},
   ISSN={2075-2180},
   url={http://dx.doi.org/10.4204/EPTCS.203.3},
   DOI={10.4204/eptcs.203.3},
   journal={Electronic Proceedings in Theoretical Computer Science},
   publisher={Open Publishing Association},
   author={Dezani-Ciancaglini, Mariangiola and Ghilezan, Silvia and Jakšić, Svetlana and Pantović, Jovanka and Yoshida, Nobuko},
   year={2016},
   month=feb, pages={29–43} }

@InProceedings{prismOG,
author="Kwiatkowska, Marta
and Norman, Gethin
and Parker, David",
editor="Field, Tony
and Harrison, Peter G.
and Bradley, Jeremy
and Harder, Uli",
title="PRISM: Probabilistic Symbolic Model Checker",
booktitle="Computer Performance Evaluation: Modelling Techniques and Tools",
year="2002",
publisher="Springer Berlin Heidelberg",
address="Berlin, Heidelberg",
pages="200--204",
isbn="978-3-540-46029-9"
}

@inproceedings{reactMods,
  author    = {Alur, Rajeev and Henzinger, Thomas A.},
  title     = {Reactive Modules},
  booktitle = {Proceedings of the 11th Annual IEEE Symposium on Logic in Computer Science},
  series    = {LICS '96},
  year      = {1996},
  pages     = {207--218},
  publisher = {IEEE Computer Society},
  address   = {Washington, DC, USA},
  doi       = {10.1109/LICS.1996.561320}
}

@article{liveness1,
  author       = {Rob van Glabbeek and
                  Peter H{\"{o}}fner and
                  Ross Horne},
  title        = {Assuming Just Enough Fairness to make Session Types Complete for Lock-freedom},
  journal      = {CoRR},
  volume       = {abs/2104.14226},
  year         = {2021},
  url          = {https://arxiv.org/abs/2104.14226},
  eprinttype    = {arXiv},
  eprint       = {2104.14226},
  bibsource    = {dblp computer science bibliography, https://dblp.org}
}

@article{liveness2,
author = {Owicki, Susan and Lamport, Leslie},
title = {Proving Liveness Properties of Concurrent Programs},
year = {1982},
issue_date = {July 1982},
publisher = {Association for Computing Machinery},
address = {New York, NY, USA},
volume = {4},
number = {3},
issn = {0164-0925},
url = {https://doi.org/10.1145/357172.357178},
doi = {10.1145/357172.357178},
journal = {ACM Trans. Program. Lang. Syst.},
month = {jul},
pages = {455–495},
numpages = {41}
}

@article{introToIMDPs,
title = {Bounded-parameter Markov decision processes},
journal = {Artificial Intelligence},
volume = {122},
number = {1},
pages = {71-109},
year = {2000},
issn = {0004-3702},
doi = {https://doi.org/10.1016/S0004-3702(00)00047-3},
url = {https://www.sciencedirect.com/science/article/pii/S0004370200000473},
author = {Robert Givan and Sonia Leach and Thomas Dean}
}

@misc{prismNotes,
  author = {Dave Parker},
  title = {Probabilistic Model Checking Lecture Notes},
  howpublished = {\url{https://www.prismmodelchecker.org/lectures/pmc/14-mdp\%20model\%20checking.pdf}},
  year = {2024}
}

@article{fairness1,
  title={Model checking for a probabilistic branching time logic with fairness},
  author={Baier, Christel and Kwiatkowska, Marta},
  journal={Distributed Computing},
  volume={11},
  number={3},
  pages={125--155},
  year={1998},
  publisher={Springer}
}

@InProceedings{fairness2,
author="Baier, Christel
and Groesser, Marcus
and Ciesinski, Frank",
editor="Liu, Zhiming
and Ravn, Anders P.",
title="Quantitative Analysis under Fairness Constraints",
booktitle="Automated Technology for Verification and Analysis",
year="2009",
publisher="Springer Berlin Heidelberg",
address="Berlin, Heidelberg",
pages="135--150",
isbn="978-3-642-04761-9"
}

@article{rewardsPRISM,
  title={Model checking expected time and expected reward formulae with random time bounds},
  author={Kwiatkowska, Marta and Norman, Gethin and Pacheco, Ant{\'o}nio},
  journal={Computers \& Mathematics with Applications},
  volume={51},
  number={2},
  pages={305--316},
  year={2006},
  publisher={Elsevier}
}

@PhDThesis{davesThesis,
author={D. Parker},
title={Implementation of Symbolic Model Checking for Probabilistic Systems},
school={University of Birmingham},
year={2002},
type={},
address={},
month={},
note={},
key={}
}

@PhDThesis{ankushThesis,
author={A. Das},
title={Resource-Aware Session Types for Digital Contracts},
school={Carnegie Mellon University},
year={2021},
type={},
address={},
month={April},
note={},
key={}
}

@article{bitcoin,
author = {Bistarelli, Stefano and Nicola, Rocco and Galletta, Letterio and Laneve, Cosimo and Mercanti, Ivan and Veschetti, Adele},
year = {2021},
month = {12},
pages = {},
title = {Stochastic modeling and analysis of the bitcoin protocol in the presence of block communication delays},
volume = {35},
journal = {Concurrency and Computation: Practice and Experience},
doi = {10.1002/cpe.6749}
}

@article{bitcoinImposs,
author = {Fischer, Michael J. and Lynch, Nancy A. and Paterson, Michael S.},
title = {Impossibility of distributed consensus with one faulty process},
year = {1985},
issue_date = {April 1985},
publisher = {Association for Computing Machinery},
address = {New York, NY, USA},
volume = {32},
number = {2},
issn = {0004-5411},
url = {https://doi.org/10.1145/3149.214121},
doi = {10.1145/3149.214121},
journal = {J. ACM},
month = apr,
pages = {374–382},
numpages = {9}
}

@inproceedings{scribble,
  author = {Nobuko Yoshida and Raymond Hu and Rumyana Neykova and Nicholas Ng},
  title = {{The Scribble Protocol Language}},
  booktitle = {8th International Symposium on Trustworthy Global Computing},
  series = {LNCS},
  volume = {8358},
  pages = {22--41},
  publisher = {Springer},
  year = 2013
}

@misc{prismSem,
    title = {PRISM Documentation},
    url = {https://www.prismmodelchecker.org/doc/semantics.pdf},
    author = {},
    year = {},
    note = {Accessed in September, 2024}
}

\end{document}